\documentclass[onecolumn
]{IEEEtran}
\usepackage{graphicx,color}
\usepackage{latexsym}
\usepackage{amssymb}
\usepackage{amsmath,bm}
\usepackage{array}
\usepackage{upgreek}

\usepackage[T1]{fontenc}
\usepackage{lmodern}
\usepackage{textcomp}
\usepackage{mathrsfs}

\begin{document}


\arraycolsep 0.5mm 


\newcommand{\Fig}{FigSn}



%
%
\newcommand{\bc}{\begin{center}}  %
\newcommand{\ec}{\end{center}}
\newcommand{\befi}{\begin{figure}[h]}  %
\newcommand{\enfi}{\end{figure}}
\newcommand{\bsb}{\begin{shadebox}\begin{center}} %
\newcommand{\esb}{\end{center}\end{shadebox}}
\newcommand{\bs}{\begin{screen}}     %
\newcommand{\es}{\end{screen}}
\newcommand{\bib}{\begin{itembox}}   %
\newcommand{\eib}{\end{itembox}}
\newcommand{\bit}{\begin{itemize}}   %
\newcommand{\eit}{\end{itemize}}
\newcommand{\defeq}{:=}
\newcommand{\qed}{\hbox{\rule[-2pt]{3pt}{6pt}}}
\newcommand{\beq}{\begin{equation}}
\newcommand{\eeq}{\end{equation}}
\newcommand{\beqa}{\begin{eqnarray}}
\newcommand{\eeqa}{\end{eqnarray}}
\newcommand{\beqno}{\begin{eqnarray*}}
\newcommand{\eeqno}{\end{eqnarray*}}
\newcommand{\ba}{\begin{array}}
\newcommand{\ea}{\end{array}}
\newcommand{\vc}[1]{\mbox{\boldmath $#1$}}
\newcommand{\lvc}[1]{\mbox{\scriptsize \boldmath $#1$}}
\newcommand{\svc}[1]{\mbox{\scriptsize\boldmath $#1$}}

\newcommand{\wh}{\hat}
\newcommand{\wt}{\tilde} 

\newcommand{\ts}{\textstyle}
\newcommand{\ds}{\displaystyle}
\newcommand{\scs}{\scriptstyle}
\newcommand{\vep}{\varepsilon}
\newcommand{\rhp}{\rightharpoonup}
\newcommand{\cl}{\circ\!\!\!\!\!-}
\newcommand{\bcs}{\dot{\,}.\dot{\,}}
\newcommand{\eqv}{\Leftrightarrow}
\newcommand{\leqv}{\Longleftrightarrow}

\newtheorem{co}{Corollary} 
\newtheorem{lm}{Lemma} 
\newtheorem{Ex}{Example} 
\newtheorem{Th}{Theorem}
\newtheorem{df}{Definition} 
\newtheorem{pr}{Property} 
\newtheorem{pro}{Proposition} 
\newtheorem{rem}{Remark}

\newtheorem{cd}{Condition} 

\newcommand{\lcv}{convex } 

\newcommand{\hugel}{{\arraycolsep 0mm
                    \left\{\ba{l}{\,}\\{\,}\ea\right.\!\!}}
\newcommand{\Hugel}{{\arraycolsep 0mm
                    \left\{\ba{l}{\,}\\{\,}\\{\,}\ea\right.\!\!}}
\newcommand{\HUgel}{{\arraycolsep 0mm
                    \left\{\ba{l}{\,}\\{\,}\\{\,}\vspace{-1mm}
                    \\{\,}\ea\right.\!\!}}
\newcommand{\huger}{{\arraycolsep 0mm
                    \left.\ba{l}{\,}\\{\,}\ea\!\!\right\}}}
\newcommand{\Huger}{{\arraycolsep 0mm
                    \left.\ba{l}{\,}\\{\,}\\{\,}\ea\!\!\right\}}}
\newcommand{\HUger}{{\arraycolsep 0mm
                    \left.\ba{l}{\,}\\{\,}\\{\,}\vspace{-1mm}
                    \\{\,}\ea\!\!\right\}}}

\newcommand{\hugebl}{{\arraycolsep 0mm
                    \left[\ba{l}{\,}\\{\,}\ea\right.\!\!}}
\newcommand{\Hugebl}{{\arraycolsep 0mm
                    \left[\ba{l}{\,}\\{\,}\\{\,}\ea\right.\!\!}}
\newcommand{\HUgebl}{{\arraycolsep 0mm
                    \left[\ba{l}{\,}\\{\,}\\{\,}\vspace{-1mm}
                    \\{\,}\ea\right.\!\!}}
\newcommand{\hugebr}{{\arraycolsep 0mm
                    \left.\ba{l}{\,}\\{\,}\ea\!\!\right]}}
\newcommand{\Hugebr}{{\arraycolsep 0mm
                    \left.\ba{l}{\,}\\{\,}\\{\,}\ea\!\!\right]}}
\newcommand{\HUgebr}{{\arraycolsep 0mm
                    \left.\ba{l}{\,}\\{\,}\\{\,}\vspace{-1mm}
                    \\{\,}\ea\!\!\right]}}

\newcommand{\hugecl}{{\arraycolsep 0mm
                    \left(\ba{l}{\,}\\{\,}\ea\right.\!\!}}
\newcommand{\Hugecl}{{\arraycolsep 0mm
                    \left(\ba{l}{\,}\\{\,}\\{\,}\ea\right.\!\!}}
\newcommand{\hugecr}{{\arraycolsep 0mm
                    \left.\ba{l}{\,}\\{\,}\ea\!\!\right)}}
\newcommand{\Hugecr}{{\arraycolsep 0mm
                    \left.\ba{l}{\,}\\{\,}\\{\,}\ea\!\!\right)}}

\newcommand{\hugepl}{{\arraycolsep 0mm
                    \left|\ba{l}{\,}\\{\,}\ea\right.\!\!}}
\newcommand{\Hugepl}{{\arraycolsep 0mm
                    \left|\ba{l}{\,}\\{\,}\\{\,}\ea\right.\!\!}}
\newcommand{\hugepr}{{\arraycolsep 0mm
                    \left.\ba{l}{\,}\\{\,}\ea\!\!\right|}}
\newcommand{\Hugepr}{{\arraycolsep 0mm
                    \left.\ba{l}{\,}\\{\,}\\{\,}\ea\!\!\right|}}

\newenvironment{jenumerate}
	{\begin{enumerate}\itemsep=-0.25em \parindent=1zw}{\end{enumerate}}
\newenvironment{jdescription}
	{\begin{description}\itemsep=-0.25em \parindent=1zw}{\end{description}}
\newenvironment{jitemize}
	{\begin{itemize}\itemsep=-0.25em \parindent=1zw}{\end{itemize}}
\renewcommand{\labelitemii}{$\cdot$}

\newcommand{\iro}[2]{{\color[named]{#1}#2\normalcolor}}
\newcommand{\irr}[1]{{\color[named]{Black}#1\normalcolor}}

\newcommand{\irb}[1]{{\color[named]{Black}#1\normalcolor}}

\newcommand{\irg}[1]{{\color[named]{Black}#1\normalcolor}}

\newcommand{\irBl}[1]{{\color[named]{Black}#1\normalcolor}}
\newcommand{\irWh}[1]{{\color[named]{White}#1\normalcolor}}

\newcommand{\irY}[1]{{\color[named]{Yellow}#1\normalcolor}}
\newcommand{\irO}[1]{{\color[named]{Black}#1\normalcolor}}
\newcommand{\irBr}[1]{{\color[named]{Black}#1\normalcolor}}
\newcommand{\IrBr}[1]{{\color[named]{Black}#1\normalcolor}}
\newcommand{\irBw}[1]{{\color[named]{Brown}#1\normalcolor}}
\newcommand{\irPk}[1]{{\color[named]{Magenta}#1\normalcolor}}
\newcommand{\irCb}[1]{{\color[named]{CadetBlue}#1\normalcolor}}

\newcommand{\irOlg}[1]{{\color[named]{Black}#1\normalcolor}}

\newcommand{\irAU}[1]{{\color[named]{Black}#1\normalcolor}}
\newcommand{\irAE}[1]{{\color[named]{Black}#1\normalcolor}}
\renewcommand{\irAU}[1]{{\color[named]{Black}#1\normalcolor}}
\renewcommand{\irAE}[1]{{\color[named]{Black}#1\normalcolor}}

\newcommand{\irRevA}[1]{{\color[named]{Blue}#1\normalcolor}}
\newcommand{\irRevB}[1]{{\color[named]{Red}#1\normalcolor}}
\newcommand{\irRevC}[1]{{\color[named]{Red}#1\normalcolor}}

\renewcommand{\irRevA}[1]{{\color[named]{Black}#1\normalcolor}}
\renewcommand{\irRevB}[1]{{\color[named]{Black}#1\normalcolor}}
\renewcommand{\irRevC}[1]{{\color[named]{Black}#1\normalcolor}}

%
%
\newcommand{\lcov}{
                     convex }

\newcommand{\cars}{s}
\newcommand{\sigNi}{\sigma_{N_i}^2}
\newcommand{\sigN}{\sigma_{N}^2}

\newcommand{\cef}{c_i}
\newcommand{\cefsq}{c_i^2}

\newcommand{\Iset}{L}

\newcommand{\IsetA}{{\Lambda_L}}
\newcommand{\IsetB}{{\Lambda_K}}

\newcommand{\Ntn}{\mbox{\boldmath $N$}}
\newcommand{\lNtn}{\mbox{\scriptsize\boldmath $N$}}
\newcommand{\Nitn}{\mbox{\boldmath $N$}_i}
\newcommand{\lNitn}{\mbox{\scriptsize\boldmath $N$}_i}
\newcommand{\Nost}{N_{0,t}}
\newcommand{\Nast}{N_{1,t}}
\newcommand{\Nlst}{N_{L,t}}

\newcommand{\tinbNs}{\tilde{N}
                    }
\newcommand{\tiNs}{\tilde{\mbox{\boldmath $N$}}
                  }
\newcommand{\tilNs}{\tilde{\mbox{\scriptsize\boldmath$N$}}
                   }
\newcommand{\Xotn}{\mbox{\boldmath $X$}_0}
\newcommand{\lXotn}{\mbox{\scriptsize\boldmath $X$}_0}
\newcommand{\Xost}{X_{0,t}}

\newcommand{\Xatn}{\mbox{\boldmath $X$}_1}
\newcommand{\Xast}{X_{1}(t)}

\newcommand{\Xbtn}{\mbox{\boldmath $X$}_2}
\newcommand{\Xbst}{X_{2}(t)}

\newcommand{\Xltn}{\mbox{\boldmath $X$}_L}
\newcommand{\Xlst}{X_{L}(t)}
\newcommand{\Xlsn}{X_{L}(n)}

\newcommand{\Xitn}{\mbox{\boldmath $X$}_i}
\newcommand{\lXitn}{\mbox{\scriptsize\boldmath $X$}_i}
\newcommand{\Xisa}{X_{i}(1)}
\newcommand{\Xisb}{X_{i}(2)}
\newcommand{\Xist}{X_{i}(t)}
\newcommand{\Xisn}{X_{i}(n)}
\newcommand{\Xtn}{\mbox{\boldmath $X$}}

\newcommand{\hatXotn}{\hat{\mbox{\boldmath $X$}}_0}
\newcommand{\hatXost}{\hat{X}_{0,t}}

\newcommand{\tiXs}{
                  {\mbox{\boldmath $Y$}}
                  }
\newcommand{\tilXs}{
                   {\mbox{\scriptsize\boldmath $Y$}}
                   }

\newcommand{\Zatn}{\mbox{\boldmath $Z$}_1}
\newcommand{\lZatn}{\mbox{\scriptsize\boldmath $Z$}_1}
\newcommand{\Zbtn}{\mbox{\boldmath $Z$}_2}
\newcommand{\lZbtn}{\mbox{\scriptsize\boldmath $Z$}_2}

\newcommand{\rdf}{J}  

\newcommand{\Dff}{-}  
\newcommand{\coS}{S^{\rm c}} 

\newcommand{\piso}{\pi(k_1)} 
\newcommand{\pisi}{\pi(k_i)} 
\newcommand{\pisiadd}{\pi(k_{i+1})} 
\newcommand{\pisimo}{\pi(k_{i-1})} 
\newcommand{\pisj}{\pi(k_j)} 
\newcommand{\pisjmo}{\pi(k_{j-1})} 
\newcommand{\pisjadd}{\pi(k_{j+1})} 
\newcommand{\piss}{\pi(k_s)} 
\newcommand{\pissmo}{\pi(k_{s-1})} 
\newcommand{\pios}{\pi(S)} 

\newcommand{\pibi}{\pi(B_i)} 
\newcommand{\picobi}{\pi(S\Dff B_{i})}
\newcommand{\pibimo}{\pi(B_{i-1})} 
\newcommand{\picobimo}{\pi(S\Dff B_{i-1})}
\newcommand{\pibj}{\pi(B_j)} 
\newcommand{\picobj}{\pi(S\Dff B_{j})}
\newcommand{\pibs}{\pi(B_s)} 
\newcommand{\pibsmo}{\pi(B_{s-1})} 

\newcommand{\maho}{many-help-one } 
\newcommand{\Mho}{Many-help-one } 
\newcommand{\oho}{one-helps-one } 
\newcommand{\RateDist}{source coding } 

\newcommand{\One}{\rm (i)}
\newcommand{\Two}{\rm (ii)}
\newcommand{\Thr}{\rm (iii)}
\newcommand{\Fou}{\rm (iv)}
\newcommand{\Fiv}{\rm (v)}

\newcommand{\D}{\mbox{\rm d}} %
\newcommand{\E}{\mbox{\rm E}} %

\newcommand{\conv}{\mbox{\rm conv}} %
\newcommand{\rsub}{\empty}

\newcommand{\DisT}{\Sigma_d}
\newcommand{\DisTi}{\Sigma_{\tilde{d}}}
\newcommand{\Npre}{\preceq{\!\!\!\!\!|\:\:}}
\newcommand{\EP}[1]
{
\ts \frac{1}{2\pi{\rm e}}{\rm e}^{\scriptstyle \frac{2}{n}h(#1)}
}
\newcommand{\CdEP}[2]
{
\ts \frac{1}{2\pi{\rm e}}{\rm e}^{\frac{2}{n}
h(\scriptstyle #1|\scriptstyle #2)}
}
\newcommand{\MEq}[1]{\stackrel{
{\rm (#1)}}{=}}

\newcommand{\MLeq}[1]{\stackrel{
{\rm (#1)}}{\leq}}

\newcommand{\ML}[1]{\stackrel{
{\rm (#1)}}{<}}

\newcommand{\MGeq}[1]{\stackrel{
{\rm (#1)}}{\geq}}

\newcommand{\MG}[1]{\stackrel{
{\rm (#1)}}{>}}

\newcommand{\MPreq}[1]{\stackrel{
{\rm (#1)}}{\preceq}}

\newcommand{\MSueq}[1]{\stackrel{
{\rm (#1)}}{\succeq}}

\newcommand{\auxan}{{X}^n}
\newcommand{\auxbn}{{U}^n}
\newcommand{\rvxn}{\empty}
\newcommand{\vauxa}{{\vc X}}
\newcommand{\vauxb}{{\vc U}}
\newcommand{\vx}{{\empty}}
\newcommand{\lvauxa}{{\lvc X}}
\newcommand{\lvauxb}{{\lvc U}}
\newcommand{\lvx}{{\empty}}

\newcommand{\iN}{\rm (in)}
\newcommand{\ouT}{\rm (out)}

\newcommand{\markov}{\leftrightarrow}

\newcommand{\nbn}{\frac{1}{n}}
\newcommand{\ra}{\rightarrow}
\newcommand{\la}{\leftarrow}
\newcommand{\ldo}{\ldots}
\newcommand{\typi}{A_{\epsilon }^{n}}
\newcommand{\bx}{\hspace*{\fill}$\Box$}
\newcommand{\pa}{\vert}
\newcommand{\ignore}[1]{}

\newcommand{\Cls}{class NL}
\newcommand{\vSpa}{\vspace{0.3mm}}
\newcommand{\Prmt}{\zeta}
\newcommand{\pj}{\omega_n}

\newcommand{\Vcx}{\mbox{\boldmath $x$}}
\newcommand{\Vcy}{\mbox{\boldmath $y$}}

\newcommand{\nth}{\empty}

\newcommand{\VarXun}{X^n}
\newcommand{\VarYun}{Y^n}
\newcommand{\VarZum}{Y^m}

\newcommand{\VarX}{X}
\newcommand{\VarY}{Y}
\newcommand{\VarZ}{Z}

\newcommand{\calVarX}{{\cal X}}
\newcommand{\calVarY}{{\cal Y}}
\newcommand{\calVarZ}{\cal Z}

\newcommand{\calVarXun}{{\cal X}^n}
\newcommand{\calVarYun}{{\cal Y}^n}
\newcommand{\calVarZum}{{\cal Z}^m}

\newcommand{\Var}{\mbox{\bf Var}}  

\newcommand{\Dist}[1]{{#1}}

\newcommand{\OMeg}[1]{\tilde{Y}_{#1}^m}




%
%

\newcommand{\varx}{x}
\newcommand{\varxun}{x^n}
\newcommand{\varxa}{x_{1}}
\newcommand{\varxb}{x_{2}}
\newcommand{\varxn}{x_{n}}
\newcommand{\varxt}{x_{t}}

\newcommand{\VarXa}{X_{1}}
\newcommand{\VarXb}{X_{2}}
\newcommand{\VarXn}{X_{n}}
\newcommand{\VarXt}{X_{t}}

\newcommand{\vary}{y}
\newcommand{\varyun}{y^n}
\newcommand{\varya}{y_{1}}
\newcommand{\varyb}{y_{2}}
\newcommand{\varyn}{y_{n}}
\newcommand{\varyt}{y_{t}}

\newcommand{\VarYa}{Y_{1}}
\newcommand{\VarYb}{Y_{2}}
\newcommand{\VarYn}{Y_{n}}
\newcommand{\VarYt}{Y_{t}}

\newcommand{\varz}{z}
\newcommand{\varzum}{z^m}
\newcommand{\varza}{z_1}
\newcommand{\varzb}{z_2}
\newcommand{\varzm}{z_m}
\newcommand{\varzt}{z_t}

\newcommand{\VarZa}{Z_1}
\newcommand{\VarZb}{Z_2}
\newcommand{\VarZm}{Z_m}
\newcommand{\VarZt}{Z_t}

\newcommand{\tX}{\tilde{X}}
\newcommand{\tY}{\tilde{Y}}
\newcommand{\tZ}{\tilde{Z}}
\newcommand{\tZum}{\tilde{Z}^m}

\newcommand{\SZZpp}{

\newcommand{\vcc}{{c}^n}
\newcommand{\vck}{{k}^n}
\newcommand{\vcx}{{x}^n}
\newcommand{\vcy}{{y}^n}
\newcommand{\vcz}{{z}^n}
\newcommand{\vckone}{{k}_1^n}
\newcommand{\vcktwo}{{k}_2^n}
\newcommand{\vcxone}{{x}^n}

\newcommand{\vcxtwo}{{x}_2^n}
\newcommand{\vcyone}{{y}_1^n}
\newcommand{\vcytwo}{{y}_2^n}

\newcommand{\cvcx}{\check{x}^n}
\newcommand{\cvcy}{\check{y}^n}
\newcommand{\cvcz}{\check{z}^n}
\newcommand{\cvcxone}{\check{x}^n}

\newcommand{\cvcxtwo}{\check{x}_2^n}

\newcommand{\hvcx}{\widehat{x}^n}
\newcommand{\hvcy}{\widehat{y}^n}
\newcommand{\hvcz}{\widehat{z}^n}
\newcommand{\hvckone}{\widehat{k}_1^n}
\newcommand{\hvcktwo}{\widehat{k}_2^n}

\newcommand{\hvcxone}{\widehat{x}^n}

\newcommand{\hvcxtwo}{\widehat{x}_2^n}

\newcommand{\lvcc}{{c}^n}
\newcommand{\lvck}{{k}^n}
\newcommand{\lvcx}{{x}^n}
\newcommand{\lvcy}{{y}^n}
\newcommand{\lvcz}{{z}^n}

\newcommand{\lvckone}{{k}_1^n}
\newcommand{\lvcktwo}{{k}_2^n}
\newcommand{\lvcxone}{{x}^n}

\newcommand{\lvcxtwo}{{x}_2^n}
\newcommand{\lvcyone}{{y}_1^n}
\newcommand{\lvcytwo}{{y}_2^n}

\newcommand{\clvcxone}{\check{x}^n}

\newcommand{\clvcxtwo}{\check{x}_2^n}

\newcommand{\hlvckone}{\widehat{k}_1^n}
\newcommand{\hlvcktwo}{\widehat{k}_2^n}

\newcommand{\hlvcxone}{\widehat{x}^n}

\newcommand{\hlvcxtwo}{\widehat{x}_2^n}

\newcommand{\rvcc}{{C}^n}
\newcommand{\rvck}{{K}^n}
\newcommand{\rvcx}{{X}^n}
\newcommand{\rvcy}{{Y}^n}
\newcommand{\rvcz}{{Z}^n}
\newcommand{\rvccone}{{C}_1^n}
\newcommand{\rvcctwo}{{C}_2^n}
\newcommand{\rvckone}{{K}_1^n}
\newcommand{\rvcktwo}{{K}_2^n}
\newcommand{\rvcxone}{{X}^n}

\newcommand{\rvcxtwo}{{X}_2^n}
\newcommand{\rvcyone}{{Y}_1^n}
\newcommand{\rvcytwo}{{Y}_2^n}
\newcommand{\hrvcx}{\widehat{X}^n}
\newcommand{\hrvcxone}{\widehat{X}_1^n}
\newcommand{\hrvcxtwo}{\widehat{X}_2^n}

\newcommand{\lrvcc}{{C}^n}
\newcommand{\lrvck}{{K}^n}
\newcommand{\lrvcx}{{X}^n}
\newcommand{\lrvcy}{{Y}^n}
\newcommand{\lrvcz}{{Z}^n}
\newcommand{\lrvckone}{{K}_1^n}
\newcommand{\lrvcktwo}{{K}_2^n}

\newcommand{\lrvcxone}{{X}^n}
\newcommand{\lrvcxtwo}{{X}_2^n}
\newcommand{\lrvcyone}{{Y}_1^n}
\newcommand{\lrvcytwo}{{Y}_2^n}
\newcommand{\rvcci}{{C}_i^n}
\newcommand{\rvcki}{{K}_i^n}
\newcommand{\rvcxi}{{X}_i^n}
\newcommand{\rvcyi}{{Y}_i^n}
\newcommand{\hrvcxi}{\widehat{X}_i^n}
\newcommand{\vcki}{{k}_i^n}
\newcommand{\vcsi}{{s}_i^n}
\newcommand{\vcti}{{t}_i^n}
\newcommand{\vcvi}{{v}_i^n}
\newcommand{\vcwi}{{w}_i^n}
\newcommand{\vcxi}{{x}_i^n}
\newcommand{\vcyi}{{y}_i^n}

\newcommand{\vcs}{{s}^n}
\newcommand{\vct}{{t}^n}
\newcommand{\vcv}{{v}^n}
\newcommand{\vcw}{{w}^n}
}

\newcommand{\vca}{{\vc a}}
\newcommand{\vcb}{{\vc b}}
\newcommand{\vcc}{{\vc c}}
\newcommand{\vck}{{\vc k}}
\newcommand{\vcx}{{\vc x}}
\newcommand{\vcy}{{\vc y}}
\newcommand{\vcz}{{\vc z}}
\newcommand{\vckone}{{\vc k}_1}
\newcommand{\vcktwo}{{\vc k}_2}
\newcommand{\vcxone}{{\vc x}_1}
\newcommand{\vcxtwo}{{\vc x}_2}
\newcommand{\vcyone}{{\vc y}_1}
\newcommand{\vcytwo}{{\vc y}_2}

\newcommand{\cvcx}{\check{\vc x}}
\newcommand{\cvcy}{\check{\vc y}}
\newcommand{\cvcz}{\check{\vc z}}
\newcommand{\cvcxone}{\check{\vc x}_1}
\newcommand{\cvcxtwo}{\check{\vc x}_2}

\newcommand{\hvcx}{\widehat{\vc x}}
\newcommand{\hvcy}{\widehat{\vc y}}
\newcommand{\hvcz}{\widehat{\vc z}}
\newcommand{\hvckone}{\widehat{\vc k}_1}
\newcommand{\hvcktwo}{\widehat{\vc k}_2}
\newcommand{\hvcxone}{\widehat{\vc x}_1}
\newcommand{\hvcxtwo}{\widehat{\vc x}_2}

\newcommand{\lvca}{{\lvc a}}
\newcommand{\lvcb}{{\lvc b}}
\newcommand{\lvcc}{{\lvc c}}
\newcommand{\lvck}{{\lvc k}}
\newcommand{\lvcx}{{\lvc x}}
\newcommand{\lvcy}{{\lvc y}}
\newcommand{\lvcz}{{\lvc z}}

\newcommand{\lvckone}{{\lvc k}_1}
\newcommand{\lvcktwo}{{\lvc k}_2}

\newcommand{\lvcxi}  {{\lvc x}_i}
\newcommand{\lvcxone}{{\lvc x}_1}
\newcommand{\lvcxtwo}{{\lvc x}_2}

\newcommand{\lvcyone}{{y}_1}
\newcommand{\lvcytwo}{{y}_2}

\newcommand{\clvcxone}{\check{x}_1}
\newcommand{\clvcxtwo}{\check{x}_2}

\newcommand{\hlvckone}{\widehat{k}_1}
\newcommand{\hlvcktwo}{\widehat{k}_2}
\newcommand{\hlvcxone}{\widehat{x}_1}
\newcommand{\hlvcxtwo}{\widehat{x}_2}

\newcommand{\rvcc}{{\vc C}}
\newcommand{\rvck}{{\vc K}}

\newcommand{\rvcx}{{\vc X}}
\newcommand{\ovrvcx}{\overline{\vc X}}

\newcommand{\rvcy}{{\vc Y}}
\newcommand{\ovrvcy}{\overline{\vc Y}}

\newcommand{\rvcz}{{\vc Z}}
\newcommand{\rvccone}{{\vc C}_1}
\newcommand{\rvcctwo}{{\vc C}_2}
\newcommand{\rvckone}{{\vc K}_1}
\newcommand{\rvcktwo}{{\vc K}_2}

\newcommand{\rvcxone}{{\vc X}_1}
\newcommand{\rvcxtwo}{{\vc X}_2}
\newcommand{\rvcyone}{{\vc Y}_1}
\newcommand{\rvcytwo}{{\vc Y}_2}
\newcommand{\hrvcxone}{\widehat{\vc X}_1}
\newcommand{\hrvcxtwo}{\widehat{\vc X}_2}

\newcommand{\lrvcc}{{\lvc C}}
\newcommand{\lrvck}{{\lvc K}}
\newcommand{\lrvcx}{{\lvc X}}
\newcommand{\lrvcy}{{\lvc Y}}
\newcommand{\lrvcz}{{\lvc Z}}

\newcommand{\ovrvcz}{\overline{\vc Z}}

\newcommand{\lovrvcx}{\overline{\lvc X}}
\newcommand{\lovrvcy}{\overline{\lvc Y}}
\newcommand{\lovrvcz}{\overline{\lvc Z}}

\newcommand{\lrvcxi  }{{\lvc X}_i}
\newcommand{\lrvckone}{{\lvc K}_1}
\newcommand{\lrvcktwo}{{\lvc K}_2}
\newcommand{\lrvcxone}{{\lvc X}_1}
\newcommand{\lrvcxtwo}{{\lvc X}_2}
\newcommand{\lrvcyone}{{\lvc Y}_1}
\newcommand{\lrvcytwo}{{\lvc Y}_2}
\newcommand{\rvcci}{{\vc C}_i}
\newcommand{\rvcki}{{\vc K}_i}
\newcommand{\rvcxi}{{\vc X}_i}
\newcommand{\rvcyi}{{\vc Y}_i}
\newcommand{\hrvcxi}{\widehat{\vc X}_i}
\newcommand{\vcki}{{\vc k}_i}
\newcommand{\vcsi}{{\vc s}_i}
\newcommand{\vcti}{{\vc t}_i}
\newcommand{\vcvi}{{\vc v}_i}
\newcommand{\vcwi}{{\vc w}_i}
\newcommand{\vcxi}{{\vc x}_i}
\newcommand{\vcyi}{{\vc y}_i}

\newcommand{\vcs}{{\vc s}}
\newcommand{\vct}{{\vc t}}
\newcommand{\vcv}{{\vc v}}
\newcommand{\vcw}{{\vc w}}
%
%

%
%
%


%
\newenvironment{indention}[1]{\par
\addtolength{\leftskip}{#1}\begingroup}{\endgroup\par}
%
\newcommand{\namelistlabel}[1]{\mbox{#1}\hfill} 
\newenvironment{namelist}[1]{%
\begin{list}{}
{\let\makelabel\namelistlabel
\settowidth{\labelwidth}{#1}
\setlength{\leftmargin}{1.1\labelwidth}}
}{%
\end{list}}
%
%
\newcommand{\bfig}{\begin{figure}[t]}
\newcommand{\efig}{\end{figure}}
\setcounter{page}{1}

\newtheorem{theorem}{Theorem}

\newcommand{\ExP}{\mbox{\rm e}}
\newcommand{\Ep}{\mbox{\rm e}}

\newcommand{\Exp}{\exp
}
\newcommand{\idenc}{{\varphi}_n}
\newcommand{\resenc}{
{\varphi}_n}
\newcommand{\ID}{\mbox{\scriptsize ID}}
\newcommand{\TR}{\mbox{\scriptsize TR}}
\newcommand{\Av}{\mbox{\sf E}}

\newcommand{\Vl}{|}
\newcommand{\Ag}{(R,P_{X^n}|W^n)}
\newcommand{\Agv}[1]{({#1},P_{X^n}|W^n)}
\newcommand{\Avw}[1]{({#1}|W^n)}

\newcommand{\Jd}{X^nY^n}
\newcommand{\IdR}{r_n}

\newcommand{\Index}{{n,i}}

\newcommand{\cid}{C_{\mbox{\scriptsize ID}}}
\newcommand{\cida}{C_{\mbox{{\scriptsize ID,a}}}}
\newcommand{\rmOH}{\empty
}

\newcommand{\NoizeVar}{\sigma^2}

\newcommand{\GN}{
\frac{{\rm e}^{-\frac{(y-x)^2}{2\NoizeVar}}}
{\sqrt{2\pi {\NoizeVar}}}}

\newcommand{\ExpF}{E}          
\newcommand{\ExpFb}{\wt{E}} 
\newcommand{\oNe}{\rm I}
\newcommand{\tWo}{\rm II}
\newcommand{\sMn}{\nu}
\newcommand{\NuNG}{\upsilon_n(\gamma)}


\date{ }
\title{
New Converse for the Multiterminal 
Hypothesis Testing Problem 
}
\author{%
Yasutada Oohama 
\thanks{
Y. Oohama is with 
University of Electro-Communications,
1-5-1 Chofugaoka Chofu-shi, Tokyo 182-8585, Japan.
}%
}
\markboth{
}
{
}
\maketitle

\begin{abstract}
In this study, we consider a communication system in which data 
generated at two points with correlation is separately encoded at each 
point and sent to an information processing center. At the information 
processing center, a simple hypothesis test is conducted for the 
simultaneous distribution of the data generated at the two points. We 
deal with the case where one of the two distributed encoders is an 
identity map. In this case we explicitly derive an upper bound of the 
optimum power exponent. This upper bound together with some analytical 
argument yields the converse coding theorem for the multiterminal zero 
rate hypothesis testing problem. From the obtained upper bound 
and a simple analytical argument, we immediately obtain a converse 
coding theorem for the case of zero-rate compression.


%
\end{abstract}

\newcommand{\oA}{(1{\rm a})}
\newcommand{\obA}{(1\bar{\rm a})}
\newcommand{\oB}{(1{\rm b})}
\newcommand{\obB}{(1\bar{\rm b})}
\newcommand{\tA}{(2{\rm a})}
\newcommand{\tbA}{(2\bar{\rm a})}
\newcommand{\tB}{(2{\rm b})}
\newcommand{\tbB}{(2\bar{\rm b})}

\newcommand{\thA}{(3{\rm a})}
\newcommand{\thbA}{(3\bar{\rm a})}
\newcommand{\thB}{(3{\rm b})}
\newcommand{\thbB}{(3\bar{\rm b})}
\section{Introduciton }
\label{sec:intro}


The problem of statistical inference in the frame work of multiterminal 
distributed source coding was posed by Berger \cite{berger:Conf79}. 
This problem provides an interesting relationship between 
information theory and statistics.

After the problem presentation by 
Berger \cite{berger:Conf79}, 
the multiterminal hypothesis testing problem has 
intensively be 
investigated so far in the field of multiterminal 
information theory. Some important partial solutions to 
this problem have been obtained by those researches 
\cite{ahlswede:86},
\cite{han:87},
\cite{han:89},
\cite{shalaby:92},
\cite{shalaby:94}.
However, for the multiterminal hypothesis 
testing problem, 
solutions to several important cases of the 
problem are still unknown. In the invited paper by Han 
and Amari \cite{han:98} the researches on the 
statistical inferences under multiterminal 
date compression
are surveyed.

In this paper, we consider the hypothesis testing 
problem based on output data from two distributed 
encoders. We deal with the case where one of the 
two distributed encoders is 
an identity map. 
As for this problem, the problem of derive 
good upper bounds 
is one of highly challenging problems.   
On this subject, we have some recent significant progress 
provided by the works 
\cite{DBLP:conf/isit/Kochman24}, 
\cite{DBLP:journals/corr/abs-2409-14148},
\cite{DBLP:journals/corr/abs-2608-23465},
\cite{DBLP:journals/corr/abs-2608-24403}.
Specifically, in \cite{DBLP:journals/corr/abs-2608-23465}, 
Wen {\it et al.} 
gave new classes of hypothesis testing 
where their upper bound is tight. Those class 
include the hypothesis testing against dependence.  
Independent of their work,  Wu and Watanabe 
\cite{DBLP:journals/corr/abs-2608-24403} 
determined the optimal power exponent 
for the hypothesis testing against dependence 
in a method quite different of that of
Wen {\it al.} \cite{DBLP:journals/corr/abs-2608-23465}.     

On the other hand 
the author has been researching upper 
bounds of the optimum power exponent under the transmission 
rate constraint for the past seven years. Those works 
are found in 
\cite{oohamaIeiceTecRep:19a}, 
\cite{oohamaSITA21}, 
\cite{oohamaIeiceTecRep:25}. Specifically, regarding 
the results previously presented 
at IEICE research meeting in March 2019 
\cite{oohamaIeiceTecRep:19a}, 
the tightness of the bound had not been sufficiently 
evaluated. Here, we report that methods developed in 
recent research by Wen {\it et al.} 
\cite{DBLP:journals/corr/abs-2608-23465} 
have revealed this upper bound 
to be extremely tight.
We further derive a new bound on 
upper bounds the optimal power exponent 
under the transmission rate constraint. 
This bound seems to improve the bound obtained by 
Wen {\it et al.} \cite{DBLP:journals/corr/abs-2608-23465}.



\section{Problem Statement and Previous Results}
\label{sec:clsOne}

\subsection{Multiterminal 
Hypothesis Testing Problem}

Let ${\cal X}$ and ${\cal Y}$ be finite sets and let $(X,Y)$ 
be a pair of two correlated random variables taking values 
in the direct product ${\cal X}\times {\cal Y}$ 
of ${\cal X}$ and ${\cal Y}$. 
Let ${\cal P}({\cal X}\times {\cal Y})$ denote a set 
of all probability distribution on ${\cal X}\times {\cal Y}$. 
Let 
$p_{XY}=\left\{p_{XY}(x,y)\right\}_{(x,y) \in {\cal X} \times {\cal Y}}$ 
$\in {\cal P}({\cal X}\times {\cal Y})$ denote a probability distribution of $(X,Y)$. 
Let $\left\{(X_{t},Y_{t})\right\}_{t=1}^{\infty}$ be a stationary 
discrete memoryless source specified with 
$({X},{Y})$. In the simple hypothesis testing problem, we consider  
the random pair $(\overline{X},\overline{Y}) 
\in {\cal X} \times {\cal Y}$ and its distribution 
$p_{\overline{X}\,\overline{Y}}
=\left\{p_{\overline{X}\,\overline{Y}}(x,y)\right\}_{(x,y)
\in {\cal X} \times {\cal Y}}$ $\in {\cal P}({\cal X}\times {\cal Y})$
as the alternative hypothesis. The quantity 
$\left\{(\overline{X}_{t}, \overline{Y}_{t})
\right\}_{t=1}^{\infty}$ 
stands for the SDMS specified with $(\overline{X},\overline{Y})$.

\newcommand{\Xss}{
Let $X$・・Y$ be two random variables taking values in the finite sets 
${\cal X}$ and ${\cal Y}$, respectively. Let 
$
p_{XY}=\{p_{XY}(x,$ $y)\}_{(x,y)\times {\cal X}\times {\cal Y}} 
$
denote the joint distribution of $(X,Y)$. Let 
$$
({\rvcx},{\rvcy}) \defeq (X_1,Y_1), \cdots, (X_n,Y_n)
$$
be a pair of two source outputs from the stationary discrete 
memoryless source (SDMS) specified with $(X,Y)$. 
We also consider the SDMS specified with $(\overline{X},\overline{Y})$. 
The random pair has the probability distribution 
$p_{\overline{X}\,\overline{Y}}$. 
Similar notations are used for $(\overline{X},\overline{Y})$. 
}

\begin{figure}[t]
\setlength{\unitlength}{0.94mm}

\begin{picture}(84,35)(0,4)

\put(3,14){\framebox(13,13)}
\put(6,24){$p_{XY}$}
\put(6,19.5){or}
\put(6,16){$p_{\overline{X}\,\overline{Y}}$}

\put(16,24){\line(1,1){4}}
\put(16,17){\line(1,-1){4}}

\put(21,31){${{\vcx}}$}
\put(20,28){\vector(1,0){7}}
\put(21,16){${{\vcy}}$}
\put(20,13){\vector(1,0){7}}

\put(27,25){\framebox(8,6){$\varphi_1^{(n)}$}}
\put(37,31){$\varphi_1^{(n)}({{\vcx}})$}
\put(37,24){rate $R_1$}
\put(27,10){\framebox(8,6){$\varphi_2^{(n)}$}}
\put(37,16){$\varphi_2^{(n)}({{\vcy}})$}
\put(37,9){rate $R_2$}

\put(50,28){\vector(1,-1){7}}

\put(50,13){\vector(1,1){7}}

\put(57,18){\framebox(7,6){$\psi^{(n)}$}}

\put(35,28){\line(1,0){15}}
\put(35,13){\line(1,0){15}}


\put(64,21){\vector(1,0){4}}
\put(69,20){ $b\in \{ 0,1 \}$ }
\end{picture}

\vspace*{-3mm}
\caption{
Hypothesis testing under multiterminal data compression 
}
\label{fig:MultiStatOne}
\vspace*{-5mm}
\end{figure}
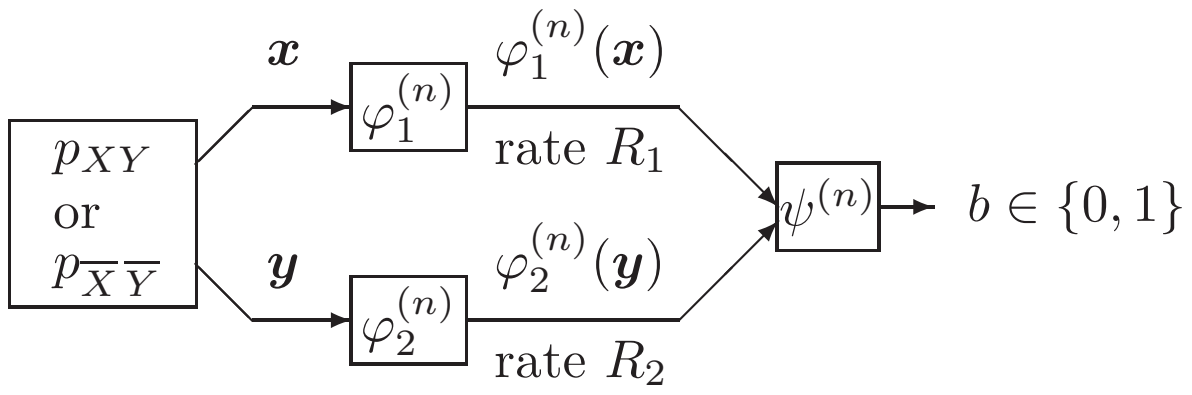

The framework of multiterminal hypothesis testing is shown 
in Fig. \ref{fig:MultiStatOne}. A pair of two correlated data sequence 
$$
({\vcx}, {\vcy})\defeq (x_1,y_1), \cdots, (x_n,y_n)
$$
is emitted from an unknown SDMS, which is $(X,Y)$ or 
$(\overline{X},\overline{Y})$. We have the two separate 
locations A and B. The components ${\vcx}$ and ${\vcy}$ of 
$({\vcx}, {\vcy})$ are observed at the locations A and B, respectively. 
The two source outputs ${\vcx}$ and ${\vcy}$ are separately 
encoded at A and B, respectively. Those two encoded data 
are sent to the information processing center C, where we have some 
statistical inference on the unknown SDMS. Formally, 
the data ${\vcx}$ observed at A is encoded to $\varphi_1^{(n)}({\vcx})$
by the map $\varphi_1^{(n)}:{\cal X}^n \to {\cal S}_1$. 
The data ${\vcy}$ observed at B is encoded to $\varphi_2^{(n)}({\vcy})$
by the map $\varphi_2^{(n)}:{\cal Y}^n \to {\cal S}_2$.
The maps $\varphi_i^{(n)},i=1,2$ satisfy the rate constraint
\beq
\frac{1}{n}\log ||\varphi_i^{(n)}|| \leq R_i,i=1,2,
\label{eqn:ZsssP} 
\eeq
where $||\varphi_i^{(n)}||$ is the range of the cardinality 
$|{\cal S}_i|$ of $\varphi_i^{(n)}$. Let ${\rm H}_0$ be the null hypothesis and let 
    ${\rm H}_1$ be the alternative hypothesis.
At the center C, based on 
$(\varphi_1^{(n)}({\vcx}),$ $\varphi_2^{(n)}({\vcy}))$, the simple 
hypothesis testing 
$
{\rm H}_0: p_{XY},\:
{\rm H}_1: p_{\overline{X}\,\overline{Y}}
$
is performed. Formally, at C, the decision function 
$\psi^{(n)}: {\cal S}_1 \times {\cal S}_2 \to \{0,1\}$
observes $(\varphi^{(n)}_1(\vcx),\varphi^{(n)}_2(\vcy))$ to output 
$b \in \{0,1\}$ in the following manner:
\begin{align*}
\psi^{(n)}(\varphi^{(n)}_1(\vcx),\varphi^{(n)}_2(\vcy))=
\left\{
\ba{l}
0,\mbox{ if }{\rm H}_0 \mbox{ is accepted,} 
\\
1,\mbox{ if }{\rm H}_0 \mbox{ is rejected.} 
\ea
\right.
\end{align*}
The acceptance region denoted by ${\cal A}_n$ is a set of all  
$({\vcx},{\vcy})\in {\cal X}^n\times {\cal Y}^n$ for which 
${\rm H}_0$ is accepted at C. Using 
$(\varphi_1^{(n)},\varphi_2^{(n)},\psi^{(n)})$, ${\cal A}_n$ 
is expressed as  
\begin{align*}
{\cal A}_n=&\{({\vcx},{\vcy}) \in {\cal X}^n \times {\cal Y}^n:
\psi^{(n)}(\varphi_1^{(n)}({\vcx}),\varphi_2^{(n)}({\vcy}))=0\}.
\end{align*}
Set $\alpha_n \defeq p_{XY}^n({\cal A}_n^{\rm c})$ 
and $\beta_n \defeq  p_{\overline{X}\,\overline{Y}}^n({\cal A}_n)$.
In the ordinary simple hypothesis testing, 
for given $\varepsilon \in (0,1)$, we wish to 
make $\beta_n$ as small as possible under 
$\alpha_n \leq \varepsilon$. 
In the multiterminal hypothesis testing problem set-up, 
in addition to the constraint $\alpha_n \leq \varepsilon$, 
we must take the rate constraint $(R_1,R_2)$ given 
by (\ref{eqn:ZsssP}) into account. 
Let ${\cal A}_n^{*}$ denote 
the optimal acceptance region which minimize 
$\beta_n=p_{\overline{X}\,\overline{Y}}^n({\cal A}_n)$ 
under $\alpha_n \leq \varepsilon$.
Set 
$$
\beta^{\ast}_n=\beta^{\ast}_n
(\varphi_1^{(n)},
 \varphi_2^{(n)},\varepsilon)
\defeq p_{\overline{X}\,\overline{Y}}^n({\cal A}_n^{\ast}).
$$
Furthermore, set
\begin{align*}
&\beta_{n}^{*}(R_1,R_2,\varepsilon|p_{XY},
p_{\overline{X}\,\overline{Y}})
\defeq \min_{(
\varphi_1^{(n)},
\varphi_2^{(n)})}\Biggl\{ 
\beta_n(\varphi_1^{(n)},\varphi_2^{(n)},\varepsilon):
\frac{1}{n}\log||\varphi_i^{(n)}||\leq R_i,i=1,2\Biggr\},
\\
&{\ExpF}_n^{*}(R_1,R_2,\varepsilon|p_{XY},
p_{\overline{X}\,\overline{Y}})
\defeq \left(\frac{-1}{n}\right)
\log \beta^{*}_{n}(R_1,R_2,\varepsilon|p_{XY},
p_{\overline{X}\,\overline{Y}}).
\end{align*}
We set 
\begin{align*}
& {\ExpF}^{*}(R_1,R_2,\vep |p_{XY},p_{\overline{X}\,\overline{Y}}) 
\defeq 
\limsup_{ n\to \infty} 
{\ExpF}_n^{*}(R_1,R_2,\varepsilon|p_{XY},
p_{\overline{X}\,\overline{Y}}),
 \\
 &{\ExpF}^{*}(R_1,R_2|p_{XY},p_{\overline{X}\,\overline{Y}}) 
\defeq 
\lim_{\varepsilon \downarrow 0} 
{\ExpF}^{*}(R_1,R_2,\varepsilon|p_{XY},
 p_{\overline{X}\,\overline{Y}}).
\end{align*}
For simplicity of notation we frequently omit the pair 
$(p_{XY},p_{\overline{X}\,\overline{Y}})$ in the 
above definitions to simply write
$\beta^{*}_{n}(R_1,R_2,\varepsilon)$ 
and ${\ExpF}^{*}_{n}(R_1,R_2,\varepsilon).$
Our aim is to find explicit characterizations 
of the optimal power exponents 
${\ExpF}^{*}(R_1,R_2,\varepsilon), \varepsilon \in (0,1)$ 
and ${\ExpF}^{*}(R_1,R_2)$.
Here we consider some simple case where 
$R_1 \geq \log |{\cal X}|$ and 
$R_2 \geq \log |{\cal Y}|$. 
In this case we can choose $\varphi_i^{(n)},i=1,2$ 
such that those are the identity maps. Then 
$
\beta^{\ast}_n=\beta^{\ast}_n(R_1,R_2,\varepsilon)
$
does not depend on $(R_1,R_2)$. We denote this quantity by 
$\beta^{\ast}_n=\beta^{\ast}_n(\varepsilon)$. 
By the Stein's lemma \cite{chernoff:52},  
we have that 
$$
{\ExpF}^{\ast}(\varepsilon)\defeq 
\lim_{n\to \infty} \left(-\frac{1}{n}\right)
\log \beta_n^{\ast}(\varepsilon)
$$
exists and for any $\varepsilon\in (0,1)$, 
$$
{\ExpF}^{\ast}(\varepsilon)=D(p_{XY}||p_{\overline{X}\,\overline{Y}}). 
$$ 
Our most interest here is an asymptotic behaviour of 
${\ExpF}_n^{\ast}(R_1,R_2,\varepsilon)$ 
as a function of $(R_1,R_2,\varepsilon)$ 
for the case where $R_1 \leq \log |{\cal X}|$
and $R_2 \leq \log |{\cal Y}|$. 

We next define some quantities related to ${\ExpF}^{*}(R_1,R_2,\varepsilon)$ ans 
${\ExpF}^{*}(R_1,R_2)$. 
Define the function ${\ExpF}_n^{\star}(R_1,R_2|p_{XY},
p_{\overline{X}\,\overline{Y}})$ by
\begin{align*}
{\ExpF}_n^{\star}(R_1,R_2|p_{XY},
p_{\overline{X}\,\overline{Y}})\defeq &
\max_{(\varphi_1^{(n)},\varphi_2^{(n)})}
\left\{ \frac{1}{n} 
D(p_{\varphi_1^{(n)}({\lrvcx})
     \varphi_2^{(n)}({\lrvcy})}||
p_{\varphi_1^{(n)}({\lovrvcx})
   \varphi_2^{(n)}({\lovrvcy})}):
\right.
\left. 
\frac{1}{n} \log ||\varphi_i^{(n)}||
\leq R_i,i=1,2 \right\}. 
\end{align*}
For simplicity of notation, we omit the pair 
$(p_{XY},p_{\overline{X}\,\overline{Y}})$ in the 
above definition to simply write ${\ExpF}_{n}^{\star}(R_1,R_2)$.
By time sharing we have that 
\begin{align}
& {\ExpF}_{m+n}^{\star}\left(
\frac{m R_1 + n R_1^{\prime}}{m+n},
\frac{m R_2 + n R_2^{\prime}}{m+n} \right) 
\geq \frac{n{\ExpF}_{m}^{\star}(R_1,R_2)
 +n{\ExpF}_{n}^{\star}(R_1^{\prime},R_2^{\prime})}{m+n}.
\label{eqn:Sdd0} 
\end{align}
Choosing $R_1=R_1^{\prime}$ and 
         $R_2=R_2^{\prime}$ in (\ref{eqn:Sdd0}), 
we have the following super-additive property: 
$$
(m+n){\ExpF}_{m+n}^{\star}(R_1,R_2)\geq
 m{\ExpF}_{m}^{\star}(R_1,R_2)
+n{\ExpF}_{n}^{\star}(R_1,R_2), 
$$
from which 
$$
{\ExpF}^{\star}(R_1,R_2)
\defeq \lim_{n\to\infty} {\ExpF}_n^{\star}(R_1,R_2)
$$
exists and we have
$
         {\ExpF}^{\star}(R_1,R_2)
=\sup_{n}{\ExpF}_n^{\star}(R_1,R_2).
$
Let $\overline{\vep}\defeq 1-\vep$. 
We have the following relation between 
${\ExpF}^{\star}(R_1,R_2)$ and 
${\ExpF}^{\ast}(R_1,R_2,\varepsilon)$:
\begin{Th}
\label{th:WkConvZero}
For any $\varepsilon \in (0,1)$ and 
any $p_{XYZ}$, 
    $p_{\overline{X}\,\overline{Y}
       \,\overline{Z}}$ 
$\in {\cal P}({\cal X}\times {\cal Y}
                      \times {\cal Z})$, 
\begin{align}
       {\ExpF}^{\star}(R_1,R_2) 
\leq {\ExpF}^{\ast}(R_1,R_2,\varepsilon)
\leq \frac{1}{\overline{\varepsilon}}
{\ExpF}^{\star}(R_1,R_2).
\label{eqn:EAstandEStar}
\end{align}
\end{Th}

{\it Proof:} We first prove 
the first inequality in (\ref{eqn:EAstandEStar}). 
Fix $n\in \mathbb{N}$. 
Application of Stein's lemma to 
$$
{\rm H}_0: p_{\varphi_1^{(n)}(\lrvcx)\varphi_2^{(n)}
(\lrvcy)},\quad 
{\rm H}_1: p_{\varphi_1^{(n)}(\lovrvcx)\varphi_2^{(n)}
(\lovrvcy)},
$$
yields that 
\begin{align}
\lim_{k \to\infty }\left(\frac{-1}{kn}\right)
\log {\beta^{\ast}_{kn}(R_1,R_2,\varepsilon)}
\geq E_n^{\star}(R_1,R_2)
\end{align}
for every $\vep\in (0,1)$. Since 
we have that for $kn\leq m <(k+1)n$,
$$
\beta^{\ast}_{kn}(R_1,R_2,\varepsilon)
\leq 
\beta^{\ast}_{m}(R_1,R_2,\varepsilon)
\leq 
\beta^{\ast}_{(k+1)n}(R_1,R_2,\varepsilon),
$$
it follows that
$$
\limsup_{m\to\infty}
\left(-\frac{1}{m}\right)\log 
\beta^{\ast}_{m}(R_1,R_2,\varepsilon)
\geq E_n^{\star}(R_1,R_2)
$$
for every $\vep\in (0,1)$. Since $n$ was 
arbitrary, this proves the first inequality 
of (\ref{eqn:EAstandEStar}).
We next prove the second inequality. 
For any $(\varphi_1^{(n)},\varphi_2^{(n)})$ 
and ${\cal A}_n$, 
we have 
\begin{align}
&
D(p_{\varphi_1^{(n)}({\lrvcx})
     \varphi_2^{(n)}({\lrvcy})
                     \lrvcz}||
p_{\varphi_1^{(n)}({\lovrvcx})
   \varphi_2^{(n)}({\lovrvcy})
   \lovrvcz})  
\geq D(\alpha_n||\overline{\beta_n})
 =\alpha_n \log \frac{\alpha_n}{\overline{\beta_n}}
 +\overline{\alpha_n}
  \log \frac{\overline{\alpha_n}}{\beta_n}
\notag\\
& \geq -h(\alpha_n) 
 + \overline{\alpha_n}\log \frac{1}{\beta_n}
 \geq -1 
 + \overline{\alpha_n}\log \frac{1}{\beta_n}.
\label{eqn:EstarEastB} 
\end{align}
Here $\alpha_n=p^n_{XYZ}({\cal A}^{\rm c}_n)$, 
     $\beta_n=p^n_{\overline{X}
                 \,\overline{Y}
                 \,\overline{Z}}({\cal A}_n)$.
We choose $(\varphi_1^{(n)},\varphi_2^{(n)})$ 
and ${\cal A}_n$ so that 
\begin{align}
& \frac{1}{n}\log ||\varphi_i^{(n)}||\leq R_i, i=1,2,
\notag\\
&\alpha_n \leq \vep, \:{\cal A}_n={\cal A}^*_n,\: 
\beta_n = \beta_n^{\ast}(R_1,R_2,\vep).
\label{eqn:EstarEastC}  
\end{align}
From (\ref{eqn:EstarEastB}) 
 and (\ref{eqn:EstarEastC}), we have
\begin{align}
& E_n^{\ast}(R_1,R_2,\vep)=
 \frac{1}{n}\log \frac{1}{\beta_n^{\ast}(R_1,R_2,\vep)}
\notag\\
& 
\leq \frac{1}{\overline{\vep}}
 \left[
\frac{1}{n}D(p_{\varphi_1^{(n)}({\lrvcx})
     \varphi_2^{(n)}({\lrvcy})
                     \lrvcz}||
p_{\varphi_1^{(n)}({\lovrvcx})
   \varphi_2^{(n)}({\lovrvcy})
   \lovrvcz})
+ \frac{1}{n}
 \right]
\leq  \frac{1}{\overline{\vep}}\left[
E_n^{\star}(R_1,R_2)+\frac{1}{n} \right].
\label{EastEstarD}
\end{align}
By letting $n\to \infty$ in (\ref{EastEstarD}),
we have the second bound in 
(\ref{eqn:EAstandEStar}).               
\hfill$\qed$ 

\newcommand{\OmiTT}{
This problem posed by Berger \cite{berger:Conf79} for about forty 
years ago provides an interesting relationship between 
information theory and statistics.

After the problem presentation by Berger \cite{berger:Conf79}, 
the multiterminal hypothesis testing problem has intensively 
be investigated so far in the litelature of multiterminal 
information theory. Some important partial solutions to 
this problem have been obtained by those researches 
\cite{ahlswede:86},
\cite{han:87},
\cite{han:89},
\cite{shalaby:91},
\cite{shalaby:94}.
However, for the multiterminal hypothesis testing problem, 
solutions to several important cases of the problem are still 
unknown. In the invited paper by Han and Amari \cite{han:98}
the researches on the statistical inferences under multiterminal 
date compression are surveyed.

In this paper, we consider the hypothesis testing problem based 
on output data from  two distributed encoders. We deal with 
the case where one of the two distributed encoders is an identity map. 
In this case we explicitly derive an upper bound of the optimum 
power exponent. This upper bound 
together with some analytical arguments yields the converse coding 
theorem for the multiterminal zero rate hypothesis testing problem. 
}

We can show that the functions 
${\ExpF}^{\ast}(R_1,R_2,\varepsilon)$ 
and ${\ExpF}^{\star}(R_1,R_2)$ satisfy the following
properties: 
\begin{pr}\label{pr:prThetaZero} We assume that 
$D(p_{XY}||p_{\overline{X}\overline{Y}})<\infty$.
Under this assumption we have the following: 
\begin{itemize}
\item[a)] For $i=1,2$ and for fixed $R_{3-i}$, the quantities 
${\ExpF}^{\ast}(R_1,R_2,\varepsilon)$ and ${\ExpF}^{\star}(R_1,R_2)$ 
are monotone increasing function of $R_i\geq 0$. 
Furthermore, for any $R_1,R_2\geq 0$, we have 
\begin{align*}
{\ExpF}^{\ast}(R_1,R_2,\varepsilon), 
{\ExpF}^{\star}(R_1,R_2)
\leq D(p_{XY}||p_{\overline{X}\overline{Y}}).  
\end{align*} 
\item[b)] For any $R_i>0,i=1,2$, and any $\tau$ 
satisfying $\tau \in (0,$ $(1/4)\min\{R_1^2,R_2^2\})$, we have
\begin{align*} 
& 0\leq  {\ExpF}^{\star}(R_1+\tau,R_2+\tau)
- {\ExpF}^{\star}(R_1,R_2)
   \leq \sqrt{\tau}D(p_{XY}||p_{\overline{X}\overline{Y}}). 
\end{align*} 
\item[c)] For any $R_i,R_i^{\prime}>0,i=1,2,$ 
and any $\lambda \in [0,1]$, we have
\begin{align*} 
{\ExpF}^{\star}
(\lambda R_1 +\overline{\lambda} R_1^{\prime},
 \lambda R_2 +\overline{\lambda} R_2^{\prime})
&\geq       \lambda  {\ExpF}^{\star}(R_1,R_2)
+\overline{\lambda} {\ExpF}^{\star}
(R_1^{\prime},R_2^{\prime}).
\end{align*}
\end{itemize}
\end{pr}

Proof of Property \ref{pr:prThetaZero} is given 
in Appendix \ref{sub:ApdaAAAA}. 
\newcommand{\ApdaAAAA}{
\subsection{
General Properties on 
${\ExpF}^{*}(R_1,R_2,\varepsilon)$ and 
${\ExpF}^{\star}(R_1,R_2)$
}\label{sub:ApdaAAAA}
In this appendix we prove Property \ref{pr:prThetaZero} 
describing 
general properties on ${\ExpF}^{\star}(R_1,R_2)$. 

{\it Proof of Property \ref{pr:prThetaZero}:} 
By definition it is obvious that for $i=1,2$ and for fixed 
$r_{3-i}$,
${\ExpF}^{\star}(r_1,r_2)$ is a monotone increasing function 
of $r_i>0$. We prove the part b). By time sharing we have that 
\beqa
& &{\ExpF}_{m+n}^{\star}\left(
\frac{m r_1 + n r_1^{\prime}}{n+m},
\frac{m r_2 + n r_2^{\prime}}{n+m}
\right) 
\geq \frac{m 
{\ExpF}_{m}^{\star}(r_1,r_2) + n 
{\ExpF}_{n}^{\star}(r_1^{\prime},r_2^{\prime})}{m+n}.
\label{eqn:SddKodd} 
\eeqa
We prove the part b) and c). 
Let $ \lfloor a  \rfloor $ be an integer part of $a$.   
Fix any $\alpha\in [0,1]$. Let $\bar{\alpha}=1-\alpha$. 
We choose $(m,n)$ so that 
$$
m=k_\lambda         \defeq \lfloor k      \lambda \rfloor,\: 
n=k_{\bar{\lambda}} \defeq \lfloor k \bar{\lambda}\rfloor.
$$ 
For this choice of $m$ and $n$, we have
\beq
\left.
\ba{l}
\ds \left(1-\frac{1}{k}\right)\lambda \leq 
\frac{m}{m+n}\leq \frac{k}{k-2}\lambda
\vspace*{1mm}\\
\ds \left(1-\frac{1}{k}\right) \bar{\lambda} \leq 
\frac{n}{m+n}\leq \frac{k}{k-2}\bar{\lambda}\\
\ea
\right\}
\label{eqn:Sddaa} 
\eeq
Fix small positive $\tau$ arbitrary. We choose 
$k$ so that  
\beq
k> 2\cdot \max_{i=1,2}
\left[\frac{\lambda r_i+\bar{\lambda}r_i^{\prime}}{\tau}+1\right].
\label{eqn:SdEER}
\eeq
For the above choice of $k$, we have the following 
chain of inequalities:
\begin{align}
& {\ExpF}^{\star}_{k_\lambda+k_{\bar{\lambda}}}
  \left(\lambda r_1+\bar{\lambda}r_1^{\prime}+\tau,
        \lambda r_2^{\prime}+\bar{\lambda}r_2^{\prime}
+\tau  \right) 
\MGeq{a}
{\ExpF}^{\star}_{k_\lambda+k_{\bar{\lambda}}}
\left(\frac{k}{k-2}
\left(\lambda r_1+\bar{\lambda}r_1^{\prime}\right),
      \frac{k}{k-2}
\left(\lambda r_2+\bar{\lambda}r_2^{\prime}\right)
\right)
\nonumber\\
&\MGeq{b}{\ExpF}^{\star}_{m+n}
 \left(\frac{m r_1 + n r_1^{\prime}}{m+n},
       \frac{m r_2 + n r_2^{\prime}}{m+n}\right) 
 \MGeq{c} 
 \frac{m {\ExpF}_m^{\star}(r_1,r_2)+ 
      n {\ExpF}_n^{\star}(r_1^{\prime},r_2^{\prime})}{m+n}
\nonumber\\
&\MGeq{d}\left(1-\frac{1}{k}\right)
\left[ \lambda  {\ExpF}^{\star}_{k_\lambda}(r_1,r_2)
 +\bar{\lambda} {\ExpF}^{\star}_{k_{\bar{\lambda}}}
(r_1^{\prime},r_2^{\prime})
\right].
\quad \:\label{eqn:Sddzzz}
\end{align}
Step (a) follows from  
$$
\lambda r_i+\bar{\lambda}r_i^{\prime}+\tau
>\frac{k}{k-2}\left(\lambda r_1+\bar{\lambda}r_1^{\prime}\right),i=1,2,
$$
under the choice of $k$ in (\ref{eqn:SdEER}) 
and the part a) of this property.
Step (b) follows from the part a).
Step (c) follows from (\ref{eqn:SddKodd}).
Step (d) follows from (\ref{eqn:Sddaa}).
Letting $k \to\infty$ in (\ref{eqn:Sddzzz}), we have
\beqa
&  &{\ExpF}^{\star}\left(
\lambda r_1+\bar{\lambda} r_1^{\prime}+\tau,
\lambda r_2+\bar{\lambda} r_2^{\prime}+\tau 
\right)
\geq     \lambda {\ExpF}^{\star}(r_1,r_2) + 
    \bar{\lambda}{\ExpF}^{\star}(r_1^{\prime},r_2^{\prime}),
\label{eqn:adf}
\eeqa
where $\tau$ can be taken arbitrary small. 
For $R_1,R_2>0$ and for $\tau \in [0,(1/4)
\min\{R_1^2,R_2^2 \} )$, 
we choose $r_i, r_i^{\prime},i=1,2$, 
and $\lambda$ as 
\beq
\left.
\ba{l}
r_i=R_i+\tau, r_i^{\prime}
=R_i+\tau-2\sqrt{\tau}>R_i-2\sqrt{\tau}>0,i=1,2,
\\
\lambda =1-\sqrt{\tau}.
\ea
\right\}
\label{eqn:SddZ}
\eeq
For the above choice 
of $R_i, R_i^{\prime},i=1,2$, and $\lambda$, we have 
\beq
\lambda r_i+\bar{\lambda}r_i^{\prime}+\tau=R_i,
i=1,2.
\label{eqn:SddZz}
\eeq
Then we have the following chain of inequalities:
\begin{align}
&  {\ExpF}^{\star}(R_1,R_2)
\MEq{a} 
{\ExpF}^{\star}
\left(\lambda r_1 + \bar{\lambda}r_1^{\prime}+\tau,
      \lambda r_2 + \bar{\lambda}r_2^{\prime}+\tau \right)
 \MGeq{b} \lambda  {\ExpF}^{\star}(r_1,r_2)
     +\bar{\lambda} {\ExpF}^{\star}(r_1^{\prime},r_2^{\prime})
\nonumber\\
&\MEq{c}  (1-\sqrt{\tau}){\ExpF}^{\star}(R_1+\tau, R_2+\tau)
            +\sqrt{\tau} {\ExpF}^{\star}
(R_1+\tau-2\sqrt{\tau}, R_2+\tau-2\sqrt{\tau})
\nonumber\\
&\geq (1-\sqrt{\tau}){\ExpF}^{\star}(R_1+\tau, R_2+\tau)
\nonumber\\
&
\MGeq{d} {\ExpF}^{\star}(R_1+\tau, R_2+\tau)
-\sqrt{\tau}D(p_{XY}||q_{\overline{X}\overline{Y}}).
\label{eqn:adfZxxS}
\end{align}
Step (a) follows from (\ref{eqn:SddZz}). 
Step (b) follows from (\ref{eqn:adf}). 
Step (c) follows from (\ref{eqn:SddZ}). 
Step (d) follows from 
$$
{\ExpF}^{\star}(R_1+\tau,
               R_2+\tau) \leq D(p_{XY}||q_{\overline{X}\overline{Y}}).
$$
From (\ref{eqn:adfZxxS}), we have that 
$\forall \tau \in (0,(1/4)
\min\{R_1^2, R_2^2\})$,   
\beq
{\ExpF}^{\star}(R_1+\tau,R_2+\tau)\leq 
{\ExpF}^{\star}(R_1,R_2)+
\sqrt{\tau}D(p_{XY}||q_{\overline{X}\overline{Y}}).
\label{eqn:Dfhhil} 
\eeq
Thus the part b) is proved. We finally prove the part c). 
We choose $R_i=r_i$ and $R_i^{\prime}=r_i^{\prime},i=1,2$ in (\ref{eqn:adf}). 
Then we have that for any $\tau>0$
\begin{align}
&  \lambda {\ExpF}^{\star}(R_1,R_2)+ 
   \bar{\lambda}{\ExpF}^{\star}(R_1^{\prime},R_2^{\prime})
\leq {\ExpF}^{\star}
\left(\lambda R_1+\bar{\lambda} R_1^{\prime}+\tau  
      \lambda R_2+\bar{\lambda} R_2^{\prime}+\tau
\right).
\label{eqn:Dss}
\end{align}
Applying the part b) to the right member of (\ref{eqn:Dss}), we 
have that 
$$
\forall \tau \in (0,(1/4)
\min\{(\lambda R_1+\bar{\lambda} R_1^{\prime})^2,
      (\lambda R_2+\bar{\lambda} R_2^{\prime})^2\}),
$$ 
\begin{align}
& {\ExpF}^{\star}\left(
\lambda R_1+\bar{\lambda} R_1^{\prime}+\tau,
\lambda R_1+\bar{\lambda} R_1^{\prime}+\tau
\right)
\notag\\ 
& \leq {\ExpF}^{\star}
\left(\lambda R_1+\bar{\lambda} R_1^{\prime},
      \lambda R_2+\bar{\lambda} R_2^{\prime}\right)
+\sqrt{\tau}D(p_{XY}||q_{\overline{X}\overline{Y}}).
\label{eqn:DFeer}
\end{align}
From (\ref{eqn:Dss}) and  (\ref{eqn:DFeer}), we have
that $\forall R,R^{\prime}>0$, $\forall \lambda \in [0,1]$, 
and 
$$
\forall \tau \in (0,(1/4)
\min\{(\lambda R_1+\bar{\lambda} R_1^{\prime})^2,
      (\lambda R_2+\bar{\lambda} R_2^{\prime})^2\}),
$$ 
\begin{align}
&  \lambda {\ExpF}^{\star}(R_1,R_2) + 
   \bar{\lambda}{\ExpF}^{\star}(R_1^{\prime},R_2)
\notag\\
&\leq {\ExpF}^{\star}\left(
\lambda R_1+\bar{\lambda} R_1^{\prime},
\lambda R_2+\bar{\lambda} R_2^{\prime}\right)
+\sqrt{\tau}D(p_{XY}||q_{\overline{X}\overline{Y}}).
\label{eqn:DFeerB}
\end{align}
Since $\tau$ can arbitrary be small in (\ref{eqn:DFeerB}),
we have 
$$
\lambda {\ExpF}^{\star}(R_1,R_2) + 
   \bar{\lambda}{\ExpF}^{\star}(R_1^{\prime},R_2^{\prime})
\leq {\ExpF}^{\star}
\left(\lambda R_1+\bar{\lambda} R_1^{\prime},
      \lambda R_2+\bar{\lambda} R_2^{\prime}\right),
$$
completing the proof.
\hfill\IEEEQED
}

\subsection{One Side Data Compression Case}
\label{sec:cls}

\begin{figure}[t]
\setlength{\unitlength}{0.94mm}
\begin{picture}(84,35)(0,4)
\put(3,14){\framebox(13,13)}
\put(6,24){$p_{XY}$}
\put(6,19.5){or}
\put(6,16){$p_{\overline{X}\,\overline{Y}}$}

\put(16,24){\line(1,1){4}}
\put(16,17){\line(1,-1){4}}

\put(21,31){${\vcx}$}
\put(20,28){\vector(1,0){7}}
\put(21,16){${\vcy}$}
\put(20,13){\line(1,0){16}}

\put(27,25){\framebox(8,6){$\varphi^{(n)}$}}
\put(37,31){$\varphi^{(n)}({\vcx})$}
\put(37,24){rate $R$}


\put(50,28){\vector(1,-1){7}}
\put(50,13){\vector(1,1){7}}
\put(57,18){\framebox(7,6){$\psi^{(n)}$}}
\put(35,28){\line(1,0){15}}
\put(35,13){\line(1,0){15}}

\put(64,20.5){\vector(1,0){4}}
\put(69,20){$b \in \{ 0,1 \}$}

\end{picture}

\vspace*{-3mm}
\caption{
Hypothesis testing problem in the case of one-side data 
compression. 
}
\label{fig:MultiStatTwoA}
\vspace*{-4mm}
\end{figure}
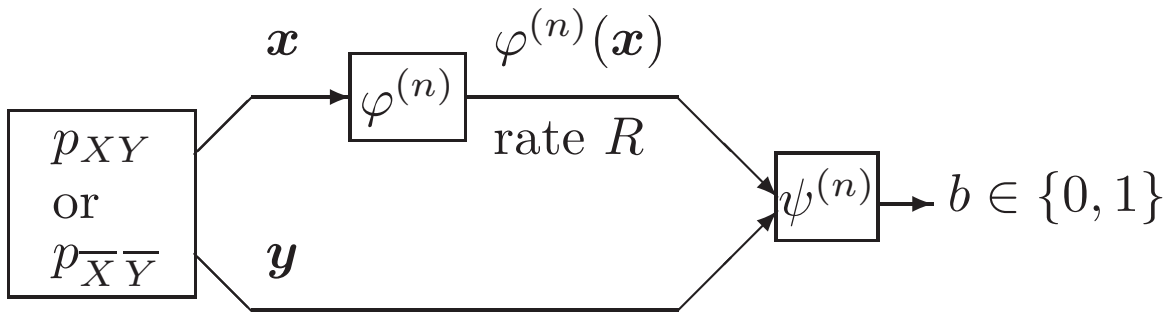

We deal with the multiterminal hypothesis 
testing problem shown in Fig. \ref{fig:MultiStatTwoA}.
The data $\vcx$ obtained at A is encoded to 
$\varphi^{(n)}(\vcx)$ by the encoder function  
$\varphi^{(n)}:$ ${\cal X}^n \to {\cal S}$.
The quantity $\varphi^{(n)}(\vcx)$ 
is sent to the information processing center C.
The data $\vcy$ obtained at B is sent to C without encoding. 
At C, based on $(\varphi^{(n)}(\vcx),\vcy)$, the simple 
hypothesis testing 
$
{\rm H}_0: p_{XY},\:
{\rm H}_1: p_{\overline{X}\,\overline{Y}}
$
is performed. Formally, for the input 
$(\varphi^{(n)}(\vcx),\vcy)$,
the decision function 
$
\psi^{(n)}:{\cal S} \times {\cal Y}^n \to \{0,1\}
$
outputs $b \in \{0,1\}$ in the following manner:  
\begin{align*}
\psi^{(n)}(\varphi^{(n)}(\vcx),\vcy)=
\left\{
\ba{l}
0,\mbox{ if }{\rm H}_0 \mbox{ is accepted,} 
\\
1,\mbox{ if }{\rm H}_0 \mbox{ is rejected.} 
\ea
\right.
\end{align*}
Using $(\varphi^{(n)}, \psi^{(n)})$, the acceptance region ${\cal A}_n$ 
is expressed as 
\begin{align*}
{\cal A}_n=&\{(\vcx,\vcy)\in {\cal X}^n \times {\cal Y}^n:
\psi^{(n)}(\varphi^{(n)}(\vcx),\vcy)=0\}.
\end{align*}
In the simple hypothesis testing problem, 
for given $\varepsilon \in (0,1)$, 
we wish to make $\beta_n=p_{\overline{X}\,\overline{Y}}^n
({\cal A}_n)$ as small as possible under 
$\alpha_n=p_{XY}^n({\cal A}_n^{\rm c})$ 
$\leq \varepsilon $. 
In the multiterminal hypothesis testing problem, in addition 
to the constraint $\alpha_n \leq \varepsilon$, 
we must take the rate constraint $(1/n)\log ||\varphi^{(n)}||\leq R$ 
into account. To examine an asymptotic behavior of the optimal 
value of $\beta_n$ under those constraints we define 
the following quantities:
\begin{align*}
\beta_n(\varphi^{(n)},\varepsilon)
&\defeq \min_{{\cal A}_n}
\{\beta_n=q_{\overline{X}\,\overline{Y}}^n({\cal A}_n): 
\alpha_n=p_{XY}^n({\cal A}_n^{\rm c})\leq\varepsilon\}, 
\\
\beta_{n}^{*}(R,\varepsilon
|p_{XY},p_{\overline{X}\,\overline{Y}})
&\defeq \min_{\varphi{^(n)}}\left\{ 
\beta_n(\varphi^{(n)},\varepsilon): 
\frac{1}{n}\log||\varphi^{(n)}||\leq R \right\},\:
\\
{\ExpF}_n^{*}(R,\varepsilon|p_{XY},p_{\overline{X}\,\overline{Y}})
&=\left(\frac{-1}{n}
\right)
\log \beta^{*}_{n}(R,\varepsilon|p_{XY},
p_{\overline{X}\,\overline{Y}}).
\end{align*}
For simplicity of notation we frequently omit the pair 
$(p_{XY},p_{\overline{X}\,\overline{Y}})$ in the 
above definitions to simply write
$\beta_n^{\ast}(R,\varepsilon)$ and 
${\ExpF}^{\ast}(R,\varepsilon)$.
Formally we have the following equalities on the above two 
quantities:
\begin{align*}
& \beta_{n}^{*}(R,\varepsilon)=\beta_{n}^{*}
(R,\log |{\cal Y}|,\varepsilon),\:
{\ExpF}_{n}^{*}(R,\varepsilon)
 ={\ExpF}_{n}^{*}(R,\log |{\cal Y}|,\varepsilon).
\end{align*}
We set 
\begin{align*}
&{\ExpF}^{*}(R,\varepsilon) \defeq {\ExpF}^{*}
(R,\log |{\cal Y}|, \varepsilon),\:
{\ExpF}^{*}(R) \defeq {\ExpF}^{*}(R,\log |{\cal Y}|)=
\lim_{\varepsilon \downarrow 0} {\ExpF}^{*}(R,\varepsilon).
\end{align*} 
Define the function ${\ExpF}_n^{\star}(R)$$={\ExpF}_n^{\star}
(R|p_{XY},p_{\overline{X}\,\overline{Y}})$ by
\begin{align*}
{\ExpF}_n^{\star}(R)\defeq &
\max_{\varphi^{(n)}}
\left\{ \frac{1}{n} D(p_{\varphi^{(n)}({\lrvcx}){\lrvcy}}||
p_{\varphi^{(n)}({\lovrvcx})
                 {\lovrvcy}}):
\right.
\left. \frac{1}{n} \log ||\varphi^{(n)}||
\leq R \right\}. 
\end{align*}
This quantity is also formally defined by
${\ExpF}_n^{\star}(R)={\ExpF}_n^{\star}(R,\log|{\cal Y}|)$. 
We set 
${\ExpF}^{\star}(R)
\defeq{\ExpF}^{\star}(R,\log|{\cal Y}|).$
It is obvious that by Property \ref{pr:prThetaZero}, the functions 
${\ExpF}^{\ast}(R,\varepsilon)
={\ExpF}^{\ast}(R,\log |{\cal Y}|,\varepsilon)$ 
and ${\ExpF}^{\star}(R)={\ExpF}^{\star}(R,\log |{\cal Y}|)$  
satisfy the following properties:  
\begin{pr}\label{pr:prTheta} We assume that 
$D(p_{XY}||p_{\overline{X}\overline{Y}})<\infty$.
Under this assumption we have the following: 
\begin{itemize}
\item[a)] The quantities 
${\ExpF}^{\ast}(R,\varepsilon)$ 
and ${\ExpF}^{\star}(R)$ are monotone increasing 
functions of $R\geq 0$. Furthermore, for any $R\geq 0$, 
we have 
\begin{align*}
{\ExpF}^{\ast}(R,\varepsilon), 
{\ExpF}^{\star}(R)\leq D(p_{XY}||p_{\overline{X}\overline{Y}}).  
\end{align*} 
\item[b)] For any $R>0$ and any $\tau$ satisfying 
$\tau \in (0,$ $(1/4)R^2)$, we have
\begin{align*} 
& 0 \leq {\ExpF}^{\ast}(R+\tau,\varepsilon)
       - {\ExpF}^{\ast}(R,\varepsilon)
    \leq \sqrt{\tau}D(p_{XY}||p_{\overline{X}\overline{Y}}), 
\\
& 0\leq  {\ExpF}^{\star}(R+\tau)- {\ExpF}^{\star}(R)
   \leq \sqrt{\tau}D(p_{XY}||p_{\overline{X}\overline{Y}}). 
\end{align*} 
\item[c)] For any $R,R^{\prime}>0$ and any 
$\lambda \in[0,1]$,
we have
\begin{align*} 
{\ExpF}^{\ast}(\lambda  R+ 
     \overline{\lambda} R^{\prime},\epsilon)
&\geq     \lambda  {\ExpF}^{\ast}(R,\epsilon)
+\overline{\lambda} {\ExpF}^{\ast}(R^{\prime},\epsilon),
\\
{\ExpF}^{\star}(\lambda R +\overline{\lambda} R^{\prime})
&\geq       \lambda  {\ExpF}^{\star}(R)
+\overline{\lambda} {\ExpF}^{\star}(R^{\prime}).
\end{align*}
\end{itemize}
\end{pr}

\subsection{
Converse Theorems for ${\ExpF}^{\ast}(R,\varepsilon)$
}

In this subsection we state the weak and strong 
converse theorems for ${\ExpF}^{\ast}(R,\varepsilon)$ 
obtained by Ahlswede and Csisz\'ar \cite{ahlswede:86}. 
Set  
\begin{align*}
&{\rm Supp}(p_{\overline{X}\,\overline{Y}}) 
\defeq \{(x,y) \in {\cal X} \times {\cal Y}: 
p_{\overline{X}\,\overline{Y}}(x,y)>0 \}.
\end{align*}
According to Ahlswede and 
Csisz\'ar \cite{ahlswede:86}, 
we have the following two results. 
\begin{Th}[Ahlswede and Csisz\'ar \cite{ahlswede:86}]
\label{th:WkConvA}
For any $\varepsilon \in (0,1)$ and 
any $p_{XY}$, 
    $p_{\overline{X}\,\overline{Y}}$ 
$\in {\cal P}({\cal X}\times {\cal Y})$, 
$$
{\ExpF}^{\star}(R)\leq {\ExpF}^{\ast}(R,\varepsilon)
\leq \frac{1}{\overline{\vep}}
{\ExpF}^{\star}(R).
$$
\end{Th}

\begin{Th}[Ahlswede and Csisz\'ar \cite{ahlswede:86}]
\label{th:StConv}
For any $\varepsilon \in (0,1)$, any $p_{XY}$ 
$\in {\cal P}({\cal X}\times {\cal Y})$
and any $p_{\overline{X}\,\overline{Y}}$
satisfying 
$
{\rm Supp}(p_{\overline{X}\,\overline{Y}})
 ={\cal X} \times {\cal Y},
$
$$
{\ExpF}^{\ast}(R,\varepsilon)={{\ExpF}^{\star}(R)}.
$$
\end{Th}

To prove Theorem \ref{th:StConv}, Ahlswede and Csisz\'ar 
used a combinatorial lemma called the blowing up lemma \cite{ahlswede:76}, 
which is a powerful tool to prove 
strong converse theorems in multi user information theory. 
It is rather surprising to know that the strong converse 
theorem can be proved  before establishing a computable 
characterization of ${\ExpF}^{\ast}(R,\varepsilon)$.

\subsection{
Zero Rate Hypothesis Testing Problem 
}

In this subsection we consider the coding problem in the case 
of zero rate data compression. In this case we discuss 
the following exponent functions:
\begin{align*}
& {\ExpF}^{*}(+0,R,\varepsilon) 
\defeq \lim_{r \downarrow 0}
{\ExpF}^{*}(r,R,\varepsilon),\: 
{\ExpF}^{*}(+0,R) \defeq \lim_{ r \downarrow 0}
{\ExpF}^{*}(r,R). 
\end{align*}
In the case of one-side data compression 
we define the following quantities: 
\begin{align*}
& {\ExpF}^{*}(+0,\varepsilon) \defeq \lim_{r \downarrow 0}
{\ExpF}^{*}(r,\varepsilon),\: 
{\ExpF}^{*}(+0)\defeq \lim_{r \downarrow 0}
{\ExpF}^{*}(r). 
\end{align*}
Formally, we have 
$$
{\ExpF}^{*}(+0,\log |{\cal Y}|,\varepsilon)
={\ExpF}^{*}(+0,\varepsilon), \:
{\ExpF}^{*}(+0,\log |{\cal Y}|)
={\ExpF}^{*}(+0).
$$
By simple observation, we can prove the following: 
\begin{align*}
&{\ExpF}^{*}(+0,R)=\lim_{\varepsilon \downarrow 0}
 {\ExpF}^{*}(+0,R,\varepsilon), \:
{\ExpF}^{*}(+0)=\lim_{\varepsilon \downarrow 0}
 {\ExpF}^{*}(+0,\varepsilon), 
\end{align*}
implying that 
\begin{align*}
&{\ExpF}^{*}(+0,R)=
 \lim_{\varepsilon \downarrow 0} \lim_{ r \downarrow 0} 
 {\ExpF}^{*}(r,R,\varepsilon) 
=\lim_{r \downarrow 0} \lim_{\varepsilon \downarrow 0} 
 {\ExpF}^{*}(r,R,\varepsilon),
\\
&{\ExpF}^{*}(+0)=
 \lim_{\varepsilon \downarrow 0} \lim_{r\downarrow 0} 
 {\ExpF}^{*}(r,\varepsilon) 
 =\lim_{r \downarrow 0} \lim_{\varepsilon \downarrow 0}
 {\ExpF}^{*}(r,\varepsilon).  
\end{align*}
For $(p_{X},p_{Y}) \in {\cal P}({\cal X})\times {\cal P}({\cal Y})$, 
set 
$$
{\cal M}(p_X,p_Y)
\defeq \{
p_{\wt{X}\wt{Y}} \in {\cal P}({\cal X}\times {\cal Y}):
 {p}_{{ \wt{X}}}=p_{X}, 
 {p}_{{ \wt{Y}}}=p_{Y}
\}. 
$$
Define  
$$
D({\cal M}(p_X,p_Y)||p_{\overline{X}\,\overline{Y}})
 \defeq \min_{{p}_{ \wt{X} \wt{Y}}
\in {\cal M}(p_X,p_Y)}
 D(p_{\wt{X}\,\wt{Y}}||p_{\overline{X}\,\overline{Y}}).
$$
The quantity 
$D({\cal M}(p_X,p_Y)|| p_{\overline{X}\,\overline{Y}})$
stands for the divergence between ${\cal M}(p_X,p_Y)$ and 
$p_{\overline{X}\,\overline{Y}}$. 
Define the exponent function 
${\ExpF}_{\oNe}(p_X,p_Y|p_{\overline{X}\,\overline{Y}})$
by
\begin{align*}
& {\ExpF}_{\oNe}(p_X,p_Y|p_{\overline{X}\,\overline{Y}})
\defeq D({\cal M}(p_X,p_Y)||p_{\overline{X}\,\overline{Y}}).
\end{align*}
When the quantity $(p_X,p_Y|p_{\overline{X}\,\overline{Y}})$ 
in the above definition is obvious from the context, 
we sometimes omit this quantity to simply write ${\ExpF}_{\oNe}$. 
The quantity ${\ExpF}_{\oNe}={\ExpF}_{\oNe}(p_X,p_Y|p_{\overline{X}\,\overline{Y}})$ 
has several interesting information 
geometrical properties. Those properties are discussed 
in \cite{han:98} and \cite{amari:89}. 
In later argument we will realize that some information 
geometrical property the quantity ${\ExpF}_{\oNe}$ has 
plays an important role in deriving upper and 
lower bounds of ${\ExpF}^{\ast}(R,\varepsilon)$.   
According to Shalaby and Papamarcou 
\cite{shalaby:92},
we have the following. 
\begin{Th}[Shalaby and Papamarcou \cite{shalaby:92}]
\label{th:ZeroRate}For any $R \geq 0$,
$$
 {\ExpF}^{\ast}(+0,R)\leq 
 {\ExpF}^{\ast}(+0, \log |{\cal Y}|)
={\ExpF}^{\ast}(+0) \leq {\ExpF}_{\oNe}.
$$
\end{Th}

The converse coding theorem for the multiterminal 
zero rate hypothesis was proved by 
Shalaby and Papamarcou \cite{shalaby:92}, 
\cite{shalaby:94}, 
Ueda and Kuzuoka \cite{ueda:15}, and  
Zhao and Lai \cite{DBLP:conf/isit/ZhaoL15}.
To obtain their results they use a blowing up 
lemma \cite{ahlswede:76}.

\subsection{
Upper Bound of 
${{\ExpF}}
^{\star}(R)$ 
}

In this subsection we state 
our previous works  
on upper bound of 
$\ExpF^{\star}(R)$ and ${\ExpF}^{\ast}(R,\vep)$.
We define several quantities to state those results.
Let $U$ an auxiliary random variable 
taking values in the finite set ${\cal U}$.
A joint distribution $p_{UXY}$ of three 
random variables $U,X,Y$
has the marginal distribution $p_{XY}$. 
The auxiliary random 
variable $U$ satisfies the Markov chain 
relationship $U \markov X \leftrightarrow Y$. 
Let $\overline{U}$ be an auxirary random variable 
taking values in 
$\overline{\cal U}$. 
A joint distribution $p_{
                 \overline{U}\,
                 \overline{X}\,
                 \overline{Y}}$
of three random variables 
$\overline{U},
 \overline{X},
 \overline{Y}$
has the marginal distribution $p_{\overline{X}\,
                                  \overline{Y}}$.
Define the following sets and function:
\begin{align*}
{\cal P}(p_{XY}, p_{\overline{X}\,\overline{Y}})
\defeq & \{
   (p_{UXY}, p_{\overline{U}\,
     \overline{X}\,
     \overline{Y}}):   
  \pa {\cal U} \pa \leq 
  \pa {\cal X} \pa +1, 
 {\cal U} \subseteq \overline{\cal U},
  \pa \overline{\cal U} \pa \leq 
            2 \pa{\cal X}\pa+1,
\\  
 & U \markov X \markov Y,\: 
\overline{U} \markov 
  \overline{X} \markov 
  \overline{Y} \},
\\
{\cal S}(R|p_{XY},p_{\overline{X}\,\overline{Y}})
\defeq &
 \{(p_{UXY},
    p_{\overline{U}\,
       \overline{X}\,
       \overline{Y}}) \in {\cal P}(p_{XY},
    p_{\overline{X}\,\overline{Y}}): 
       R \geq \max[I(U;X|Y),
              I(\overline{U};
                \overline{X}|
                \overline{Y})]\}.
\end{align*}
Define 
\begin{align*}
&{\ExpF}^{(\rm u)}(R)\defeq  
D(p_{X}||p_{\overline{X}})
+ \max_{\scs (p_{UXY},
                 p_{\overline{U}\,
                    \overline{X}\,
                    \overline{Y}}) \in 
                   \atop{\scs {\cal S}(R|p_{XY},
                   p_{\overline{X}\,\overline{Y}})
                 }
             }
\Bigl[ D(p_{Y|U}||
      p_{\overline{Y}|
        \overline{U}}|p_{U})
-D(p_{X|U}||
     p_{\overline{X}|
        \overline{U}}|p_{U})\Bigl].
\end{align*}
The author obtained the following result. 
\begin{Th}[Oohama \cite{oohamaIeiceTecRep:19a}]
\label{th:MainFristOhTh}
 For any $p_{XY}$, $p_{\overline{X}\,\overline{Y}} 
\in {\cal P}({\cal X}\times{\cal Y})$ and 
any $R\geq 0$, we have 
\begin{align}
\ExpF^{\star}(R) \leq \ExpF^{(\rm u)}(R). 
\end{align}
\end{Th}

\section{Information Geometry, 
Method of Type, and Information Spectrum Method
}

\begin{figure}[t]
\bc
\includegraphics[width=7.0
cm]{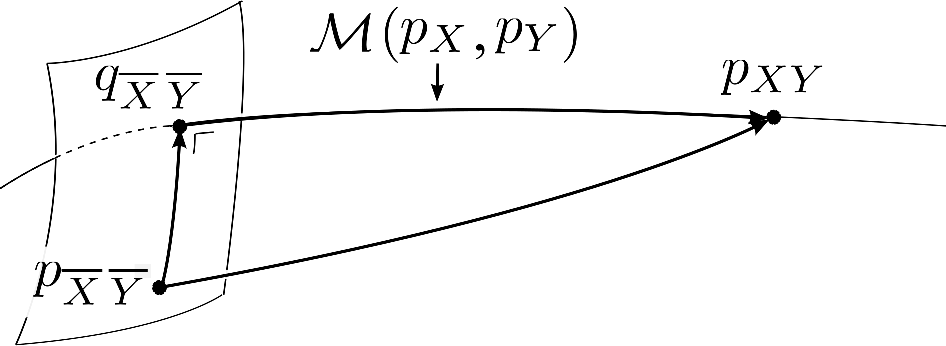} 
\ec

\vspace*{-1mm}
\caption{
Pythagorean theorem.
}
\label{fig:PhthagoTh}
\vspace*{-3mm}
\end{figure}

\subsection{Key Proposition}

In this subsection we provide a key proposition, 
which plays the most important role in establishing 
the converse coding theorem. We first provide 
some preliminaries for describing the proposition. 

The quantity ${\ExpF}_{\oNe}(p_X,p_Y|
p_{\overline{X}\,
   \overline{Y}})$ 
has several interesting information geometrical 
properties. 
Those properties are presented by \cite{han:98} 
and \cite{amari:89}. We first observe 
one of those properties, which includes a quantity 
important to describe the key proposition. Let 
$q_{\overline{X}\,\overline{Y}}$ be the unique 
probability distribution 
which attains the minimum defining 
${\ExpF}_{\oNe}(p_X,p_Y|p_{\overline{X}\,
                           \overline{Y}})$. 
That is 
$$
\min_{{p}_{ \wt{X} \wt{Y}}
\in {\cal M}(p_X,p_Y)}
 D(p_{\wt{X}\,\wt{Y}}||p_{\overline{X}\,
                          \overline{Y}})
=D(q_{\overline{X}\,\overline{Y}}||
   p_{\overline{X}\,\overline{Y}}).
$$
Then we have the following result.
\begin{pr}[Pythagorean theorem]\label{pr:PrPytha}
We have the following.
$$
D(p_{XY}||p_{\overline{X}\,\overline{Y}})=
D(p_{XY}||q_{\overline{X}\,\overline{Y}})+
D(q_{\overline{X}\,\overline{Y}}||
  p_{\overline{X}\,\overline{Y}}).
$$
\end{pr}

Pythagoras theorem is shown in Fig. \ref{fig:PhthagoTh}. 
We set 
\begin{align*}
{{\ExpF}}_{\tWo}^{\ast}(R_1,R_2,\varepsilon)
\defeq &
{{\ExpF}}^{\ast}(R_1,R_2,\varepsilon|p_{XY},
q_{\overline{X}\,\overline{Y}}), 
\\
{{\ExpF}}_{\tWo}^{\ast}(R_1,R_2)
\defeq &
\lim_{\varepsilon \downarrow 0} 
{\ExpF}^{*}(R_1,R_2,\varepsilon).
\end{align*}
On the relationships between  
          ${{\ExpF}}^{\ast}(R_1,R_2,\varepsilon)$ 
and ${{\ExpF}}_{\tWo}^{\ast}(R_1,$ $R_2,\varepsilon)$, 
we have the following proposition, which is a powerful 
tool for finding explicit characterizations of 
${\ExpF}^{\ast}(R_1,R_2,\varepsilon)$. 
\begin{pro}\label{pro:proTheta}
For any $R_1,R_2 >0$, $\varepsilon \in (0,1)$,  
and $\tau \in (0,\min\{   \varepsilon,
                       1-{\varepsilon}\})$, 
\begin{align*}
 &{\ExpF}_{\oNe} 
 +{{\ExpF}}_{\tWo}^{\ast}(R_1,R_2,\varepsilon-\tau)
\\ 
& \leq {\ExpF}^{\ast}(R_1,R_2,\varepsilon) 
  \leq {\ExpF}_{\oNe} 
 +{{\ExpF}}_{\tWo}^{\ast}(R_1,R_2,\varepsilon+\tau).
\end{align*}
Specifically, for any $R_1, R_2 > 0$, we have
$
{\ExpF}^{\ast}(R_1,R_2)={\ExpF}_{\oNe} 
+ {{\ExpF}}_{\tWo}^{\ast}(R_1,R_2). 
$ 
\end{pro}

In the remaining part of this section we give the proof 
of this proposition. To prove this proposition we use 
the information geometry, the method of type, and the 
information spectrum method. 

\subsection{Information Geometry}

In this subsection we provide some preliminaries, which
are related to the information geometry. Fix 
$(p_1,p_2) \in {\cal P}({\cal X})
            \times {\cal P}({\cal Y})$
and $(p_X,p_Y) \in {\cal P}({\cal X})
            \times {\cal P}({\cal Y})$, arbitrary. 
We define the divergence 
$D({\cal M}($ $p_1,p_2)||{\cal M}(p_X,p_Y))$
between ${\cal M}(p_1,p_2)$ and ${\cal M}(p_X,p_Y)$ by
\begin{align*}
& D({\cal M}(p_1,p_2)||{\cal M}(p_X,p_Y))
 =\max_{ 
 p_{ \wt{X} \wt{Y} }  
  \in {\cal M}(p_X,p_Y)}
  D({\cal M}(p_1,p_2) ||{\cal M}(p_X,p_Y))
\\
&=\max_{ \scs p_{ \wt{X} \wt{Y} }  
  \in {\cal M}(p_X,p_Y)} 
\min_{p_{12}\in {\cal M}(p_1,p_2)}   
 D(\tilde{p}_{12}||{p}_{ \wt{X} \wt{Y}}).
\end{align*}
For $(p_1,p_2)\in {\cal P}({\cal X}) 
           \times {\cal P}({\cal Y})$, set 
\begin{align*}
 {\rm Cyln}_{\gamma}(p_{X},p_{Y}) \defeq 
& \{ \tilde{p}_{12} \in {\cal M}(p_1,p_2): 
   D({\cal M}(p_1,p_2)||{\cal M}(p_X,p_Y))
   \leq \gamma \},
\\
 {\rm Disk}_{\gamma}(p_X,p_Y)
  \defeq & \{({p}_1,{p}_2)
\in {\cal P}({\cal X})\times {\cal P}({\cal Y}):
{\cal M}({p}_{1},{p}_{2}) \subseteq {\rm Cyln}_{\gamma}(p_{X},p_{Y})\}.
\end{align*}
Note that for $\gamma=0$, we have that 
${\rm Cyln}_{0}(p_X,p_Y)={\cal M}(p_X,p_Y)$. 
For $(p_1,p_2) \in 
{\cal P}({\cal X}) \times {\cal P}({\cal Y})$, set  
\begin{align*}
& D({\cal M}(p_1,p_2)||p_{{X}{Y}})
  \defeq \min_{\tilde{p}_{12}\in {\cal M}(p_1,p_2)}
  D(\tilde{p}_{12}||p_{{X}{Y}}),
\\
& D({\cal M}(p_1,p_2)||q_{\overline{X}\,\overline{Y}})
 \defeq \min_{\tilde{p}_{12}\in {\cal M}(p_1,p_2)}
 D(\tilde{p}_{12}||q_{\overline{X}\,\overline{Y}}),
\\
& D({\cal M}(p_1,p_2)||p_{\overline{X}\,\overline{Y}})
 \defeq \min_{\tilde{p}_{12}\in {\cal M}(p_1,p_2)}
 D(\tilde{p}_{12}||p_{\overline{X}\,\overline{Y}}).
\end{align*}
Note that when $(p_1,p_2)=(p_X,p_Y)$, we have
\begin{align*}
& D({\cal M}(p_X,p_Y)||p_{{X}{Y}})
=\min_{\tilde{p}_{12}\in {\cal M}(p_X,p_Y)}
  D(\tilde{p}_{12}||p_{XY})=0,
\\
& D({\cal M}(p_X,p_Y)||q_{\overline{X}\,\overline{Y}})=
  D({\cal M}(q_{\overline{X}},q_{\overline{Y}})
          || q_{\overline{X}  \,\overline{Y}})
= \min_{\tilde{p}_{12}
\in {\cal M}(q_{\overline{X}},q_{\overline{Y}})}
D(\tilde{p}_{12}||q_{\overline{X}\,\overline{Y}})=0.
\end{align*}
We shall give some information geometrical property on 
$D({\cal M}(p_1,p_2)||p_{\wt{X}\wt{Y}})$. 
Suppose that 
$$
{\cal X}=\{0,1,2,\cdots,a\}, 
{\cal Y}=\{0,1,2,\cdots,b\},
$$
Let
\begin{align*}
& \eta_1(x) \defeq p_1(x), x \in {\cal X}^{\ast}, 
\\
& \eta_2 (y) \defeq p_2(y),y \in {\cal Y}^{\ast}, 
\end{align*}
where
$$
{\cal X}^{\ast}=\{1,2,\cdots,a\}, 
{\cal Y}^{\ast}=\{1,2,\cdots,b\}.
$$
Set 
$$
\eta_{12,{\rm I}}\defeq 
(\{ \eta_1(x)\}_{x\in {\cal X}^{\ast}},
 \{ \eta_2(y)\}_{y\in {\cal Y}^{\ast}}).
$$
Similarly, we define
\begin{align*}
& \eta_{\wt{X}}(x) \defeq p_{\wt{X}}(x), x \in {\cal X}^{\ast}, 
\\
& \eta_{\wt{X}} (y) \defeq p_{\wt{Y}}(y),y \in {\cal Y}^{\ast},
\\
& \eta_{\wt{X}\wt{Y},{\rm I}}\defeq 
(\{ \eta_{\wt{X}}(x)\}_{x\in {\cal X}^{\ast}},
 \{ \eta_{\wt{Y}}(y)\}_{y\in {\cal Y}^{\ast}}).
\end{align*}
According to Han and Amari \cite{han:98}, we have 
the following result. 
\begin{align}
&D({\cal M}(p_1,p_2)||p_{\wt{X}\wt{Y}})
=\frac{1}{2}[\eta_{12,{\rm I}}-\eta_{\wt{X}\wt{Y},{\rm I}}]
\left[G_{\rm I}^{(p_{\wt{X}\wt{Y}})}\right]^{-1}
{}^{\uptau}\![\eta_{12,{\rm I}}-\eta_{\wt{X}\wt{Y},{\rm I}}]
+ o(||\eta_{12,{\rm I}}-\eta_{\wt{X}\wt{Y},{\rm I}}||^2),
\end{align}
where $G_{\rm I}^{(p_{\wt{X}\wt{Y}})}$ is some $(a+b)$ 
dimensional positive-definite symmetric matrix, 
whose explicit form is found in \cite{han:98}.    
Let 
$\lambda_{\max}^{(p_{\wt{X}\wt{Y}})}$ and 
$\lambda_{\min}^{(p_{\wt{X}\wt{Y}})}$,
respectively, be the maximum and minimum eigenvalues of 
$(1/2)\left[G_{\rm I}^{(p_{\wt{X}\wt{Y}})}\right]^{-1}$. 
Then we have the following lemma.
\begin{lm}\label{lm:LemMinusOne}
For each $p_{\wt{X}\wt{Y}}\in {\cal M}(p_X,p_Y)$ and for any sufficiently small 
$
||\eta_{12,{\rm I}}-\eta_{\wt{X}\wt{Y},{\rm I}}||^2
$, we have that 
\begin{align}
        \lambda_{\min}^{(p_{\wt{X}\wt{Y}})}
||\eta_{12,{\rm I}}-\eta_{\wt{X}\wt{Y},{\rm I}}||^2
    \leq D({\cal M}(p_1,p_2)||p_{\wt{X}\wt{Y}})
    \leq 2\lambda_{\max}^{(p_{\wt{X}\wt{Y}})}
||\eta_{12,{\rm I}}-\eta_{\wt{X}\wt{Y},{\rm I}}||^2.
\end{align}
\end{lm}

Let
\begin{align*}
p_{XY,\min} & 
\defeq \min_{(x,y) \in {\cal X}\times {\cal Y}: 
p_{XY}(x,y)>0}p_{XY}(x,y),
\\
p_{\overline{X}\,\overline{Y},\min}    & 
\defeq \min_{(x,y) \in {\cal X} \times {\cal Y}: 
p_{\overline{X}\,\overline{Y}}(x,y)>0}  
p_{\overline{X}\,\overline{Y}}(x,y),
\\
q_{\overline{X}\,\overline{Y},\min}    & 
\defeq \min_{(x,y) \in {\cal X} \times {\cal Y}: 
q_{\overline{X}\,\overline{Y}}(x,y)>0}  
q_{\overline{X}\,\overline{Y}}(x,y),
\\
p_{\min} & \defeq \min\{ 
p_{XY,\min},  
p_{\overline{X}\,\overline{Y},\min},
q_{\overline{X}\,\overline{Y},\min}\}.
\end{align*}
Throughout this paper we assume that $\gamma$ is a nonnegative 
parameter satisfying $\gamma \in [0,1/8]$. Define
\begin{align}
\sMn_1(\gamma) \defeq 
\sqrt{\frac{\gamma}{2}}  
\log \left[\frac{|{\cal X}|^2|{\cal Y}|^2}
{2p_{\min}^2\gamma}
\right].
\label{eqn:SDDDx} 
\end{align}
For the quantities defined as above we have the 
following property. 
\begin{pr}\label{pr:IGpr}$\quad$
\begin{itemize}
\item[a)] 
Define 
\begin{align*}
&{\cal A}_{\nu}(p_X,p_Y)\defeq 
\left\{(p_1,p_2)
\in {\cal P}({\cal X}) \times 
    {\cal P}({\cal Y}): 
D(p_1||p_X)+D(p_2||p_Y) \leq \nu \right\},
\\
&{\cal B}_{\nu}(p_X,p_Y) \defeq \{ 
\tilde{p}_{12} \in {\cal M}(p_1,p_2):
(p_1,p_2)\in {\cal A}_{\nu}(p_X,p_Y)\}.
\end{align*}
Let $p_{\wt{X}\wt{Y}, {\rm opt} }^{(p_1,p_2)}
\in {\cal M}(p_X,p_Y)$ 
be one of the optimal distributions 
giving the solution to the maximization problem   
defining 
\begin{align*}
 D({\cal M}(p_1,p_2)||{\cal M}(p_X,p_Y))
 =\max_{{p}_{ \wt{X}\wt{Y}} 
   \in {\cal M}(p_X,p_Y)} 
   D({\cal M}(p_1,p_2)||p_{\wt{X}\wt{Y}}).
\end{align*}
We set 
$$
\lambda_{\min}\defeq 
\lambda_{\min}^{(p_X \times p_Y)},\:
\lambda_{\max}\defeq 
\lambda_{\max}^{(p_{\wt{X}\wt{Y},
{\rm opt}}^{(p_1,p_2)})}
$$ 
Then for any sufficiently small $\gamma >0$ and for 
$\nu=\frac{\lambda_{\min}}
{2\lambda_{\max}}\gamma$, we have 
the following:  
$$
{\cal A}_{\nu}(p_X,p_Y)\subseteq {\rm Disk}_{\gamma}(p_X,p_Y),\:  
{\cal B}_{\nu}(p_X,p_Y)\subseteq {\rm Cyln}_{\gamma}(p_X,p_Y). 
$$
\item[b)] If $p_{12}\in {\rm Cyln}_{\gamma}(p_X,p_Y)$, then 
$\exists p_{\wt{X}\,\wt{Y}} \in {\cal M}(p_X,p_Y)$ such that 
$D(p_{12}||p_{\wt{X}\,\wt{Y}})\leq \gamma.$
Furthermore, we have
\begin{align}
& \max\{ \left|D(p_{12}||p_{\overline{X}\,\overline{Y}})
  -D(p_{\wt{X}\,\wt{Y}}||p_{\overline{X}\,\overline{Y}})\right|,
\left|        D(p_{12}||q_{\overline{X}\,\overline{Y}})
   -D(p_{\wt{X}\,\wt{Y}}||q_{\overline{X}\,\overline{Y}})\right|\}
 \leq {\sMn}_1(\gamma).
 \label{eqn:vvASxxxPPa}
\end{align}
\item[c)] We assume that $p_{12}\in {\rm Clyn}_\gamma(p_X,p_Y)$. 
Let $p_{XY}^{(p_1,p_2)}$, 
    $q_{\overline{X}\,\overline{Y}}^{(p_1,p_2)}$,
and $\tilde{q}_{\overline{X}\,\overline{Y}}^{(p_1,p_2)}$,
respectively, be the unique probability distributions 
attaining the minimum defining 
$D({\cal M}(p_1,p_2) ||p_{XY})$,
$D({\cal M}(p_1,p_2) ||q_{\overline{X}\,\overline{Y}})$, 
and 
$D({\cal M}(p_1,p_2) ||p_{\overline{X}\,\overline{Y}})$.
Then we have 
\begin{align}
\max\{
D(p_{XY}^{(p_1,p_2)}||p_{XY}),
D(q_{\overline{X}\,\overline{Y}}^{(p_1,p_2)}|| 
  q_{\overline{X}\,\overline{Y}}),
D(\tilde{q}_{\overline{X}\,\overline{Y}}^{(p_1,p_2)}|| 
  q_{\overline{X}\,\overline{Y}})
\}\leq \gamma.
\label{eqn:Aooss}
\end{align}
Furthermore, we have 
\begin{align}
&  D( {\cal M}(p_1,p_2)|| p_{XY})    
  =D(p_{XY}^{(p_1,p_2)}|| p_{XY})\leq \gamma,
\notag\\
&  D({\cal M}(p_1,p_2)||
     q_{\overline{X}\,\overline{Y}})    
  =D(q_{\overline{X}\,\overline{Y}}^{(p_1,p_2)}|| 
     q_{\overline{X}\,\overline{Y}})\leq \gamma,
\notag\\
& \left| D({\cal M}(p_1,p_2) ||p_{\overline{X}\,\overline{Y}})    
     - {\ExpF}_{\oNe}(p_X,p_Y|p_{\overline{X}\,\overline{Y}})\right|    
\notag\\
& =\left|D(\tilde{q}_{\overline{X}\,\overline{Y}}^{(p_1,p_2)}|| 
                   p_{\overline{X}\,\overline{Y}})
                -D(q_{\overline{X}\,\overline{Y}}||
                   p_{\overline{X}\,\overline{Y}})\right|
 \leq {\sMn}_1(\gamma).
\label{eqn:vvASxxxPP}
\end{align}
\end{itemize}
\end{pr}

The part a) is an immediate consequence of the following lemma.
\begin{lm}\label{lm:LemZero}
Define 
\begin{align*}
\xi(\nu|p_X,p_Y)
\defeq &
\max_{\scs (p_1,p_2) \in
\atop{\scs  {\cal A}_{\nu}(p_X,p_{Y})}}
D({\cal M}(p_1,p_2)||{\cal M}(p_X,p_Y))
\\
= &
\max_{\scs (p_1,p_2) \in 
\atop{\scs {\cal A}_{\nu}(p_X,p_{Y})}}
\max_{\scs p_{ \wt{X} \wt{Y}} \in 
\atop{\scs {\cal M}(p_X,p_Y)}} 
 D({\cal M}(p_1,p_2)||{p}_{ \wt{X} \wt{Y}}).
\end{align*}
Then we have 
$\xi(\nu|p_X,p_Y) \leq 2 (\lambda_{\max}/\lambda_{\min})\nu$.
\end{lm}

Proof of this lemma is given 
in Appendix \ref{sub:ApdLemZero}.
\newcommand{\ApdLemZero}{
\subsection{
Proof of Lemma \ref{lm:LemZero} 
}\label{sub:ApdLemZero}

In this appendix we prove Lemma \ref{lm:LemZero}.
We first define a quantity necessary 
for the proof. By the definition of 
$\xi(\nu|p_X,p_Y)$, we have 
\begin{align*}
\xi(\nu|p_X,p_Y)
= &
\max_{\scs (p_1,p_2) \in 
\atop{\scs {\cal A}_{\nu}(p_X,p_{Y})}}
\max_{\scs p_{ \wt{X} \wt{Y} \in }
\atop{\scs  {\cal M}(p_X,p_Y)}} 
      D({\cal M}(p_1,p_2) ||{p}_{ \wt{X} \wt{Y}})
\\
= &
\max_{\scs (p_1,p_2):  
\atop{\scs  D(p_1||p_Y) + D(p_2||p_{Y})\leq \nu}}
D({\cal M}(p_1,p_2) ||{p}_{\wt{X} \wt{Y},
{\rm opt}}^{(p_1,p_2)}).
\end{align*}

{\it Proof of Lemma \ref{lm:LemZero}:} 
We first observe that when 
$p_{\wt{X}\wt{Y}}=p_{X}\times p_{Y}$, we have that  
$$
D({\cal M}(p_1,p_2)||p_X \times p_Y)
=D(p_1||p_X)+D(p_2||p_Y).
$$
Then by Lemma \ref{lm:LemMinusOne}, we have that
for sufficiently small 
$||\eta_{12,{\rm I}}-\eta_{\wt{X}\wt{Y},{\rm I}}||^2$, 
\begin{align}
& \lambda_{\min}^{(p_{X} \times p_{Y})}
 || \eta_{12,{\rm I}}-\eta_{\wt{X}\wt{Y},{\rm I}}||^2
= \lambda_{\min} 
||\eta_{12,{\rm I}}-\eta_{\wt{X}\wt{Y},{\rm I}}||^2
\notag\\
&\leq D(p_1||p_X)+D(p_2||p_Y).
\label{eqn:PrLemOne1}
\end{align}
From (\ref{eqn:PrLemOne1}), we have that for any 
sufficiently small $\nu>0$ 
\begin{align}
& D(p_1||p_X)+D(p_2||p_Y)\leq \nu
\notag\\
& \Rightarrow 
\lambda_{\min} 
||\eta_{12,{\rm I}}-\eta_{\wt{X}\wt{Y},{\rm I}}||^2
\leq \nu
\notag\\
& \Leftrightarrow 
||\eta_{12,{\rm I}}-\eta_{\wt{X}\wt{Y},{\rm I}}||^2
\leq \nu/\lambda_{\min}.
\label{eqn:UpbofD}
\end{align}
If $(p_1,p_2)\in {\cal A}_{\nu}(p_X,p_Y)$ 
or equivalent to $D(p_1||p_X)+D(p_2||p_Y)\leq \nu$, 
we have the following:
\begin{align}
& D({\cal M}(p_1,p_2)||{\cal M}(p_X,p_Y))
 =D({\cal M}(p_1,p_2) ||
{p}_{\wt{X} \wt{Y},{\rm opt}}^{(p_1,p_2)})
\notag\\
& \MLeq{a} 2\lambda_{\max}^{({p}_{\wt{X} \wt{Y},{\rm opt}}^{(p_1,p_2)})}
||\eta_{12,{\rm I}}-\eta_{\wt{X}\wt{Y},{\rm I}}||^2
\MLeq{b} 2(\lambda_{\max}/\lambda_{\min})\nu.
\label{eqn:UpdOfDb}
\end{align}
Step (a) follows from Lemma \ref{lm:LemMinusOne}.
Step (b) follows from (\ref{eqn:UpbofD}).  
The bound (\ref{eqn:UpdOfDb}) implies 
the bound in Lemma \ref{lm:LemZero}. 
\hfill\IEEEQED
}
The parts b) and c) except for the bounds 
(\ref{eqn:vvASxxxPPa}) and (\ref{eqn:vvASxxxPP}), 
are proved by the information geometrical structure of 
${\cal P}({\cal X}\times {\cal Y})$, where
${\rm Clyn}_\gamma(p_X,p_Y)$ is embedded. To prove the bounds 
(\ref{eqn:vvASxxxPPa}) and (\ref{eqn:vvASxxxPP}) 
in Property \ref{pr:IGpr}, we use the following two lemmas: 
\begin{lm}\label{lm:LemAdPzbb}
Let ${\cal A}$ be a finite set and let 
${\cal P}({\cal A})$ be a set 
of all probability distributions on ${\cal A}$.  
For $p_i \in {\cal P}({\cal A}),i=1,2$,
$$
d_{\rm V}(p_1,p_2) \defeq 
\sum_{a \in {\cal A}} |p_1(a)-p_2(a)|
$$
is a variational distance between $p_1$ and $p_2$. 
Then we have
$$
d_{\rm V}(p_1,p_2)\leq \sqrt{2 D(p_1||p_2)}.  
$$
\end{lm}
\begin{lm}\label{lm:LemAdPzz}
Let ${\cal A}$ be a finite set and let 
${\cal P}({\cal A})$ be a set 
of all probability distributions on ${\cal A}$. We 
assume that for $p_i \in {\cal P}({\cal A}),i=1,2,3$, 
we have ${\rm Supp}(p_i) \subseteq {\rm Supp}(p_3),i=1,2,$ 
and 
$$
d_{\rm V}(p_1,p_2) 
=\sum_{a \in {\cal A}}|p_1(a)-p_2(a)|
\leq \tau \leq \frac{1}{2}.
$$
Set $\nu \defeq \min_{a:p_3(a)>0}p_3(a)$. Then we have
$$
|D(p_1||p_3)-D(p_2||p_3)| \leq |H(p_1)-H(p_2)|
+d_V(p_1,p_2)
\left[\log \frac{1}{\nu}\right]
\leq \tau \log \frac {|{\cal A}|}{\tau \nu}.
$$
\end{lm}

{\it Proof of Property \ref{pr:IGpr}:}
We prove the bounds (\ref{eqn:vvASxxxPPa}) 
and (\ref{eqn:vvASxxxPP}) in Property \ref{pr:IGpr}.
The two bounds $D(p_{12}||p_{\wt{X}\,\wt{Y}})\leq \gamma$
      and  $D(\tilde{q}_{\overline{X}\,\overline{Y}}^{(p_1,p_2)}|| 
                      q_{\overline{X}\,\overline{Y}})\leq \gamma$
together with Lemma \ref{lm:LemAdPzbb}, yields the following:
\begin{align}
& \max\left\{d_{\rm V}(p_{12},p_{\wt{X}\,\wt{Y}}),
        d_{\rm V}(\tilde{q}_{\overline{X}\,\overline{Y}}^{(p_1,p_2)}, 
                          q_{\overline{X}\,\overline{Y}})\right\} 
  \leq \sqrt{2\gamma}. \label{eqn:oZDDx}
\end{align}
Hence if $\sqrt{2\gamma}\leq (1/2)$ or equivalent to 
$\gamma \in [0,1/8]$, then (\ref{eqn:oZDDx}) together 
with Lemma \ref{lm:LemAdPzz} yields the following: 
\begin{align*}
& \max \Bigl\{ \left| D(p_{12}||p_{\overline{X}\,\overline{Y}})
   -D(p_{\wt{X}\,\wt{Y}}||p_{\overline{X}\,\overline{Y}})\right|,
\\
& \quad\quad\:\: \left|        D(p_{12}||q_{\overline{X}\,\overline{Y}})
   -D(p_{\wt{X}\,\wt{Y}}|| q_{\overline{X}\,\overline{Y}})\right|,
\\
& \quad\quad\:\: \left| 
D(\tilde{q}_{\overline{X}\,\overline{Y}}^{(p_1,p_2)}|| 
            p_{\overline{X}\,\overline{Y}})
         -D(q_{\overline{X}\,\overline{Y}}||
            p_{\overline{X}\,\overline{Y}}) \right| \Bigr\}
\\
&\leq \sqrt{2\gamma} 
   \log   \frac {|{\cal X}||{\cal Y}|}{\sqrt{2\gamma}p_{\min}}=
\sqrt{\frac{\gamma}{2}}
\log \left[\frac{|{\cal X}|^2|{\cal Y}|^2}{2p_{\min}^2\gamma}
     \right]={\sMn}_1(\gamma),
\end{align*}
completing the proof. 
\hfill\IEEEQED

\subsection{Type of Sequences}

\begin{df}
For any $n$-sequence 
${\Vcx} =x_{1}$ $x_{2}$ $\cdots$ 
$x_{n}\in$ ${\cal X}^{n}$, 
$n(x|{\Vcx})$ denotes the number 
of $t$ such that $x_t=x$.
The relative frequency 
$\{n(x|{\Vcx})$$\}_{x\in}$${}_{\calVarX}$ 
of the components of ${\Vcx}$ is called 
the type of ${\Vcx}$ on $\calVarX$ denoted by 
${\sf t}_{1,{\lvc x} }$. Furthermore, the set of all 
types on $\calVarX$ is denoted by 
${\cal P}_{n}(\calVarX)$. 
Similarly, for ${\Vcy} =y_{1}$$y_{2}$ $\cdots$ $y_{n}\in$ 
${\cal Y}^{n}$, 
the relative frequency 
$\{n(y|{\Vcy})$$\}_{y\in}$${}_{\calVarY}$ 
of the components of ${\Vcy}$ is called the type of ${\Vcy}$ on $\calVarY$ 
denoted by ${\sf t}_{2,{\lvc y}}$.
Furthermore, the set of all types on $\calVarY$ is denoted by 
${\cal P}_{n}(\calVarY)$. 

\end{df}

\begin{df}
For any two $n$-sequences 
${\Vcx} =x_{1}$ $x_{2}$ $\cdots$ $x_{n}\in$ ${\cal X}^{n}$ and  
${\Vcy} =y_{1}$ $y_{2}$ $\cdots$ $y_{n}\in$ ${\cal Y}^{n}$, 
$n(x,y|{\Vcx} ,{\Vcy} )$ denotes the number 
of $t$ such that $(x_t,$ $y_t)=(x,$ $y)$.
The relative frequency 
$
\{n(x,y|{\Vcx},{\Vcy})/n$ $\}_{(x,y)\in}$ 
${}_{\calVarX\times\calVarY}$ 
of the components of $({\Vcx},{\Vcy})$ is called 
the joint type of $({\Vcx}, {\Vcy})$ on $\calVarX\times\calVarY$ denoted by 
${\sf t}_{12,{\lvc x}{\lvc y} }$. Furthermore, the set of all 
joint types on $\calVarX\times\calVarY$ is denoted by 
${\cal P}_{n}(\calVarX\times\calVarY)$. 
\newcommand{\DelZZZ}{
For each 
$({\Vcx},{\Vcy} ) \in {\cal X}^n\times {\cal Y}^n$,
the joint type ${\sf t}_{12,{\lvc x}{\lvc y} }$ 
induces the type ${\sf t}_{1, {\lvc x} }$ given by 
$$
{\sf t}_{1,{\lvc x} }(x)
=\sum_{y \in {\cal Y}}{\sf t}_{12,{\lvc x}{\lvc y} }(x,y).
$$
Such types induced by a joint type are called the 
marginal types. For ${\sf t}_{1,{\lvc x} }(x)>0$, we set 
$$ 
{\sf t}_{2|1,{\lvc y}|{\lvc x} }(y|x)=
\frac{{\sf t}_{12,{\lvc x}{\lvc y} }(x,y)}{{\sf t}_{1,{\lvc x} }(x)}
=\frac{n(x,y|{\Vcx} ,{\Vcy} )}{n(x|{\Vcx})}.
$$
For each $x\in {\cal X}$ with ${\sf t}_{1,{\lvc x} }(x)>0$, 
$$
   {\sf t}_{2|1,{\lvc y}|{\lvc x} }(\cdot|x)
=\{{\sf t}_{2|1,{\lvc y}|{\lvc x} }(y|x)\}_{y\in {\cal Y}}
$$ 
becomes a conditional probability distribution. We call this the conditional type denoted by ${\sf t}_{2|1,{\lvc y} |{\lvc x} }$. 
The formal definition of this quantity is 
$$
{\sf t}_{2|1,{\lvc y}|{\lvc x} }=\{
{\sf t}_{2|1,{\lvc y}|{\lvc x} }(\cdot|x)\}_{ x \in{\cal X}: 
{\sf t}_{1,{\lvc x}}(x)>0}.
$$ 
}
\end{df}

\newcommand{\DelZZZOne}{
\begin{df}{\rm 
For ${\sf t}_1\in {\cal P}_n({\cal X})$, let
${\cal P}_n({\cal Y}|{\sf t}_1)$ be a set of all 
possible conditional type on 
${\cal Y}$ given ${\sf t}_1$. 
Every ${\sf t}_{12,{\lvc x}{\lvc y} }$ 
$\in {\cal P}({\cal X}\times{\cal Y})$ 
corresponds to ${\sf t}_{1,{\lvc x} } 
\in {\cal P}_n({\cal X})$ 
and ${\sf t}_{2|1,{\lvc y} |{\lvc x} }
\in {\cal P}_n({\cal Y}|{\sf t}_{{\lvc x} })$ 
in a one-to-one manner, that is, 
$$
{\sf t}_{12,{\lvc x}{\lvc y} }=
({\sf t}_{1,{\lvc x} },{\sf t}_{2|1,{\lvc y}|{\lvc x} }) 
\in \bigcup_{ {\sf t}_1 
\in {\cal P}_n({\cal X})} \{{\sf t}_1 \} 
\times {\cal P}_n({\cal Y}|{\sf t}_1)={\cal P}_n({\cal X} 
\times {\cal Y}).
$$ 
Conversely, for each ${\sf t}_1\in {\cal P}_n({\cal X})$ and 
${\sf t}_{2|1}\in {\cal P}_n({\cal Y}| {\sf t}_1)$, there 
exists $({\Vcx},{\Vcy}) \in {\cal X}^n \times{\cal Y}^n$ 
such that 
$$
{\sf t}_{12,{\lvc x}{\lvc y}}=({\sf t}_1,{\sf t}_{2|1}) \in 
\bigcup_{ \tilde{\sf t}_1 \in {\cal P}_n({\cal X})}
\{\tilde{\sf t}_1\}
 \times {\cal P}_n({\cal Y}|\tilde{{\sf t}}_1)
={\cal P}_n({\cal X}\times{\cal Y}).
$$ 
For 
$
{\sf t}_{12,{\lvc x}{\lvc y}}
=({\sf t}_1,{\sf t}_{2|1}) 
\in {\cal P}_n({\cal X}\times{\cal Y}),
$
the marginal type ${\sf t}_{2,{\lvc y}}$ is induced by the product 
of ${\sf t}_1$ and ${\sf t}_{2|1}$, that is, 
$$
{\sf t}_{2,{\lvc y}}(y)
=\sum_{x \in {\cal X}}{\sf t}_1(x){\sf t}_{2|1}(y|x). 
$$
We denote such ${\sf t}_{2,{\lvc y} }$ by ${\sf t}_1{\sf t}_{2|1}$. 
It is obvious that ${\sf t}_2={\sf t}_1{\sf t}_{2|1}$.
}\end{df}
}

We set 
\begin{align*}
& T_1^{\nth} \defeq {\sf t}_{1,\lrvcx} \in {\cal P}_{n}({\cal X}),
  T_2^{\nth} \defeq {\sf t}_{2,\lrvcy} \in {\cal P}_{n}({\cal Y}). 
\end{align*}
Similarly, we set 
\begin{align*}
& \overline{T}_1^{\nth} \defeq {\sf t}_{1,\overline{\lrvcx}} 
  \in {\cal P}_{n}({\cal X}),
  \overline{T}_2^{\nth} \defeq {\sf t}_{2,\overline{\lrvcy}} 
  \in {\cal P}_{n}({\cal Y}).
\end{align*}
We present a basic lemma, which provides several results on 
$(T_1,T_2)$ and $(\overline{T}_1,\overline{T}_2)$.  
To describe this lemma, we define several quantities:   
For $(p_1,p_2) 
\in {\cal P}({\cal X}) \times 
    {\cal P}({\cal Y}) $, set  
\begin{align*}
& 
 D({\cal M}(p_1,p_2)||
 p_{\overline{X}\,\overline{Y}})
 \defeq \min_{\tilde{p}_{12}\in {\cal M}(p_1,p_2)}
 D(\tilde{p}_{12}||p_{\overline{X}\,\overline{Y}}).
\end{align*}
Furthermore for 
$({\sf t}_1, {\sf t}_2) \in 
{\cal P}_{n}({\cal X})  \times {\cal P}_{n}({\cal Y})$, set  
\begin{align*}
& D_{n}({\cal M}({\sf t}_1,{\sf t}_2) ||p_{XY})
 \defeq \min_{\scs  \tilde{\sf t}_{12} 
             \in {\cal M}({\sf t}_1,{\sf t}_2)
        \atop{\scs \cap {\cal P}_n({\cal X}\times {\cal Y})}}
        D(\tilde{\sf t}_{12} || p_{XY}),
\\
& D_{n}({\cal M}({\sf t}_1,{\sf t}_2)||
|q_{\overline{X}\,\overline{Y}})
 \defeq \min_{\scs  \tilde{\sf t}_{12} 
    \in {\cal M}({\sf t}_1,{\sf t}_2)
     \atop{\scs \cap {\cal P}_n({\cal X}\times {\cal Y})}}
   D(\tilde{\sf t}_{12} || q_{\overline{X}\,\overline{Y}}),
\\
& D_{n}({\cal M}({\sf t}_1,{\sf t}_2)||
  p_{\overline{X}\,\overline{Y}})
 \defeq \min_{\scs  \tilde{\sf t}_{12} 
 \in {\cal M}({\sf t}_1,{\sf t}_2)
  \atop{\scs \cap {\cal P}_n({\cal X}\times {\cal Y})}}
  D(\tilde{\sf t}_{12}||p_{\overline{X}\,\overline{Y}}).
\end{align*}
We set
\begin{align}
&\NuNG \defeq 
 \left\{(n+1)^{|{\cal X}|}+(n+1)^{|{\cal Y}|}
\right\}
{\rm e}^{-n\left(
           \frac{\lambda_{\min}}{4\lambda_{\max}}
          \right)\gamma}.
\label{eqn:DefNu}
\end{align} 
Then we have the following lemma.
\begin{lm}\label{lm:LemProb0}
On $(T_1,T_2)$ and 
$(\overline{T}_1,
  \overline{T}_2)$, 
we have the following. 
\begin{itemize}
\item[a)]  
$$ 
\Pr\left\{
(T_1,T_2)\notin {\rm Disk}_{\gamma}(p_X,p_Y)
\right\}\leq 
\Pr\left\{
(T_1,T_2)\notin {\cal A}_{
  \left(\frac{\lambda_{\min}}{2\lambda_{\max}}\right)\gamma}(p_X,p_Y) 
  \right\}\leq \NuNG.
$$ 
\item[b)] 
$\forall ({\sf t}_1,{\sf t}_2) \in {\cal P}_n({\cal X}) 
                            \times {\cal P}_n({\cal Y})
\cap {\rm Disk}_{\gamma}(p_X,p_Y)$, 
\begin{align}
1 \geq & p_{{T}_1^{\nth} 
            {T}_2^{\nth}}({\sf t}_1,{\sf t}_2)
\geq (n+1)^{-|{\cal X}||{\cal Y}|}
\exp \left\{ -n D_{n}({\cal M}({\sf t}_1,{\sf t}_2)
         ||p_{XY}) \right\},
\label{eqn:ExpnPXY}\\
1 \geq & q_{\overline{T}_1^{\nth} 
            \overline{T}_2^{\nth}}({\sf t}_1,{\sf t}_2)
\geq (n+1)^{-|{\cal X}||{\cal Y}|}
\exp \left\{ -n D_{n}({\cal M}({\sf t}_1,{\sf t}_2)||
            q_{\overline{X}\,\overline{Y}})
     \right\},
\label{eqn:ExpnQbXbY}\\
& p_{\overline{T}_1^{\nth}
     \overline{T}_2^{\nth}}({\sf t}_1,{\sf t}_2)
\leq (n+1)^{|{\cal X}||{\cal Y}|}
\exp \left\{-n D({\cal M}({\sf t}_1,{\sf t}_2)
 ||p_{\overline{X}\,\overline{Y}})\right\},
\label{eqn:ExpPbXbY}\\
& p_{\overline{T}_1^{\nth} 
     \overline{T}_2^{\nth}}({\sf t}_1,{\sf t}_2)
\geq (n+1)^{-|{\cal X}||{\cal Y}|}
\exp \left\{ -n 
D_{n}({\cal M}({\sf t}_1,{\sf t}_2)|| 
p_{\overline{X}\,\overline{Y}})
     \right\}.
\label{eqn:ExpnPbXbY}
\end{align}
\item[c)]
$\forall ({\sf t}_1,{\sf t}_2) \in {\cal P}_n({\cal X}) 
                            \times {\cal P}_n({\cal Y})
\cap {\rm Disk}_{\gamma}(p_X,p_Y)$ 
and $\forall (\vcx,\vcy) \in {\cal T}_{\tilde{\sf t}_{12}}$ 
with $\tilde{\sf t}_{12} \in {\cal M}({\sf t}_1,{\sf t}_2)$, 
we have 
\begin{align}
 \frac{1}{n}\log 
\frac{q_{\overline{X}\,\overline{Y}}^{n}
(\vcx,\vcy)}
{p_{\overline{X}\,\overline{Y}}^{n}
(\vcx,\vcy)}= D(\tilde{\sf t}_{12}||
              p_{\overline{X}\,\overline{Y}})
             -D(\tilde{\sf t}_{12}||
              q_{\overline{X}\,\overline{Y}}).
\label{eqn:ProbComp}
\end{align}
\end{itemize}
\end{lm}

Lemma \ref{lm:LemProb0} part a) is proved by Property 
\ref{pr:IGpr} part a) and a combinatorial argument 
based on types. Lemma \ref{lm:LemProb0} parts b) and c) 
are proved by combinatorial arguments based on types. 
Details of those proofs are given in 
Appendix \ref{sub:ApdLemOneA}.
\newcommand{\PrLemProbZero}{}
\newcommand{\ApdLemOneA}{
\subsection{
Proof of Lemma \ref{lm:LemProb0}. 
}\label{sub:ApdLemOneA}
In this appendix we prove Lemma \ref{lm:LemProb0}. 
We first prove the part a) and next prove 
the parts b) and c).

\begin{df}{
For ${\sf t}_1 \in {\cal P}_n({\cal X})$, set 
${\cal T}_{{\sf t}_1}\defeq \{{\Vcx}:\, 
 {\sf t}_{1,{\lvc x} }={\sf t}_1 \}.$
For  
\beq
{\sf t}_{12}
\in 
{\cal P}_n({\cal X} \times {\cal Y}),
\label{eqn:Asssgg}
\eeq
set 
$$
 {\cal T}_{{\sf t}_{12}}
\defeq \{({\Vcx},{\Vcy}) :\,
{\sf t}_{12,{\lvc x}{\lvc y} }={\sf t}_{12}.
$$
}
\end{df}
For set of types and joint types the following lemma holds. 
For the detail of the proof see Csisz\'ar and K\"orner 
\cite{csiszar-korner:81}. 
\begin{lm}\label{lm:Lem1}{\rm 
$\quad$
\begin{itemize}
\item[a)]
   $\ba[t]{l} 
   |{\cal P}_{n}({\calVarX})|
   \leq (n+1)^{|{\calVarX}|},\\  
    |{\cal P}_{n}({\calVarY})|
   \leq (n+1)^{|{\calVarY}|},\\ 
   |{\cal P}_{n}({\calVarX}\times\calVarY)|
    \leq 
   (n+1)^{|{\calVarX}||{\calVarY}|}.
   \ea$
\item[b)] For ${\sf t}_1 \in {\cal P}_{n}(\calVarX)$, 
              ${\sf t}_2 \in {\cal P}_{n}(\calVarY)$, and 
    ${\sf t}_{12} \in {\cal P}_{n}(\calVarX \times \calVarY)$.  
\begin{align*}
 (n+1)^{-{|\calVarX|}}
{\ExP}^{nH({\sf t}_i)}  &\leq  |{\cal T}_{{\sf t}_i}|
\leq {\ExP}^{nH({\sf t}_i)}, i=1,2,
\\
 (n+1)^{-{|\calVarX||\calVarY|}}
{\ExP}^{nH({\sf t}_{12})}
&\leq  |{\cal T}_{{\sf t}_{12}} |  \leq {\ExP}^{nH({\sf t}_{12})}.
\end{align*}
\item[c)] Suppose that  
${\sf t}_{1}\in {\cal P}_{n}(\calVarX)$,
${\sf t}_{2}\in {\cal P}_{n}(\calVarY)$, and 
${\sf t}_{12}\in {\cal P}_{n}(\calVarX \times \calVarY)$. 
For ${\Vcx} \in {\cal T}_{ {\sf t}_{1} }$,
    ${\Vcy} \in {\cal T}_{ {\sf t}_{2} }$, and 
$({\Vcx},{\Vcy}) \in {\cal T}_{{\sf t}_{12}}$,
\begin{align*}
p_{X}^n({\Vcx})
&={\ExP}^{-n[H({\sf t}_{1})+D({\sf t}_{1}||p_X)]},
\\
p_{Y}^n({\Vcy})
&={\ExP}^{-n[H({\sf t}_{2})+D({\sf t}_{2}||p_Y)]},
\\
p_{XY}^n(\vcx,\vcy)
&={\ExP}^{-n[H({\sf t}_{12})+D({\sf t}_{12}||p_{XY})]}.
\end{align*}
\end{itemize}
}
\end{lm}

 {\it Proof of Lemma \ref{lm:LemProb0} part a):} 
On upper bound of 
$\Pr\left\{(T_1,T_2) \notin 
 {\rm Disk}_{\gamma}(p_X,p_Y)\right\}$, we have the following 
chain of inequalities:
\begin{align}
& 0 \leq 
\Pr\left\{
  (T_1,T_2)\notin {\rm Disk}_{\gamma}(p_X,p_Y)\right\}
  \MLeq{a} \Pr\left\{ ( {\sf t}_{1,\lrvcx}, {\sf t}_{2,\lrvcy}) \notin 
  {\cal A}_{\left(\frac{\lambda_{\min}}
  {2\lambda_{\max}}\right)\gamma}(p_X,p_Y)
 \right\}
\notag\\
&\leq \Pr\left\{D({\sf t}_{1,\lrvcx}||p_X)+D( {\sf t}_{2,\lrvcx}||p_Y) 
\geq \left({\ts \frac{\lambda_{\min}}{2\lambda_{\max}}}\right)\gamma
\right\}
\notag\\
&\leq 
\Pr\left\{D({\sf t}_{1,\lrvcx}||p_X) \geq 
\left({\ts \frac{\lambda_{\min}}{4\lambda_{\max}}}\right)\gamma
\lor
 D({\sf t}_{2,\lrvcy}||p_Y) \geq 
\left({\ts \frac{\lambda_{\min}}{4\lambda_{\max}}}\right)\gamma
\right\}
\notag\\
&\leq 
\Pr\left\{D({\sf t}_{1,\lrvcx}||p_X) \geq 
\left({\ts \frac{\lambda_{\min}}{4\lambda_{\max}}}\right)\gamma
\right\}
+\Pr\left\{
 D({\sf t}_{2,\lrvcy}||p_Y) \geq 
\left({\ts \frac{\lambda_{\min}}{4\lambda_{\max}}}\right)\gamma
\right\}.
\label{eqn:Lem8prOne}
\end{align}
Step (a) follows from Property \ref{pr:IGpr} part a). 
On the first term in (\ref{eqn:Lem8prOne}), we have the following:
\begin{align}
& \Pr\left\{D({\sf t}_{1,\lrvcx}||p_X) \geq 
\left({\ts \frac{\lambda_{\min}}{8\lambda_{\max}}}\right)\gamma
\right\}
=\sum_{\scs \tilde{\sf t}_{1} \in  {\cal P}_n({\cal X}):
            \atop{\scs D(\tilde{\sf t}_{1}||p_{X})
             \geq \left({\ts \frac{\lambda_{\min}}
              {4\lambda_{\max}}}\right)\gamma
            }
        }
\sum_{\scs \lvcx\in 
      {\cal T}_{ \tilde{\sf t}_{1}}} p_{{X}}^{n}(\vcx)  
\notag\\
& \MEq{a} 
\sum_{\scs \tilde{\sf t}_{1} \in  {\cal P}_n({\cal X}):
            \atop{\scs D(\tilde{\sf t}_{1}||p_{X})
             \geq \left({\ts \frac{\lambda_{\min}}
              {4\lambda_{\max}}}\right)\gamma
            }
        }
|{\cal T}_{ \tilde{\sf t}_{1} }|
{\rm e}^{ 
 -n[H( \tilde{\sf t}_{1} )+D( \tilde{\sf t}_{1} || p_{X})]
        }
\MLeq{b}
\sum_{\scs \tilde{\sf t}_{1} \in  {\cal P}_n({\cal X}):
            \atop{\scs D(\tilde{\sf t}_{1}||p_{X})
             \geq \left({\ts \frac{\lambda_{\min}}
              {4\lambda_{\max}}}\right)\gamma
            }
        }
{\rm e}^{ 
        -nD(\tilde{\sf t}_{1}||p_{X}) 
}
\notag\\
&\leq |{\cal P}_n( {\cal X})|
{\rm e}^{ 
-n \left({\ts \frac{\lambda_{\min}}
              {4\lambda_{\max}}}\right)\gamma
}
\MLeq{c} 
(n+1)^{|{\cal X}|}
{\rm e}^{-n\left({\ts\frac{\lambda_{\min}}
             {4\lambda_{\max}}}\right)\gamma
    }. 
\label{eqn:Lem8prOne0}   
\end{align}
Step (a) follows from Lemma \ref{lm:Lem1} part c).
Step (b) follows from Lemma \ref{lm:Lem1} part b).
Step (c) follows from Lemma \ref{lm:Lem1} part a).
In a similar manner we have
\begin{align}
& \Pr\left\{D({\sf t}_{2,\lrvcy}||p_Y) \geq 
\left({\ts \frac{\lambda_{\min}}{8\lambda_{\max}}}\right)\gamma
\right\}
\leq 
(n+1)^{|{\cal Y}|}
{\rm e}^{-n\left({\ts\frac{\lambda_{\min}}
             {4\lambda_{\max}}}\right)\gamma
    }. 
\label{eqn:Lem8prOne1}   
\end{align}
Combining 
(\ref{eqn:Lem8prOne}),
(\ref{eqn:Lem8prOne0}), and 
(\ref{eqn:Lem8prOne1}), we have the bound in Lemma \ref{lm:LemProb0}. 
\hfill\IEEEQED 

{\it Proof Lemma \ref{lm:LemProb0} parts b) and c):} 
 We first prove (\ref{eqn:ExpnPXY})
-(\ref{eqn:ExpnPbXbY}). The two bounds  
$p_{{T}_1^{\nth}{T}_2^{\nth}}({\sf t}_1,{\sf t}_2)\leq 1$
and 
$q_{\overline{T}_1^{\nth} 
 \overline{T}_2^{\nth}}({\sf t}_1,{\sf t}_2)\leq 1$
are obvious. We only prove the upper and lower bounds of 
$p_{\overline{T}_1^{\nth} \overline{T}_2^{\nth}}({\sf t}_1,{\sf t}_2)$.
The derivations of the lower bounds of  
$p_{{T}_1^{\nth}{T}_2^{\nth}}({\sf t}_1,{\sf t}_2)$  
and 
$q_{\overline{T}_1^{\nth} 
 \overline{T}_2^{\nth}}({\sf t}_1,{\sf t}_2)$
are quite parallel with that of 
$p_{\overline{T}_1^{\nth} \overline{T}_2^{\nth}}({\sf t}_1,{\sf t}_2)$.
We first observe the following:  
\begin{align}
&p_{\overline{T}_1^{\nth}
    \overline{T}_2^{\nth}}({\sf t}_1,{\sf t}_2) 
=\sum_{\scs \tilde{\sf t}_{12} \in  {\cal P}_n({\cal X}\times {\cal Y})
            \atop{\scs \cap {\cal M}({\sf t}_1, {\sf t}_2)
            }
        }
\sum_{\scs (\lvcx, \lvcy) \in 
      {\cal T}_{ \tilde{\sf t}_{12}}}
     p_{\overline{X}\,\overline{Y}}^{n}(\vcx,\vcy)  
\notag\\
& \MEq{a} \sum_{\scs 
           \tilde{\sf t}_{12} \in {\cal P}_n({\cal X}\times {\cal Y})
                \atop{\scs \cap {\cal M}({\sf t}_1, {\sf t}_2)
                 }
           }
|{\cal T}_{ \tilde{\sf t}_{12} }|
\exp \left\{
 -n[H( \tilde{\sf t}_{12} )+D( \tilde{\sf t}_{12} || p_{\overline{X}\,\overline{Y}})]
     \right\}.
\label{eqn:xSffaa}
\end{align} 
Step (a) follows from Lemma \ref{lm:Lem1} part c).
Based on (\ref{eqn:xSffaa}), we evaluate upper bounds of 
$p_{\overline{T}_1^{\nth} \overline{T}_2^{\nth}}({\sf t}_1,{\sf t}_2)$ 
to have the following chain of equalities:
\begin{align*}
& p_{\overline{T}_1^{\nth}
     \overline{T}_2^{\nth}}({\sf t}_1,{\sf t}_2)
\MLeq{a} \sum_{\scs
                 \tilde{\sf t}_{12}\in{\cal P}_n({\cal X}\times {\cal Y})
                    \atop{\scs \cap {\cal M}({\sf t}_1, {\sf t}_2)
                    }
                }
 \exp \left\{
        -nD(\tilde{\sf t}_{12}||p_{\overline{X}\,\overline{Y}}) 
      \right\}
\\
&\leq |{\cal P}_n( {\cal X} \times {\cal Y} )|
\exp \left\{ -n D({\cal M}({\sf t}_1,{\sf t}_2)
                        || p_{\overline{X}\,
                              \overline{Y}}) 
      \right\}
\MLeq{b} 
(n+1)^{|{\cal X}||{\cal Y}|}
\exp \left\{
    -n D({\cal M}({\sf t}_1,{\sf t}_2)|| 
               p_{\overline{X}\,
                  \overline{Y}}) 
     \right\}.
\end{align*}
Step (a) follows from Lemma \ref{lm:Lem1} part b).
Step (b) follows from Lemma \ref{lm:Lem1} part a).
Based on (\ref{eqn:xSffaa}), we evaluate lower bounds of 
$p_{\overline{T}_1^{\nth} \overline{T}_2^{\nth}}({\sf t}_1,{\sf t}_2)$ 
to have the following chain of equalities:
\begin{align*}
& p_{\overline{T}_1^{\nth}
     \overline{T}_2^{\nth}}({\sf t}_1,{\sf t}_2)
\MGeq{a} (n+1)^{-|{\cal X}||{\cal Y}|}
  \sum_{\scs
         \tilde{\sf t}_{12}\in{\cal P}_n({\cal X}\times {\cal Y})
           \atop{\scs \cap {\cal M}({\sf t}_1, {\sf t}_2)
                }
           }
 \exp \left\{
        -nD(\tilde{\sf t}_{12}||p_{\overline{X}\,\overline{Y}}) 
      \right\}
\\
&\geq (n+1)^{-|{\cal X}||{\cal Y}|}
       \exp \left\{ -n D_{n}({\cal M}({\sf t}_1,{\sf t}_2)
                         ||p_{\overline{X}\,
                              \overline{Y}}) 
      \right\}.
\end{align*}
Step (a) follows from Lemma \ref{lm:Lem1} part b). We finally 
prove (\ref{eqn:ProbComp}). By Lemma \ref{lm:Lem1} part c), we have 
that for $(\vcx, \vcy) \in {\cal T}_{ \tilde{\sf t}_{12}}$,
\begin{align}
& p_{\overline{X}\,\overline{Y}}^n(\vcx,\vcy)
  ={\ExP}^{-n[H(\tilde{\sf t}_{12})+D(\tilde{\sf t}_{12}||
  p_{\overline{X}\,\overline{Y}})]},
\label{eqn:AppSSSa}
\\
& q_{\overline{X}\,\overline{Y}}^n(\vcx,\vcy)
  ={\ExP}^{-n[H(\tilde{\sf t}_{12})+D(\tilde{\sf t}_{12}||
   q_{\overline{X}\,\overline{Y}})]}.
\label{eqn:AppSSSb}
\end{align}
From (\ref{eqn:AppSSSa}) and (\ref{eqn:AppSSSb}), we have
$$
\frac{1}{n} \log \frac{q_{\overline{X}\,\overline{Y}}^n(\vcx,\vcy)}
                      {p_{\overline{X}\,\overline{Y}}^n(\vcx,\vcy)}
= D(\tilde{\sf t}_{12}||
   p_{\overline{X}\,\overline{Y}})
 -D(\tilde{\sf t}_{12}||
   q_{\overline{X}\,\overline{Y}}),
$$
completing the proof. 
\hfill\IEEEQED
}
Let ${\sMn}_{1}(\gamma)$ be the same quantity as 
(\ref{eqn:SDDDx}).  
Define 
\begin{align*}
&{\sMn}_{2,n} \defeq \frac{|{\cal X}||{\cal Y}|}{n}\log(n+1),\:
 {\sMn}_{3,n} \defeq \frac{2|{\cal X}||{\cal Y}|}{n}
\log\left[\frac{2|{\cal X}|^2|{\cal Y}|^2n}{p_{\min}} \right].
\end{align*}
By Property \ref{pr:PrPytha} (Pythagoras theorem),
Property \ref{pr:IGpr} parts b), c), 
Lemma \ref{lm:LemAdPzz},
Lemma \ref{lm:LemProb0} parts b), c), 
and some analytical arguments, we obtain the following lemma.
\begin{lm}\label{lm:LemOneA} $\forall n\geq 4|{\cal X}||{\cal Y}|$,
$\forall ({\sf t}_1,{\sf t}_2) \in {\cal P}_n({\cal X}) 
                            \times {\cal P}_n({\cal Y})
\cap {\rm Disk}_{\gamma}(p_X,p_Y)$, and 
$\forall (\vcx,\vcy) \in {\cal T}_{\tilde{\sf t}_{12}}$ 
with $\tilde{\sf t}_{12} \in {\cal M}({\sf t}_1,{\sf t}_2)$, 
we have 
\begin{align}
& \frac{1}{n} 
\log  \frac{1}{p_{T_1^{\nth}T_2^{\nth}}({\sf t}_1,{\sf t}_2)}
\in [0, \gamma +{\sMn}_{2,n}+{\sMn}_{3,n}],
\label{eqn:lemOneAEq1}
\\
& \frac{1}{n} \log \frac{1}{q_{
\overline{T}_1^{\nth}
\overline{T}_2^{\nth}}
({\sf t}_1,{\sf t}_2)}
\in [0, \gamma + {\sMn}_{2,n}+{\sMn}_{3,n}],
\label{eqn:lemOneAEq2}
\\
& \frac{1}{n} \log \frac{1}{p_{
\overline{T}_1^{\nth}\overline{T}_2^{\nth}
}({\sf t}_1,{\sf t}_2)}-{\ExpF}_{\oNe}
\in [-({\sMn}_{1}(\gamma)+{\sMn}_{2,n}),
       {\sMn}_{1}(\gamma)+{\sMn}_{2,n}+{\sMn}_{3,n}],
\label{eqn:lemOneAEq3}
\\
& \frac{1}{n}\log 
\frac{q_{\overline{X}\,\overline{Y}}^{n}
(\vcx,\vcy)}
{p_{\overline{X}\,\overline{Y}}^{n}
(\vcx,\vcy)}-{\ExpF}_{\oNe}
\in [-2{\sMn}_{1}(\gamma),2{\sMn}_{1}(\gamma)].
\label{eqn:lemOneAEq4}
\end{align}
\end{lm}

{\it Proof:} 
We first prove (\ref{eqn:lemOneAEq1}). 
Based on (\ref{eqn:ExpnPXY}) in Lemma \ref{lm:LemProb0} part b), 
we define an upper bound of 
$D_{n}({\cal M}({\sf t}_1,{\sf t}_2)$ $||p_{XY})$.
Let $p_{XY}^{({\sf t}_1,{\sf t}_2)} 
\in {\cal M}({\sf t}_1,{\sf t}_2)$ be 
the unique probability distribution which attains the minimum defining 
$D({\cal M}({\sf t}_1,{\sf t}_2)||p_{XY})$. In general 
$p_{XY}^{({\sf t}_1,{\sf t}_2)} \in {\cal M}({\sf t}_1,{\sf t}_2)$ 
does not belong to ${\cal P}_n({\cal X}\times {\cal Y})$. 
Let $\hat{p}_{XY}^{({\sf t}_1,{\sf t}_2)} 
\in {\cal M}({\sf t}_1,{\sf t}_2) \cap 
{\cal P}_n({\cal X} \times {\cal Y})$ be 
an approximation of $p_{XY}^{({\sf t}_1,{\sf t}_2)}$. 
By some simple analytical argument 
we can find a proper choice of $\hat{p}_{XY}^{({\sf t}_1,{\sf t}_2)}$ 
such that for $n \geq 4|{\cal X}||{\cal Y}|$, we have
\begin{align}
d_{\rm V}(\hat{p}_{XY}^{({\sf t}_1,{\sf t}_2)},
              {p}_{XY}^{({\sf t}_1,{\sf t}_2)})
\leq \frac{2|{\cal X}||{\cal Y}|}{n} \leq \frac{1}{2}.
\label{eqn:Sxxc}
\end{align}
Then we have the following chain of inequalities:
\begin{align}
& D_{n}({\cal M}({\sf t}_1,{\sf t}_2)||p_{XY})
   \MLeq{a} D(\hat{p}_{XY}^{({\sf t}_1,{\sf t}_2)}||{p}_{XY})
\notag\\
& \MLeq{b} D({p}_{XY}^{({\sf t}_1,{\sf t}_2)}||{p}_{XY})+{\sMn}_{3,n} 
  \MLeq{c} \gamma +{\sMn}_{3,n}. 
\label{eqn:Sxxcb}
\end{align}
Step (a) follows from the definition of 
$D_{n}({\cal M}({\sf t}_1,{\sf t}_2)|| 
p_{XY})$.
Step (b) follows from (\ref{eqn:Sxxc}) and Lemma \ref{lm:LemAdPzz}. 
Step (c) follows from  (\ref{eqn:Aooss}) 
in Property \ref{pr:IGpr} part c).
From (\ref{eqn:ExpnPXY}) in Lemma \ref{lm:LemProb0} part b) 
and (\ref{eqn:Sxxcb}), we have 
$$
1 \geq p_{{T}_1^{\nth} 
            {T}_2^{\nth}}({\sf t}_1,{\sf t}_2)
\geq (n+1)^{-|{\cal X}||{\cal Y}|}
 \exp  \left\{ -n[\gamma +{\sMn}_{3,n}]           \right\}
=\exp  \left\{ -n[\gamma +{\sMn}_{2,n}+{\sMn}_{3,n}]\right\}.
$$
         Thus (\ref{eqn:lemOneAEq1}) is proved. 
We next prove (\ref{eqn:lemOneAEq2}). By an argument 
quite parallel with that of the derivation 
of (\ref{eqn:Sxxcb}), we obtain 
\begin{align}
&D_{n}({\cal M}({\sf t}_1,{\sf t}_2)|| 
q_{\overline{X}\,\overline{Y}}) 
 \leq \gamma +{\sMn}_{3,n}. 
\label{eqn:Sxxcc}
\end{align}
From (\ref{eqn:ExpnQbXbY}) in Lemma \ref{lm:LemProb0} part b) and (\ref{eqn:Sxxcc}), we have 
$$
1 \geq q_{\overline{T}_1^{\nth} 
          \overline{T}_2^{\nth}}({\sf t}_1,{\sf t}_2)
\geq (n+1)^{-|{\cal X}||{\cal Y}|}
 \exp \left\{ -n[\gamma +{\sMn}_{3,n}]           \right\}
=\exp \left\{ -n[\gamma +{\sMn}_{2,n}+{\sMn}_{3,n}]\right\}.
$$
Thus (\ref{eqn:lemOneAEq2}) is proved. To prove (\ref{eqn:lemOneAEq3}), 
we use the bounds (\ref{eqn:ExpPbXbY}) and (\ref{eqn:ExpnPbXbY})
in Lemma \ref{lm:LemProb0} part b). 
Based on (\ref{eqn:ExpPbXbY}), we derive 
a lower bound of 
$D({\cal M}({\sf t}_1,{\sf t}_2)||p_{\overline{X}\,\overline{Y}})$.
Based on (\ref{eqn:ExpnPbXbY}), we derive an upper bound of 
$D_{n}({\cal M}({\sf t}_1,{\sf t}_2)||p_{\overline{X}\,\overline{Y}})$.
Let $\tilde{q}_{\overline{X}\,\overline{Y}}^{({\sf t}_1,{\sf t}_2)} 
\in {\cal M}({\sf t}_1,{\sf t}_2)$ be the unique probability distribution 
attaining the minimum in the definition of 
$D({\cal M}({\sf t}_1,{\sf t}_2)||p_{XY})$.
On the lower bound of 
$D({\cal M}({\sf t}_1,{\sf t}_2)|| 
 p_{\overline{X}\,\overline{Y}})$, we have the following chain 
 of inequalities:
\begin{align}
&  D({\cal M}({\sf t}_1,{\sf t}_2)||p_{XY})=
   D(\tilde{q}_{\overline{X}\,\overline{Y}}^{({\sf t}_1,{\sf t}_2)}||
            {p}_{\overline{X}\,\overline{Y}})
\MGeq{a} D({q}_{\overline{X}\,\overline{Y}} ||
             {p}_{\overline{X}\,\overline{Y}})-{\sMn}_{1}(\gamma) 
  ={\ExpF}_{\oNe}(p_X,p_Y|{p}_{\overline{X}\,\overline{Y}})- {\sMn}_1(\gamma). 
\label{eqn:aSxxcdd}
\end{align}
Step (a) follows from (\ref{eqn:vvASxxxPP}) 
in Property \ref{pr:IGpr} part c). To derive the upper bound of 
$D_{n}({\cal M}({\sf t}_1,{\sf t}_2)|| 
p_{\overline{X}\,\overline{Y}})$, 
let us consider $\hat{q}_{\overline{X}\,\overline{Y}}^{({\sf t}_1,{\sf t}_2)} 
\in {\cal M}({\sf t}_1,{\sf t}_2) \cap {\cal P}_n({\cal X} \times {\cal Y})$ 
serving as an approximation of 
$\tilde{q}_{\overline{X}\,\overline{Y}}^{({\sf t}_1,{\sf t}_2)}$. 
By some simple analytical argument we can find a proper choice of 
$\hat{q}_{\overline{X}\,\overline{Y}}^{({\sf t}_1,{\sf t}_2)}$ 
such that for $n \geq 4|{\cal X}||{\cal Y}|$, we have
\begin{align}
d_{\rm V}\left(
  \hat{q}_{\overline{X}\,\overline{Y}}^{({\sf t}_1,{\sf t}_2)},
\tilde{q}_{\overline{X}\,\overline{Y}}^{({\sf t}_1,{\sf t}_2)}
         \right)
\leq \frac{2|{\cal X}||{\cal Y}|}{n} \leq \frac{1}{2}.
\label{eqn:Sffxdd}
\end{align}
Then we have the following chain of inequalities:
\begin{align}
& D_{n}({\cal M}({\sf t}_1,{\sf t}_2)|| 
                {p}_{\overline{X}\,\overline{Y}})
 \MLeq{a} D(\hat{q}_{\overline{X}\,\overline{Y}}^{({\sf t}_1,{\sf t}_2)}||
                {p}_{\overline{X}\,\overline{Y}})
\MLeq{b} D(\tilde{q}_{\overline{X}\,\overline{Y}}^{({\sf t}_1,{\sf t}_2)}||
                   {p}_{\overline{X}\,\overline{Y}})+{\sMn}_{3,n} 
  \MLeq{c} {\ExpF}_{\oNe}+ {\sMn}_1(\gamma) +{\sMn}_{3,n}. 
\label{eqn:Sllldd}
\end{align}
Step (a) follows from the definition of 
$D_{n}({\cal M}({\sf t}_1,{\sf t}_2)||p_{\overline{X}\,\overline{Y}})$.
Step (b) follows from (\ref{eqn:Sffxdd}) and Lemma \ref{lm:LemAdPzz}. 
Step (c) follows from (\ref{eqn:vvASxxxPP}) 
in Property \ref{pr:IGpr} part c).
On upper and lower bounds of 
$p_{\overline{T}_1^{\nth}\overline{T}_2^{\nth}}
({\sf t}_1,{\sf t}_2)$, we have the following two chains of inequalities:
\begin{align*}
&p_{\overline{T}_1^{\nth}\overline{T}_2^{\nth}}
({\sf t}_1,{\sf t}_2)
\MLeq{a} (n+1)^{|{\cal X}||{\cal Y}|}
   \exp \left\{ -n[{\ExpF}_{\oNe}-{\sMn}_1(\gamma)]\right\}
\\   
&=\exp \left\{ -n[{\ExpF}_{\oNe}-{\sMn}_1(\gamma) 
  -{\sMn}_{2,n}]\right\},
\\
&p_{\overline{T}_1^{\nth}\overline{T}_2^{\nth}}
 ({\sf t}_1,{\sf t}_2)
   \MGeq{b} (n+1)^{-|{\cal X}||{\cal Y}|}
   \exp \left\{ -n[{\ExpF}_{\oNe}+{\sMn}_1(\gamma)
   +{\sMn}_{3,n}]
   \right\}
\\
&=\exp \left\{ -n[{\ExpF}_{\oNe}+{\sMn}_1(\gamma)
  +{\sMn}_{2,n}+{\sMn}_{3,n}]\right\}.
\end{align*}
Step (a) follows from  
(\ref{eqn:ExpPbXbY}), 
and  (\ref{eqn:aSxxcdd}). Step (b) follows 
from (\ref{eqn:ExpnPbXbY}) and (\ref{eqn:Sllldd}).
Thus (\ref{eqn:lemOneAEq3}) is proved. We finally prove (\ref{eqn:lemOneAEq4}).
Note that $\tilde{\sf t}_{12}\in {\rm Cyln}_{\gamma}(p_X,p_Y)$. 
Then by Property \ref{pr:IGpr} part b), 
$\exists p_{\wt{X}\,\wt{Y}} \in {\cal M}(p_X,p_Y)$ 
such that 
$D(\tilde{\sf t}_{12}||p_{\wt{X}\,\wt{Y}})
 \leq \gamma$. Furthermore, we have
\begin{align}
 &\max\{ \left| D(\tilde{\sf t}_{12}||
  p_{\overline{X}\,\overline{Y}})
 -D(p_{\wt{X}\,\wt{Y}}||p_{\overline{X}\,\overline{Y}})
 \right|, 
\nonumber\\
 &\qquad\:\: \left| D(\tilde{\sf t}_{12}||
 q_{\overline{X}\,\overline{Y}})
                   -D(p_{\wt{X}\,\wt{Y}}||
 q_{\overline{X}\,\overline{Y}})\right|\}
 \leq {\sMn}_1(\gamma).
 \label{eqn:gghhiPPa}
\end{align}
By (\ref{eqn:ProbComp}) in Lemma \ref{lm:LemProb0} part c) 
and (\ref{eqn:gghhiPPa}), we have the following chain of inequalities:
\begin{align*}
& \frac{1}{n}\log 
 \frac{q_{\overline{X}\,
          \overline{Y}}^{n}(\vcx,\vcy)}
      {p_{\overline{X}\,
          \overline{Y}}^{n}(\vcx,\vcy)}
=  D(\tilde{\sf t}_{12}||
    p_{\overline{X}\,\overline{Y}})
  -D(\tilde{\sf t}_{12}||
    q_{\overline{X}\,\overline{Y}})
\MLeq{a} D(p_{\wt{X}\,\wt{Y}}||
             p_{\overline{X}\,\overline{Y}})
          -D(p_{\wt{X}\,\wt{Y}}||
             q_{\overline{X}\,\overline{Y}}) +2{\sMn}_1(\gamma)
\MEq{b}     {\ExpF}_{\oNe}+2{\sMn}_1(\gamma).
\end{align*}
Step (a) follows from (\ref{eqn:gghhiPPa}).  
Step (b) follows from Property \ref{pr:PrPytha} (Pythagoras theorem).
In a similar manner we can prove the following:  
\begin{align*}
 \frac{1}{n}\log 
 \frac{q_{\overline{X}\,\overline{Y}}^{n}
(\vcx,\vcy)}
{p_{\overline{X}\,\overline{Y}}^{n}
(\vcx,\vcy)}&
\geq {\ExpF}_{\oNe}-2{\sMn}_1(\gamma).
\end{align*}
Thus (\ref{eqn:lemOneAEq4}) is proved. 
\hfill\IEEEQED

We fix $({\sf t}_1,{\sf t}_2) \in {\cal P}_n({\cal X})
                           \times {\cal P}_n({\cal Y})$
arbitrary. Note that 
$\forall (\vcx,\vcy) \in {\cal T}_{\tilde{\sf t}_{12}}$ 
with $\tilde{\sf t}_{12} \in {\cal M}({\sf t}_1,{\sf t}_2)$, 
we have 
\begin{align}
&p_{\lovrvcx\,\lovrvcy|
           \overline{T}_1\overline{T}_2}
           (\vcx,\vcy|{\sf t}_1,{\sf t}_2)
=\frac{p_{\overline{X}\,\overline{Y}}^{n}(\vcx,\vcy)}
      {p_{\overline{T}_1^{\nth} 
          \overline{T}_2^{\nth}}({\sf t}_1,{\sf t}_2)},
\label{eqn:SvSOne}\\
&q_{\lovrvcx\,\lovrvcy|
           \overline{T}_1\overline{T}_2}
           (\vcx,\vcy|{\sf t}_1,{\sf t}_2)
=\frac{q_{\overline{X}\,\overline{Y}}^{n}(\vcx,\vcy)}
      {q_{\overline{T}_1^{\nth} 
          \overline{T}_2^{\nth}}({\sf t}_1,{\sf t}_2)}.
\label{eqn:SvSTwo}
\end{align}
Lemma \ref{lm:LemOneA} together with (\ref{eqn:SvSOne}) 
and (\ref{eqn:SvSTwo}) yields the following lemma.
\begin{lm}\label{lm:LemOneB}
$\forall n\geq 4|{\cal X}||{\cal Y}|$, 
$\forall ({\sf t}_1,{\sf t}_2) \in {\cal P}_n({\cal X}) 
                            \times {\cal P}_n({\cal Y})
\cap {\rm Disk}_{\gamma}(p_X,p_Y)$ 
and $\forall (\vcx,\vcy) \in {\cal T}_{\tilde{\sf t}_{12}}$ 
with $\tilde{\sf t}_{12} \in {\cal M}({\sf t}_1,{\sf t}_2)$, 
we have 
\begin{align}
& \frac{1}{n} \log \frac{
 p_{T_1^{\nth}T_2^{\nth}}({\sf t}_1,{\sf t}_2)}
{q_{\overline{T}_1^{\nth}
    \overline{T}_2^{\nth}}({\sf t}_1,{\sf t}_2)}
\in [-(\gamma+{\sMn}_{2,n}+{\sMn}_{3,n}),\gamma+{\sMn}_{2,n}+{\sMn}_{3,n}],
\label{eqn:lemOneBEq1}
\\
& \frac{1}{n} \log \frac{
  p_{T_1^{\nth}T_2^{\nth}}({\sf t}_1,{\sf t}_2)}
{p_{\overline{T}_1^{\nth}
    \overline{T}_2^{\nth}}({\sf t}_1,{\sf t}_2)}-{\ExpF}_{\oNe}
\in [-(\gamma + {\sMn}_1(\gamma)+2{\sMn}_{2,n}+{\sMn}_{3,n}), 
        {\sMn}_1(\gamma)+{\sMn}_{2,n}+{\sMn}_{3,n}],
\label{eqn:lemOneBEq2}
\\
& \frac{1}{n}\log 
  \frac{q_{\lovrvcx\,\lovrvcy|
           \overline{T}_1\overline{T}_2}
           (\vcx,\vcy|{\sf t}_1,{\sf t}_2)}
       {p_{\lovrvcx\,\lovrvcy|
           \overline{T}_1\overline{T}_2}
           (\vcx,\vcy|{\sf t}_1,{\sf t}_2)}
\in [-(3{\sMn}_{1}(\gamma)+{\sMn}_{2,n} +{\sMn}_{3,n}), 
       \gamma+3{\sMn}_{1}(\gamma)+2{\sMn}_{2,n}+{\sMn}_{3,n}].
\label{eqn:lemOneBEq3}
\end{align}
\end{lm}

We set 
\begin{align*}
& S_1^{\nth} \defeq \varphi_1^{(n)}(\rvcx) \in {\cal S}_1, 
  S_2^{\nth} \defeq \varphi_2^{(n)}(\rvcy) \in {\cal S}_2. 
\end{align*}
Similarly, we set 
\begin{align*}
& \overline{S}_1^{\nth} \defeq \varphi_1^{(n)}
(\overline{\rvcx}) \in {\cal S}_1, 
  \overline{S}_2^{\nth} \defeq \varphi_2^{(n)}
(\overline{\rvcy}) \in {\cal S}_2. 
\end{align*}
Let 
\begin{align*}
& \kappa_{n}(\gamma)\defeq \gamma 
 +3{\sMn}_{1}(\gamma)+2{\sMn}_{2,n}+{\sMn}_{3,n}
\\
&=\gamma 
   +\sqrt{\frac{9\gamma}{2}}  
   \log \left[
        \frac{|{\cal X}|^2|{\cal Y}|^2}{2p_{\min}^2\gamma}
        \right]
   +\frac{2|{\cal X}||{\cal Y}|}{n}
   \log\left[\frac{2|{\cal X}|^2|{\cal Y}|^2n(n+1)}{p_{\min}}\right]. 
\end{align*}

Lemma \ref{lm:LemOneB} together with a simple computation yields 
the following result.
\begin{lm}\label{lm:LemTwo}$\forall n\geq 4|{\cal X}||{\cal Y}|$,
$\forall ({\sf t}_1,{\sf t}_2) \in {\cal P}_n({\cal X}) 
                            \times {\cal P}_n({\cal Y})
\cap {\rm Disk}_{\gamma}(p_X,p_Y)$ 
and $\forall(s_1, s_2) \in {\cal S}_1\times {\cal S}_2$ 
with  
$
(\varphi_i^{(n)})^{-1}(s_i)\cap {\cal T}_{\tilde{\sf t}_{i}}
\neq \emptyset, i=1,2,
$
we have 
\begin{align}
& \frac{1}{n}\log
\frac{p_{T_1^{\nth} T_2^{\nth}}
         ({\sf t}_1,{\sf t}_2)}
{q_{\overline{T}_1^{\nth} 
    \overline{T}_2^{\nth}}
        ({\sf t}_1,{\sf t}_2)}
\in [-\kappa_n(\gamma),
      \kappa_n(\gamma)],
\label{eqn:SfDDOne}\\
& \frac{1}{n}\log
\frac{p_{ T_1^{\nth} T_2^{\nth}}
         ({\sf t}_1,{\sf t}_2)}
{p_{\overline{T}_1^{\nth} 
    \overline{T}_2^{\nth}}
        ({\sf t}_1,{\sf t}_2)}
-{\ExpF}_{\oNe} 
\in [-\kappa_n(\gamma),
      \kappa_n(\gamma)],
\label{eqn:SfDDTwo}\\
& \frac{1}{n}\log
\frac{p_{ S_1^{\nth} S_2^{\nth}|T_1^{\nth} T_2^{\nth}}
         (s_1,s_2|{\sf t}_1,{\sf t}_2)}
{p_{\overline{S}_1^{\nth} 
    \overline{S}_2^{\nth}
   |\overline{T}_1^{\nth} 
    \overline{T}_2^{\nth}}
(s_1,s_2|{\sf t}_1,{\sf t}_2)}
-\frac{1}{n}\log
  \frac{p_{S_1^{\nth} S_2^{\nth}| T_1^{\nth} T_2^{\nth}}
          (s_1,s_2 | {\sf t}_1,{\sf t}_2)}
{q_{\overline{S}_1^{\nth} 
    \overline{S}_2^{\nth}
   |\overline{T}_1^{\nth} 
    \overline{T}_2^{\nth}}
(s_1,s_2|{\sf t}_1,{\sf t}_2)}
\in [-\kappa_n(\gamma),
      \kappa_n(\gamma)].
\label{eqn:SfDDThr}
\end{align}
\end{lm}

{\it Proof:} The bounds (\ref{eqn:SfDDOne}) and (\ref{eqn:SfDDTwo}) are obvious from Lemma \ref{lm:LemOneB} 
and the definition of $\kappa_n(\gamma)$. We show the bound (\ref{eqn:SfDDThr}). Since   
\begin{align*}
&\frac{1}{n}\log
  \frac{p_{ S_1^{\nth} S_2^{\nth}|T_1^{\nth} T_2^{\nth}}
         (s_1,s_2|{\sf t}_1,{\sf t}_2)}
{p_{\overline{S}_1^{\nth} 
    \overline{S}_2^{\nth}
   |\overline{T}_1^{\nth} 
    \overline{T}_2^{\nth}}
(s_1,s_2|{\sf t}_1,{\sf t}_2)}
-\frac{1}{n}\log
  \frac{p_{S_1^{\nth} S_2^{\nth}| T_1^{\nth} T_2^{\nth}}
          (s_1,s_2 | {\sf t}_1,{\sf t}_2)}
{q_{\overline{S}_1^{\nth} 
    \overline{S}_2^{\nth}
   |\overline{T}_1^{\nth} 
    \overline{T}_2^{\nth}}
(s_1,s_2|{\sf t}_1,{\sf t}_2)}
=
\frac{1}{n}\log
\frac{
 q_{\overline{S}_1^{\nth} 
    \overline{S}_2^{\nth}
   |\overline{T}_1^{\nth} 
    \overline{T}_2^{\nth}}
(s_1,s_2|{\sf t}_1,{\sf t}_2)}
{p_{\overline{S}_1^{\nth} 
    \overline{S}_2^{\nth}
   |\overline{T}_1^{\nth} 
    \overline{T}_2^{\nth}}
(s_1,s_2|{\sf t}_1,{\sf t}_2)},
\end{align*}
it suffices to show  
\begin{align}
\frac{1}{n}\log
\frac{
 q_{\overline{S}_1^{\nth} 
    \overline{S}_2^{\nth}
   |\overline{T}_1^{\nth} 
    \overline{T}_2^{\nth}}
(s_1,s_2|{\sf t}_1,{\sf t}_2)}
{p_{\overline{S}_1^{\nth} 
    \overline{S}_2^{\nth}
   |\overline{T}_1^{\nth} 
    \overline{T}_2^{\nth}}
(s_1,s_2|{\sf t}_1,{\sf t}_2)}
\in [-\kappa_n(\gamma),
      \kappa_n(\gamma)]
\label{eqn:PrMainLemZero}
\end{align}
to prove the bound (\ref{eqn:SfDDThr}). 
By (\ref{eqn:lemOneBEq3}) in Lemma \ref{lm:LemOneB} and 
the definition of $\kappa_n(\gamma)$, we have that 
$\forall ({\sf t}_1,{\sf t}_2) \in {\cal P}_n({\cal X}) 
                            \times {\cal P}_n({\cal Y})
\cap {\rm Disk}_{\gamma}(p_X,p_Y)$ 
and $\forall (\vcx,\vcy) \in {\cal T}_{\tilde{\sf t}_{12}}$ 
with $\tilde{\sf t}_{12} \in {\cal M}({\sf t}_1,{\sf t}_2)$, 
we have 
\begin{align*}
& \frac{1}{n}\log 
  \frac{q_{\lovrvcx\,\lovrvcy|
           \overline{T}_1\overline{T}_2}
           (\vcx,\vcy|{\sf t}_1,{\sf t}_2)}
       {p_{\lovrvcx\,\lovrvcy|
           \overline{T}_1\overline{T}_2}
           (\vcx,\vcy|{\sf t}_1,{\sf t}_2)}
\in [-\kappa_n(\gamma),\kappa_n(\gamma)], 
\end{align*}
which is equivalent to 
\begin{align}
{\rm e}^{-n\kappa_n(\gamma)}
p_{\lovrvcx\,\lovrvcy|
           \overline{T}_1\overline{T}_2}
           (\vcx,\vcy|{\sf t}_1,{\sf t}_2)
\leq 
q_{\lovrvcx\,\lovrvcy|
           \overline{T}_1\overline{T}_2}
           (\vcx,\vcy|{\sf t}_1,{\sf t}_2)
\leq {\rm e}^{n\kappa_n(\gamma)}
p_{\lovrvcx\,\lovrvcy|
           \overline{T}_1\overline{T}_2}
           (\vcx,\vcy|{\sf t}_1,{\sf t}_2).
\label{eqn:PrMainLemOne}
\end{align}
We fix  $({\sf t}_1,{\sf t}_2) \in {\cal P}_n({\cal X}) 
                            \times {\cal P}_n({\cal Y})
\cap {\rm Disk}_{\gamma}(p_X,p_Y)$, arbitrary.
By the definition of
$p_{ \overline{S}_1^{\nth}
     \overline{S}_2^{\nth}
    |\overline{T}_1^{\nth}
     \overline{T}_2^{\nth}}
(s_1,s_2|{\sf t}_1,{\sf t}_2)$ 
and 
$ p_{ \overline{S}_1^{\nth}
     \overline{S}_2^{\nth}
    |\overline{T}_1^{\nth}
     \overline{T}_2^{\nth}}
(s_1,s_2|{\sf t}_1,{\sf t}_2)$
for $(s_1,s_2) \in {\cal S}_1\times {\cal S}_2$, we have
\begin{align}
&p_{ \overline{S}_1^{\nth}
     \overline{S}_2^{\nth}
    |\overline{T}_1^{\nth}
     \overline{T}_2^{\nth}}
(s_1,s_2|{\sf t}_1,{\sf t}_2)
\notag\\
&= \sum_{\scs \tilde{\sf t}_{12} \in {\cal P}_n({\cal X}
\times {\cal Y})
\atop{\scs \cap {\cal M}({\sf t}_1, {\sf t}_2)}}
\sum_{\scs (\lvcx, \lvcy) \in {\cal T}_{\tilde{\sf t}_{12}}
\atop{\scs \cap (\varphi_1^{(n)})^{-1}(s_1)
\times (\varphi_2^{(n)})^{-1}(s_2)}}
p_{\lovrvcx\,\lovrvcy|
           \overline{T}_1\overline{T}_2}
           (\vcx,\vcy|{\sf t}_1,{\sf t}_2),
\label{eqn:PrMainLemTwo}
\\
&q_{ \overline{S}_1^{\nth} 
     \overline{S}_2^{\nth}
    |\overline{T}_1^{\nth} 
     \overline{T}_2^{\nth}}
(s_1,s_2|{\sf t}_1,{\sf t}_2) 
\notag\\
&= \sum_{\scs \tilde{\sf t}_{12} \in {\cal P}_n({\cal X}
\times {\cal Y})
\atop{\scs \cap {\cal M}({\sf t}_1, {\sf t}_2)}}
\sum_{\scs (\lvcx, \lvcy) \in {\cal T}_{\tilde{\sf t}_{12}}
\atop{\scs \cap (\varphi_1^{(n)})^{-1}(s_1)
\times (\varphi_2^{(n)})^{-1}(s_2)}}
q_{\lovrvcx\,\lovrvcy|
           \overline{T}_1\overline{T}_2}
           (\vcx,\vcy|{\sf t}_1,{\sf t}_2).
\label{eqn:PrMainLemThr}
\end{align}
Considering (\ref{eqn:PrMainLemTwo}) and (\ref{eqn:PrMainLemThr}), 
we take the summations of three sides in (\ref{eqn:PrMainLemOne}),
obtaining the following bounds:   
\begin{align}
{\rm e}^{-n\kappa_n(\gamma)}
p_{\overline{S}_1
   \overline{S}_2|
   \overline{T}_1
   \overline{T}_2}
           (s_1,s_2|{\sf t}_1,{\sf t}_2)
\leq 
q_{\overline{S}_1
   \overline{S}_2|
   \overline{T}_1
   \overline{T}_2}
           (s_1,s_2|{\sf t}_1,{\sf t}_2)
\leq 
{\rm e}^{n\kappa_n(\gamma)}
p_{\overline{S}_1
   \overline{S}_2|
   \overline{T}_1
   \overline{T}_2}
           (s_1,s_2|{\sf t}_1,{\sf t}_2).
\label{eqn:PrMainLemFiv}
\end{align}
The bound (\ref{eqn:PrMainLemFiv}) is equivalent to 
(\ref{eqn:PrMainLemZero}).
\hfill\IEEEQED

\subsection{Information Spectrum Method} 

In this subsection we prove Proposition \ref{pro:proTheta}.
We prepare a lemma necessary for the proof of Proposition \ref{pro:proTheta}. This lemma is the following:
\begin{lm}\label{lm:LemProb}$\forall n\geq 4|{\cal X}||{\cal Y}|$,
\begin{align}
& \Pr \left\{
 \frac{1}{n}\log 
 \frac{p_{S_1S_2T_1T_2}(S_1,S_2,T_1,T_2)}
      {q_{\overline{S}_1
          \overline{S}_2
          \overline{T}_1
          \overline{T}_1} 
          (S_1,S_2,T_1,T_2)} 
\leq a-5\kappa_n(\gamma)\right\}-2\NuNG 
\notag\\
\leq &\Pr \left\{
\frac{1}{n}\log 
\frac{p_{S_1S_2T_1T_2}(S_1,S_2,T_1,T_2)}
     {p_{\overline{S}_1
         \overline{S}_2
         \overline{T}_1
         \overline{T}_1} 
         (S_1,S_2,T_1,T_2)} 
\leq {\ExpF}_{\oNe} + a 
\right\}
\notag\\
\leq & \Pr \left\{
\frac{1}{n}\log 
 \frac{p_{S_1S_2T_1T_2}(S_1,S_2,T_1,T_2)}
      {q_{\overline{S}_1
          \overline{S}_2
          \overline{T}_1
          \overline{T}_1} 
          (S_1,S_2,T_1,T_2)} 
\leq a+5\kappa_n(\gamma)\right\} +2\NuNG.
\notag
\end{align}
\end{lm}

We can prove this lemma by using Lemma \ref{lm:LemProb0} 
part a) and Lemma \ref{lm:LemTwo}. The detail of 
the proof is in Appendix \ref{sub:ApdPrLemProb}. 
\newcommand{\ApdPrLemProb}{
\subsection{
Proof of Lemma \ref{lm:LemProb}:
}\label{sub:ApdPrLemProb}


In this appendix we prove Lemma \ref{lm:LemProb}. We first 
prepare a lemma necessary for the proof.
\begin{lm}
\label{lm:DSss}$\forall \eta>0$, we have
\begin{align}
     &  \Pr\{Z_2\leq z_2-\eta \}
        -\Pr\{Z_1\geq z_1+\eta \land Z_3\in A\}
        -\Pr\{Z_3\notin A \}
\label{eqn:DsdA}\\
\leq & \Pr\{Z_1+Z_2 \leq z_1 + z_2\}
\notag \\
\leq & \Pr\{Z_2\leq z_2+\eta\} 
       +\Pr\{Z_1\leq z_1-\eta \land Z_3\in A \}
       +\Pr\{Z_3\notin A \}.
\label{eqn:DsdB}
\end{align}
\end{lm}

Proof of Lemma \ref{lm:DSss} is easy. We omit this. 

{\it Proof of Lemma \ref{lm:LemProb}:} 
We set
\begin{align*}
& Z_1=\frac{1}{n}\log 
\frac{p_{T_1T_2}(T_1,T_2)}
     {p_{\overline{T}_1
         \overline{T}_1} 
         (T_1,T_2)}, 
Z_2=
\frac{1}{n}\log 
\frac{p_{S_1S_2|T_1T_2}(S_1,S_2|T_1,T_2)}
     {p_{\overline{S}_1
         \overline{S}_2|
         \overline{T}_1
         \overline{T}_1} 
         (S_1,S_2|T_1,T_2)}. 
\end{align*}
Then we have 
\begin{align*}
& Z_1+Z_2=
\frac{1}{n}\log 
\frac{p_{S_1S_2T_1T_2}(S_1,S_2,T_1,T_2)}
     {p_{\overline{S}_1
         \overline{S}_2
         \overline{T}_1
         \overline{T}_1} 
         (S_1,S_2,T_1,T_2)}. 
\end{align*}
We further set
\begin{align*} 
& Z_3=(T_1,T_2),A={\rm Disk}_{\gamma}(p_X,p_Y),
\eta=2\kappa_n(\gamma),z_1={\ExpF}_{\oNe}, z_2=a. 
\end{align*} 
Applying Lemma \ref{lm:DSss} for those quantities and taking 
Lemma \ref{lm:LemProb0} part a) into account, we obtain the 
following bound:   
\begin{align}
& \Pr \left\{
 \frac{1}{n}\log 
 \frac{p_{S_1S_2|T_1T_2}(S_1,S_2|T_1,T_2)}
      {p_{\overline{S}_1
          \overline{S}_2|
          \overline{T}_1
          \overline{T}_2} 
          (S_1,S_2|T_1,T_2)} 
\leq a-2\kappa_n(\gamma)\right\}-\zeta_1 -\NuNG 
\notag\\
\leq &\Pr \left\{
\frac{1}{n}\log 
\frac{p_{S_1S_2T_1T_2}(S_1,S_2,T_1,T_2)}
     {p_{\overline{S}_1
         \overline{S}_2
         \overline{T}_1
         \overline{T}_2} 
         (S_1,S_2,T_1,T_2)} 
\leq {\ExpF}_{\oNe} + a 
\right\}
\notag\\
\leq & \Pr \left\{
\frac{1}{n}\log 
 \frac{p_{S_1S_2|T_1T_2}(S_1,S_2|T_1,T_2)}
      {p_{\overline{S}_1
          \overline{S}_2|
          \overline{T}_1
          \overline{T}_2} 
          (S_1,S_2|T_1,T_2)} 
\leq a+2\kappa_n(\gamma)\right\}+\zeta_2 +\NuNG,
\notag
\end{align}
where we set 
\begin{align*}
& \zeta_1 \defeq \Pr\left\{
\frac{1}{n}\log 
\frac{p_{T_1T_2}(T_1,T_2)}
     {p_{\overline{T}_1
         \overline{T}_1} 
         (T_1,T_2)}\geq {\ExpF}_{\oNe}+2\kappa_n(\gamma) 
\land (T_1,T_2)\in {\rm Disk}_{\gamma}(p_X,p_Y)
\right\},
\\
&\zeta_2 \defeq \Pr\left\{
\frac{1}{n}\log 
\frac{p_{T_1T_2}(T_1,T_2)}
     {p_{\overline{T}_1
         \overline{T}_1} 
         (T_1,T_2)} \leq {\ExpF}_{\oNe}-2\kappa_n(\gamma) 
\land (T_1,T_2)\in {\rm Disk}_{\gamma}(p_X,p_Y)
\right\}.
\end{align*}
By (\ref{eqn:SfDDTwo}) in Lemma \ref{lm:LemTwo}, $\zeta_i=0,i=1,2$. 
Hence we have the following bound:
\begin{align}
& \Pr \left\{
 \frac{1}{n}\log 
 \frac{p_{S_1S_2|T_1T_2}(S_1,S_2|T_1,T_2)}
      {p_{\overline{S}_1
          \overline{S}_2|
          \overline{T}_1
          \overline{T}_2} 
          (S_1,S_2|T_1,T_2)} 
\leq a-2\kappa_n(\gamma)\right\}-\NuNG 
\label{eqn:AdopZOne}
\\
\leq &\Pr \left\{
\frac{1}{n}\log 
\frac{p_{S_1S_2T_1T_2}(S_1,S_2,T_1,T_2)}
     {p_{\overline{S}_1
         \overline{S}_2
         \overline{T}_1
         \overline{T}_2} 
         (S_1,S_2,T_1,T_2)} 
\leq {\ExpF}_{\oNe} + a 
\right\}
\notag\\
\leq & \Pr \left\{
\frac{1}{n}\log 
 \frac{p_{S_1S_2|T_1T_2}(S_1,S_2|T_1,T_2)}
      {p_{\overline{S}_1
          \overline{S}_2|
          \overline{T}_1
          \overline{T}_2} 
          (S_1,S_2|T_1,T_2)} 
\leq a+2\kappa_n(\gamma)\right\} +\NuNG.
\label{eqn:AdopZTwo}
\end{align}
For lower bounds of the first term in (\ref{eqn:AdopZOne}), 
we have the following chain of inequalities:
\begin{align}
&\Pr \left\{
 \frac{1}{n}\log 
 \frac{p_{S_1S_2|T_1T_2}(S_1,S_2|T_1,T_2)}
      {p_{\overline{S}_1
          \overline{S}_2|
          \overline{T}_1
          \overline{T}_2} 
          (S_1,S_2|T_1,T_2)} 
\leq a-2\kappa_n(\gamma) 
\right\}
\notag\\
&\geq 
\Pr \left\{
 \frac{1}{n}\log 
 \frac{p_{S_1S_2|T_1T_2}(S_1,S_2|T_1,T_2)}
      {p_{\overline{S}_1
          \overline{S}_2|
          \overline{T}_1
          \overline{T}_2} 
          (S_1,S_2|T_1,T_2)} 
\leq a-2\kappa_n(\gamma) \land 
(T_1,T_2)\in {\rm Disk}_{\gamma}(p_X,p_Y)
\right\}
\notag\\
&\MGeq{a} 
\Pr \left\{
 \frac{1}{n}\log 
 \frac{p_{S_1S_2|T_1T_2}(S_1,S_2|T_1,T_2)}
      {q_{\overline{S}_1
          \overline{S}_2|
          \overline{T}_1
          \overline{T}_2} 
          (S_1,S_2|T_1,T_2)} 
\leq a-3\kappa_n(\gamma) \land 
(T_1,T_2)\in {\rm Disk}_{\gamma}(p_X,p_Y)
\right\}
\notag \\
& \geq  
\Pr \left\{
 \frac{1}{n}\log 
 \frac{p_{S_1S_2T_1T_2}(S_1,S_2,T_1,T_2)}
      {q_{\overline{S}_1
          \overline{S}_2
          \overline{T}_1
          \overline{T}_2} 
          (S_1,S_2,T_1,T_2)} 
    \leq a-5\kappa_n(\gamma)\right. 
\notag\\
&\qquad \left. \land
 \frac{1}{n}\log 
 \frac{p_{T_1T_2}(T_1,T_2)}
      {q_{\overline{T}_1
          \overline{T}_2} 
          (T_1,T_2)}\geq -2\kappa_n(\gamma) 
\land (T_1,T_2)\in {\rm Disk}_{\gamma}(p_X,p_Y)
\right\}
\notag\\
& \geq  
\Pr \left\{
 \frac{1}{n}\log 
 \frac{p_{S_1S_2T_1T_2}(S_1,S_2,T_1,T_2)}
      {q_{\overline{S}_1
          \overline{S}_2
          \overline{T}_1
          \overline{T}_2} 
          (S_1,S_2,T_1,T_2)} 
    \leq a-5\kappa_n(\gamma)\right\} 
\notag\\
&\qquad 
-\Pr \left\{
 \frac{1}{n}\log 
 \frac{p_{T_1T_2}(T_1,T_2)}
      {q_{\overline{T}_1
          \overline{T}_2} 
          (T_1,T_2)}\leq -2\kappa_n(\gamma) 
\land (T_1,T_2)\in {\rm Disk}_{\gamma}(p_X,p_Y)
\right\}
\notag\\
&\qquad 
-\Pr \left\{
 (T_1,T_2)\notin {\rm Disk}_{\gamma}(p_X,p_Y)
\right\}
\notag\\
& \MGeq{b}  
\Pr \left\{
 \frac{1}{n}\log 
 \frac{p_{S_1S_2T_1T_2}(S_1,S_2,T_1,T_2)}
      {q_{\overline{S}_1
          \overline{S}_2
          \overline{T}_1
          \overline{T}_2} 
          (S_1,S_2,T_1,T_2)} 
    \leq a-5\kappa_n(\gamma)\right\}-\NuNG.
\label{eqn:SghhTwo} 
\end{align}
Step (a) follows from (\ref{eqn:SfDDThr}) in Lemma \ref{lm:LemTwo}. 
Step (b) follows from (\ref{eqn:SfDDOne}) in Lemma \ref{lm:LemTwo} 
and Lemma \ref{lm:LemProb0} part a). 
For upper bounds of the first term in  (\ref{eqn:AdopZTwo}), 
we have the following chain of inequalities:
\begin{align}
&\Pr \left\{
 \frac{1}{n}\log 
 \frac{p_{S_1S_2|T_1T_2}(S_1,S_2|T_1,T_2)}
      {p_{\overline{S}_1
          \overline{S}_2|
          \overline{T}_1
          \overline{T}_2} 
          (S_1,S_2|T_1,T_2)} 
\leq a+2\kappa_n(\gamma) 
\right\}
\notag\\
&\leq 
\Pr \left\{
 \frac{1}{n}\log 
 \frac{p_{S_1S_2|T_1T_2}(S_1,S_2|T_1,T_2)}
      {p_{\overline{S}_1
          \overline{S}_2|
          \overline{T}_1
          \overline{T}_2} 
          (S_1,S_2|T_1,T_2)} 
\leq a+2\kappa_n(\gamma) \land 
(T_1,T_2)\in {\rm Disk}_{\gamma}(p_X,p_Y)
\right\}
\\
&\qquad + \Pr \left\{
(T_1,T_2)\notin {\rm Disk}_{\gamma}(p_X,p_Y)
\right\}
\notag\\
&\MLeq{a} 
\Pr \left\{
 \frac{1}{n}\log 
 \frac{p_{S_1S_2|T_1T_2}(S_1,S_2|T_1,T_2)}
      {q_{\overline{S}_1
          \overline{S}_2|
          \overline{T}_1
          \overline{T}_2} 
          (S_1,S_2|T_1,T_2)} 
\leq a+3\kappa_n(\gamma) \land 
(T_1,T_2)\in {\rm Disk}_{\gamma}(p_X,p_Y)
\right\}+\NuNG
\notag\\
& \leq  
\Pr \left\{
 \frac{1}{n}\log 
 \frac{p_{S_1S_2|T_1T_2}(S_1,S_2|T_1,T_2)}
      {q_{\overline{S}_1
          \overline{S}_2|
          \overline{T}_1
          \overline{T}_2} 
          (S_1,S_2|T_1,T_2)} 
    \leq a+3\kappa_n(\gamma)\right. 
\notag\\
&\qquad \left. \land
 \frac{1}{n}\log 
 \frac{p_{T_1T_2}(T_1,T_2)}
      {q_{\overline{T}_1
          \overline{T}_2} 
          (T_1,T_2)}\leq 2\kappa_n(\gamma) 
\land (T_1,T_2)\in {\rm Disk}_{\gamma}(p_X,p_Y)
\right\}
\notag\\
&\qquad  + \Pr \left\{
  \frac{1}{n}\log 
 \frac{p_{T_1T_2}(T_1,T_2)}
      {q_{\overline{T}_1
          \overline{T}_2} 
          (T_1,T_2)}\geq 2\kappa_n(\gamma) 
\land (T_1,T_2)\in {\rm Disk}_{\gamma}(p_X,p_Y)
\right\} +\NuNG
\notag\\
& \MLeq{b}
\Pr \left\{
 \frac{1}{n}\log 
 \frac{p_{S_1S_2T_1T_2}(S_1,S_2,T_1,T_2)}
      {q_{\overline{S}_1
          \overline{S}_2
          \overline{T}_1
          \overline{T}_2} 
          (S_1,S_2,T_1,T_2)} 
    \leq a+5\kappa_n(\gamma)\right\}+\NuNG.
\label{eqn:SghhThr}
\end{align}
Step (a) follows from (\ref{eqn:SfDDThr}) in Lemma \ref{lm:LemTwo}
and Lemma \ref{lm:LemProb0} part a).
Step (b) follows from (\ref{eqn:SfDDOne}) in Lemma \ref{lm:LemTwo}. 
Combining 
(\ref{eqn:AdopZOne}), 
(\ref{eqn:AdopZTwo}), 
(\ref{eqn:SghhTwo}), and (\ref{eqn:SghhThr}), 
we have the bound in Lemma \ref{lm:LemProb}.
\hfill\IEEEQED

}

{\it Proof of Proposition \ref{pro:proTheta}:} In the following argument 
we assume that $n\geq 4|{\cal X}||{\cal Y}|$.
We first prove the bound 
$$
{\ExpF}^{\ast}(R_1,R_2,\varepsilon)
\leq {\ExpF}_{\oNe} +{{\ExpF}}_{\tWo}^{\ast}(R_1,R_2,\varepsilon+\tau)
\mbox{ for }\tau \in (0,1-\varepsilon).
$$
Fix $\tau \in (0,1-\varepsilon)$ arbitrary. 
For the hypothesis testing  
$$
{\rm H}_0: p_{\varphi_1^{(n)}({\lrvcx})  \varphi_2^{(n)}({\lrvcy})},\: 
{\rm H}_1: p_{\varphi_1^{(n)}({\lovrvcx})\varphi_2^{(n)}({\lovrvcy})},
$$
we choose any $({\cal A}_n,\varphi_1^{(n)},\varphi_2^{(n)})$ 
such that 
$(1/n)\log || \varphi_i^{(n)}||\leq R_i,i=1,2$ and 
$$
\alpha_n=\Pr\{(\varphi_1^{(n)}({\rvcx}),
               \varphi_2^{(n)}({\rvcy}) )
 \notin {\cal A}_n\} 
\leq \varepsilon.
$$
Set 
$$
\beta_n \defeq  \Pr\{(\varphi_1^{(n)}({\ovrvcx}),
                      \varphi_2^{(n)}({\ovrvcy}))
\in {\cal A}_n \}. 
$$
Define 
$
\varphi_{1,\rm ext}^{(n)}:{\cal X}^n 
\to {\cal S}_1 \times {\cal P}_n ({\cal X}),\: 
\varphi_{2,\rm ext}^{(n)}:{\cal Y}^n 
\to {\cal S}_2 \times {\cal P}_n ({\cal Y})
$ 
by  
\begin{align*}
& \varphi_{1,\rm ext}^{(n)}({\vcx}) \defeq 
(\varphi^{(n)}_1({\vcx}),{\sf t}_{1,\lvcx})
\mbox{ for } {\vcx} \in {\cal X}^n,
\\
& \varphi_{2,\rm ext}^{(n)}({\vcy}) \defeq 
 (\varphi^{(n)}_2({\vcy}),{\sf t}_{2,\lvcy})
\mbox{ for } {\vcy} \in {\cal Y}^n.
\end{align*}
For the rate constraint on $\varphi_{i,\rm ext}^{(n)},i=1,2$, 
we have 
\begin{align}
\frac{1}{n} \log || \varphi_{1,\rm ext}^{(n)}||
& \leq R_1 + \frac{1}{n}\log|{\cal P}_n({\cal X})| 
\leq R_1 + \frac{ |{\cal X}| }{n}\log(n+1)
=R_1 + \delta_{1,n}, 
\\
\frac{1}{n} \log || \varphi_{2,\rm ext}^{(n)}||
& \leq R_2 + \frac{1}{n}\log|{\cal P}_n({\cal Y})| 
\leq R_2 + \frac{ |{\cal Y}| }{n}\log(n+1)=R_2 + \delta_{2,n}, 
\end{align}
where we set 
$$
\delta_{1,n} \defeq  (|{\cal X}|/n)\log(n+1),\quad
\delta_{2,n} \defeq  (|{\cal Y}|/n)\log(n+1).
$$
For $\varphi_{i,\rm ext}^{(n)}=(\varphi_i^{(n)},{\sf t}_i),i=1,2$, 
we define the acceptance region $\hat{\cal A}_n$ by 
disregarding the component ${\sf t}_{i}$ 
of $\varphi_{i,\rm ext}^{(n)}$. 
Then we have 
\begin{align*}
 \hat{\alpha}_n \defeq &
\Pr\{(\varphi_{1,\rm ext}^{(n)}({\rvcx}),
      \varphi_{2,\rm ext}^{(n)}({\rvcy}))
\notin \hat{\cal A}_n \}
=
\Pr\{(\varphi_1^{(n)}({\rvcx}),
         \varphi_2^{(n)}({\rvcy}))
\notin {\cal A}_n \}=\alpha_n, 
\\ 
\hat{\beta}_n \defeq &
  \Pr\{(\varphi_{1, \rm ext}^{(n)}({\ovrvcx}),
        \varphi_{2, \rm ext}^{(n)}({\ovrvcy}))
\in \hat{\cal A}_n \}
 =
 \Pr\{(\varphi_1^{(n)}({\ovrvcx}),
          \varphi_2^{(n)}({\ovrvcy}))
    \in {\cal A}_n \}=\beta_n. 
\end{align*}
We set 
\begin{align*}
& \varphi_{1,\rm ext}^{(n)}({\rvcx})=(S_1,T_1),
  \varphi_{2,\rm ext}^{(n)}({\rvcy})=(S_2,T_2), 
\\
& \varphi_{1,\rm ext}^{(n)}({\ovrvcx})=(\overline{S}_1,
                                        \overline{T}_1),
  \varphi_{2,\rm ext}^{(n)}({\ovrvcy})=(\overline{S}_2,
                                        \overline{T}_2).
\end{align*}
Then by the converse lemma for the hypothesis testing 
we have that for any $\xi$,
\begin{align}
& \Pr \left\{
\frac{1}{n}\log 
\frac{p_{S_1S_2T_1T_2}(S_1,S_2,T_1,T_2)}
     {p_{\overline{S}_1
         \overline{S}_2
         \overline{T}_1
         \overline{T}_2}(S_1,S_2,T_1,T_2)}
         \leq \xi \right\}
\label{eqn:Dgeeef}\\
& \leq \hat{\alpha}_n + \hat{\beta}_n{\rm e}^{n\xi}
          ={\alpha}_n + \beta_n {\rm e}^{n \xi}
    \leq  \varepsilon + \beta_n {\rm e}^{n \xi}.
\notag
\end{align}
Let $({\cal A}_{{\rm opt},n},
\varphi_{1, \rm opt}^{(n)}, 
\varphi_{2, \rm opt}^{(n)})$
be one of the triples attaining 
$\beta_n^{\ast}(R_1,R_2,$ $\varepsilon)$. 
We choose 
\begin{align*} 
&  {\cal A}_n={\cal A}_{ {\rm opt},n},
 \varphi_1^{(n)}=\varphi_{1,\rm opt}^{(n)},
 \varphi_2^{(n)}=\varphi_{2,\rm opt}^{(n)},
\\
&  \xi=\frac{1}{n}
\log \frac{1}{\beta_n^{\ast}(R_1,R_2,\varepsilon)}
-\gamma={\ExpF}_n^{\ast}(R_1,R_2,\varepsilon)-\gamma,
\\
&a=\xi-{\ExpF}_{\oNe}
  ={\ExpF}_n^{\ast}(R_1,R_2,\varepsilon)-{\ExpF}_{\oNe}-\gamma.
\end{align*}
To derive a lower bound of (\ref{eqn:Dgeeef}), 
we apply Lemma \ref{lm:LemProb}, obtaining  
\begin{align}
& \Pr \Biggl\{
 \frac{1}{n} \log 
 \frac{p_{S_1S_2T_1T_2}(S_1,S_2,T_1,T_2)}
     {q_{\overline{S}_1
         \overline{S}_1
         \overline{T}_1
         \overline{T}_1}
      (S_1,S_2,T_1,T_2)} 
\leq {\ExpF}_n^{\ast}(R_1,R_2,\varepsilon)
            -{\ExpF}_{\oNe}-\gamma -5\kappa_n(\gamma) 
\Biggr\}-2\NuNG
\notag\\
& \leq \varepsilon + \beta_n^{\ast}(R_1,R_2,\varepsilon)
\frac{{\rm e}^{-n\gamma}}
{\beta_n^{\ast}(R_1,R_2,\varepsilon)} 
=\varepsilon + {\rm e}^{-n\gamma}.
\label{eqn:BsDgeeOne}
\end{align}
From (\ref{eqn:BsDgeeOne}), we obtain
\begin{align}
&\Pr \Biggl\{
 \frac{1}{n} \log 
 \frac{p_{S_1S_1T_1T_2}(S_1,S_2,T_1,T_2)}
      {q_{\overline{S}_1
          \overline{S}_2
          \overline{T}_1
          \overline{T}_2}(S_1,S_2,T_1,T_2)}
\leq {\ExpF}_n^{\ast}(R_1,R_2,\varepsilon) 
             -{\ExpF}_{\oNe} -\gamma-5\kappa_n(\gamma) \Biggr\}
\leq \varepsilon +{\rm e}^{-n \gamma }+2\NuNG. 
\label{eqn:LsstD}
\end{align}
We choose $\tilde{\varphi}_i^{(n)},i=1,2$ so that 
$\tilde{\varphi}_{i}^{(n)}$
$=\varphi_{i,\rm ext}^{(n)},i=1,2$.
The bound (\ref{eqn:LsstD}) provides a power exponent 
function for the hypothesis testing 
$$
\tilde{\rm H}_0: 
p_{\tilde{\varphi}_1^{(n)}({\lrvcx})  
   \tilde{\varphi}_2^{(n)}({\lrvcy})},\: 
\tilde{\rm H}_1: 
q_{\tilde{\varphi}_1^{(n)}({\lovrvcx})
   \tilde{\varphi}_2^{(n)}({\lovrvcy})}.
$$
In fact define the acceptance region 
$\tilde{\cal A}_n$ by   
\begin{align*}
 \tilde{\cal A}_n
\defeq &
\Biggl\{(s_1,s_2,{\sf t}_1,{\sf t}_2):
 \frac{1}{n} \log 
 \frac{p_{S_1S_1T_1T_2}(s_1,s_2,{\sf t}_1,{\sf t}_2)}
      {q_{\overline{S}_1
          \overline{S}_2
          \overline{T}_1
          \overline{T}_2}(s_1,s_2,{\sf t}_1,{\sf t}_2)}
\geq {\ExpF}_n^{\ast}(R_1,R_2,\varepsilon) 
      -{\ExpF}_{\oNe}-\gamma-5\kappa_n(\gamma) \Biggr\}.
\end{align*}
Computing the first and second kind of error probabilities for 
the acceptance region $\tilde{\cal A}_n$, we have 
\begin{align}
& \tilde{\alpha}_n=\Pr\{(S_1,S_2,T_1,T_2)\notin \tilde{\cal A}_n \}
  \leq \varepsilon +{\rm e}^{-n \gamma }+2\NuNG, 
\\
& \tilde{\beta}_n=
   \Pr\{(\overline{S}_1,\overline{S}_2,
         \overline{T}_1,\overline{T}_2) 
         \in \tilde{\cal A}_n \}\leq 
      \exp\left\{-n \left[ {\ExpF}_n^{\ast}
      (R_1,R_2,\varepsilon) 
      -{\ExpF}_{\oNe}-\gamma-5\kappa_n(\gamma)\right]\right\}.
\label{eqn:ADDppOne}
\end{align}
Since 
$$
\lim_{n\to \infty }{\rm e}^{-n \gamma }+2\NuNG=0, 
\lim_{n\to \infty }\delta_{i,n}=0, 
$$
$\exists n_0=n_0(\gamma,\tau)$ such that for $n\geq n_0$, 
we have 
\begin{align}
& \tilde{\alpha}_n \leq \varepsilon
+{\rm e}^{-n \gamma }+2\NuNG\leq \varepsilon+\tau,
\label{eqn:ADDppTwo}\\
&\frac{1}{n}\log ||\tilde{\varphi}_i||\leq R_i+\delta_{i,n}
 \leq R_i+\gamma, \mbox{ for }i=1,2.
\label{eqn:ADDppThr}
\end{align} 
Combining 
(\ref{eqn:ADDppOne}), 
(\ref{eqn:ADDppTwo}),
and (\ref{eqn:ADDppThr}), we have that for $n\geq n_0$, 
\begin{align*}
{\ExpF}_n^{\ast}(R_1,R_2,\varepsilon) 
             -{\ExpF}_{\oNe}-\gamma-5\kappa_n(\gamma)
\leq {{\ExpF}}_{\tWo, {\it n}}^{\ast}
(R_1+\gamma,
 R_2+\gamma,\varepsilon+\tau), 
\end{align*}
from which we have that for $n\geq n_0$, 
\begin{align}
{\ExpF}_n^{\ast}(R_1,R_2,\varepsilon) 
\leq {\ExpF}_{\oNe}+{{\ExpF}}_{\tWo, {\it n}}^{\ast}
(R_1+\gamma,R_2+\gamma,\varepsilon+\tau)
+\gamma+5\kappa_n(\gamma).
\label{eqn:ADDppFou}
\end{align}
Letting $n\to \infty$ in (\ref{eqn:ADDppFou}) and taking
\beq
\lim_{n\to\infty}{\kappa}_n(\gamma)=\gamma + 3{\sMn}_1(\gamma)
\label{eqn:limkappa}
\eeq
into account, we obtain 
\begin{align}
& {\ExpF}^{\ast}(R_1,R_2,\varepsilon)
 \leq {\ExpF}_{\oNe}+{{\ExpF}}_{\tWo}^{\ast}
(R_1+\gamma,R_2+\gamma,\varepsilon+\tau)
+6\gamma+15{\sMn}_1(\gamma)
\notag\\
& \MLeq{a}{\ExpF}_{\oNe}+{{\ExpF}}_{\tWo}^{\ast}(R_1,R_2,\varepsilon+\tau)
+\sqrt{\gamma}D(p_{XY}||q_{\overline{X}\,\overline{Y}})
+6\gamma+15{\sMn}_1(\gamma).
\label{eqn:ADDppFiv}
\end{align}
Step (a) follows from Property \ref{pr:prThetaZero} part b). 
Since $\gamma$ can arbitrary be small in (\ref{eqn:ADDppFiv}), 
we conclude that
$
{\ExpF}^{\ast}(R_1,R_2,\varepsilon) 
\leq {\ExpF}_{\oNe}+ {{\ExpF}}_{\tWo}^{\ast}(R_1,R_2,\varepsilon+\tau).
$ 

We next prove the bound 
$
{\ExpF}_{\oNe}+{{\ExpF}}_{\tWo}^{\ast}(R_1,R_2,\varepsilon-\tau)
\leq {\ExpF}^{\ast}(R_1,R_2,\varepsilon)
\mbox{ for }\tau \in (0,\varepsilon).
$
Fix $\tau \in (0,\varepsilon)$ arbitrary. For the hypothesis 
testing 
$$
\tilde{\rm H}_0: p_{\tilde{\varphi}_1^{(n)}({\lrvcx})  
                    \tilde{\varphi}_2^{(n)}({\lrvcy})},\: 
\tilde{\rm H}_1: q_{\tilde{\varphi}_1^{(n)}({\lovrvcx})
                    \tilde{\varphi}_2^{(n)}({\lovrvcy})},
$$
we choose any 
$(\tilde{\cal A}_n,\tilde{\varphi}_1^{(n)},
                   \tilde{\varphi}_2^{(n)})$ 
such that
$(1/n)\log ||\tilde{\varphi}_i^{(n)}||\leq R_i,i=1,2$ and 
$$
\tilde{\alpha}_n=\Pr\{(\tilde{\varphi}_1^{(n)}({\rvcx}),
                       \tilde{\varphi}_2^{(n)}({\rvcy}) )
 \notin \tilde{\cal A}_n\} 
\leq \varepsilon-\tau.
$$
Set 
$$
\tilde{\beta}_n \defeq 
                 \Pr\{(\tilde{\varphi}_1^{(n)}({\ovrvcx}),
                       \tilde{\varphi}_2^{(n)}({\ovrvcy}))
\in \tilde{\cal A}_n \}. 
$$
Define 
$
\tilde{\varphi}_{1,\rm ext}^{(n)}:{\cal X}^n 
\to \tilde{\cal S}_1 \times {\cal P}_n ({\cal X}),\: 
\tilde{\varphi}_{2,\rm ext}^{(n)}:{\cal Y}^n 
\to \tilde{\cal S}_2 \times {\cal P}_n ({\cal Y})
$ 
by  
\begin{align*}
& \tilde{\varphi}_{1,\rm ext}^{(n)}({\vcx}) \defeq 
 (\tilde{\varphi}_1^{(n)}({\vcx}),{\sf t}_{1,\lvcx})
\mbox{ for } {\vcx} \in {\cal X}^n,
\\
& \tilde{\varphi}_{2,\rm ext}^{(n)}({\vcy}) \defeq 
 (\tilde{\varphi}_2^{(n)}({\vcy}),{\sf t}_{2,\lvcy})
\mbox{ for } {\vcy} \in {\cal Y}^n.
\end{align*}
For the rate constraint on 
$\tilde{\varphi}_{i,\rm ext}^{(n)},i=1,2,$ we have 
\begin{align}
& \frac{1}{n} \log ||\tilde{\varphi}_{i,\rm ext}^{(n)}||
  \leq R_i + \delta_{i,n}, i=1,2.
\end{align}
For $\tilde{\varphi}_{i,\rm ext}^{(n)}
=(\varphi_i^{(n)},{\sf t}_i),i=1,2$, 
we define the acceptance region $\check{\cal A}_n$ by 
disregarding the component ${\sf t}_{i}$ of 
$\tilde{\varphi}_{i,\rm ext}^{(n)}$. Then we have 
\begin{align*}
 \check{\alpha}_n \defeq &
\Pr\{(\tilde{\varphi}_{1,\rm ext}^{(n)}({\rvcx}),
      \tilde{\varphi}_{2,\rm ext}^{(n)}({\rvcy}))
\notin \check{\cal A}_n \}
=
\Pr\{(\tilde{\varphi}_1^{(n)}({\rvcx}),
         \tilde{\varphi}_2^{(n)}({\rvcy}))
\notin \tilde{\cal A}_n \}=\tilde{\alpha}_n, 
\\ 
\check{\beta}_n \defeq &
  \Pr\{(\tilde{\varphi}_{1, \rm ext}^{(n)}({\ovrvcx}),
        \tilde{\varphi}_{2, \rm ext}^{(n)}({\ovrvcy}))
\in \check{\cal A}_n \}
 =
 \Pr\{(\tilde{\varphi}_1^{(n)}({\ovrvcx}),
          \tilde{\varphi}_2^{(n)}({\ovrvcy}))
    \in \tilde{\cal A}_n \}=\tilde{\beta}_n. 
\end{align*}
We set 
\begin{align*}
& \tilde{\varphi}_{1,\rm ext}^{(n)}({\rvcx})=(S_1,T_1),
  \tilde{\varphi}_{2,\rm ext}^{(n)}({\rvcy})=(S_2,T_2), 
\\
& \tilde{\varphi}_{1,\rm ext}^{(n)}({\ovrvcx})=(\overline{S}_1,
                                         \overline{T}_1),
  \tilde{\varphi}_{2,\rm ext}^{(n)}({\ovrvcy})=(\overline{S}_2,
                                         \overline{T}_2).
\end{align*}
Then by the converse lemma for the hypothesis testing we have
that for any $\xi$,  
\begin{align}
& \Pr \left\{
\frac{1}{n}\log 
\frac{p_{S_1S_2T_1T_2}(S_1,S_2,T_1,T_2)}
     {q_{\overline{S}_1
         \overline{S}_2
         \overline{T}_1
         \overline{T}_2}(S_1,S_2,T_1,T_2)}
         \leq {\xi} \right\}
\label{eqn:BDgeeef}\\
& \leq \check{\alpha}_n + \check{\beta}_n {\rm e}^{n\xi}
          =\tilde{\alpha}_n + \tilde{\beta}_n {\rm e}^{n \xi}
    \leq  \varepsilon -\tau + \tilde{\beta}_n {\rm e}^{n \xi}.
\notag
\end{align}
Let $(\tilde{\cal A}_{{\rm opt},n},
\tilde{\varphi}_{1, \rm opt}^{(n)}, 
\tilde{\varphi}_{2, \rm opt}^{(n)})$
be one of the triples attaining 
$\tilde{\beta}_n^{\ast}(R_1,R_2,$ 
$\varepsilon-\tau)$. 
We choose 
\begin{align*} 
& \tilde{\cal A}_n=\tilde{\cal A}_{ {\rm opt},n},
  \tilde{\varphi}_1^{(n)}=\tilde{\varphi}_{1,\rm opt}^{(n)},
  \tilde{\varphi}_2^{(n)}=\tilde{\varphi}_{2,\rm opt}^{(n)},
\\
&   {\xi}=\frac{1}{n}
\log \frac{1}{\tilde{\beta}_n^{\ast}(R_1,R_2,\varepsilon-\tau)}
-\gamma={{\ExpF}}_{\tWo, {\it n}}^{\ast}(R_1,R_2,\varepsilon-\tau)-\gamma,
\\
&a={\xi}-5\kappa_n(\gamma)
  ={{\ExpF}}_{\tWo, {\it n}}^{\ast}(R_1,R_2,\varepsilon-\tau)
   -\gamma-5\kappa_n(\gamma).
\end{align*}
To derive a lower bound of (\ref{eqn:BDgeeef}), 
we apply Lemma \ref{lm:LemProb}, obtaining  
\begin{align}
& \Pr \Biggl\{
 \frac{1}{n} \log 
 \frac{p_{S_1S_2T_1T_2}(S_1,S_2,T_1,T_2)}
     {p_{\overline{S}_1
         \overline{S}_1
         \overline{T}_1
         \overline{T}_1}
      (S_1,S_2,T_1,T_2)} 
\leq {\ExpF}_{\oNe}+ 
{{\ExpF}}_{\tWo, {\it n}}^{\ast}(R_1,R_2,\varepsilon-\tau)
             -\gamma -5\kappa_n(\gamma) \Biggr\}
             -2\NuNG 
\notag\\
& 
\leq \varepsilon-\tau + 
 \tilde{\beta}_n^{\ast}(R_1,R_2,\varepsilon-\tau)
\frac{{\rm e}^{-n\gamma}}
{\tilde{\beta}_n^{\ast}(R_1,R_2,\varepsilon-\tau)} 
=\varepsilon-\tau + {\rm e}^{-n\gamma}.
\label{eqn:BDgeeOne}
\end{align}
From (\ref{eqn:BDgeeOne}), we obtain
\begin{align}
&\Pr \Biggl\{
 \frac{1}{n} \log 
 \frac{p_{S_1S_1T_1T_2}(S_1,S_2,T_1,T_2)}
      {p_{\overline{S}_1
          \overline{S}_2
          \overline{T}_1
          \overline{T}_2}(S_1,S_2,T_1,T_2)}
\leq {\ExpF}_{\oNe}+{{\ExpF}}_{\tWo, {\it n}}^{\ast}(R_1,R_2,\varepsilon-\tau) 
             -\gamma-5\kappa_n(\gamma) \Biggr\}
\leq \varepsilon -\tau +{\rm e}^{-n \gamma }+2\NuNG. 
\label{eqn:BLsstD}
\end{align}
We choose ${\varphi}_i^{(n)},i=1,2$ so that 
$\varphi_{i}^{(n)}=$$\tilde{\varphi}_{i,\rm ext}^{(n)}, i=1,2$.
The bound (\ref{eqn:BLsstD}) provides a power 
exponent function for the hypothesis testing 
$$
{\rm H}_0: 
p_{{\varphi}_1^{(n)}({\lrvcx})  
   {\varphi}_2^{(n)}({\lrvcy})},\: 
{\rm H}_1: 
p_{{\varphi}_1^{(n)}({\lovrvcx})
   {\varphi}_2^{(n)}({\lovrvcy})}.
$$
In fact define the acceptance region 
${\cal A}_n$ by   
\begin{align*}
 {\cal A}_n
\defeq &
\Biggl\{(s_1,s_2,{\sf t}_1,{\sf t}_2):
 \frac{1}{n} \log 
 \frac{p_{S_1S_1T_1T_2}(s_1,s_2,{\sf t}_1,{\sf t}_2)}
      {p_{\overline{S}_1
          \overline{S}_2
          \overline{T}_1
          \overline{T}_2}(s_1,s_2,{\sf t}_1,{\sf t}_2)}
\geq {\ExpF}_{\oNe}+{\ExpF}_{{\tWo}, n}^{\ast}
       (R_1,R_2,\varepsilon-\tau) 
       -\gamma-5\kappa_n(\gamma) \Biggr\}.
\end{align*}
Computing the first and second kind of error probability for 
the acceptance region ${\cal A}_n$, we have 
\begin{align}
& {\alpha}_n=\Pr\{(S_1,S_2,T_1,T_2)\notin {\cal A}_n \}
  \leq \varepsilon -\tau +{\rm e}^{-n \gamma }+2\NuNG, 
\\
& {\beta}_n=
   \Pr\{(\overline{S}_1,\overline{S}_2,
         \overline{T}_1,\overline{T}_2) 
          \in {\cal A}_n \}\leq 
      \exp\left\{-n \left[{\ExpF}_{\oNe}
      +{{\ExpF}}_{\tWo, {\it n}}^{\ast}
      (R_1,R_2,\varepsilon-\tau) 
      -\gamma-5\kappa_n(\gamma)\right]\right\}.
\label{eqn:BADDppOne}
\end{align}
Since 
$$
\lim_{n\to \infty }{\rm e}^{-n \gamma }+2\NuNG=0, 
\lim_{n\to \infty }\delta_{i,n}=0, 
$$
$\exists n_0=n_0(\gamma,\tau)$ such that for $n\geq n_0$, 
we have 
\begin{align}
& {\alpha}_n \leq \varepsilon-\tau
+{\rm e}^{-n \gamma }+2\NuNG \leq \varepsilon,
\label{eqn:BADDppTwo}\\
&\frac{1}{n}\log ||{\varphi}_i||\leq R_i+\delta_{i,n}
 \leq R_i+\gamma, \mbox{ for }i=1,2.
\label{eqn:BADDppThr}
\end{align} 
Combining 
(\ref{eqn:BADDppOne}), 
(\ref{eqn:BADDppTwo}),
and (\ref{eqn:BADDppThr}), we have that for $n\geq n_0$, 
\begin{align*}
{\ExpF}_{\oNe}+{{\ExpF}}_{\tWo, {\it n}}^{\ast}
       (R_1,R_2,\varepsilon-\tau) 
             -\gamma-5\kappa_n(\gamma)
\leq {{\ExpF}}_n^{\ast}
(R_1+\gamma,
 R_2+\gamma,\varepsilon), 
\end{align*}
from which we have that for $n\geq n_0$, 
\begin{align}
{\ExpF}_{\oNe}+
{{\ExpF}}_{\tWo, {\it n}}^{\ast}(R_1,R_2,\varepsilon-\tau) 
\leq {\ExpF}_n^{\ast}(R_1+\gamma,R_2+\gamma,\varepsilon)
+\gamma+5\kappa_n(\gamma).
\label{eqn:BADDppFou}
\end{align}
Letting $n\to \infty$ in (\ref{eqn:BADDppFou}) and taking
(\ref{eqn:limkappa})
into account, we obtain 
\begin{align}
&  {\ExpF}_{\oNe} 
+ {{\ExpF}}_{\tWo}^{\ast}(R_1,R_2,\varepsilon-\tau)
 \leq {\ExpF}^{\ast}(R_1+\gamma,
                     R_2+\gamma,
                    \varepsilon)
 +6\gamma+15{\sMn}_1(\gamma)
\notag\\
& \MLeq{a} {\ExpF}^{\ast}(R_1,R_2,\varepsilon)
+\sqrt{\gamma}D(p_{XY}||p_{\overline{X}\,\overline{Y}})
+6\gamma+15{\sMn}_1(\gamma).
\label{eqn:BADDppFiv}
\end{align}
Step (a) follows from Property \ref{pr:prThetaZero} part b). 
Since $\gamma$ can 
arbitrary be small in (\ref{eqn:BADDppFiv}), we conclude that
$
{\ExpF}_{\oNe} + {{\ExpF}}_{\tWo}^{\ast}(R_1,R_2,\varepsilon-\tau)
\leq {\ExpF}^{\ast}(R_1,R_2,\varepsilon).
$ 
\hfill\IEEEQED

\section{Main Results}

We have the following corollary from 
Proposition \ref{pro:proTheta}.
\begin{co}\label{co:coThetaTwo}
For any $R> 0$, $\varepsilon \in (0,1)$,  
and $\tau \in (0,\min\{\varepsilon,$ $
                       1-{\varepsilon}\})$, 
\begin{align*}
& {\ExpF}_{\oNe} +{{\ExpF}}_{\tWo}^{\ast}(R,\varepsilon-\tau)
\leq {\ExpF}^{\ast}(R,\varepsilon) 
  \leq {\ExpF}_{\oNe} +{{\ExpF}}_{\tWo}^{\ast}(R,\varepsilon+\tau).
\end{align*}
Specifically for any $R > 0$, we have
$
{\ExpF}^{\ast}(R)={\ExpF}_{\oNe} + {{\ExpF}}_{\tWo}^{\ast}(R). 
$ 
\end{co}

Set 
${{\ExpF}}_{\tWo}^{\star}(R) \defeq
{{\ExpF}}^{\star}(R|p_{XY},q_{\overline{X}\,\overline{Y}}).$
The above corollary together with Theorems 
\ref{th:WkConvA} and \ref{th:StConv} yields the following two 
results:

\begin{co}\label{co:coWkConv}
For any $R\geq 0$, $\varepsilon \in (0,1)$, 
and any $p_{XY}$, 
        $p_{\overline{X}\,\overline{Y}}$ 
$\in {\cal P}({\cal X}\times {\cal Y})$, 
$$
{\ExpF}_{\oNe}+ {{\ExpF}}_{\tWo}^{\star}(R) 
\leq {\ExpF}^{\ast}(R,\varepsilon)
\leq {\ExpF}_{\oNe}+\frac{1}{\overline{\vep}}
{{\ExpF}}_{\tWo}^{\star}(R).
$$
Specifically, ${\ExpF}^{\ast}(R)={\ExpF}_{\oNe}+ {{\ExpF}}_{\tWo}^{\star}(R)$.
\end{co}

\begin{co}\label{co:coStConv}
For any $R\geq 0$, $\varepsilon \in (0,1)$, 
 and any $p_{\overline{X}\,\overline{Y}}$ satisfying 
$
{\rm Supp}(p_{\overline{X}\,\overline{Y}})
 ={\cal X} \times {\cal Y},
$
$$
{\ExpF}^{\ast}(R)={\ExpF}^{\ast}(R,\varepsilon)
={\ExpF}_{\oNe}+{{\ExpF}}_{\tWo}^{\star}(R).
$$
\end{co}

\begin{figure}[t]
\setlength{\unitlength}{0.94mm}
\begin{picture}(84,35)(0,4)

\put(3,14){\framebox(13,13)}
\put(6,24){$p_{XY}$}
\put(6,19.5){or}
\put(6,16){$q_{\overline{X}\,\overline{Y}}$}

\put(16,24){\line(1,1){4}}
\put(16,17){\line(1,-1){4}}

\put(21,31){${{\vcx}}$}
\put(20,28){\vector(1,0){7}}
\put(21,16){${{\vcy}}$}
\put(20,13){\line(1,0){16}}

\put(27,25){\framebox(8,6){$\varphi^{(n)}$}}
\put(37,31){$\varphi^{(n)}({{\vcx}})$}
\put(37,24){rate $R$}


\put(50,28){\vector(1,-1){7}}
\put(50,13){\vector(1,1){7}}
\put(57,18){\framebox(7,6){$\psi^{(n)}$}}
\put(35,28){\line(1,0){15}}
\put(35,13){\line(1,0){15}}

\put(64,21){\vector(1,0){4}}
\put(69,20){$b \in \{ 0,1 \}$}

\end{picture}

\vspace*{-3mm}
\caption{
Multiterminal 
Hypothesis testing in the case of one 
side data compression.
}
\label{fig:MultiStatTwo}
\vspace*{-4mm}
\end{figure}
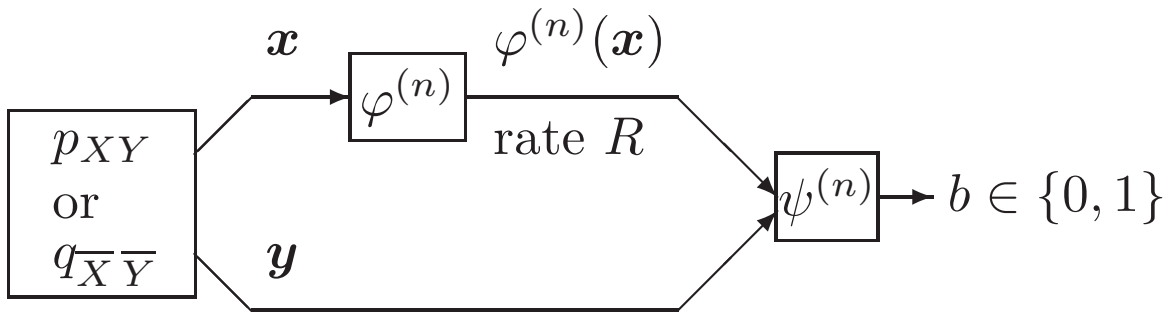

In this section we deal with the multiterminal hypothesis 
testing problem shown in Fig. \ref{fig:MultiStatTwo}.

\newcommand{\DEXXX}{
The data $x^{n}$ obtained at A is encoded to 
$\varphi^{(n)}(x^{n})$ by the encoder function  
$\varphi^{(n)}:$ ${\cal X}^n \to {\cal S}$.
The quantity $\varphi^{(n)}(x^{n})$ 
is sent to the information processing center C.
The data ${\vcy}$ obtained at B is sent to C without encoding. 
At C, based on $(\varphi^{(n)}({\vcx}),{\vcy})$, the simple 
hypothesis testing 
$
{\rm H}_0: p_{XY},\:
{\rm H}_1: p_{\overline{X}\,\overline{Y}}
$
is performed. Formally, for the input $(\varphi^{(n)}(x^{n}),y^{n})$,
the decision function 
$
\psi^{(n)}:{\cal S} \times {\cal Y}^n \to \{0,1\}
$
outputs $b \in \{0,1\}$ in the following manner:  
\begin{align*}
\psi^{(n)}(\varphi^{(n)}({\vcx}),{\vcy})=
\left\{
\ba{l}
0,\mbox{ if }{\rm H}_0 \mbox{ is accepted,} 
\\
1,\mbox{ if }{\rm H}_0 \mbox{ is rejected.} 
\ea
\right.
\end{align*}
Using $(\varphi^{(n)}, \psi^{(n)})$, 
the acceptance region ${\cal A}_n$ 
is expressed as 
\begin{align*}
{\cal A}_n=&\{({\vcx},{\vcy})\in {\cal X}^n \times {\cal Y}^n:
\psi^{(n)}(\varphi^{(n)}({\vcx}),{\vcy})=0\}.
\end{align*}
}
\newcommand{\ZSDD}{
For given $\varepsilon \in (0,1)$, we wish to 
make $\tilde{\beta}_n \defeq 
q_{\overline{X}\,\overline{Y}}^n({\cal A}_n)$
as small as possible under 
$\alpha_n=p_{XY}^n({\cal A}_n^{\rm c})$ 
$\leq \varepsilon $ and $(1/n)\log ||\varphi^{(n)}||\leq R$. 
To examine an asymptotic behavior of 
the optimal value of $\tilde{\beta}_n$ under those constraints 
we define the following quantities:
\begin{align*}
\tilde{\beta}_n(\varphi^{(n)},\varepsilon)
&\defeq \min_{{\cal A}_n}
\{\tilde{\beta}_n
=q_{\overline{X}\,\overline{Y}}^n({\cal A}_n): 
\alpha_n=p_{XY}^n({\cal A}_n^{\rm c})\leq\varepsilon\}, 
\\
\tilde{\beta}_{n}^{*}(R,\varepsilon)
&\defeq \min_{\varphi{^(n)}}\left\{ 
\tilde{\beta}_n(\varphi^{(n)},\varepsilon): 
\frac{1}{n}\log||\varphi^{(n)}||\leq R \right\},
\\
{{\ExpF}}_{\tWo, {\it n}}^{*}(R,\varepsilon)&=\left(\frac{-1}{n}\right)
\log \tilde{\beta}^{*}_{n}(R,\varepsilon).
\end{align*}
By time sharing we have that 
\begin{align}
& {{\ExpF}}_{\tWo}_{m+n}^{*}
\left(\frac{m R + n R^{\prime}}{m+n},\varepsilon \right) 
\geq \frac{
   m {{\ExpF}}_{\tWo}_{m}^{*}(R,\varepsilon)
  +n {{\ExpF}}_{\tWo}_{n}^{*}(R^{\prime},\varepsilon)}{n+m}.
\label{eqn:Sddpp} 
\end{align}
Choosing $R=R^{\prime}$ in (\ref{eqn:Sddpp}), 
we have the following super-additive property: 
$$
(m+n){{\ExpF}}_{\tWo}_{m+n}^{*}(R,\varepsilon)\geq
 m {{\ExpF}}_{\tWo}_{m}^{*}(R,\varepsilon)
+n {{\ExpF}}_{\tWo}_{n}^{*}(R,\varepsilon), 
$$
from which 
$$
{{\ExpF}}_{\tWo}^{\ast}(R,\varepsilon) 
\defeq \lim_{n\to\infty} {{\ExpF}}_{\tWo, {\it n}}^{*}(R,\varepsilon)=
\lim_{n\to\infty}\left(\frac{-1}{n}\right) 
\log \tilde{\beta}^{*}_{n}(R,\varepsilon)
$$
exists and we have 
${{\ExpF}}_{\tWo}^{*}(R,\varepsilon)
=\sup_{n}{{\ExpF}}_{\tWo, {\it n}}^{*}(R,\varepsilon).$
Furthermore set 
$$
\tilde{\ExpF}^{*}(R) \defeq 
\lim_{\varepsilon \downarrow 0} \tilde{\ExpF}^{*}(R,\varepsilon).
$$
Our aim is to find explicit forms of the optimal power exponents 
${{\ExpF}}_{\tWo}^{*}(R,\varepsilon), \varepsilon \in (0,1)$ 
and ${{\ExpF}}_{\tWo}^{*}(R)$. We next define some quantities 
related to the characterizations of 
${{\ExpF}}_{\tWo}^{*}(R,\varepsilon)$ and 
${{\ExpF}}_{\tWo}^{*}(R)$. Define the function 
${{\ExpF}}_{\tWo, {\it n}}^{\star}(R)$ by
\begin{align*}
{{\ExpF}}_{\tWo, {\it n}}^{\star}(R)\defeq &
\max_{\varphi^{(n)}}
\left\{ \frac{1}{n} D(p_{\varphi^{(n)}({\lrvcx}){\lrvcy}}||
p_{\varphi^{(n)}({\lovrvcx})
                 {\lovrvcy}}):
\right.
\\
& \qquad \left. \frac{1}{n} \log ||\varphi^{(n)}||
\leq R \right\}. 
\end{align*}
By time sharing we have that 
\begin{align}
& {{\ExpF}}_{\tWo}_{m+n}^{\star}\left(
\frac{m R + n R^{\prime}}{m+n} \right) 
\geq \frac{n{{\ExpF}}_{\tWo}_{m}^{\star}(R)
 +n {{\ExpF}}_{\tWo}_{n}^{\star}(R^{\prime})}{m+n}.
\label{eqn:Sdd} 
\end{align}
Choosing $R=R^{\prime}$ in (\ref{eqn:Sdd}), we have the 
following super-additive property: 
$$
(m+n){{\ExpF}}_{\tWo}_{m+n}^{\star}(R)\geq
 m{{\ExpF}}_{\tWo}_{m}^{\star}(R)
+n{{\ExpF}}_{\tWo}_{n}^{\star}(R), 
$$
from which 
$$
{{\ExpF}}_{\tWo}^{\star}(R)
\defeq \lim_{n\to\infty} {{\ExpF}}_{\tWo, {\it n}}^{\star}(R)
$$
exists and we have
$\tilde{\ExpF}^{\star}(R)=\sup_{n}\tilde{\ExpF}_n^{\star}(R).$
We can show that the functions ${{\ExpF}}_{\tWo}^{\ast}(R,\varepsilon)$ 
and ${{\ExpF}}_{\tWo}^{\star}(R)$ satisfy the following properties:  

\begin{pr}\label{pr:prThetaTwo} We assume that 
$D(p_{XY}||q_{\overline{X}\,\overline{Y}})<\infty$.
Under this assumption we have the following: 
\begin{itemize}
\item[a)] The quantities 
${{\ExpF}}_{\tWo}^{\ast}(R,\varepsilon)$ and 
${{\ExpF}}_{\tWo}^{\star}(R)$ are monotone increasing 
functions of $R\geq 0$. Furthermore, for any $R\geq 0$, we have 
\begin{align*}
{{\ExpF}}_{\tWo}^{\ast}(R,\varepsilon), 
{{\ExpF}}_{\tWo}^{\star}(R)\leq D(p_{XY}||p_{\overline{X}\overline{Y}}).  
\end{align*} 

\item[b)] For any $R>0$ and any $\tau$ satisfying 
$\tau \in (0,$ $(1/4)R^2)$, we have
\begin{align*} 
& 0\leq {{\ExpF}}_{\tWo}^{\ast}(R+\tau,\varepsilon) - 
  {{\ExpF}}_{\tWo}^{\ast}(R,\varepsilon)
  \leq \sqrt{\tau}D(p_{XY}||q_{\overline{X}\,\overline{Y}}), 
\\
& 0\leq {{\ExpF}}_{\tWo}^{\star}(R+\tau) - 
        {{\ExpF}}_{\tWo}^{\star}(R)
 \leq \sqrt{\tau}D(p_{XY}||q_{\overline{X}\,\overline{Y}}). 
\end{align*}
\item[c)] For any $R,R^{\prime}>0$ and any 
$\lambda \in [0,1]$,
we have
\begin{align*} 
{{\ExpF}}_{\tWo}^{\ast}(\lambda  R + 
     \overline{\lambda} R^{\prime},\epsilon)
&\geq       \lambda  {{\ExpF}}_{\tWo}^{\ast}(R,\epsilon)
+\overline{\lambda} {{\ExpF}}_{\tWo}^{\ast} (R^{\prime},\epsilon),
\\
{{\ExpF}}_{\tWo}^{\star}
(\lambda R +\overline{\lambda} R^{\prime})
&\geq       \lambda  {{\ExpF}}_{\tWo}^{\star}(R)
+\overline{\lambda}  {{\ExpF}}_{\tWo}^{\star}(R^{\prime}).
\end{align*}
\end{itemize}
\end{pr}
}

\subsection{Explicit Upper Bound of 
${{\ExpF}}_{\tWo}^{\star}(R)$ 
}

In this subsection we state our main result. 
From Theorem \ref{th:StConv}, we can see 
that ${\ExpF}^{\ast}(R)$
serves as the optimal power exponent function 
${\ExpF}^{*}(R,\varepsilon)$ 
not depending on $\varepsilon \in (0,1)$. 
We obtain an explicit upper bound of ${\ExpF}^{\star}(R)$. 
We define several quantities to state this result. Let $U$ and $V$ 
be two auxiliary random variables taking values in the finite sets 
${\cal U}$ and ${\cal V}$, respectively. A joint distribution 
$p_{UVXY}$ of four random variables $U,V,X,Y$ has the marginal 
distribution $p_{XY}$. 
Let $\overline{U}$ and $\overline{V}$ be two auxiliary random variable taking values in $\overline{\cal U}$ and 
$\overline{\cal V}$, respectively.
A joint distribution ${q}_{
                 \overline{U}\,
                 \overline{V}\,
                 \overline{X}\,
                 \overline{Y}}$
of four random variables 
$\overline{U},
 \overline{V},
 \overline{X},
 \overline{Y}$
has the marginal distribution 
${q}_{\overline{X}\,\overline{Y}}\in {\cal M}(p_X,p_Y)$. 
For simplicity of notation, we omit the suffix of joint 
probability distribution to simply write $p=p_{UVXY}$, 
${q}={q}_{\overline{U}\,
          \overline{V}\,
          \overline{X}\,
          \overline{Y}}$. 
Define 
the subset 
${\cal P}{}(p_{XY},
         q_{\overline{X}\,
            \overline{Y}})$ 
of 
${\cal P}^2({\cal U}
     \times{\cal V}
     \times{\cal X}
     \times{\cal Y})$
and the subset      
${\cal P}^{(\rm out)}(p_{XY},
         q_{\overline{X}\,
            \overline{Y}})$ 
of 
${\cal P} ({\cal U}
     \times{\cal V}
     \times{\cal X}
     \times{\cal Y})$ 
$\times$ ${\cal P} (
    \overline{\cal U}\times
    \overline{\cal V}\times
             {\cal X}\times
             {\cal Y})$    
     by
\begin{align*}
&{\cal P} (\irOlg{p_{XY}}, 
                    \irBr{q}_{
                    \irBr{\overline{X}}\,
                    \irBr{\overline{Y}}})
\defeq 
\{(\irOlg{p}, 
   \irBr{\hat{q}}): 
\pa \irOlg{\cal U} \pa \leq \pa {\cal X} \pa+2,
  \pa \irOlg{{\cal V}} \pa \leq \pa {\cal X} \pa+1,
\\
& \qquad\irOlg{p}=(\irOlg{p_U},\irOlg{p_{V|U}}, 
  \irOlg{p_{X|UV}}, \irOlg{p_{Y|X}}),
\\ 
& \qquad\irBr{\hat{q}}=(\irOlg{p_{U}},
\irOlg{p_{V|U}},\irOlg{p_{X|UV}},
     \irBr{ q_{\overline{Y}|\overline{X}}})\},
\\
&{\cal P}^{(\rm out)} (\irOlg{p_{XY}}, 
                    \irBr{q}_{
                    \irBr{\overline{X}}\,
                    \irBr{\overline{Y}}})
\defeq 
\{(\irOlg{p}, 
   \irBr{q}): 
  \pa \irOlg{\cal U} \pa \leq \pa {\cal X} \pa+3,
  {\cal V}\subseteq \overline{\cal V},
  \pa \irOlg{\cal V} \pa \leq 
\pa {\cal X} \pa+1, 
\pa \irOlg{\overline{\cal V} }\pa \leq 
2\pa {\cal X} \pa,
\\
& \qquad\irOlg{p}=(\irOlg{p_U},\irOlg{p_{V|U}},\irOlg{ p_{X|UV}},
            \irOlg{p_{Y|X}}),
\\ 
& \qquad \irBr{q}=(\irOlg{p_U},
\irBr{q_{\overline{V}|
         \overline{U}}},
\irBr{q_{\overline{X}|
         \overline{U}\,
         \overline{V}}},
\irBr{q_{\overline{Y}|\overline{X}}}),
\irOlg{p_{X|U}}=\irBr{q_{\overline{X}|\overline{U}}}
\}.
\end{align*}
By definition it is obvious that 
${\cal P}(p_{XY},
         q_{\overline{X}\,
            \overline{Y}})$
$\subseteq {\cal P}^{\rm (out)}($ $p_{XY},
         q_{\overline{X}\,
            \overline{Y}})$.
We set 
\begin{align*}
{\cal F}{} (R|p_{XY},q_{\overline{X}\,
                      \overline{Y}})
&\defeq 
  \{(p,\hat{q}) \in {\cal P}
   (p_{XY},{q}_{\overline{X}\,
                \overline{Y}}): 
       R \geq \max[I(U;X),I(UV;X|Y)]
                \},
\\
{\cal F}^{(\rm out)} (R|p_{XY},q_{\overline{X}\,
                      \overline{Y}})
&\defeq 
 \{(p,q) \in {\cal P}^{\rm (out)}
   (p_{XY}, {q}_{\overline{X}\,
                 \overline{Y}}): 
       R \geq \max[I(U;X),I(UV;X|Y)
                ]\}.
\end{align*}
Define
\begin{align*}
 {{\ExpF}}_{\tWo}{}(R) & \defeq
\max_{(p,\hat{q})
\in {\cal F}{}(R|p_{XY},q_{\overline{X}\,
                         \overline{Y}})} 
            D(p_{Y|UV}||
  \hat{q}_{\overline{Y}|
           \overline{U}\,   
           \overline{V}}|p_{UV}),
\\
 {{\ExpF}}_{\tWo}^{(\rm u)}(R) & \defeq 
\max_{(p,q)
\in {\cal F}^{(\rm out)}(R|p_{XY},q_{\overline{X}\,
                         \overline{Y}})}
\Bigl[ 
D(p_{Y|UV}||
      {q}_{\overline{Y}|
           \overline{U}\,   
           \overline{V}}|p_{UV})
       -D(p_{X|UV}||
      {q}_{\overline{X}|
           \overline{U}\,
           \overline{V}}|p_{UV})
\Bigr].
\end{align*}

We next state some regularly conditions we assume for 
$p_{XY}$, $p_{\overline{X}\,\overline{Y}}$ 
$\in {\cal P}({\cal X}\times{\cal Y})$. Those are as follows: 

{\it Condition:} 
\begin{itemize}
\item[C1:]
$(\irOlg{X}, \irOlg{Y})$ 
is {\it indecomposable} if there are no functions 
$f$ and $g$ with respective domains 
${\cal X}$ and ${\cal Y}$ so that 
\begin{itemize}
\item[(i)]  $\Pr \left\{f(\irOlg{X}) = g(\irOlg{Y})=1 \right\}$ 
and 
\item[(ii)] $f(X)$ takes at least two valued with non-zero probability. 
\end{itemize}
\item[C2:]
On $p_{\overline{X}\,
       \overline{Y}}$, we assume that 
${\rm Supp}(p_{\overline{X}\,\overline{Y}})
={\cal X}\times{\cal Y}$. 
It is obvious that under this condition, 
${\rm Supp}(\irBr{q_{\overline{X}\,\overline{Y}}})
={\cal X}\times{\cal Y}$.
\end{itemize}

Let 
$$
c_{XY}\defeq 
\sup_{\scs \scs |{\cal Z}| \leq |{\cal X}|+2,
       \atop{\scs Z \markov X \markov Y, 
             {\scs I(Z;X)>0
       }}} 
 \frac{I(Z;Y)}{I(Z;X)}.
$$ 
According to Ahlswede {\it et. al} 
(1976) \cite{ahlswede:76}, 
we have the following result:
\begin{lm}\label{lm:LemAG} For the following 
two statements a) and b), we have that 
the statement a) is equivalent to 
the statement b).
\begin{itemize}
\item[a)] $p_{XY}$ is indecomposable.
\item[b)] $c_{XY} \in (0,1)$.
\end{itemize}
\end{lm}

We have the following property for 
${{\ExpF}}_{\tWo}(R)$ and 
${{\ExpF}}_{\tWo}^{(\rm u)}(R)$. 
\begin{pr}\label{pr:prTwoE} $\quad$
\begin{itemize}
\item[a)] 
Let $\check{\cal P}{}(p_{XY}, q_{\overline{X}\,
                                 \overline{Y}})$ 
be a set obtained by deleting the conditions 
on $|{\cal U}|$ and $|{\cal V}|$ 
appearing in ${\cal P}(p_{XY}$, 
             $q_{\overline{X}\,
                 \overline{Y}})$.
Similarly, we define 
$\check{\cal P}^{({\rm out})}(p_{XY},$ $ 
              q_{\overline{X}\,
                 \overline{Y}})$
by deleting the conditions 
on $|{\cal U}|$, $|{\cal V}|$, and 
$|\overline{\cal V}|$ 
appearing in 
${\cal P}^{({\rm out})}
(p_{XY}, q_{\overline{X}\,
            \overline{Y}})$.
We define the function $\check{{\ExpF}}_{\tWo}(R)$ by replacing ${\cal P}{}($$p_{XY}, q_{\overline{X}\,\overline{Y}})$
in the definition of ${{\ExpF}}_{\tWo}(R)$ with 
$\check{\cal P}{}(p_{XY},q_{\overline{X}\,\overline{Y}})$.
In a similar manner we define 
$\check{{\ExpF}}_{\tWo}^{(\rm u)}(R)$ based 
on $\check{\cal P}^{({\rm out})}
(p_{XY}, q_{\overline{X}\,
            \overline{Y}})$. 
Then we have 
$\check{{\ExpF}}_{\tWo}(R)={{\ExpF}}_{\tWo}(R)$ and 
$\check{{\ExpF}}_{\tWo}^{\rm (u)}(R)
                  ={{\ExpF}}_{\tWo}^{\rm (u)}(R)$.
\item[b)]
${{\ExpF}}_{\tWo}{} (R)$ 
and ${{\ExpF}}_{\tWo}^{\rm (u)}(R)$ and  
are monotone increasing and convex upward functions 
for $R\geq 0$.
\item[c)] For $R\geq 0$,
$$
0 
 \leq {{\ExpF}}_{\tWo}^{\rm (u)}(R) 
 \leq D(p_{Y|X}||q_{\overline{Y}|
                    \overline{X}}|p_{X})
              =D( p_{XY}||
       q_{\overline{X}\,
          \overline{Y}}).      
$$
Specifically, when $R\geq H(X|Y)$,
$$
{{\ExpF}}_{\tWo}^{\rm (u)}(R) 
 = D(p_{Y|X}||q_{\overline{Y}|
                 \overline{X}}|p_{X}) 
  =    D( p_{XY}||
       q_{\overline{X}\,
          \overline{Y}}).           
$$
\item[d)]We assume that for 
$p_{XY}$ $\in {\cal P}({\cal X}\times {\cal Y})$ and 
         $p_{\overline{X}\,
             \overline{Y}}$ 
$\in {\cal P}({\cal X}\times {\cal Y})$, respectively,
we have the conditions C1 and C2. 
Then we have the condition C2 for  
$\irBr{q_{\overline{X}\,\overline{Y}}}$. 
Let 
\begin{align*}
&  \irBr{q_{\overline{Y}, \min }}\defeq \min_{y \in {\cal Y}}
   \irBr{q_{\overline{Y}}(\irBl{y})},\: 
\irBr{q_{\overline{Y}|\overline{X},\min}}\defeq  
  \min_{(x,y) \in {\cal X} \times {\cal Y}}
  \irBr{q_{\overline{Y}|\overline{X}}
(\irBl{y}|\irBl{x})}.
\end{align*}
Then we have that $\forall \delta \in [0,1]$ and 
$\forall \irb{R} \in [0,\delta]$, 
\begin{align}
0 \leq &{{\ExpF}}_{\tWo}{}(\irb{R})
\leq \frac{\delta}{1-\irOlg{c_{XY}}}
      +\sqrt{\frac{8\delta}{1-\irOlg{c_{XY}}}}
\log \max \left(
\irBr{q_{\overline{Y},\min}^{-1}},
\irBr{q_{\overline{Y}|\overline{X},\min}^{-1}}
\right),
\label{eqn:BoundOne}\\
  0 \leq & {{\ExpF}}_{\tWo}^{\rm (u)}(\irb{R}) 
    \leq   {{\ExpF}}_{\tWo}{}(\irb{R}) 
+\sqrt{\frac{8\delta}
{1-\irOlg{c_{XY}}}}
\cdot \log 
 \irBr{q_{\overline{Y}|\overline{X},\min}^{-1}}.
\label{eqn:BoundTwo}
\end{align}
The above two bounds 
imply that 
\begin{align}
& \lim_{R \downarrow 0} {{\ExpF}}_{\tWo}{}(R)
=
\lim_{R \downarrow 0} {{\ExpF}}_{\tWo}^{\rm (u)}(R)
={{\ExpF}}_{\tWo}(0)=0.
\label{eqn:ProTwoPartb}
\end{align}
\end{itemize}
\end{pr}

Property \ref{pr:prTwoE} part a) is proved by 
straightforward applications of the support
lemma, which is found in Appendix C 
in \cite{elgamal-kim-book}. Although the proof of 
this part is standard, an argument considering 
two different stochastic matrices $p_{V|U}$ and 
$q_{\overline{V}|\overline{U}}$ and the 
condition ${\cal V} \subseteq \overline{\cal V}$
is necessary.
Proof of Property \ref{pr:prTwoE} part a) is 
given in Appendix \ref{sub:PrTwobProof}.
Proof of Property \ref{pr:prTwoE} part b) is 
given in Appendix \ref{sub:PrTwoConvProof}.
Proof of Property \ref{pr:prTwoE} part c) is  
given in Appendix \ref{sub:PrTwocProof}.
Proof of Property \ref{pr:prTwoE} part d) is 
given in Appendix \ref{sub:PrTwoProof}.
\newcommand{\PrTwobProof}{
\subsection{
Proofs of Properties 
\ref{pr:prTwoE}, \ref{pr:prTwoEb}, and \ref{pr:prTwoEc}, 
part a)}
\label{sub:PrTwobProof}
In this appendix we  prove Properties 
\ref{pr:prTwoE}, \ref{pr:prTwoEb}, and 
\ref{pr:prTwoEc} part a).
We first prove $\check{{\ExpF}}_{\tWo}(R)
={{\ExpF}}_{\tWo}(R)$ and next prove 
$\check{{\ExpF}}_{\tWo}^{\rm (u)}(R)
      ={{\ExpF}}_{\tWo}^{\rm (u)}(R)$.              
Proof of $\check{\tilde{\ExpF}}_{\tWo}(R)
               ={\tilde{\ExpF}}_{\tWo}(R)$
                  is easy. We omit the detail. 
We thirdly prove 
$\check{\tilde{\ExpF}}_{\tWo}^{\rm (u)}(R)
      ={\tilde{\ExpF}}_{\tWo}^{\rm (u)}(R)$.
 
We first provide several definitions necessary 
for the proof of $\check{{\ExpF}}_{\tWo}(R)={{\ExpF}}_{\tWo}(R)$.
Set $l=|{\cal X}|$ and ${\cal X}=\{0,1,\cdots,l-1\}$. 
For each $u \in {\cal U}$, we define the following $l+2$ quantities:
\begin{align*}
\pi_i^{\oA}(u)&=\pi_{i}^{\oA}(p_{X|U}(\cdot|u))
\defeq p_{X|U}(i|u), i=1,2,\cdots, l-1,
\\
\pi_l^{\oA}(u)&=\pi_{l}^{\oA}(p_{X|U}(\cdot|u)) 
\defeq  I(U=u;X)
=\sum_{\scs x \in {\cal X} }
p_{X|U}(x|u) \log 
\frac{p_{X|U}(x|u)}
     {p_{X}(x)},
\\
\pi_{l+1}^{\oA}(u)&
=\pi_{l+1}^{\oA}( (p_{X|UV}(\cdot|u,v))_{v\in{\cal V}} ) 
\defeq I(U=u,V;X|Y)
\\
&=
\sum_{v\in {\cal V}}p_{V|U}(v|u)
\sum_{\scs (x,y) 
        \atop{\scs \in {\cal X}\times {\cal Y}}
     }
p_{X|UV}(x|u,v)p_{Y|X}(y|x)
\log 
\frac{p_Y(y) p_{X|UV}(x|u,v)}
     {p_{X}(x)\left[ \ds \sum_{j=0}^{l-1} 
      p_{Y|X}(y|j)p_{X|UV}(j|u,v)\right]},
\\
\pi_{l+2}^{\oA}(u) &=\pi_{l+2}^{\oA}
\left((p_{X|UV}(\cdot|u,v))_{v\in{\cal V}}\right) 
\defeq D(p_{Y|UV}(\cdot|u,\cdot)|| 
   \hat{q}_{\overline{Y}|
      \overline{U}\,
      \overline{V}}(\cdot|u,\cdot))
\\
&=\sum_{v\in {\cal V}}p_{V|U}(v|u)
  \sum_{\scs (x,y) 
        \atop{\scs \in 
             {\cal X}\times {\cal Y}}
        }
p_{X|UV}(x|u,v)p_{Y|X}(y|x)
\log 
\frac{
\left[ \ds \sum_{j=0}^{l-1}
      p_{Y|X}(y|j)p_{X|UV}(j|u,v)\right]}
     {
      \left[ \ds \sum_{j=0}^{l-1}
      {q}_{\overline{Y}|\overline{X}}(y|j)
      {p}_{{X}|{U}V}(j|u,v)\right]}.
\end{align*}
Then we have the following $l+2$ equalities: 
\begin{align}
&\sum_{u \in {\cal U}}p_U(u) 
\pi_{i}^{\oA}(p_{X|U}(\cdot|u)),
=p_{{X}}(i),
i=1,2,\cdots,l-1, 
\label{eqn:OaCarboundOne}
\\
& \sum_{u \in {\cal U}}p_{U}(u)
\pi_{l}^{\oA}(p_{X|U}(\cdot|u))=I(U;X),
\label{eqn:OaCarboundTwo}
\\
&\sum_{u \in {\cal U}}p_{U}(u)
\pi_{l+1}^{\oA}
\left((p_{X|UV}(\cdot|u,v))_{v\in{\cal V}}\right)
=I(UV;X|Y),
\label{eqn:OaCarboundThr}
\\
&\sum_{u \in {\cal U}}p_{U}(u)
\pi_{l+2}^{\oA}
\left((p_{X|UV}(\cdot|u,v))_{v\in{\cal V}}\right)
=D(p_{Y|UV}||{q}_{\overline{Y}|
                  \overline{U}\,\overline{V}}|p_{UV}).
\label{eqn:OaCarboundFou}
\end{align}
Define
\begin{align*}
\underline{\pi}^{\oA}(u)= &\underline{\pi}^{\oA}
(p_{X|U}(\cdot|u))
\\
\defeq & \left(
\pi_1^{\oA}(u),\cdots, 
\pi_{l-1}^{\oA}(u), 
  \pi_{l}^{\oA}(u), 
\pi_{l+1}^{\oA}(u) \right), u \in {\cal U},
\\
\underline{c}^{\oA}
\defeq &
\Bigl( p_X(1),\cdots,p_{X}(l-1),I(U;X),I(UV;X|Y), 
\left.
  D(p_{Y|UV}||
    \hat{q}_{\overline{Y}|
             \overline{U}\,
             \overline{V}}|p_{UV}) \right).
\end{align*}
Then the $l+2$ equations of 
(\ref{eqn:OaCarboundOne})-(\ref{eqn:OaCarboundFou})
can be expressed as
\begin{align}
\sum_{u \in {\cal U}}p_{U}(u)
\underline{\pi}^{\oA}(u)=\underline{c}^{\oA}.
\label{eqn:OaCarB}
\end{align}
%
%
Fix any $u\in {\cal U}$. For each $v\in {\cal V}$, 
we define the following $l+1$ quantities: 
\begin{align*}
 {\pi}_{i}^{\oB}(v|u)&=
{\pi}_{i}^{\oB}({p}_{X|UV}(\cdot|u,v))
\defeq {p}_{X|UV}(i|u,v), 
i=1,2,\cdots, l-1,
\\
\pi_{l}^{\oB}(v|u)&=\pi_{l}^{\oB}( p_{X|UV}(\cdot|u,v)) 
\defeq I((U,V)=(u,v);X|Y)
\\
&=
\sum_{\scs (x,y) 
        \atop{\scs \in {\cal X}\times {\cal Y}}
     }
p_{X|UV}(x|u,v)p_{Y|X}(y|x)
\log 
\frac{p_Y(y) p_{X|UV}(x|u,v)}
     {p_{X}(x)\left[ \ds \sum_{j=0}^{l-1} 
      p_{Y|X}(y|j)p_{X|UV}(j|u,v)\right]},
\\      
\pi_{l+1}^{\oB}(v|u)&=\pi_{l+1}^{\oB}
\left(p_{X|UV}(\cdot|u,v)\right) 
\defeq  D(p_{Y|UV}(\cdot|u,v)|| 
   \hat{q}_{\overline{Y}|
      \overline{U}\,
      \overline{V}}(\cdot|u,v))
\\
&=\sum_{\scs (x,y) 
        \atop{\scs \in 
             {\cal X}\times {\cal Y}}
        }
p_{X|UV}(x|u,v)p_{Y|X}(y|x)
\log 
\frac{
\left[ \ds \sum_{j=0}^{l-1}
      p_{Y|X}(y|j)p_{X|UV}(j|u,v)\right]}
     {
      \left[ \ds \sum_{j=0}^{l-1}
      {q}_{\overline{Y}|\overline{X}}(y|j)
      {p}_{{X}|{U}V}(j|u,v)\right]}.
\end{align*}
Then for each $u\in {\cal U}$, we have the following 
$l+1$ equalities: 
\begin{align}
&\sum_{v \in {\cal V}}p_{V|U}(v|u) 
\pi_{i}^{\oB}(p_{X|UV}(\cdot|u,v))
=p_{X|U}(i|u), i=1,2,\cdots,l-1, 
\label{eqn:OBCardboundZero}
\\
&\sum_{v \in {\cal V}}p_{V|U}(v|u)
\pi_{l}^{\oB}
\left(p_{X|UV}(\cdot|u,v)\right)=I(U=u,V;X|Y),
\label{eqn:ObCarboundOne}
\\
& \sum_{v \in {\cal V}}p_{V|U}(v|u)
\pi_{l+1}^{\oB}
\left(p_{X|UV}(\cdot|u,v)\right)=
D(p_{Y|UV}(\cdot|u,\cdot)||
\hat{q}_{\overline{Y}|
         \overline{U}\,
         \overline{V}}
            (\cdot|u,\cdot)).
\label{eqn:ObCarboundTwo}
\end{align}
For each $u\in {\cal U}$, define
\begin{align*}  
\underline{\pi}^{\oB}(v|u)=
&\underline{\pi}^{\oB}
(p_{X|UV}(\cdot|u,v))
\\
\defeq & \left(
 \pi_1^{\oB}(v|u),\cdots, \pi_{l-1}^{\oB}(v|u), 
      \pi_{l}^{\oB}(v|u), \pi_{l+1}^{\oB}(v|u)
  \right), v \in {\cal V},
\\
\underline{c}^{\oB}(u)
=&
\left(p_{X|U}(1|u),\cdots,p_{X|U}(l-1|u), 
  I(U=u,V;X|Y), 
  D(p_{Y|UV}(\cdot|u,\cdot)||
     \hat{q}_{\overline{Y}|
              \overline{U}\,
              \overline{V}}(\cdot|u,\cdot)            
\right).          
\end{align*}
Then, the three 
equations of
    (\ref{eqn:OBCardboundZero}),
    (\ref{eqn:ObCarboundOne}), 
and (\ref{eqn:ObCarboundTwo}) 
can be expressed as 
\begin{align}
\sum_{v \in {\cal V}}p_{V|U}(v|u)
\underline{{\pi}}^{\oB}(v|u)
=\underline{c}^{\oB}(u), u\in {\cal U}.
\label{eqn:ObCarB}
\end{align}

{\it Proof of $\check{{\ExpF}}_{\tWo}(R)
={{\ExpF}}_{\tWo}(R)$:}
We first derive a cardinality bound on 
$|{\cal V}|$. We first apply Support 
Lemma which is found in 
Appendix C in \cite{elgamal-kim-book}
to (\ref{eqn:ObCarB}). Then 
$\exists {\cal V}^{\prime}\subseteq {\cal V}$ satisfying 
$
|{\cal V}^{\prime}| 
\leq {\rm dim}(\underline{c}^{\oB}(u))=l+1 
$ 
such that for each $u \in {\cal U}$,
\begin{align}
\sum_{v \in {\cal V}^{\prime}}p^{\prime}_{V|U}(v|u)
\underline{\pi}^{\oB}(u)=\underline{c}^{\oB}(u).
\label{eqn:obCarBc}
\end{align}
We next derive a cardinality bound on 
$|{\cal U}|$.
We apply Support Lemma to (\ref{eqn:OaCarB}). Then 
$\exists {\cal U}^{\prime}$ satisfying 
$
|{\cal U}^{\prime}| 
\leq {\rm dim}(\underline{c}^{\oA})=l+2
$ 
such that 
\begin{align}
\sum_{u \in {\cal U}^{\prime}}p^{\prime}_{U}(u)
\underline{\pi}^{\oA}(u)=\underline{c}^{\oA}.
\label{eqn:oACarBa}
\end{align}
Thus we have $\check{{\ExpF}}_{\tWo}(R)
={{\ExpF}}_{\tWo}(R)$.
\hfill 
\hfill\IEEEQED

We next provide several definitions necessary for 
the proof of 
$\check{{\ExpF}}_{\tWo}^{({\rm u})}(R)
 ={{\ExpF}}_{\tWo}^{({\rm u})}(R)$.
For each $u\in {\cal U}$, we define the following 
$l+3$ quantities:
\begin{align*}
\pi_i^{\tA}(u)&=\pi_{i}^{\oA}(u),
i=1,2,\cdots, l+1,
\\
\pi_{l+2}^{\tA}(u)&=\pi_{l+2}^{\tA}
\left(p_{X|U}(\cdot|u), 
      q_{\overline{X}|
         \overline{U}}(\cdot|u)\right) 
\defeq D(p_{X|U}(\cdot|u)||
       q_{\overline{X}|
          \overline{U}}(\cdot|u))
=\sum_{\scs (x,y) 
        \atop{\scs \in {\cal X}\times {\cal Y}}
     }
p_{X|U}(x|u) \log 
\frac{p_{X|U}(x|u)}
     {q_{\overline{X}|\overline{U} } (x|u)},
\end{align*}
\begin{align*}
\pi_{l+3}^{\tA}(u)&
=\pi_{l+3}^{\tA}\left(
(p_{X|UV}(\cdot|u,v))_{v\in {\cal V}},
(q_{\overline{X}|
   \overline{U}\,
   \overline{V}}(\cdot|u,v))_{v\in {\cal V}}
\right) 
\\
&\defeq D(p_{Y|UV}(\cdot|u,\cdot)||
          q_{\overline{Y}|
             \overline{U}\,
              \overline{V}}(\cdot|u,\cdot))
     - D(p_{X|UV}(\cdot|u,\cdot)||
          q_{\overline{X}|
             \overline{U}\,
             \overline{V}}(\cdot|u,\cdot))
\\
&
=\sum_{v \in {\cal V}}p_{V|U}(v|u)
\sum_{\scs (x,y) 
        \atop{\scs \in 
             {\cal X}\times {\cal Y}}
        }
p_{X|UV}(x|u,v)p_{Y|X}(y|x)
\log 
\frac{{q}_{\overline{X}|
           \overline{U}\,
           \overline{V}}(x|u,v)\left[ \ds \sum_{j=0}^{l-1}
      p_{Y|X}(y|j)p_{X|UV}(j|u,v)\right]}
     {p_{X|UV}(x|u,v)\left[ \ds \sum_{j=0}^{l-1}
      {q}_{\overline{Y}|\overline{X}}(y|j)
      {q}_{\overline{X}|
           \overline{U}\,
           \overline{V}}(j|u,v)\right]}.
\end{align*}
Then we have the following $l+3$ equalities: 
\begin{align}
&\sum_{u \in {\cal U}}p_U(u)\pi_{i}^{\tA}(p_{X|U}(\cdot|u))
= p_{X}(i), i=1,2,\cdots,l-1, 
\label{eqn:tACardboundOne}
\\
&\sum_{u \in {\cal U}}p_{U}(u)
\pi_{l}^{\tA}(p_{X|U}(\cdot|u))=I(U;X),
\label{eqn:tACardboundTwo}
\\
&\sum_{u \in {\cal U}}p_{U}(u)
\pi_{l+1}^{\tA}
\left((p_{X|UV}(\cdot|u,v))_{v\in{\cal V}}\right)
=I(UV;X|Y),
\label{eqn:tACardboundThr}
\\
&\sum_{u \in {\cal U}}p_{U}(u)
\pi_{l+2}^{\tA}
\left(p_{X|U}(\cdot|u), 
      q_{\overline{X}|
         \overline{U}}(\cdot|u)\right)
=D(p_{X|U}||{q}_{\overline{X}|\overline{U}}| p_{U}), 
\label{eqn:tACardboundFou}
\\
& \sum_{u \in {\cal U}}p_{U}(u)
\pi_{l+3}^{\tA}\left(
(p_{X|UV}(\cdot|u,v))_{v\in {\cal V}},
(q_{\overline{X}|
   \overline{U}\,
   \overline{V}}(\cdot|u,v))_{v\in {\cal V}}
\right)
\notag\\
&= D(p_{Y|UV}||{q}_{\overline{Y}|\overline{U}\,\overline{V}}|
p_{UV}) 
-D(p_{X|UV}||{q}_{\overline{X}|\overline{U}\,\overline{V}}|
p_{UV}). 
\label{eqn:tACardboundFiv}
\end{align}
Here we note that the condition 
$p_{X|U}=q_{\overline{X}|
            \overline{U}}$
appearing in ${\cal P}^{({\rm out})}(p_{XY},
q_{\overline{X}\,\overline{Y}})$ is 
equivalent to the condition 
$D(p_{X|U}||{q}_{\overline{X}|\overline{U}}| p_{U})=0$. 
This condition is reflected in the $(l+2)$-th equality 
(\ref{eqn:tACardboundFou}) in the above equalities.   
Define
\begin{align*}
\underline{\pi}^{\tA}(u)= &\underline{\pi}^{\tA}
\left(( p_{X|UV}(\cdot|u,v) )_{v\in {\cal V}},
 (q_{\overline{X}|
      \overline{U}\,
      \overline{V}}(\cdot|u,v) )_{v\in {\cal V}} 
      \right)
\\
\defeq & \left(
\pi_1^{\tA}(u),\cdots, \pi_{l-1}^{\tA}(u), 
\pi_{l+1}^{\tA}(u),
\pi_{l+2}^{\tA}(u), 
\pi_{l+3}^{\tA}(u)
\right), u \in {\cal U},
\\
\underline{c}^{\tA}
\defeq &
\Bigl( p_X(1),\cdots,p_{X}(l-1),I(U;X),I(UV;X|Y), 
D(p_{X|U}||{q}_{\overline{X}|\overline{U}}|p_U),
\\
& \left. 
  D(p_{Y|UV}|| {q}_{\overline{Y}|
                    \overline{U}\,
                     \overline{V}}|p_{UV}) 
 -D(p_{X|UV}|| {q}_{\overline{X}|
                    \overline{U}\,
                    \overline{V}}|p_{UV})                  
  \right).
\end{align*}
Then the $l+3$ equations of 
(\ref{eqn:tACardboundOne})-(\ref{eqn:tACardboundFiv})
can be expressed as
\begin{align}
\sum_{u \in {\cal U}}p_{U}(u)
\underline{\pi}^{\tA}(u)=\underline{c}^{\tA}.
\label{eqn:tACarB}
\end{align}
Fix any $u\in {\cal U}$. For each $v\in {\cal V}$, 
we define the following $l+1$ quantities: 
\begin{align*}
 {\pi}_{i}^{\tB}(v|u)&=
{\pi}_{i}^{\tB}({p}_{X|UV}(\cdot|u,v))
\defeq {p}_{X|UV}(i|u,v), 
i=1,2,\cdots, l-1,
\\
\pi_{l}^{\tB}(v|u)&=\pi_{l}^{\tB}( p_{X|UV}(\cdot|u,v)) 
\defeq I((U,V)=(u,v);X|Y),
\\
\pi_{l+1}^{\tB}(v|u)&
=\pi_{l+1}^{\tB}\left(
p_{X|UV}(\cdot|u,v),
q_{\overline{X}|
   \overline{U}\,
   \overline{V}}(\cdot|u,v)\right) 
\\
&\defeq D(p_{Y|UV}(\cdot|u,v)||
          q_{\overline{Y}|
             \overline{U}\,
              \overline{V}}(\cdot|u,v))
     - D(p_{X|UV}(\cdot|u,v)||
          q_{\overline{X}|
             \overline{U}\,
             \overline{V}}(\cdot|u,v))
\\
&=\sum_{\scs (x,y) 
        \atop{\scs \in 
             {\cal X}\times {\cal Y}}
        }
p_{X|UV}(x|u,v)p_{Y|X}(y|x)
\log 
\frac{{q}_{\overline{X}|
           \overline{U}\,
           \overline{V}}(x|u,v)\left[ \ds \sum_{j=0}^{l-1}
      p_{Y|X}(y|j)p_{X|UV}(j|u,v)\right]}
     {p_{X|UV}(x|u,v)\left[ \ds \sum_{j=0}^{l-1}
      {q}_{\overline{Y}|\overline{X}}(y|j)
      {q}_{\overline{X}|
           \overline{U}\,
           \overline{V}}(j|u,v)\right]}.
\end{align*}
Then for each $u\in {\cal U}$, we have the following 
$l+1$ equalities: 
\begin{align}
&\sum_{u \in {\cal U}}p_{V|U}(v|u) 
\pi_{i}^{\tB}(p_{X|UV}(\cdot|u,v)),
=p_{X|U}(i|u), i=1,2,\cdots,l-1, 
\label{eqn:tBCardboundOne}
\\
&\sum_{v \in {\cal V}}p_{V|U}(v|u)
\pi_{l}^{\tB}
\left((p_{X|UV}(\cdot|u,v))_{v\in{\cal V}}\right)
=I(U=u,V;X|Y),
\label{eqn:tBCardboundTwo}
\\
&\sum_{v \in {\cal V}}p_{V|U}(v|u)
\pi_{l+1}^{\tB}
\left(p_{X|UV}(\cdot|u,v),
      q_{\overline{X}|
         \overline{U}\, 
         \overline{V}}(\cdot|u,v)
\right)
\notag\\
&= D(p_{Y|UV}(\cdot|u,\cdot)||
      q_{\overline{Y}|
         \overline{U}\,
         \overline{V}}
            (\cdot|u,\cdot))
 -D(p_{X|UV}(\cdot|u,\cdot)||
      q_{\overline{X}|
         \overline{U}\,
         \overline{V}}
            (\cdot|u,\cdot)).
\label{eqn:tBCardboundThr}
\end{align}
Fix any $u\in {\cal U}$. For each 
$v\in {\cal V}$, we define the following $l-1$ quantities: 
\begin{align*}
{\pi}_{i}^{\tbB}(v|u)&=
{\pi}_{i}^{\tbB}
      ({q}_{\overline{X}|
            \overline{U}\,
            \overline{V}}(\cdot|u,v))
\defeq {q}_{\overline{X}|
            \overline{U}\,
            \overline{V}}(i|u,v), 
i=1,2,\cdots, l-1.
\end{align*}
Then for each $u\in {\cal U}$, we have 
the following 
$l-1$ equalities:
\begin{align}
&\sum_{v \in \overline{\cal V} }
  {q}_{\overline{V}|\overline{U}}(v|u)
{\pi}_{i}^{\tbB}
      ({q}_{\overline{X}|
            \overline{U}\,
            \overline{V}}(\cdot|u,v))
={q}_{\overline{X}| \overline{U}}(i|u),      
i=1,2,\cdots,l-1, 
\label{eqn:tbBCardboundOne}
\end{align}
For each $u\in {\cal U}$, define
\begin{align*}  
\underline{\pi}^{\tB}(v|u)=
&\underline{\pi}^{\tB}
\left( p_{X|UV}(\cdot|u,v),
     q_{\overline{X}|
        \overline{U}\,
        \overline{V}}(\cdot|u,v) 
      \right)
\\
\defeq & \left(
 \pi_1^{\tB}(v|u),\cdots,
 \pi_{l-1}^{\tB}(v|u), 
 \pi_l^{\tB}(v|u),
 \pi_{l+1}^{\tB}(v|u)  
  \right), v \in {\cal V},
\\
\underline{c}^{\tB}(u)
\defeq & \Bigl(p_{X|U}(1|u),\cdots, p_{X|U}(l-1|u),
    I(U=u,V;X|Y), 
\\
& \left.  
  D(p_{Y|UV}(\cdot|u,\cdot)||
        {q}_{\overline{Y}|
              \overline{U}\,
              \overline{V}}(\cdot|u,\cdot)   
 -D(p_{X|UV}(\cdot|u,\cdot)||
         {q}_{\overline{X}|
              \overline{U}\,
              \overline{V}}(\cdot|u,\cdot)                
  \right),
\\  
\underline{\pi}^{\tbB}(v|u)=
&\underline{\pi}^{\tbB}
(q_{\overline{X}|
    \overline{U}\,
    \overline{V}}(\cdot|u,v))
\\
\defeq & 
\left(
 \pi_1^{\tbB}(v|u),\cdots,
 \pi_{l-1}^{\tbB}(v|u)
 \right), v \in {\cal V},
\\
\underline{c}^{\tbB}(u)
\defeq & \left(q_{\overline{X}|\overline{U}}(1|u),\cdots, 
         q_{\overline{X}|\overline{U}}(l-1|u)        
  \right).   
\end{align*}
Then from the $l+1$ equations of 
(\ref{eqn:tBCardboundOne})-(\ref{eqn:tBCardboundThr}) 
and from the $l-1$ equations of (\ref{eqn:tbBCardboundOne}),
we obtain the following two equations: 
\begin{align}
&\sum_{v \in {\cal V}}p_{V|U}(v|u)
\underline{{\pi}}^{\tB}(v|u)
=\underline{c}^{\tB}(u), u\in {\cal U},
\label{eqn:tBCarB}
\\
&\sum_{v \in \overline{\cal V}}
q_{\overline{V}|
   \overline{U}}(v|u)
\underline{{\pi}}^{\tbB}(v|u)
=\underline{c}^{\tbB}(u), u\in {\cal U}.
\label{eqn:tbBCarB}
\end{align}

{\it Proof of 
$\check{{\ExpF}}_{\tWo}^{({\rm u})}(R)
={{\ExpF}}_{\tWo}^{({\rm u})}(R)$:}
We first derive cardinality bounds on 
$|{\cal V}|$ and $|\overline{\cal V}|$ based on (\ref{eqn:tBCarB}) and (\ref{eqn:tbBCarB}).
We apply Support Lemma which is found in 
Appendix C in \cite{elgamal-kim-book}
to (\ref{eqn:tBCarB}). Then 
$\exists {\cal V}^{\prime}\subseteq {\cal V}$ satisfying 
$
|{\cal V}^{\prime}| \leq {\rm dim}(\underline{c}^{\tB}(u))=l+1
$ 
such that for each $u \in {\cal U}$,
\begin{align}
\sum_{v \in {\cal V}^{\prime}}p^{\prime}_{V|U}(v|u)
\underline{\pi}^{\tB}(v|u)=\underline{c}^{\tB}(u).
\label{eqn:tbCarBc}
\end{align}
We next observe (\ref{eqn:tbBCarB}).
We decompose the quantity in the left member of 
(\ref{eqn:tbBCarB}) into the following two parts:  
\begin{align}
& \sum_{v \in \overline{\cal V}-{\cal V}^{\prime}}
      {q}_{\overline{V}|\overline{U}}(v|u)
 \underline{{\pi}}^{\tbB}(v|u)
+\sum_{v \in {\cal V}^{\prime}}
{q}_{\overline{V}|\overline{U}}(v|u)
 \underline{{\pi}}^{\tbB}(v|u)
\notag\\
&=\kappa(u)\cdot 
 \sum_{v \in \overline{\cal V}-{\cal V}^{\prime}}
 \tilde{q}_{\overline{V}|\overline{U}}(v|u)
 \underline{\pi}^{\tbB}(v|u)
\label{eqn:CadBoundbb}
\\
&\quad +\sum_{v \in {\cal V}^{\prime}}
{q}_{\overline{V}|\overline{U}}(v|u)
 \underline{\pi}^{\tbB}(v|u)
=\underline{c}^{\tbB}(u).
\label{eqn:CadBoundbbc}
\end{align}
Here we set  
\begin{align*}
&
\left.
\ba{rcl} 
\kappa(u) &\defeq & 
\ds \sum_{v \in \overline{\cal V}-{\cal V}^{\prime}}
{q}_{\overline{V}|\overline{U}}(v|u),
\vspace{1mm}\\
\tilde{q}_{\overline{V}|\overline{U}}(v|u) &\defeq  &
[\kappa(u)]^{-1} {q}_{\overline{V}|\overline{U}}
(v|u), v \in \overline{\cal V}
-{\cal V}^{\prime}. 
\ea
\right\}
\end{align*} 
By definition we have that 
$\tilde{q}_{\overline{V}|\overline{U}}(v|u)$ 
becomes a probability distribution
on $\overline{\cal V}-{\cal V}^{\prime}$. Applying 
Support Lemma to (\ref{eqn:CadBoundbb}), 
$\exists \overline{\cal V}^{\prime} \subseteq 
 \overline{\cal V}
         -{\cal V}^{\prime}$ satisfying 
$
|\overline{\cal V}^{\prime}| 
\leq {\rm dim}(\underline{c}^{\tbB}(u))=l-1 
$ 
such that for $u\in {\cal U}$,
\begin{align}
&\sum_{v \in \overline{\cal V}
                     -{\cal V}^{\prime}}
 \tilde{q}_{\overline{V}|\overline{U} }(v|u)
 \underline{{\pi} }^{\tbB}(v|u)
=\sum_{ v  \in  \overline{\cal V}^{\prime} }
\tilde{q}^{\prime}_{\overline{V}|\overline{U}}(v|u)
\underline{\pi}^{\tbB}(v|u).
\label{eqn:CadBoundss}
\end{align}
From (\ref{eqn:CadBoundbbc}) and (\ref{eqn:CadBoundss}), we have 
for $u\in {\cal U}$, 
\begin{align}
&\sum_{v  \in \overline{\cal V}^{\prime}  }
\kappa(u) \tilde{q}^{\prime}_{\overline{V}|\overline{U}}(v|u)
\underline{\pi}^{\tbB}(v|u)
 +\sum_{v \in {\cal V}^{\prime}}
 {q}_{\overline{V}|\overline{U}}(v|u)
 \underline{\pi}^{\tbB}(v|u)
=\underline{c}^{\tbB}(v|u).
\label{eqn:CadBoundzzc}
\end{align}
We next define a probability distribution 
$q^{\prime}_{\overline{V}|\overline{U}}(\cdot|u)$
on $\overline{\cal V}^{\prime}
         \cup{\cal V}^{\prime}$ by 
$$
q^{\prime}_{\overline{V}|\overline{U}}(v|u)=
\left\{
\ba{rl}
\kappa(u) 
\tilde{q}^{\prime}_{\overline{V}|\overline{U}}(v|u),
& v \in \overline{\cal V}^{\prime},
\\
{q}_{\overline{V}|\overline{U}}(v|u),
& v \in {\cal V}^{\prime}.
\ea
\right.
$$
Then from (\ref{eqn:CadBoundzzc}), we have that 
for $u\in {\cal U}$,
\beq
\sum_{v \in \overline{\cal V}^{\prime}
              \cup {\cal V}^{\prime}}
q^{\prime}_{\overline{V}|\overline{U}}(v|u)
 \underline{{\pi}}^{\tbB}(v|u)
=\underline{c}^{\tbB}(u).
\label{eqn:CadBoundzzcd}
\eeq
In (\ref{eqn:tbCarBc}), we have 
$|{\cal V}^{\prime}|\leq l+1$. Furthermore, in (\ref{eqn:CadBoundzzcd}), we have that 
for $u\in {\cal U}$,
\begin{align*}
& |\overline{\cal V}^{\prime} \cup {\cal V}^{\prime}|
=|\overline{\cal V}^{\prime}|   +|{\cal V}^{\prime}|
\leq 
{\rm dim}(\underline{c}^{\tbB}(u))+
{\rm dim}(\underline{c}^{\tbB}(u))
=l-1+l+1=2l.
\end{align*}
We finally derive a cardinality bound on 
$|{\cal U}|$ based on (\ref{eqn:tACarB}).
We apply Support Lemma to (\ref{eqn:tACarB}). Then 
$\exists {\cal U}^{\prime}$ satisfying 
$
|{\cal U}^{\prime}| 
\leq {\rm dim}(\underline{c}^{\tA})=l+3
$ 
such that 
\begin{align}
\sum_{u \in {\cal U}^{\prime}}p^{\prime}_{U}(u)
\underline{\pi}^{\tA}(u)=\underline{c}^{\tA}.
\label{eqn:tACarBa}
\end{align}
Thus we have $\check{{\ExpF}}_{\tWo}^{({\rm u})}(R)
={{\ExpF}}_{\tWo}^{({\rm u})}(R)$.
\hfill 
\hfill\IEEEQED
}

\newcommand{\PrTwoConvProof}{
\subsection{
Proofs of Properties \ref{pr:prTwoE} 
                and \ref{pr:prTwoEb} 
part b)
}
\label{sub:PrTwoConvProof}

In this appendix we prove Properties \ref{pr:prTwoE} 
and \ref{pr:prTwoEb} part b).
We only prove Property \ref{pr:prTwoE} part b).  
Property \ref{pr:prTwoEb} part b) can be proved 
in a manner quite parallel with that for   
Property \ref{pr:prTwoE} part b).

{\it Proofs of Property \ref{pr:prTwoE} part b):} 
We prove the part b) only for 
${\ExpF}_{\tWo}^{(\rm u)}(R)$.  
The part b) for ${\ExpF}_{\tWo}(R)$ can be proved 
in a manner quite parallel with 
that for ${\ExpF}_{\tWo}^{(\rm u)}(R)$. 
We assume that for each $i=1,2$,
    $\exists (U_i,V_i) \in {\cal U} \times {\cal V}$ 
and $\exists (\overline{U}_i,
              \overline{V}_i)
                 \in \overline{\cal U} 
              \times \overline{\cal V}$
with 
$$
(p_i,q_i)=(
p_{i,U_iV_iXY},
q_{i, \overline{U}_i
      \overline{V}_i
      \overline{X}
      \overline{Y}})
   \in {\cal F}^{({\rm out})}
   (R_i|p_{XY},q_{\overline{X}\,
                \overline{Y}})
$$
such that
\begin{align}
{{\ExpF}}_{\tWo}^{(\rm u)}(R_i)
 =D(p_{Y|U_iV_i}||
     q_{\overline{Y}|
        \overline{U}_i
        \overline{V}_i}|
         p_{U_iV_i}) 
 -D(p_{X|U_iV_i}||
     q_{\overline{X}|
        \overline{U}_i
        \overline{V}_i}|
         p_{U_iV_i}).  
\end{align}  
Let $T\in \{1,2\}$ be a binary random 
variable with $p_{T}(1)=\lambda\in [0,1]$. 
We assume that $T$ is independent of all other random 
variables. Using $T$, define $(U,V)$ 
and $(\overline{U},
      \overline{V})$ by 
$(U,V)\defeq (U_T,V_T,T)$
and 
$(\overline{U},
  \overline{V})
 \defeq (\overline{U}_T,
         \overline{V}_T,T)$.
Then we have the following: 
\begin{align*}
 I(UV;Y|X)&=       \lambda I(U_1V_1;Y|X)
             +(1-{\lambda})I(U_2V_2;Y|X)=0,
\\
 I(\overline{U}\,
   \overline{V};Y|X)&=
             \lambda I(\overline{U}_1
                       \overline{V}_1;Y|X)
             +(1-\lambda)I(\overline{U}_2
                           \overline{V}_2;Y|X)=0,           
\\
 D(p_{X|U}||q_{\overline{X}|
              \overline{U}}|p_U)
 &= \lambda D(p_{X|U_1}||
              q_{\overline{X}|
                 \overline{U}_1}
                |p_{U_1})
 +(1-\lambda) D(p_{X|U_2}||
             q_{\overline{X}|
                \overline{U}_2}
              |p_{U_2})=0,       
\\              
I(U;X)&= 
      \lambda I(U_1;X)
  +(1-\lambda)I(U_2;X)
  \leq \lambda R_1+(1-\lambda) R_2,
\\              
I(UV;X|Y)&= 
      \lambda  I(U_1 V_1;X|Y)
  +(1-\lambda) I(U_2 V_2;X|Y)
  \leq \lambda R_1+(1-\lambda) R_2,
\end{align*}
implying that 
\begin{align}
(p,q)=(p_{UVXY},
      q_{\overline{U}\,
         \overline{V}\,
         \overline{X}\,
         \overline{Y}})\in 
\check{\cal F}^{({\rm out})}
(\lambda R_1+(1-\lambda)R_2|
p_{XY},q_{\overline{X}\,
          \overline{Y}}),  
\label{eqn:pqinFout}          
\end{align}
where for $R\geq 0$, $\check{\cal F}^{({\rm out})}$
$(R|p_{XY},q_{\overline{X}\,
          \overline{Y}})$ is defined by
\begin{align*}
& \check{\cal F}^{(\rm out)} (R|\irOlg{p_{XY}}, 
                    \irBr{q}_{
                    \irBr{\overline{X}}\,
                    \irBr{\overline{Y}}})
\defeq 
\{(\irOlg{p}, 
   \irBr{q}): 
\\
& \qquad\irOlg{p}=(\irOlg{p_U},\irOlg{p_{V|U}},\irOlg{ p_{X|UV}},
            \irOlg{p_{Y|X}}),
\\ 
& \qquad \irBr{q}=(\irOlg{p_U},
\irBr{q_{\overline{V}|
         \overline{U}}},
\irBr{q_{\overline{X}|
         \overline{U}\,
         \overline{V}}},
\irBr{q_{\overline{Y}|\overline{X}}}),
\irOlg{p_{X|U}}=\irBr{q_{\overline{X}|\overline{U}}}
\\
&\qquad R \geq \max[I(U;X),I(UV;X|Y)] \}.
\end{align*}  
Under the condition (\ref{eqn:pqinFout}), we have 
\begin{align}
& D(p_{Y|UV}||
     q_{\overline{Y}|
        \overline{U}
        \overline{V}}| p_{UV}) 
 -D(p_{X|UV}||
     q_{\overline{X}|
        \overline{U}
        \overline{V}}| p_{UV})
\notag\\
& \leq  \check{{\ExpF}}_{\tWo}^{(\rm u)}
      (\lambda R_1+(1-\lambda)R_2) 
 \MEq{a} {{\ExpF}}_{\tWo}^{(\rm u)}
         (\lambda R_1+(1-\lambda)R_2).
\label{eqn:DivBounda}        
\end{align}  
Step (a) follows from Property \ref{pr:prTwoE} part a).
On the other hand, we have 
\begin{align}  
& D(p_{Y|UV}||
     q_{\overline{Y}|
        \overline{U}
        \overline{V}}|
         p_{UV}) 
  -D(p_{X|UV}||
     q_{\overline{X}|
        \overline{U}
        \overline{V}}|
         p_{UV})
\notag\\
&=\lambda[
     D(p_{Y|U_1V_1}||
      q_{\overline{Y}|
         \overline{U}_1
         \overline{V}_1}|
          p_{U_1V_1}) 
  -D(p_{X|U_iV_i}||
     q_{\overline{X}|
        \overline{U}_1
        \overline{V}_1}|
         p_{U_1V_1})]
\notag\\
&\quad +(1-\lambda)[
     D(p_{Y|U_2V_2}||
      q_{\overline{Y}|
         \overline{U}_2
         \overline{V}_2}|
          p_{U_2V_2}) 
  -D(p_{X|U_2V_2}||
     q_{\overline{X}|
        \overline{U}_2
        \overline{V}_2}|
         p_{U_2V_2})]
\notag \\
& =   \lambda{{\ExpF}}_{\tWo}^{(\rm u)}(R_1)
 +(1-\lambda){{\ExpF}}_{\tWo}^{(\rm u)}(R_2).
\label{eqn:DivBoundb}         
\end{align}  
From (\ref{eqn:DivBounda}) 
and (\ref{eqn:DivBoundb}), we have
$$
 \lambda{{\ExpF}}_{\tWo}^{(\rm u)}(R_1)
 +(1-\lambda){{\ExpF}}_{\tWo}^{(\rm u)}(R_2)
\leq  
  {{\ExpF}}_{\tWo}^{(\rm u)}
         (\lambda R_1+(1-\lambda)R_2),
$$
completing the proof.\hfill \IEEEQED
}
\newcommand{\PrTwocProof}{
\subsection{
Proofs of Properties \ref{pr:prTwoE} 
                 and \ref{pr:prTwoEb} part c)}
\label{sub:PrTwocProof}


In this appendix we prove Properties \ref{pr:prTwoE} 
and \ref{pr:prTwoEb} part c).
We only prove Property \ref{pr:prTwoE} part c).  
Property \ref{pr:prTwoEb} part c) can be proved 
in a manner quite parallel with that for   
Property \ref{pr:prTwoE} part c).

{\it Proof of Property \ref{pr:prTwoE} part c):} 
By definition it is obvious that 
$0\leq {{\ExpF}}_{\tWo}(R)
  \leq {{\ExpF}}_{\tWo}^{(\rm u)}(R)$. We can show 
that for any $R\geq 0$, 
\beq
0\leq {{\ExpF}}_{\tWo}(R)\leq 
{{\ExpF}}_{\tWo}^{(\rm u)}(R) \leq 
D(p_{Y|X}||q_{\overline{Y}|
              \overline{X}}|p_{X})
              =D( p_{XY}||
         q_{\overline{X}\,
           \overline{Y}}).
\label{eqn:ExpUpOne}
\eeq  
In fact, for any 
$(p,q)\in {\cal F}^{(\rm out)}(R|p_{XY},
                       q_{\overline{X}\,
                          \overline{Y}})$,
we have the following chain of inequalities:
\begin{align*}
&  D(p_{Y|UV}||{q}_{\overline{Y}|
                    \overline{U}\,   
                    \overline{V}}|p_{UV})
  -D(p_{X|UV}||{q}_{\overline{X}|
                    \overline{U}\,
                    \overline{V}}|p_{UV})
\\
&=    D(p_{YUV}|| {q}_{\overline{Y}\,
                       \overline{U}\,   
                       \overline{V}})
      -D(p_{XUV}||{q}_{\overline{X}\,
                       \overline{U}\,
                       \overline{V}})
\\
&\leq  D(p_{YXUV}|| {q}_{\overline{Y}\,
                         \overline{X}\,
                         \overline{U}\,   
                         \overline{V}})
       -D(p_{XUV}||{q}_{\overline{X}\,
                        \overline{U}\,
                         \overline{V}})  
=D(p_{Y|XUV}|| {q}_{\overline{Y}|
                    \overline{X}\,
                    \overline{U}\,   
                    \overline{V}}
                    |p_{XUV})    
\\
&\MEq{a}D(p_{Y|X}||{q}_{\overline{Y}|
                        \overline{X}}|p_{X}).    
\end{align*}
Step (a) follows from the two Markov chains 
$(U,V)\markov X\markov Y$ and   
$(\overline{U},\overline{V})\markov 
  \overline{X}\markov \overline{Y}$. Thus we 
have (\ref{eqn:ExpUpOne}). Here we consider the case 
of $R\geq H(X|Y)$. In this case we choose 
   $(p,{q}) 
  \in {\cal P}^{(\rm out)}
  (p_{XY},q_{\overline{X}\,\overline{Y}})$
so that $U,\overline{U}$ are constant and 
$V=X$, $\overline{V}=\overline{X}$. 
For the above choices of $(p,{q})$, 
we have 
  $(p,{q}) 
  \in {\cal F}^{(\rm out)}(R|p_{XY},
q_{\overline{X}\,
   \overline{Y}})$.
Furthermore, we have
\begin{align*}
& D(p_{Y|UV}|| {q}_{\overline{Y}|
                    \overline{U}\,   
                    \overline{V}}|p_{UV})
=D(p_{Y|X}||{q}_{\overline{Y}|
                  \overline{X}}|p_{X}), 
\end{align*}
implying that for $R\geq H(X|Y)$, 
\begin{align*}
& {{\ExpF}}_{\tWo}^{\rm (u)} (R)
 = D(p_{X|Y}||q_{\overline{X}|
                 \overline{Y}}|p_{Y}),
\end{align*} 
which together with (\ref{eqn:ExpUpOne})
yields that for $R\geq H(X|Y)$,  
\begin{align*}
& 
{{\ExpF}}_{\tWo}^{\rm (u)}(R) 
 = D(p_{X|Y}||q_{\overline{X}|
                 \overline{Y}}|p_{Y}),
\end{align*} 
completing the proof.\hfill\IEEEQED
}
\newcommand{\PrTwoProof}{
\subsection{Proofs of Properties \ref{pr:prTwoE} and \ref{pr:prTwoEb} part d)}
\label{sub:PrTwoProof}

In this appendix we prove Properties \ref{pr:prTwoE}
and \ref{pr:prTwoEb} part d). The following lemma 
is necessary for the proof.
\begin{lm}\label{lm:LemAdddP}
Let ${\cal A}$ be a finite set and let 
$ {\cal P}({\cal A})$ be a set of all probability distributions 
on ${\cal A}$. We assume that 
For $p_i \in {\cal P}({\cal A}),i=1,2,3,4$, we have
$$
\sum_{a \in {\cal A}}|p_1(a)-p_2(a)|
\left|\log \frac{p_3(a)}{p_4(a)}\right|
\leq d_{\rm V}(p_1,p_2)\log 
\max \left( p_{3,\min}^{-1}, p_{4,\min}^{-1}\right). 
$$
\end{lm}

{\it Proof Property \ref{pr:prTwoE} part d):} 
We fix any  
${p}=p_{UVXY}
\in {\cal P}({\cal U}\times
             {\cal V}\times
             {\cal X}\times
             {\cal Y})$,
$\hat{q}=\hat{q}_{\overline{U}\,   
          \overline{V}\,   
          \overline{X}\,   
          \overline{Y}}
\in {\cal P}({\cal U}\times
             {\cal V}\times
             {\cal X}\times
             {\cal Y})$
and 
${q}=   {q}_{\overline{U}\,   
             \overline{V}\,   
             \overline{X}\,   
             \overline{Y}}
\in {\cal P}(\overline{\cal U}\times
             \overline{\cal V}\times
             {\cal X}\times
             {\cal Y})$
such that 
\begin{align}
(p,\hat{q})&
   \in {\cal F}(R| p_{XY},q_{\overline{X}
                           \,\overline{Y}}), 
  (p,q)
\in {\cal F}^{\rm (out)}(R| p_{XY}, q_{\overline{X}\,\overline{Y}}).
\label{eqn:SxxxLL}
\end{align}
We assume that $R\in [0,\delta]$. Then we have 
\begin{align}
\delta \geq R& \geq I(X;UV|Y)
=I(X;UV)-I(Y;UV)\geq 0.
\end{align}
Then by Lemma \ref{lm:LemAG}, we have
\begin{align} 
0 \leq I(Y;UV)\leq I(X;UV) \leq \frac{\delta}{1-c_{XY}}.
\label{eqn:UpIuvy}
\end{align}
Then by Lemma \ref{lm:LemAdPzbb}, 
we have that
\begin{align}
& d_{\rm V}(p_{UVX},(p_{UV},p_{X}))
 ={\rm E}_{p_{UV}}\left[d_{\rm V}(p_{X},p_{X|UV})\right]
 \leq \sqrt{\frac{2\delta}{1-c_{XY}}},
 \label{eqn:pxBound}\\
& d_{\rm V}(p_{UVY},(p_{UV},p_{Y}))
 ={\rm E}_{p_{UV}}\left[d_{\rm V}(p_{Y},p_{Y|UV})\right]
 \leq \sqrt{\frac{2\delta}{1-c_{XY}}}.
 \label{eqn:pyBound}
 \end{align}
On $d_{\rm V}(
(\hat{q}_{\overline{U}\, 
          \overline{V}},
 \hat{q}_{\overline{Y}}),
 \hat{q}_{\overline{U}\, 
          \overline{V}\,
          \overline{Y}})$, 
we have the following chain of inequalities: 
\begin{align}
& d_{\rm V}(
(\hat{q}_{\overline{U}\, 
          \overline{V}},
 \hat{q}_{\overline{Y}}),
 \hat{q}_{\overline{U}\, 
          \overline{V}\,
          \overline{Y}})
={\rm E}_{p_{UV}}
\left[ d_{\rm V}(\hat{q}_{\overline{Y}},
                 \hat{q}_{\overline{Y}|
                          \overline{U}\,
                          \overline{V}})\right]
\notag\\
&= \sum_{(u,v)}p_{UV}(u,v)\sum_{y}
\left|
\sum_{x}\left(\hat{q}_{\overline{X}}(x)
             -\hat{q}_{\overline{X}|
                       \overline{U}\,
                       \overline{V}}(x|u,v)
        \right)\hat{q}_{\overline{Y}|
                        \overline{X}}(y|x)
\right|
\notag\\
&\leq \sum_{(u,v)}p_{UV}(u,v)
\sum_{y}\hat{q}_{\overline{Y}|
                 \overline{Y}}(y|x)
\sum_{x}\left|\hat{q}_{\overline{X}}(x)
             -\hat{q}_{\overline{X}|
                       \overline{U}\,
                       \overline{V}}(x|u,v)
       \right|
\notag\\
&={\rm E}_{p_{UV}}\left[
d_{\rm V}(\hat{q}_{\overline{X}},
          \hat{q}_{\overline{X}|
                   \overline{U}\,
                   \overline{V}})\right]
={\rm E}_{p_{UV}}\left[d_{\rm V}(p_{X},p_{X|UV})\right]
\leq \sqrt{\frac{ 2\delta}{1-c_{XY}}}.
\label{eqn:hatqyBound}
\end{align}
On $d_{\rm V}(p_{UVY},
\hat{q}_{\overline{U}\, 
         \overline{V}\,
         \overline{Y}})$,
we have the following chain of inequalities: 
\begin{align}
& d_{\rm V}(p_{UVY},
 \hat{q}_{\overline{U}\, 
          \overline{V}\,
          \overline{Y}})
\leq d_{\rm V}(p_{UVY},(p_{UV},p_{Y}))
+ d_{\rm V}((p_{UV},p_{Y}), 
            \hat{q}_{\overline{U}\, 
                     \overline{V}\,
                     \overline{Y}})
\notag\\
&=d_{\rm V}(p_{UVY},(p_{UV},p_{Y}))
+ d_{\rm V}((\hat{q}_{\overline{U}\, 
                      \overline{V}},
             \hat{q}_{\overline{Y}}),
             \hat{q}_{\overline{U}\, 
                      \overline{V}\,
                      \overline{Y}})
\MLeq{a} 2\sqrt{ \frac{{2}\delta }{1-c_{XY}}}
    =\sqrt{\frac{8\delta }{1-c_{XY}}}.
\label{eqn:phatqyBound}
\end{align}
Step (a) follows from (\ref{eqn:pyBound}) 
and (\ref{eqn:hatqyBound}).
Fix $(u,v)\in {\cal U}\times {\cal V}$ arbitrary. 
We evaluate the following two quantities:
$$
\min_{y \in {\cal Y}}  \hat{q}_{\overline{Y}|
                             \overline{U}\,    
                             \overline{V}}(y|u,v),
\:
\min_{y \in {\cal Y}}  {q}_{\overline{Y}|
                            \overline{U}\,    
                            \overline{V}}(y|u,v).
$$
We observe the following equalities:
\begin{align}
&\hat{q}_{\overline{Y}|
          \overline{U}\,    
          \overline{V}}(y|u,v)
=\sum_{x \in {\cal X}}
       q_{\overline{Y}|
          \overline{X}}(y|x)
     {p}_{\overline{X}|
          \overline{U}\,    
          \overline{V}}(x|u,v),
\label{eqn:AfGsGxxbb}
\\
&    {q}_{\overline{Y}|
          \overline{U}\,    
          \overline{V}}(y|u,v)
=\sum_{x \in {\cal X}}
       q_{\overline{Y}|
          \overline{X}}(y|x)
     {q}_{\overline{X}|
          \overline{U}\,    
          \overline{V}}(x|u,v).
\label{eqn:AfGsGxxaa}
\end{align}
From (\ref{eqn:AfGsGxxbb}) and 
     (\ref{eqn:AfGsGxxaa}),
we have that under the condition C2,
\begin{align*}
&\hat{q}_{\overline{Y}|
          \overline{U}\,    
          \overline{V}}(y|u,v)
\geq q_{\overline{Y}|\overline{X},\min}
\sum_{x \in {\cal X}}
     {p}_{\overline{X}|
          \overline{U}\,    
          \overline{V}}(x|u,v)=q_{\overline{Y}|\overline{X},\min},
\\
&    {q}_{\overline{Y}|
          \overline{U}\,    
          \overline{V}}(y|u,v)
\geq q_{\overline{Y}|\overline{X},\min}
\sum_{x \in {\cal X}}
     {p}_{\overline{X}|
          \overline{U}\,    
          \overline{V}}(x|u,v)=q_{\overline{Y}|\overline{X},\min}.
\end{align*}
Hence we have that 
$\forall (u,v)\in {\cal U}\times {\cal Y}$, 
\begin{align}
& \min 
\left\{
\min_{y \in{\cal Y}}\hat{q}_{\overline{Y}|
                              \overline{U}\,    
                              \overline{V}}(y|u,v),
  \min_{y\in {\cal Y}}{q}_{\overline{Y}|
                           \overline{U}\,    
                           \overline{V}}(y|u,v)
\right\}
\geq q_{\overline{Y}|\overline{X},\min}.
\label{eqn:AfGsGxx}
\end{align}
We first prove (\ref{eqn:BoundOne}). On upper bound of 
$D(p_{\overline{X}\,\overline{Y}|
      \overline{U}\,\overline{V}}||
   \hat{q}_{\overline{X}\,\overline{Y}|
             \overline{U}\,\overline{V}}|
          p_{\overline{U}\,\overline{V}})$,
we have the following chain of inequalities:
\begin{align}
& D(p_{Y|UV}||
    \hat{q}_{\overline{Y}|
             \overline{U}\,
             \overline{V}}|p_{UV})
=I(Y;UV) 
+{\rm E}_{p_{UVY}}
    \left[\log \frac{ {p}_{Y}(Y)}
                    {\hat{q}_{\overline{Y}|
                              \overline{U}\,   
                              \overline{V}}(Y|UV)}
  \right]
\notag\\
&\MEq{a}I(Y;UV)-I(\overline{Y};
                  \overline{U}\,
                  \overline{V})
+{\rm E}_{p_{UVY}}
  \left[\log \frac{ q_{ \overline{Y}}(Y)}
              {\hat{q}_{\overline{Y}|
                        \overline{U}\,   
                        \overline{V}}(Y|UV)}
          \right]
  -{\rm E}_{\hat{q}_{\overline{U}\,
                     \overline{V}\,
                     \overline{Y}}}
  \left[\log \frac{    {q}_{\overline{Y}}(Y)}
                  {\hat{q}_{\overline{Y}|
                            \overline{U}\,   
                            \overline{V}}(Y|UV)}
  \right]
\notag\\
&\MLeq{b} \frac{\delta}
{1-\irOlg{c_{XY}}} +
 \sum_{(u,v)}p_{UV}(u,v)\sum_{y}
 \left|p_{Y|UV}(y|u,v)-\hat{q}_{\overline{Y}|
                                \overline{U}\,
                                \overline{V}}(y|u,v)
\right|
\left| \log \frac{
       {q}_{\overline{Y}}(y)}
  {\hat{q}_{\overline{Y}|
            \overline{U}\,
            \overline{V}}(y|u,v)}
\right|
\notag\\
&\MLeq{c} \frac{\delta}
{1-\irOlg{c_{XY}}}
+\sqrt{\frac{8\delta}
{1-\irOlg{c_{XY}}}}
\log \max \left(
\irBr{q_{\overline{Y},\min}^{-1}},
\irBr{q_{\overline{Y}|\overline{X},\min}^{-1}}
\right).
\label{eqn:saSDFqqq}
\end{align}
Step (a) follows from 
$p_{Y}=\hat{q}_{\overline{Y}}={q}_{\overline{Y}}$.
Step (b) follows from (\ref{eqn:UpIuvy}).
Step (c) follows from Lemma \ref{lm:LemAdddP}, 
(\ref{eqn:phatqyBound}),
and (\ref{eqn:AfGsGxx}).
We next prove (\ref{eqn:BoundTwo}). 
We observe the following: 
\begin{align}
& \left|
{\rm E}_{p_{UVY}}
    \left[\log \frac{
\hat{q}_{\overline{Y}|
         \overline{U}\,    
         \overline{V}}(Y|UV)}
  { {q}_{\overline{Y}|
         \overline{U}\,   
         \overline{V}}(Y|UV) }
         \right]
-D(\hat{q}_{\overline{Y}|
            \overline{U}\,
            \overline{V}}||
       {q}_{\overline{Y}|
            \overline{U}\,
            \overline{V}}|
            {p}_{UV})
\right|
\notag\\
&\leq \sum_{(u,v)}p_{UV}\sum_{y}
\left|p_{Y|UV}(y|u,v)-\hat{q}_{\overline{Y}|
                               \overline{U}
                               \overline{V}}(y|u,v)
\right|
\left| \log \frac{
   \hat{q}_{\overline{Y}|
            \overline{U}\,
            \overline{V}}(y|u,v)}
      {{q}_{\overline{Y}|
            \overline{U}\,
            \overline{V}}(y|u,v)}
\right|
\MLeq{a} \sqrt{\frac{8\delta}
{1-\irOlg{c_{XY}}}}
\log q_{\overline{Y}|\overline{X},\min}^{-1}.
\label{eqn:SDFqqq}
\end{align}
Step (a) follows from Lemma \ref{lm:LemAdddP}, 
(\ref{eqn:phatqyBound}), and 
(\ref{eqn:AfGsGxx}).
We set 
$$
{\sMn}_{4}(\delta) \defeq \sqrt{\frac{8\delta}
{1-\irOlg{c_{XY}}}}
\log q_{\overline{Y}|\overline{X},\min}^{-1}.
$$
Note that
\begin{align}
& D(\hat{q}_{\overline{X}\,\overline{Y}|
             \overline{U}\,\overline{V}}||
        {q}_{\overline{X}\,\overline{Y}|
             \overline{U}\,\overline{V}}|
    \hat{q}_{\overline{U}\,\overline{V}})
\MEq{a}
D(p_{X|UV},q_{\overline{Y}|\overline{X}}||
     {q}_{\overline{X}|\overline{U}\,\overline{V}},
       q_{\overline{Y}|\overline{X}}|
                    p_{UV})
\notag\\
&=D(p_{X|UV}||
        {q}_{\overline{X}|
             \overline{U}\,\overline{V}}|p_{UV}).
\label{eqn:Sddiiip}
\end{align}
Step (a) follows from (\ref{eqn:SxxxLL}). 
Then we have the following chain of inequalities:
\begin{align}
& D(p_{Y|UV}||
        {q}_{\overline{Y}|
             \overline{U}\,\overline{V}}|p_{UV})
=D(p_{Y|UV}||\hat{q}_{\overline{Y}|
                       \overline{U}\,   
                       \overline{V}}|p_{UV})
+{\rm E}_{p_{UVY}}
    \left[\log \frac{
\hat{q}_{\overline{Y}|
         \overline{U}\,    
         \overline{V}}(Y|UV)}
  { {q}_{\overline{Y}|
         \overline{U}\,   
         \overline{V}}(Y|UV) }
         \right]
\notag\\
&\MLeq{a} D(p_{Y|UV}||\hat{q}_{\overline{Y}|
                       \overline{U}\,   
                       \overline{V}}|p_{UV})
+D(\hat{q}_{\overline{Y}|
            \overline{U}\,    
            \overline{V}}||
       {q}_{\overline{Y}|
            \overline{U}\,   
            \overline{V}}|p_{UV})+{\sMn}_{4}(\delta)
\notag\\
&=D(p_{Y|UV}||\hat{q}_{\overline{Y}|
                       \overline{U}\,   
                       \overline{V}}|p_{UV})
+D(\hat{q}_{\overline{X}\,
            \overline{Y}|
            \overline{U}\,
            \overline{V}}||
       {q}_{\overline{X}\,
            \overline{Y}|
            \overline{U}\,
            \overline{V}}|
            {p}_{UV})
-D(\hat{q}_{\overline{X}|
            \overline{Y}\,
            \overline{U}\,
            \overline{V}}||
       {q}_{\overline{X}|
            \overline{Y}\,
            \overline{U}\,
            \overline{V}}|
    \hat{q}_{\overline{Y}\,
             \overline{U}\,
             \overline{V}})
     +{\sMn}_{4}(\delta)
\notag\\
&\MEq{b}D(p_{Y|UV}|
|\hat{q}_{\overline{Y}|
          \overline{U}\,   
          \overline{V}}|p_{UV})
+D(    {p}_{{X}|
            {U}{V}}||
       {q}_{\overline{X}|
            \overline{U}\,
            \overline{V}}|p_{UV})
-D(\hat{q}_{\overline{X}|
            \overline{Y}\,
            \overline{U}\,
            \overline{V}}||
       {q}_{\overline{X}|
            \overline{Y}\,   
            \overline{U}\,
            \overline{V}}|
    \hat{q}_{\overline{Y}\,   
             \overline{U}\,
             \overline{V}})
  +{\sMn}_{4}(\delta)
\notag\\
&\leq D(p_{Y|UV}||\hat{q}_{\overline{Y}|
                           \overline{U}\,   
                           \overline{V}}|p_{UV})
+D(    {p}_{{X}|{U}
            {V}}||
       {q}_{\overline{X}|
            \overline{U}\,
            \overline{V}}|p_{UV})+{\sMn}_{4}(\delta).
\label{eqn:SdWWW}
\end{align}
Step (a) follows from (\ref{eqn:SDFqqq}).
Step (b) follows from (\ref{eqn:Sddiiip}).
From (\ref{eqn:SdWWW}), we have
\begin{align}
& D(p_{Y|UV}||
        {q}_{\overline{Y}|\overline{U}\,   
                          \overline{V}}|p_{UV})
- D(p_{X|UV}||
        {q}_{\overline{X}|\overline{U}\,
                          \overline{V}}|p_{UV})
\leq D(p_{Y|UV}||\hat{q}_{\overline{Y}|
                           \overline{U}\,   
                           \overline{V}}|p_{UV})+{\sMn}_{4}(\delta). 
\label{eqn:SdWWWzz}
\end{align}
Note that (\ref{eqn:SdWWWzz}) holds for every 
$(p,q)\in {\cal F}^{(\rm out)}
(R|p_{XY},q_{\overline{X}\,
            \overline{Y}})$.
Hence we have 
\begin{align*}
& {{\ExpF}}_{\tWo}^{(\rm u)}(R) = 
 \max_{(p,q)
 \in {\cal F}^{(\rm out)}(R|p_{XY},q_{\overline{X}\,
                         \overline{Y}})}
\Bigl[     D(p_{Y|UV}||
      {q}_{\overline{Y}|
           \overline{U}\,   
           \overline{V}}|p_{UV})
          -D(p_{X|UV}||
      {q}_{\overline{X}|
           \overline{U}\,
           \overline{V}}|p_{UV})
\Bigr]
\\
& \leq  \max_{(p,\hat{q}) 
              \in {\cal F} (R|p_{XY},q_{\overline{X}\,
                                        \overline{Y}})}
 D(p_{Y|UV}||\hat{q}_{\overline{Y}|
                      \overline{U}\,   
                      \overline{V}}|p_{UV})+{\sMn}_{4}(\delta)
={{\ExpF}}_{\tWo}(R)+{\sMn}_{4}(\delta), 
\end{align*}
completing the proof.
\hfill \IEEEQED
}
Our main result is the following. 
\begin{Th}
\label{th:MainTh}\irBl{
For any $\varepsilon \in (0,1)$, 
any $\irb{R}\geq 0 $, and 
any $\irOlg{p_{XY}}$, 
    $\irBr{q_{\overline{X}\,\overline{Y}}}$ 
    $\in {\cal P}({\cal X}\times {\cal Y})$,
$ {{\ExpF}}_{\tWo}^{\star}(\irb{R}) 
\leq {{\ExpF}}_{\tWo}^{\rm (u)}(\irb{R}).$ 
}
\end{Th}

Proof of Theorem \ref{th:MainTh} 
is given in Section \ref{subsec:proofth}.
From Corollary \ref{co:coThetaTwo} and 
\irr{Theorems \ref{th:WkConvA} 
and \ref{th:MainTh}}, we obtain 
the following:

\begin{co}\label{co:CorZero}\irBl{
For any $\varepsilon \in (0,1)$, 
any $\irb{R}\geq 0$, and any 
$\irOlg{p_{XY}}$, 
$\irr{p_{\overline{X}\,\overline{Y}}}$  
$\in {\cal P}({\cal X}\times{\cal Y})$ 
satisfying 
${\rm Supp}(\irOlg{p_{XY}})\subseteq
{\rm Supp}(\irr{p_{\overline{X}\,
                   \overline{Y}}})$,
\begin{align*}
{\ExpF}^{\ast}(\irb{R},\varepsilon) 
\leq {\ExpF}_{\oNe} + 
\frac{1}{\overline{\varepsilon}}
{{\ExpF}}_{\tWo}^{\rm (u)}(\irb{R}).
\end{align*}
Specifically, 
$
{\ExpF}^{\ast}(\irb{R}) \leq 
{\ExpF}_{\oNe}+{{\ExpF}}_{\tWo}^{\rm (u)}(\irb{R}).
$
}\end{co}

From Corollary \ref{co:coThetaTwo} and 
\irr{Theorems \ref{th:StConv} and \ref{th:MainTh}}, 
we obtain the following:

\begin{co}\label{co:CorOne}\irBl{
For any $\varepsilon \in (0,1)$, any $ \irb{R} \geq 0$, any 
$\irOlg{p_{XY}}$ $\in {\cal P}({\cal X}\times{\cal Y})$, 
and any $\irr{p_{\overline{X}\,\overline{Y}}}$  
$\in {\cal P}({\cal X}\times{\cal Y})$ 
satisfying 
$
{\rm Supp}(\irr{p_{\overline{X}\,\overline{Y}}})
={\cal X}\times {\cal Y},$
$$
{\ExpF}^{\ast}(\irb{R},\varepsilon) 
\leq {\ExpF}_{\oNe}+{{\ExpF}}_{\tWo}^{\rm (u)}(\irb{R}).
$$ 
}\end{co}

\subsection{Test against Dependence}

We next consider the case of $p_{XY}=p_X{\times}p_Y$,
which is called the test against dependence. 
Since we must ${\rm Supp}(p_X{\times}p_Y) \subseteq 
{\rm Supp}(p_{\overline{X}\,\overline{Y}})$
We must have 
${\rm Supp}(p_{\overline{X}\,\overline{Y}})=
{\cal X} \times {\cal Y}$. 
In this case we have that for any $\varepsilon \in (0,1)$, 
any $\irb{R}\geq 0$, we have the following: 
\begin{align*}
& {{\ExpFb}}_{\tWo}^{\ast}(\irb{R}) 
  ={{\ExpFb}}_{\tWo}^{\ast}(\irb{R},\varepsilon) 
  ={{\ExpFb}}_{\tWo}^{\star}(\irb{R}),
\\   
& {\ExpFb}^{\ast}(\irb{R}) 
 ={\ExpFb}^{\ast}(\irb{R},\varepsilon)
 ={\ExpFb}^{\star}(\irb{R})=
 {\ExpFb}_{\oNe}+{{\ExpFb}}_{\tWo}^{\star}(\irb{R}).
\end{align*}
Define
\begin{align*}
{\ExpFb}^{\ast}(R,\varepsilon)
\defeq &{\ExpF}^{\ast}(R,\varepsilon|p_X{\times}p_Y,     
p_{\overline{X}\,\overline{Y}}),\:
{{\ExpFb}}_{\tWo}^{\ast}(R,\varepsilon)
\defeq {\ExpF}^{\ast}(R,\varepsilon|p_X{\times}p_Y,     
q_{\overline{X}\,\overline{Y}}),
\\
{\ExpFb}^{\ast}(R)
\defeq &\lim_{\varepsilon \downarrow 0}{\ExpFb}^{\ast}(R,\varepsilon),\:
{{\ExpFb}}_{\tWo}^{\ast}(R)
\defeq \lim_{\varepsilon \downarrow 0}{{\ExpFb}}_{\tWo}^{\ast}
(R,\varepsilon).
\end{align*}
Define 
\begin{align*}
& {\cal Q} (\irOlg{p_{X}}\times \irOlg{p_{Y}}, 
                    \irBr{q}_{
                    \irBr{\overline{X}}\,
                    \irBr{\overline{Y}}})
\defeq 
\{(\irOlg{p}, 
   \irBr{\hat{q}}): 
\pa \irOlg{\cal U} \pa \leq \pa {\cal X} \pa+1,
\\
& \qquad\irOlg{p}=(\irOlg{p_U},\irOlg{ p_{X|U}},
            \irOlg{p_{Y}}),
\irBr{\hat{q}}=(\irOlg{p_U},\irOlg{p_{X|U}},
     \irBr{ q_{\overline{Y}|\overline{X}} })\},
\\
&{\cal Q}^{(\rm out)} (\irOlg{p_{X}}\times \irOlg{p_{Y}},
                    \irBr{q}_{
                    \irBr{\overline{X}}\,
                    \irBr{\overline{Y}}})
\defeq 
\{(\irOlg{p}, 
   \irBr{q}): 
  \pa \irOlg{\cal U} \pa \leq \pa {\cal X} \pa+2,
 {\cal V}\subseteq \overline{\cal V}, 
\pa \irOlg{\overline{\cal V} }\pa \leq 
\pa {\cal X} \pa,
\\
& \qquad\irOlg{p}=(\irOlg{p_U},
 \irOlg{p_{V|U}},\irOlg{ p_{X|U}},
                 \irOlg{p_{Y}}),
\\ 
& \qquad \irBr{q}=(\irOlg{p_{U}}, 
\irBr{q_{\overline{V}|
         \overline{U}}},
\irBr{q_{\overline{X}|
         \overline{U}\,
         \overline{V}}},
\irBr{q_{\overline{Y}|\overline{X}}}),
\irOlg{p_{X|U}}
=\irBr{q_{\overline{X}|\overline{U}}}
\}, 
\\
&{{\ExpFb}}_{\tWo}(R) =  
 {{\ExpFb}}_{\tWo}(R|p_X{\times}p_Y,
                    q_{\overline{X}\,\overline{Y}})
\\
& \defeq \max_{\scs 
(p,\hat{q}) \in {\cal Q}(\irOlg{p_{X}}\times \irOlg{p_{Y}}, 
q_{\overline{X}\,\overline{Y}}):
\atop{\scs I(U;X)\leq R}}
         D(p_{Y}||
        \hat{q}_{\overline{Y}|
             \overline{U}}|p_{U}),
\\
&{{\ExpFb}}_{\tWo}^{\rm (u)}(R) =  
{{\ExpFb}}_{\tWo}^{\rm (u)}
(R|p_X{\times}p_Y,q_{\overline{X}\,\overline{Y}})
\\
& \defeq \max_{\scs 
(p,q)\in {\cal Q}^{\rm (out)}
(\irOlg{p_{X}}\times \irOlg{p_{Y}}, 
q_{\overline{X}\,\overline{Y}}):
\atop{\scs I(U;X)\leq R}}\Bigl[
D(p_{Y}||
        {q}_{\overline{Y}|
             \overline{U}\,
             \overline{V}}|p_{UV})
-D(p_{X|U}||
        {q}_{\overline{X}|
             \overline{U}\,
             \overline{V}}|p_{UV})
\Bigr].
\end{align*}
We have the following property for 
$\ExpFb_{\tWo}(R)$ 
and ${\ExpFb}_{\tWo}^{(\rm u)}(R)$. 
\begin{pr}\label{pr:prTwoEb} $\quad$
\begin{itemize}

\item[a)] 
Let $\check{\cal Q}(p_{X}\times p_{Y}, q_{\overline{X}\,
                                          \overline{Y}})$ 
be a set obtained by deleting the condition 
on $|{\cal U}|$  
appearing in ${\cal Q}{}
(p_{X}\times p_{Y}, q_{\overline{X}\,
                       \overline{Y}})$.
Similarly, we define 
$\check{\cal Q}^{({\rm out})}
(p_{X}\times{p}_{Y}, q_{\overline{X}\,
                       \overline{Y}})$
by deleting the conditions 
on $|{\cal U}|$ and 
$|\overline{\cal V}|$ 
appearing in  
${\cal Q}^{({\rm out})}
(p_{X}\times p_{Y}, q_{\overline{X}\,
                       \overline{Y}})$.
We define the function 
$\check{\ExpFb}_{\tWo}(R)$ by replacing 
${\cal Q}
(p_{X} \times p_{Y},q_{\overline{X}\,
                       \overline{Y}})$
in the definition of ${{\ExpFb}}_{\tWo}(R)$ with 
$\check{\cal Q}
(p_{X}\times{p}_{X}, q_{\overline{X}\,
                        \overline{Y}})$.
In a similar manner we define  
$\check{{\ExpFb}}_{\tWo}^{(\rm u)}(R)$ based on 
$\check{\cal Q}^{({\rm out})}
(p_{X}\times{p}_{Y}, q_{\overline{X}\,
                       \overline{Y}})$. 
Then we have 
$\check{{\ExpFb}}_{\tWo}(R)={{\ExpFb}}_{\tWo}(R)$ and 
$\check{{\ExpFb}}_{\tWo}^{\rm (u)}(R)
                  ={{\ExpFb}}_{\tWo}^{\rm (u)}(R)$.
 \item[b)]
 ${\ExpFb}_{\tWo}(R)$ and ${\ExpFb}_{\tWo}^{\rm (u)}(R)$ 
are monotone increasing and convex upward 
functions of $R\geq 0$.           
\item[c)] For $R\geq 0$,
$$
0\leq {\tilde{\ExpF}}_{\tWo}{} (R) 
 \leq {\tilde{\ExpF}}_{\tWo}^{\rm (u)}(R) 
 \leq D(p_{Y}||q_{\overline{Y}|
                  \overline{X}}|p_{X})
= D( p_{X}\times p_{Y}||
       q_{\overline{X}\,
          \overline{Y}}). 
$$
Specifically, when $R\geq H(X)$,
$${\tilde{\ExpF}}_{\tWo}{} (R)={\tilde{\ExpF}}_{\tWo}^{\rm (u)}(R) 
 = D(p_{Y}||q_{\overline{Y}|
               \overline{X}}|p_{X})
 = D( p_{X}\times p_{Y}||
       q_{\overline{X}\,
          \overline{Y}})                     . 
$$                  
\item[d)] For $p_{XY}=p_{X}\times p_{Y}$, we 
no longer have the condition C1 but we have $c_{XY}=0$. 
For 
$q_{\overline{X}\,
              \overline{Y}}$ 
$\in {\cal P}({\cal X}\times {\cal Y})$,
we have the condition C2. Under those conditions 
we have that  
$\forall \delta \in [0,1]$ and 
$\forall \irb{R} \in [0,\delta]$, 
\begin{align}
0 \leq &{{\ExpFb}}_{\tWo}{}(\irb{R})\leq 
         \sqrt{{2\delta}}
\log \max \left(
\irBr{q_{\overline{Y},\min}^{-1}},
\irBr{q_{\overline{Y}|\overline{X},\min}^{-1}}
\right),
\label{eqn:BoundOneb}\\
  0 \leq & {{\ExpFb}}_{\tWo}^{\rm (u)}(\irb{R}) 
    \leq   {{\ExpFb}}_{\tWo}{}(\irb{R}) 
+\sqrt{{2\delta}}
\cdot \log 
 \irBr{q_{\overline{Y}|\overline{X},\min}^{-1}}.
\label{eqn:BoundTwob}
\end{align}
The above two bounds imply that 
\begin{align}
& \lim_{R \downarrow 0} 
{{\ExpFb}}_{\tWo}{}(R)
=\lim_{R \downarrow 0}{{\ExpFb}}_{\tWo}^{(u)}(R)
={{\ExpFb}}_{\tWo}{}(0)=0.
\label{eqn:ProTwoPartbb}
\end{align}
\end{itemize}
\end{pr}

Property \ref{pr:prTwoEb} 
part a) is proved by 
straightforward applications of the support 
lemma, which is found 
in Appendix C in \cite{elgamal-kim-book}.
Although the proof of this part is standard, 
an argument considering two different stochastic 
matrices $p_{V|U}$ and $q_{\overline{V}|\overline{U}}$ 
and the condition 
${\cal V} \subseteq \overline{\cal V}$ is necessary.   
Proof of Property \ref{pr:prTwoEb} part a) is 
given in Appendix \ref{sub:PrTwobProof}.
Proof of Property \ref{pr:prTwoEb} part b) is 
given in Appendix \ref{sub:PrTwoConvProof}.
Proof of Property \ref{pr:prTwoEb} part c) is  
given in Appendix \ref{sub:PrTwocProof}.
Proof of Property \ref{pr:prTwoEb} part d) is 
given in Appendix \ref{sub:PrTwoProof}.

\newcommand{\PrTwobProofB}{

We 
prove 
$\check{\tilde{\ExpF}}_{\tWo}^{({\rm u})}(R)
      ={\tilde{\ExpF}}_{\tWo}^{({\rm u})}(R)$. 
We provide several definitions necessary for the 
proof of the above equality. 
For each $u\in {\cal U}$, we define the following 
$l+2$ quantities.
\begin{align*}
&\tilde{\pi}_i^{\tA}(u)=\pi_{i}^{\tA}(u),
i=1,2,\cdots,l,\:
\tilde{\pi}_{l+1}^{\tA}(u)=\pi_{l+2}^{\tA}(u),
\\
&\tilde{\pi}_{l+2}^{\tA}(u)
=\tilde{\pi}_{l+2}^{\tA}\left(
 p_{X|U}(\cdot|u),
(q_{\overline{X}|
    \overline{U}\,
    \overline{V}}(\cdot|u,v))_{v\in {\cal V}}
\right) 
%
\\
&\defeq D(p_{Y}(\cdot)||
          q_{\overline{Y}|
             \overline{U}\,
              \overline{V}}(\cdot|u,\cdot))
     - D(p_{X|U}(\cdot|u)||
          q_{\overline{X}|
             \overline{U}\,
             \overline{V}}(\cdot|u,\cdot))
\\
&=\sum_{v \in {\cal V}}p_{V|U}(v|u)
\sum_{\scs (x,y) 
        \atop{\scs \in 
             {\cal X}\times {\cal Y}}
        }
p_{X|U}(x|u)p_{Y|X}(y|x)
\log 
\frac{{q}_{\overline{X}|
           \overline{U}\,
           \overline{V}}(x|u,v)\left[ \ds \sum_{j=0}^{l-1}
      p_{Y|X}(y|j)p_{X|U}(j|u)\right]}
     {p_{X|U}(x|u)\left[ \ds \sum_{j=0}^{l-1}
      {q}_{\overline{Y}|\overline{X}}(y|j)
      {q}_{\overline{X}|
           \overline{U}\,
           \overline{V}}(j|u,v)\right]}.
\end{align*}
Then we have the following $l+2$ equalities: 
\begin{align}
&\sum_{u \in {\cal U}}p_U(u) 
\tilde{\pi}_{i}^{\tA}(p_{X|U}(\cdot|u))
=p_{X}(i), 
i=1,2,\cdots,l-1, 
\label{eqn:ttACardboundOne}
\\
&\sum_{u \in {\cal U}}p_{U}(u)
\tilde{\pi}_{l}^{\tA}(p_{X|U}(\cdot|u))
=I(U;X),
\label{eqn:ttACardboundTwo}
\\
& \sum_{u \in {\cal U}}p_{U}(u)
\tilde{\pi}_{l+1}^{\tA}
\left(p_{X|U}(\cdot|u), 
      q_{\overline{X}|
         \overline{U}}(\cdot|u)\right)
=D(p_{X|U}||{q}_{\overline{X}|\overline{U}}| p_{U}), 
\label{eqn:ttACardboundThr}
\\
&\sum_{u \in {\cal U}}p_{U}(u)
\tilde{\pi}_{l+2}^{\tA}\left(
    p_{X|U}(\cdot|u),
   (q_{\overline{X}|
       \overline{U}\,
       \overline{V}}(\cdot|u,v))_{v\in {\cal V}}
\right) 
\notag\\
&= D(p_{Y}||{q}_{\overline{Y}
               |\overline{U}\,
               \overline{V}}|p_{UV})
-D(p_{X|U}||{q}_{\overline{X}|
                 \overline{U}\,
                 \overline{V}}|p_{UV}).
\label{eqn:ttACardboundFou}
\end{align}
Here we note that the condition 
$p_{X|U}=q_{\overline{X}|
            \overline{U}}$
appearing in ${\cal P}^{({\rm out})}(p_{XY},
q_{\overline{X}\,\overline{Y}})$ is 
equivalent to the condition 
$D(p_{X|U}||{q}_{\overline{X}|\overline{U}}| p_{U})=0$. 
This condition is reflected in the $(l+1)$-th equality  (\ref{eqn:ttACardboundThr}) in the above equalities.    
Define
\begin{align*}
\underline{\tilde{\pi}}^{\tA}(u)
\defeq & \left(
\tilde{\pi}_1^{\tA}(u),
\tilde{\pi}_2^{\tA}(u), \cdots, 
\tilde{\pi}_{l+2}^{\tA}(u)
\right), u \in {\cal U},
\\
\underline{\tilde{c}}^{\tA}
\defeq &
\Bigl( p_X(1),\cdots,p_{X}(l-1),I(U;X), 
\\
& \:D(p_{X|U}||{q}_{\overline{X}|\overline{U}}|p_U),
\\
& \left. 
  D(p_{Y}|| {q}_{\overline{Y}|
                    \overline{U}\,
                     \overline{V}}|p_{UV}) 
 -D(p_{X|U}|| {q}_{\overline{X}|
                    \overline{U}\,
                    \overline{V}}|p_{UV})                   
  \right).
\end{align*}
Then the $l+2$ equations of 
(\ref{eqn:ttACardboundOne})-(\ref{eqn:ttACardboundFou})
can be expressed as
\begin{align}
\sum_{u \in {\cal U}}p_{U}(u)
\underline{\tilde{\pi}}^{\tA}(u)=\underline{\tilde{c}}^{\tA}.
\label{eqn:ttACarB}
\end{align}
Fix any $u\in {\cal U}$. For each $v\in {\cal V}$, 
we define the following one quantity: 
\begin{align*}
&\tilde{\pi}^{\tB}(v|u)
=\tilde{\pi}^{\tB}\left(
p_{X|U}(\cdot|u),
q_{\overline{X}|
   \overline{U}\,
   \overline{V}}(\cdot|u,v)\right) 
\\
&\defeq D(p_{Y}(\cdot)||
          q_{\overline{Y}|
             \overline{U}\,
              \overline{V}}(\cdot|u,v))
     - D(p_{X|U}(\cdot|u)||
          q_{\overline{X}|
             \overline{U}\,
             \overline{V}}(\cdot|u,v))
\\
&=\sum_{\scs (x,y) 
        \atop{\scs \in 
             {\cal X}\times {\cal Y}}
        }
p_{X|U}(x|u)p_{Y|X}(y|x)
\log 
\frac{{q}_{\overline{X}|
           \overline{U}\,
           \overline{V}}(x|u,v)p_{Y}(y)}
     {p_{X|U}(x|u)\left[ \ds \sum_{j=0}^{l-1}
      {q}_{\overline{Y}|\overline{X}}(y|j)
      {q}_{\overline{X}|
           \overline{U}\,
           \overline{V}}(j|u,v)\right]}.
\end{align*}
Then for each $u\in {\cal U}$, we have the following 
one equality. 
\begin{align}
&\sum_{v \in {\cal V}}p_{V|U}(v|u)
\tilde{\pi}^{\tB}
\left(p_{X|U}(\cdot|u),
      q_{\overline{X}|
         \overline{U}\, 
         \overline{V}}(\cdot|u,v)
\right)
\notag\\
&=D(p_{Y}(\cdot)||
      q_{\overline{Y}|
         \overline{U}\,
         \overline{V}}
            (\cdot|u,\cdot))
 -D(p_{X|U}(\cdot|u,\cdot)||
      q_{\overline{X}|
         \overline{U}\,
         \overline{V}}
            (\cdot|u,\cdot)).          
\label{eqn:ttBCardboundOne}
\end{align}
Fix any $u\in {\cal U}$. For each $v\in {\cal V}$, 
we define the following $l-1$ quantities: 
\begin{align*}
\tilde{\pi}_{i}^{\tbB}(v|u)&=
\tilde{\pi}_{i}^{\tbB}
      ({q}_{\overline{X}|
            \overline{U}\,
            \overline{V}}(\cdot|u,v))
\defeq {q}_{\overline{X}|
            \overline{U}\,
            \overline{V}}(i|u,v), 
i=1,2,\cdots, l-1.
\end{align*}
Then for each $u\in {\cal U}$, we have the following 
$l-1$ equalities:
\begin{align}
&\sum_{v \in \overline{\cal V} }
  {q}_{\overline{V}|\overline{U}}(v|u)
{\pi}_{i}^{\tbB}
      ({q}_{\overline{X}|
            \overline{U}\,
            \overline{V}}(\cdot|u,v))
={q}_{\overline{X}|\overline{U}}(i|u),
i=1,2,\cdots,l-1. 
\label{eqn:ttbBCardboundOne}
\end{align}
For each $u\in {\cal U}$, define
\begin{align*}  
\underline{\tilde{\pi}}^{\tB}(v|u)
\defeq & \tilde{\pi}^{\tB}(v|u)
       = D(p_{Y}(\cdot)||
        {q}_{\overline{Y}|
             \overline{U}\,
             \overline{V}}(\cdot|u,v))   
\\             
&\quad -D(p_{X|U}(\cdot|u)||
         {q}_{\overline{X}|
              \overline{U}\,
              \overline{V}}(\cdot|u,v)), v \in {\cal V},
\\              
\underline{\tilde{c}}^{\tB}(u)
\defeq & 
  D(p_{Y}(\cdot)||
        {q}_{\overline{Y}|
              \overline{U}\,
              \overline{V}}(\cdot|u,\cdot) )  
 -D(p_{X|U}(\cdot|u)||
         {q}_{\overline{X}|
              \overline{U}\,
              \overline{V}}(\cdot|u,\cdot) ),              
\\  
\underline{\tilde{\pi}}^{\tbB}(v|u)=
&\underline{\tilde{\pi}}^{\tbB}
(q_{\overline{X}|
    \overline{U}\,
    \overline{V}}(\cdot|u,v))
\\
\defeq & \left(
 \tilde{\pi}_1^{\tbB}(v|u),\cdots,
 \tilde{\pi}_{l-1}^{\tbB}(v|u)
 \right), v \in {\cal V},
\\
\underline{\tilde{c}}^{\tbB}(u)
\defeq & \left(q_{\overline{X}|\overline{U}}(1|u),\cdots, 
         q_{\overline{X}|\overline{U}}(l-1|u)        
  \right).  
\end{align*}
Then from the equation  
(\ref{eqn:ttBCardboundOne})
and from the $l-1$ equations of (\ref{eqn:ttbBCardboundOne}),
we obtain the following two equations: 
\begin{align}
&\sum_{v \in {\cal V}}p_{V|U}(v|u)
\underline{\tilde{\pi}}^{\tB}(v|u)
=\underline{\tilde{c}}^{\tB}(u), u\in {\cal U},
\label{eqn:ttBCarB}
\\
&\sum_{v \in \overline{\cal V}}
q_{\overline{V}|
   \overline{U}}(v|u)
\underline{\tilde{\pi}}^{\tbB}(v|u)
=\underline{\tilde{c}}^{\tbB}(u), u\in {\cal U}.
\label{eqn:ttbBCarB}
\end{align}

{\it Proof of 
$\check{\tilde{\ExpF}}_{\tWo}^{({\rm u})}(R)
={\tilde{\ExpF}}_{\tWo}^{({\rm u})}(R)$:}
We first derive cardinality bounds on 
$|{\cal V}|$ and $|\overline{\cal V}|$.
We apply Support Lemma which is found in 
Appendix C in \cite{elgamal-kim-book}
to (\ref{eqn:ttBCarB}). Then 
$\exists {\cal V}^{\prime}\subseteq {\cal V}$ satisfying 
$
|{\cal V}^{\prime}| 
\leq {\rm dim}(\underline{c}^{\tB}(u))=1
$ 
such that for each $u \in {\cal U}$,
\begin{align}
\sum_{v \in {\cal V}^{\prime}}p^{\prime}_{V|U}(v|u)
\underline{\tilde{\pi}}^{\tB}(v|u)
=\underline{\tilde{c}}^{\tB}(u),
\label{eqn:ttbCarBc}
\end{align}
which implies that ${\cal V}^{\prime}$ 
consists of one element $v^{\prime}$ and that
$$
p^{\prime}_{V|U}(v^{\prime}|u)=1,\:
\underline{\tilde{\pi}}^{\tB}(v^{\prime}|u)
=\underline{\tilde{c}}^{\tB}(u).
$$
We next observe (\ref{eqn:ttbBCarB}).
We decompose the quantity in the left member of 
(\ref{eqn:ttbBCarB}) into the following two parts:  
\begin{align}
& \sum_{v \in \overline{\cal V}-\{v^{\prime}\}}
      {q}_{\overline{V}|\overline{U}}(v|u)
 \underline{{\pi}}^{\tbB}(v|u)
+{q}_{\overline{V}|\overline{U}}(v^{\prime}|u)
 \underline{{\pi}}^{\tbB}(v^{\prime}|u)
\notag\\
&=\kappa(u)\cdot 
 \sum_{v \in \overline{\cal V}-\{v^{\prime}\}}
 \tilde{q}_{\overline{V}|\overline{U}}(v|u)
 \underline{\tilde{\pi}}^{\tbB}(v|u)
\label{eqn:tCadBoundbb}
\\
&\quad +{q}_{\overline{V}|\overline{U}}(v^{\prime}|u)
 \underline{\tilde{\pi}}^{\tbB}(v^{\prime}|u)
=\underline{\tilde{c}}^{\tbB}(u).
\label{eqn:tCadBoundbbc}
\end{align}
Here we set  
\begin{align*}
&
\left.
\ba{rcl} 
\kappa(u) &\defeq & 
\ds \sum_{v \in \overline{\cal V}-\{v^{\prime}\}}
{q}_{\overline{V}|\overline{U}}(v|u),
\vspace{1mm}\\
\tilde{q}_{\overline{V}|\overline{U}}(v|u) &\defeq  &
[\kappa(u)]^{-1} {q}_{\overline{V}|\overline{U}}(v|u), 
v \in \overline{\cal V}
-\{v^{\prime}\}. 
\ea
\right\}
\end{align*} 
By definition we have that 
$\tilde{q}_{\overline{V}|\overline{U}}(v|u)$ 
becomes a probability distribution
on $\overline{\cal V}-\{v^{\prime}\}$. Applying 
Support Lemma to (\ref{eqn:tCadBoundbb}), 
$\exists \overline{\cal V}^{\prime} \subseteq 
 \overline{\cal V}
         -\{v^{\prime}\}$ satisfying 
$
|\overline{\cal V}^{\prime}| 
\leq {\rm dim}(\underline{c}^{\tbB}(u))=l-1 
$ 
such that for $u\in {\cal U}$,
\begin{align}
&\sum_{v \in \overline{\cal V}
                     -\{v^{\prime}\}}
 \tilde{q}_{\overline{V}|\overline{U} }(v|u)
 \underline{{\tilde{\pi}} }^{\tbB}(v|u)
=\sum_{ v  \in  \overline{\cal V}^{\prime} }
\tilde{q}^{\prime}_{\overline{V}|\overline{U}}(v|u)
\underline{\tilde{\pi}}^{\tbB}(v|u).
\label{eqn:tCadBoundss}
\end{align}
From (\ref{eqn:tCadBoundbbc}) and (\ref{eqn:tCadBoundss}), 
we have for $u\in {\cal U}$, 
\begin{align}
&\sum_{v  \in \overline{\cal V}^{\prime}  }
\kappa(u) \tilde{q}^{\prime}_{\overline{V}|\overline{U}}(v|u)
\underline{\tilde{\pi}}^{\tbB}(v|u)
\notag\\
&\quad 
 +{q}_{\overline{V}|\overline{U}}(v^{\prime}|u)
 \underline{\tilde{\pi}}^{\tbB}(v^{\prime}|u)
=\underline{\tilde{c}}^{\tbB}(u).
\label{eqn:tCadBoundzzc}
\end{align}
We next define a probability distribution 
$q^{\prime}_{\overline{V}|\overline{U}}(\cdot|u)$
on $\overline{\cal V}^{\prime}
         \cup \{ v^{\prime}\}$ by 
$$
q^{\prime}_{\overline{V}|\overline{U}}(v|u)=
\left\{
\ba{rl}
\kappa(u) 
\tilde{q}^{\prime}_{\overline{V}|\overline{U}}(v|u),
& v \in \overline{\cal V}^{\prime},
\\
{q}_{\overline{V}|\overline{U}}(v^{\prime}|u),
& v =v^{\prime}.
\ea
\right.
$$
Then from (\ref{eqn:tCadBoundzzc}), we have that 
for $u\in {\cal U}$,
\beq
\sum_{v \in \overline{\cal V}^{\prime}
                \cup \{v^{\prime}\}}
q^{\prime}_{\overline{V}|\overline{U}}(v|u)
 \underline{{\tilde{\pi}}}^{\tbB}(v|u)
=\underline{\tilde{c}}^{\tbB}(u).
\label{eqn:tCadBoundzzcd}
\eeq
In (\ref{eqn:tCadBoundzzcd}), we have 
for $u\in {\cal U}$,
\begin{align*}
& |\overline{\cal V}^{\prime} \cup \{v^{\prime}\}|
=|\overline{\cal V}^{\prime}| +1
\leq 
{\rm dim}(\underline{\tilde{c}}^{\tbB}(u))+1
=l-1+1=l.
\end{align*}
We finally derive a cardinality bound on 
$|{\cal U}|$.
We apply Support Lemma to (\ref{eqn:ttACarB}). Then 
$\exists {\cal U}^{\prime}$ satisfying 
$
|{\cal U}^{\prime}| \leq {\rm dim}(\underline{c}^{\tA})=l+2
$ 
such that 
\begin{align}
\sum_{u \in {\cal U}^{\prime}}p^{\prime}_{U}(u)
\underline{\tilde{\pi}}^{\tA}(u)=\underline{\tilde{c}}^{\tA}.
\label{eqn:ttACarBa}
\end{align}
Thus we have 
$\check{\tilde{\ExpF}}_{\tWo}^{({\rm u})}(R)
 ={\tilde{\ExpF}}_{\tWo}^{({\rm u})}(R)$.
\hfill 
\hfill\IEEEQED
}

\newcommand{\PrTwoProofB}{

{\it Proof Property \ref{pr:prTwoEb} part d):} 
We fix any  
${p}=p_{UVXY}
\in {\cal P}({\cal U}\times
             {\cal V}\times
             {\cal X}\times
             {\cal Y})$,
$\hat{q}=\hat{q}_{\overline{U}\,   
          \overline{V}\,   
          \overline{X}\,   
          \overline{Y}}
\in {\cal P}({\cal U}\times
             {\cal V}\times
             {\cal X}\times
             {\cal Y})$
and 
${q}=   {q}_{\overline{U}\,   
             \overline{V}\,   
             \overline{X}\,   
             \overline{Y}}
\in {\cal P}(\overline{\cal U}\times
             \overline{\cal V}\times
             {\cal X}\times
             {\cal Y})$
such that 
\begin{align}
(p,\hat{q})&
   \in {\cal Q}(p_{X}\times p_{Y},
                          q_{\overline{X}
                           \,\overline{Y}}), 
  (p,q)
\in {\cal Q}^{\rm (out)}(p_{X}\times p_{X}, 
q_{\overline{X}\,\overline{Y}}).
\label{eqn:SxxxLLb}
\end{align}
We assume that $R\geq I(U;X)$ and $R\in [0,\delta]$. 
Note that when 
$p_{XY}=p_{X} \times p_{Y}$, we have $(U,V,X) \perp Y$ and 
$V \markov U \markov X$.
Then we have 
\begin{align}
\delta \geq R& \geq I(U;X)=I(UV;X).
\end{align}
Then by Lemma \ref{lm:LemAdPzbb}, 
we have that
\begin{align}
& d_{\rm V}(p_{UVX},(p_{UV},p_{X}))
 ={\rm E}_{p_{UV}}\left[d_{\rm V}(p_{X},p_{X|UV})\right]
 \leq \sqrt{2\delta}.
  \label{eqn:pxBoundB}
 \end{align}
On $d_{\rm V}(
(\hat{q}_{\overline{U}\, 
          \overline{V}},
 \hat{q}_{\overline{Y}}),
 \hat{q}_{\overline{U}\, 
          \overline{V}\,
          \overline{Y}})$, 
we have the following chain of inequalities: 
\begin{align}
& d_{\rm V}(
(\hat{q}_{\overline{U}\, 
          \overline{V}},
 \hat{q}_{\overline{Y}}),
 \hat{q}_{\overline{U}\, 
          \overline{V}\,
          \overline{Y}})
={\rm E}_{p_{UV}}
\left[ d_{\rm V}(\hat{q}_{\overline{Y}},
                 \hat{q}_{\overline{Y}|
                          \overline{U}\,
                          \overline{V}})\right]
\notag\\
&= \sum_{(u,v)}p_{UV}(u,v)\sum_{y}
\left|
\sum_{x}\left(\hat{q}_{\overline{X}}(x)
             -\hat{q}_{\overline{X}|
                       \overline{U}\,
                       \overline{V}}(x|u,v)
        \right)\hat{q}_{\overline{Y}|
                        \overline{X}}(y|x)
\right|
\notag\\
&\leq \sum_{(u,v)}p_{UV}(u,v)
\sum_{y}\hat{q}_{\overline{Y}|
                 \overline{Y}}(y|x)
\sum_{x}\left|\hat{q}_{\overline{X}}(x)
             -\hat{q}_{\overline{X}|
                       \overline{U}\,
                       \overline{V}}(x|u,v)
       \right|
\notag\\
&={\rm E}_{p_{UV}}\left[
d_{\rm V}(\hat{q}_{\overline{X}},
          \hat{q}_{\overline{X}|
                   \overline{U}\,
                   \overline{V}})\right]
={\rm E}_{p_{UV}}\left[d_{\rm V}(p_{X},p_{X|UV})\right]
\leq \sqrt{ 2\delta}.
\label{eqn:hatqyBoundB}
\end{align}
On $d_{\rm V}(p_{UVY},
\hat{q}_{\overline{U}\, 
         \overline{V}\,
         \overline{Y}})$,
we have the following chain of inequalities: 
\begin{align}
& d_{\rm V}(p_{UVY},
 \hat{q}_{\overline{U}\, 
          \overline{V}\,
          \overline{Y}})
= d_{\rm V}((p_{UV},p_{Y}), 
            \hat{q}_{\overline{U}\, 
                     \overline{V}\,
                     \overline{Y}})
=d_{\rm V}((\hat{q}_{\overline{U}\, 
                      \overline{V}},
             \hat{q}_{\overline{Y}}),
             \hat{q}_{\overline{U}\, 
                      \overline{V}\,
                      \overline{Y}})
\leq \sqrt{2\delta}.
\label{eqn:phatqyBoundB}
\end{align}
\newcommand{\OmitSDD}{
Fix $(u,v)\in {\cal U}\times {\cal V}$ arbitrary. 
We evaluate the following two quantities:
$$
\min_{y \in {\cal Y}}  \hat{q}_{\overline{Y}|
                             \overline{U}\,    
                             \overline{V}}(y|u,v),
\:
\min_{y \in {\cal Y}}  {q}_{\overline{Y}|
                            \overline{U}\,    
                            \overline{V}}(y|u,v).
$$
We observe the following equalities:
\begin{align}
&\hat{q}_{\overline{Y}|
          \overline{U}\,    
          \overline{V}}(y|u,v)
=\sum_{x \in {\cal X}}
       q_{\overline{Y}|
          \overline{X}}(y|x)
     {p}_{\overline{X}|
          \overline{U}\,    
          \overline{V}}(x|u,v),
\label{eqn:AfGsGxxbbB}
\\
&    {q}_{\overline{Y}|
          \overline{U}\,    
          \overline{V}}(y|u,v)
=\sum_{x \in {\cal X}}
       q_{\overline{Y}|
          \overline{X}}(y|x)
     {q}_{\overline{X}|
          \overline{U}\,    
          \overline{V}}(x|u,v).
\label{eqn:AfGsGxxaaB}
\end{align}
From (\ref{eqn:AfGsGxxbbB}) and 
     (\ref{eqn:AfGsGxxaaB}),
we have that under the condition C2,
\begin{align*}
&\hat{q}_{\overline{Y}|
          \overline{U}\,    
          \overline{V}}(y|u,v)
\geq q_{\overline{Y}|\overline{X},\min}
\sum_{x \in {\cal X}}
     {p}_{\overline{X}|
          \overline{U}\,    
          \overline{V}}(x|u,v)=q_{\overline{Y}|\overline{X},\min},
\\
&    {q}_{\overline{Y}|
          \overline{U}\,    
          \overline{V}}(y|u,v)
\geq q_{\overline{Y}|\overline{X},\min}
\sum_{x \in {\cal X}}
     {p}_{\overline{X}|
          \overline{U}\,    
          \overline{V}}(x|u,v)=q_{\overline{Y}|\overline{X},\min}.
\end{align*}
Hence we have that 
$\forall (u,v)\in {\cal U}\times {\cal Y}$, 
\begin{align}
& \min 
\left\{
\min_{y \in{\cal Y}}\hat{q}_{\overline{Y}|
                              \overline{U}\,    
                              \overline{V}}(y|u,v),
\min_{y\in {\cal Y}}{q}_{\overline{Y}|
                         \overline{U}\,    
                         \overline{V}}(y|u,v)
\right\}
\geq q_{\overline{Y}|\overline{X},\min}.
\label{eqn:AfGsGxxbB}
\end{align}
}
We first prove (\ref{eqn:BoundOneb}). On upper bound of 
$D(p_{\overline{X}\,\overline{Y}|
      \overline{U}\,\overline{V}}||
   \hat{q}_{\overline{X}\,\overline{Y}|
             \overline{U}\,\overline{V}}|
          p_{\overline{U}\,\overline{V}})$,
we have the following chain of inequalities:
\begin{align}
& D(p_{Y}||
    \hat{q}_{\overline{Y}|
             \overline{U}\,
             \overline{V}}|p_{UV})
= {\rm E}_{p_{UVY}}
    \left[\log \frac{    {p}_{{Y}}(Y)}
                    {\hat{q}_{\overline{Y}|
                              \overline{U}\,   
                              \overline{V}}(Y|UV)}
  \right]
\notag\\
&\MEq{a}        -I(\overline{Y};
                  \overline{U}\,
                  \overline{V})
+{\rm E}_{p_{UVY}}
  \left[\log \frac{ q_{ \overline{Y}}(Y)}
              {\hat{q}_{\overline{Y}|
                        \overline{U}\,   
                        \overline{V}}(Y|UV)}
          \right]
  -{\rm E}_{\hat{q}_{\overline{U}\,
                     \overline{V}\,
                     \overline{Y}}}
  \left[\log \frac{    {q}_{\overline{Y}}(Y)}
                  {\hat{q}_{\overline{Y}|
                            \overline{U}\,   
                            \overline{V}}(Y|UV)}
  \right]
\notag\\
&\leq 
 \sum_{(u,v)}p_{UV}(u,v)\sum_{y}
 \left|p_{Y}(y)-\hat{q}_{\overline{Y}|
                         \overline{U}\,
                         \overline{V}}(y|u,v)
\right|
\left| \log \frac{
       {q}_{\overline{Y}}(y)}
  {\hat{q}_{\overline{Y}|
            \overline{U}\,
            \overline{V}}(y|u,v)}
\right|
\MLeq{b} \sqrt{2\delta}
\log \max \left(
\irBr{q_{\overline{Y},\min}^{-1}},
\irBr{q_{\overline{Y}|\overline{X},\min}^{-1}}
\right).
\label{eqn:saSDFqqqB}
\end{align}
Step (a) follows from 
$p_Y=\hat{q}_{\overline{Y}}={q}_{\overline{Y}}$.
Step (b) follows from Lemma \ref{lm:LemAdddP}, 
(\ref{eqn:AfGsGxx}), and 
(\ref{eqn:phatqyBoundB}).
We next prove (\ref{eqn:BoundTwob}). 
We observe the following:
\begin{align}
& \left|
{\rm E}_{p_{UVY}}
    \left[\log \frac{
\hat{q}_{\overline{Y}|
         \overline{U}\,    
         \overline{V}}(Y|UV)}
  { {q}_{\overline{Y}|
         \overline{U}\,   
         \overline{V}}(Y|UV) }
         \right]
-D(\hat{q}_{\overline{Y}|
            \overline{U}\,
            \overline{V}}||
       {q}_{\overline{Y}|
            \overline{U}\,
            \overline{V}}|
            {p}_{UV})
\right|
\notag\\
&\leq \sum_{(u,v)}p_{UV}\sum_{y}
\left|p_{Y}(y)-\hat{q}_{\overline{Y}|
                               \overline{U}
                               \overline{V}}(y|u,v)
\right|
\left| \log \frac{
   \hat{q}_{\overline{Y}|
            \overline{U}\,
            \overline{V}}(y|u,v)}
      {{q}_{\overline{Y}|
            \overline{U}\,
            \overline{V}}(y|u,v)}
\right|
\MLeq{a} \sqrt{\delta}
 \log q_{\overline{Y}|\overline{X},\min}^{-1}.
\label{eqn:SDFqqqB}
\end{align}
Step (a) follows from Lemma \ref{lm:LemAdddP}, 
(\ref{eqn:AfGsGxx}), and 
(\ref{eqn:phatqyBoundB}).
We set 
$
{\sMn}_{5}(\delta) \defeq \sqrt{2\delta}
\log q_{\overline{Y}|\overline{X},\min}^{-1}.
$
Note that
\begin{align}
& D(\hat{q}_{\overline{X}\,\overline{Y}|
             \overline{U}\,\overline{V}}||
        {q}_{\overline{X}\,\overline{Y}|
             \overline{U}\,\overline{V}}|
    \hat{q}_{\overline{U}\,\overline{V}})
\MEq{a}
D(p_{X|U},q_{\overline{Y}|\overline{X}}||
     {q}_{\overline{X}|\overline{U}\,\overline{V}},
       q_{\overline{Y}|\overline{X}}|
                    p_{UV})
=D(p_{X|U}||
        {q}_{\overline{X}|
             \overline{U}\,\overline{V}}|p_{UV}).
\label{eqn:SddiiipB}
\end{align}
Step (a) follows from (\ref{eqn:SxxxLLb}). 
Then we have the following chain of inequalities:
\begin{align}
& D(p_{Y}||
        {q}_{\overline{Y}|
             \overline{U}\,\overline{V}}|p_{UV})
=D(p_{Y}||\hat{q}_{\overline{Y}|
                       \overline{U}\,   
                       \overline{V}}|p_{UV})
+{\rm E}_{p_{UVY}}
    \left[\log \frac{
\hat{q}_{\overline{Y}|
         \overline{U}\,    
         \overline{V}}(Y|UV)}
  { {q}_{\overline{Y}|
         \overline{U}\,   
         \overline{V}}(Y|UV) }
         \right]
\notag\\
&\MLeq{a} D(p_{Y}||\hat{q}_{\overline{Y}|
                       \overline{U}\,   
                       \overline{V}}|p_{UV})
+D(\hat{q}_{\overline{Y}|
            \overline{U}\,    
            \overline{V}}||
       {q}_{\overline{Y}|
            \overline{U}\,   
            \overline{V}}|p_{UV})+{\sMn}_{5}(\delta)
\notag\\
&=D(p_{Y}||\hat{q}_{\overline{Y}|
                       \overline{U}\,   
                       \overline{V}}|p_{UV})
+D(\hat{q}_{\overline{X}\,
            \overline{Y}|
            \overline{U}\,
            \overline{V}}||
       {q}_{\overline{X}\,
            \overline{Y}|
            \overline{U}\,
            \overline{V}}|
            {p}_{UV})
-D(\hat{q}_{\overline{X}|
            \overline{Y}\,
            \overline{U}\,
            \overline{V}}||
       {q}_{\overline{X}|
            \overline{Y}\,
            \overline{U}\,
            \overline{V}}|
    \hat{q}_{\overline{Y}\,
             \overline{U}\,
             \overline{V}})
     +{\sMn}_{5}(\delta)
\notag\\
&\MEq{b}D(p_{Y}||\hat{q}_{\overline{Y}|
                             \overline{U}\,   
                             \overline{V}}|p_{UV})
+D(    {p}_{{X}|
            {U}}||
       {q}_{\overline{X}|
            \overline{U}\,
            \overline{V}}|p_{UV})
-D(\hat{q}_{\overline{X}|
            \overline{Y}\,
            \overline{U}\,
            \overline{V}}||
       {q}_{\overline{X}|
            \overline{Y}\,   
            \overline{U}\,
            \overline{V}}|
    \hat{q}_{\overline{Y}\,   
             \overline{U}\,
             \overline{V}})
  +{\sMn}_{5}(\delta)
\notag\\
&\leq D(p_{Y}||\hat{q}_{\overline{Y}|
                        \overline{U}\,   
                        \overline{V}}|p_{UV})
+D(    {p}_{{X}|{U}}||
       {q}_{\overline{X}|
            \overline{U}\,
            \overline{V}}|p_{UV})+{\sMn}_{5}(\delta).
\label{eqn:SdWWWB}
\end{align}
Step (a) follows from (\ref{eqn:SDFqqqB}).
Step (b) follows from (\ref{eqn:SddiiipB}).
From (\ref{eqn:SdWWWB}), we have
\begin{align}
& D(p_{Y}||
        {q}_{\overline{Y}|\overline{U}\,   
                          \overline{V}}|p_{UV})
- D(p_{X|U}||
        {q}_{\overline{X}|\overline{U}\,
        \overline{V}}|p_{UV})
\leq D(p_{Y}||\hat{q}_{\overline{Y}|
                   \overline{U}\,   
                   \overline{V}}|p_{UV})+{\sMn}_{5}(\delta). 
\label{eqn:SdWWWzzB}
\end{align}
Note that (\ref{eqn:SdWWWzzB}) holds for every 
$(p,q)\in {\cal F}^{(\rm out)}
(R|p_{XY},q_{\overline{X}\,
            \overline{Y}})$.
Hence we have 
\begin{align*}
& {\tilde{\ExpF}}_{\tWo}^{(\rm u)}(R) = 
\max_{\scs 
(p,q)\in {\cal Q}^{\rm (out)}
(\irOlg{p_{X}}\times \irOlg{p_{Y}}, 
q_{\overline{X}\,\overline{Y}}):
\atop{\scs I(U;X)\leq R}}
\Bigl[     D(p_{Y}||
      {q}_{\overline{Y}|
           \overline{U}\,   
           \overline{V}}|p_{UV})
          -D(p_{X|U}||
      {q}_{\overline{X}|
           \overline{U}\,
           \overline{V}}|p_{UV})
\Bigr]
\\
& \leq  
\max_{\scs 
(p,\hat{q})\in {\cal Q}
(\irOlg{p_{X}}\times \irOlg{p_{Y}}, 
q_{\overline{X}\,\overline{Y}}):
\atop{\scs I(U;X)\leq R}}
D(p_{Y}||\hat{q}_{\overline{Y}|
                      \overline{U}\,   
                      \overline{V}}|p_{UV})+{\sMn}_{5}(\delta)
={\tilde{\ExpF}}_{\tWo}(R)+{\sMn}_{5}(\delta), 
\end{align*}
completing the proof.
\hfill \IEEEQED
}

Let 
$
{{\ExpFb}}_{\tWo}^{\star}(R)
\defeq {{\ExpF}}^{\star}
(R|p_X{\times}p_Y,q_{\overline{X}\,\overline{Y}}).
$
Our main result is the following. 
\begin{Th}
\label{th:MainThTwo}\irBl{
For any $\irb{R}\geq 0 $, 
and any 
$(p_{X}\times p_{Y}, p_{\overline{X}\,\overline{Y}})$  
$\in {\cal P}^2({\cal X}\times{\cal Y})$ 
satisfying 
${\rm Supp}(\irr{p_{\overline{X}\,\overline{Y}}})
={\cal X} \times {\cal Y}$,
$$ {{\ExpFb}}_{\tWo}^{\star}(\irb{R}) 
\leq {{\ExpFb}}_{\tWo}^{\rm (u)}(\irb{R}).$$.
}\end{Th}

Proof of this theorem is given in the next section. 
Theorem \ref{th:MainThTwo} together with 
Corollary \ref{co:coWkConv} and 
yields the following:
\begin{co}\label{co:CorTwo}\irBl{
For any $\varepsilon \in (0,1)$, 
any $\irb{R}\geq 0$ and any 
\begin{align*}
& {{\ExpFb}}_{\tWo}^{\ast}(\irb{R}) 
  ={{\ExpFb}}_{\tWo}^{\ast}(\irb{R},\varepsilon) 
  ={{\ExpFb}}_{\tWo}^{\star}(\irb{R})
   \leq {{\ExpFb}}_{\tWo}^{\rm (u)}(\irb{R}),
\\   
& {\ExpFb}^{\ast}(\irb{R}) 
 ={\ExpFb}^{\ast}(\irb{R},\varepsilon)
 ={\ExpFb}^{\star}(\irb{R})=
 {\ExpFb}_{\oNe}+{{\ExpFb}}_{\tWo}^{\star}(\irb{R})
\leq {\ExpF}_{\oNe} + {{\ExpFb}}_{\tWo}^{\rm (u)}(\irb{R}).
\end{align*}}
\end{co}

\subsection{Zero Rate Data Compression Case
}

In this subsection we next consider the coding problem 
in the case of zero rate data compression. 
We assume that we have the condition (C1) and (C2). 
By \irO{Property \ref{pr:prTwoE}} part b), we have 
that under the conditions (C1) and (C2), 
$\lim_{\irb{R} \downarrow 0} 
{{\ExpF}}_{\tWo}^{\rm (u)}(\irb{R})=0$. 
Hence we have the following corollary.
\begin{co}\label{co:CorFou}\irBl{
For any $\varepsilon \in (0,1)$, any indecomposable 
$\irOlg{p_{XY}}$ $\in {\cal P}({\cal X}\times{\cal Y})$ 
and any $\irr{p_{\overline{X}\,\overline{Y}}}$  
$\in {\cal P}({\cal X}\times{\cal Y})$ 
satisfying 
$
{\rm Supp}(\irr{p_{\overline{X}\,\overline{Y}}})
={\cal X}\times {\cal Y},
$
$
{\ExpF}^{\ast}(+0,\varepsilon) 
= {\ExpF}_{\oNe}.
$
}\end{co}

The above corollary implies the converse coding theorem for 
the multiterminal zero rate hypothesis testing problem. 
We prove the converse coding theorem without using the 
blowing up lemma. Hence we give an alternative proof 
on the converse coding theorem for the multiterminal 
zero rate hypothesis testing problem. 

\section{New Results on Upper Bounds of 
$E_{\tWo}^{\star}(R)$}

\subsection{An Improved Upper Bound of 
$E_{\tWo}^{({\rm u})}(R)$}

\newcommand{\List}{
\newcommand{\ExpF}{E}          
\newcommand{\ExpFb}{\wt{E}} 
\newcommand{\oNe}{\rm I}
\newcommand{\tWo}{\rm II}
\newcommand{\sMn}{\nu}
\newcommand{\NuNG}{\upsilon_n(\gamma)}
}

Define 
\newcommand{\DelXXX}{
the subset 
${\cal P}{}(p_{XY},
         q_{\overline{X}\,
            \overline{Y}})$ 
of 
${\cal P}({\cal U}
     \times{\cal V}
     \times{\cal X}
     \times{\cal Y})$
     $\times$
${\cal P}({\cal U}
     \times{\cal V}
     \times{\cal X}
     \times{\cal Y})$     
and }
the subset      
${\cal P}^{(\rm out^{\prime})}(p_{XY},
         q_{\overline{X}\,
            \overline{Y}})$ 
of 
${\cal P} ({\cal U}
     \times{\cal V}
     \times{\cal X}
     \times{\cal Y})$ 
$\times$ ${\cal P} (
    \overline{\cal U}\times
    \overline{\cal V}\times
             {\cal X}\times
             {\cal Y})$    
     by
\begin{align*}
&{\cal P}^{(\rm out^{\prime})} (\irOlg{p_{XY}}, 
                    \irBr{q}_{
                    \irBr{\overline{X}}\,
                    \irBr{\overline{Y}}})
\defeq 
\{(\irOlg{p}, 
   \irBr{q}): 
  \pa \irOlg{\cal U} \pa \leq \pa {\cal X} \pa+4,
  {\cal V}\subseteq \overline{\cal V},
\\
& \qquad
  \pa \irOlg{\cal V} \pa \leq 
\pa {\cal X} \pa+1, 
\pa \irOlg{\overline{\cal V} }\pa \leq 
2\pa {\cal X} \pa+1,
\\
& \qquad\irOlg{p}=(
\irOlg{p_U},
\irOlg{p_{V|U}},
\irOlg{ p_{X|UV}},          
\irOlg{p_{Y|X}}), 
\\ 
& \qquad \irBr{q}=(\irOlg{p_U},
\irBr{q_{\overline{V}|
         \overline{U}}},
\irBr{q_{\overline{X}|
         \overline{U}\,
         \overline{V}}},
\irBr{q_{\overline{Y}|\overline{X}}}),
\irOlg{p_{X|U}}
=\irBr{q_{\overline{X}|\overline{U}}}
\}.
\end{align*}
By definition it is obvious that 
${\cal P}(p_{XY},
         q_{\overline{X}\,
            \overline{Y}})$
$\subseteq {\cal P}^{\rm (out^{\prime})}($ $p_{XY},
         q_{\overline{X}\,
            \overline{Y}})$.
We set 
\begin{align*}
&{\cal F}^{(\rm out^{\prime})} (R|p_{XY},
                   q_{\overline{X}\,
                      \overline{Y}})
\defeq 
 \{(p,q) \in {\cal P}^{\rm (out^{\prime})}
   (p_{XY}, {q}_{\overline{X}\,
                 \overline{Y}}): 
\\
&\qquad\quad
       R \geq I(U;X) 
         \geq \max\{ I(UV;X|Y),  
             I_q(\overline{U}\,
                 \overline{V};
                \overline{X}|
                \overline{Y})\} \}, 
\\
& {{\ExpF}}_{\tWo}^{(\rm u^{\prime})}(R) \defeq 
\max_{(p,q)
\in {\cal F}^{(\rm out^{\prime})}(R|p_{XY},
                      q_{\overline{X}\,
                         \overline{Y}})}
\Bigl[ 
D(p_{Y|UV}||
      {q}_{\overline{Y}|
           \overline{U}\,   
           \overline{V}}|p_{UV})
       -D(p_{X|UV}||
      {q}_{\overline{X}|
           \overline{U}\,
           \overline{V}}|p_{UV})
\Bigr].
\end{align*}
We have the following property for 
${{\ExpF}}_{\tWo}^{(\rm u^{\prime})}(R)$. 
\begin{pr}\label{pr:prTwoEc} $\quad$
\begin{itemize}
\item[a)] 
Let $\check{\cal P}^{({\rm out}^{\prime})}
(p_{XY}, q_{\overline{X}\,
                                 \overline{Y}})$ 
be a set obtained by deleting the conditions 
on $|{\cal U}|$ and $|{\cal V}|$ 
appearing in ${\cal P}^{({\rm out}^{\prime})}(p_{XY}$, 
             $q_{\overline{X}\,
                 \overline{Y}})$.
We define the function 
$\check{{\ExpF}}_{\tWo}^{({\rm u}^{\prime})}(R)$ 
by replacing ${\cal P}^{({\rm out})}
($$p_{XY}, q_{\overline{X}\,\overline{Y}})$
in the definition of 
${{\ExpF}}_{\tWo}^{({\rm u}^{\prime})}(R)$ with 
$\check{\cal P}^{({\rm out}^{\prime})} 
(p_{XY},q_{\overline{X}\,\overline{Y}})$.
Then we have 
$\check{{\ExpF}}_{\tWo}^{\rm (u^{\prime})}(R)
      ={{\ExpF}}_{\tWo}^{\rm (u^{\prime})}(R)$.
\item[b)]
${{\ExpF}}_{\tWo}^{\rm (u^{\prime})}(R)$ is a  
monotone increasing and convex 
upward function of $R\geq 0$.
\item[c)] For $R\geq 0$,
$$
0\leq {{\ExpF}}_{\tWo}{} (R) 
 \leq {{\ExpF}}_{\tWo}^{\rm (u^{\prime})}(R) 
  \leq {{\ExpF}}_{\tWo}^{\rm (u) }(R)
 \leq D(p_{Y|X}||q_{\overline{Y}|
                    \overline{X}}|p_{X})
              =D( p_{XY}||
       q_{\overline{X}\,
          \overline{Y}}).      
$$
Specifically, when $R\geq H(X)$,
$$
{{\ExpF}}_{\tWo}(R)=
{{\ExpF}}_{\tWo}^{\rm (u^{\prime})}(R)
={{\ExpF}}_{\tWo}^{\rm (u)}(R) 
 = D(p_{Y|X}||q_{\overline{Y}|
                 \overline{X}}|p_{X}) 
  =    D( p_{XY}||
       q_{\overline{X}\,
          \overline{Y}}).           
$$
Their exists $R_{\rm cr}\in [H(X|Y),H(X)]$ 
such that for $ R\geq R_{\rm cr}$, 
we have 
${{\ExpF}}_{\tWo}^{\rm (u^{\prime})}(R)
=    D( p_{XY}||
        q_{\overline{X}\,
           \overline{Y}}).$
\end{itemize}
\end{pr}

Property \ref{pr:prTwoEc} part a) is proved by 
straightforward applications of the support
lemma, which is found in Appendix C 
in \cite{elgamal-kim-book}. Although the proof of 
this part is standard, an argument considering 
two different stochastic matrices $p_{V|U}$ and 
$q_{\overline{V}|\overline{U}}$ and the 
condition ${\cal V} \subseteq \overline{\cal V}$
is necessary.
Proof of Property \ref{pr:prTwoEc} part a) is 
given in Appendix \ref{sub:PrTwobProof}.
Proof of Property \ref{pr:prTwoEc} part b) is 
given in Appendix \ref{sub:PrTwoConvProof}.
Proof of Property \ref{pr:prTwoEc} part c) is  
given in Appendix \ref{sub:PrTwocProof}.
\newcommand{\PrTwoProofC}{

We finally prove Property \ref{pr:prTwoEc} 
part a).
We provide several definitions necessary for 
the proof of 
$\check{{\ExpF}}_{\tWo}^{({\rm u}^{\prime})}(R)
 ={{\ExpF}}_{\tWo}^{({\rm u})}(R)$.
For each $u\in {\cal U}$, we define 
$l+4$ quantities $\pi_i^{\thA}(u), 1\leq i\leq l+4$ 
by 
\begin{align*}
\pi_i^{\thA}(u)&=\pi_i^{\tA}(u)=\pi_{i}^{\oA}(u),
i=1,2,\cdots, l+1,
\\
\pi_{l+2}^{\thA}(u)&=\pi_{l+2}^{\tA}(u)
=
D(p_{X|U}(\cdot|u)||
       q_{\overline{X}|
          \overline{U}}(\cdot|u))
\\
\pi_{l+3}^{\thA}(u)&
=\pi_{l+3}^{\tA}(u)
= D(p_{Y|UV}(\cdot|u,\cdot)||
          q_{\overline{Y}|
             \overline{U}\,
              \overline{V}}(\cdot|u,\cdot))
     - D(p_{X|UV}(\cdot|u,\cdot)||
          q_{\overline{X}|
             \overline{U}\,
             \overline{V}}(\cdot|u,\cdot)),
\\
 \pi_{l+4}^{\thA}(u)&
=\pi_{l+4}^{\thA}( (q_{
\overline{X}|\overline{U}\,
             \overline{V}}
             (\cdot|u,v))_{v \in \overline{\cal V}} ) 
\defeq I_q(\overline{U}=u,
           \overline{V};
           \overline{X}|
           \overline{Y})
\\
&=
\sum_{v\in {\cal V}}
q_{\overline{V}|\overline{U}}(v|u)
\sum_{\scs (x,y) 
        \atop{\scs \in {\cal X}\times {\cal Y}}}
q_{\overline{X}|
  \overline{U}\overline{V}}(x|u,v)
   q_{\overline{Y}|
      \overline{X}}(y|x)
\log 
\frac{q_{\overline{Y}}(y) 
      q_{\overline{X}|
         \overline{U}\,\overline{V}}(x|u,v)}
     {q_{\overline{X}}(x)
      \left[ \ds \sum_{j=0}^{l-1} 
      q_{\overline{Y}|\overline{X}}(y|j)
      q_{\overline{X}|\overline{U}\,\overline{V}}
      (j|u,v)\right]}.
\end{align*}
Then we have the following $l+4$ equalities: 
\begin{align}
& \sum_{u \in {\cal U}}p_U(u) 
\pi_{i}^{\thA}(p_{X|U}(\cdot|u))=p_{X}(i),\: 
i=1,2,\cdots,l-1, 
\label{eqn:tACardboundOnec}
\\
& \sum_{u \in {\cal U}}p_{U}(u)
\pi_{l}^{\thA}(p_{X|U}(\cdot|u))=I(U;X),
\label{eqn:tACardboundTwoc}
\\
& \sum_{u \in {\cal U}}p_{U}(u)
\pi_{l+2}^{\thA}
\left((p_{X|UV}(\cdot|u,v))_{v\in{\cal V}}\right)
=I(UV;X|Y),
\label{eqn:tACardboundThrc}
\\
&  \sum_{u \in {\cal U}}p_{U}(u)
\pi_{l+1}^{\thA}
\left(p_{X|U}(\cdot|u), 
      q_{\overline{X}|
         \overline{U}}(\cdot|u)\right)
= D(p_{X|U}||{q}_{\overline{X}|\overline{U}}| p_{U}), 
\label{eqn:tACardboundFouc}
\\
&\sum_{u \in {\cal U}}p_{U}(u)
\pi_{l+3}^{\thA}(u)
=D(p_{Y|UV}||{q}_{\overline{Y}|
\overline{U}\,\overline{V}}|p_{UV} )
-D(p_{X|UV}||{q}_{\overline{X}|
\overline{U}\,\overline{V}}|p_{UV}),
\label{eqn:tACardboundFivc}
\\
& \sum_{u \in {\cal U}}p_{{U}}(u)
\pi_{l+4}^{\thA}
\left((q_{\overline{X}|\overline{U}\overline{V}}
(\cdot|u,v))_{v\in \overline{\cal V}}\right)
=I_q(\overline{U}\,\overline{V};
     \overline{X}|\overline{Y}).
\label{eqn:tACardboundSix}
\end{align}
Here we note that the condition 
$p_{X|U}=q_{\overline{X}|
            \overline{U}}$
appearing in ${\cal P}^{({\rm out}^{\prime})}
(p_{XY},q_{\overline{X}\,\overline{Y}})$ is 
equivalent to the condition 
$D(p_{X|U}||{q}_{\overline{X}|\overline{U}}| p_{U})=0$. 
This condition is reflected in the $(l+2)$-th 
equality (\ref{eqn:tACardboundFouc}) in the above equalities. 
Define
\begin{align*}
\underline{\pi}^{\thA}(u)
\defeq & \left(
\pi_1^{\thA}(u),\cdots, 
\pi_{l+1}^{\thA}(u),
\pi_{l+2}^{\thA}(u),
\pi_{l+3}^{\thA}(u), 
\pi_{l+4}^{\thA}(u)\right), 
u \in {\cal U},
\\
\underline{c}^{\thA}
\defeq &
\Bigl( p_X(1),\cdots,p_{X}(l-1),
I(U;X),I(UV;X|Y), D(p_{X|U}|| {q}_{\overline{X}|\overline{U}}
|p_U),
\\
& \quad \left. 
  D(p_{Y|UV}|| {q}_{\overline{Y}|
                    \overline{U}\,
                     \overline{V}}|p_{UV}) 
 -D(p_{X|UV}|| {q}_{\overline{X}|
                    \overline{U}\,
                    \overline{V}}|p_{UV}), 
                    I_q(\overline{U}\,\overline{V};
       \overline{X}|\overline{Y})          
  \right).
\end{align*}
Then the $l+4$ equations of 
(\ref{eqn:tACardboundOnec})-(\ref{eqn:tACardboundSix})
can be expressed as
\begin{align}
\sum_{u \in {\cal U}}p_{U}(u)
\underline{\pi}^{\thA}(u)=\underline{c}^{\thA}.
\label{eqn:tACarBz}
\end{align}
Fix any $u\in {\cal U}$. For each $v\in {\cal V}$, 
we define the following $l+2$ quantities: 
\begin{align*}
&  {\pi}_{i}^{\thB}(v|u)={\pi}_{i}^{\tB}(v|u)
={p}_{X|UV}(i|u,v), 
i=1,2,\cdots, l-1,
\\
&\pi_{l}^{\thB}(v|u)=\pi_{l}^{\tB}(v|u)
= I((U,V)=(u,v);X|Y),
\\
&\pi_{l+1}^{\thB}(v|u)
=\pi_{l+1}^{\tB}\left(
p_{X|UV}(\cdot|u,v),
q_{\overline{X}|
   \overline{U}\,
   \overline{V}}(\cdot|u,v)\right) 
\\
&= D(p_{Y|UV}(\cdot|u,v)||
          q_{\overline{Y}|
             \overline{U}\,
              \overline{V}}(\cdot|u,v))
     - D(p_{X|UV}(\cdot|u,v)||
          q_{\overline{X}|
             \overline{U}\,
             \overline{V}}(\cdot|u,v)). 
\end{align*}
Then for each $u\in {\cal U}$, we have 
the following $l+1$ equalities: 
\begin{align}
&\sum_{v \in {\cal V}}p_{V|U}(v|u) 
\pi_{i}^{\thB}(p_{X|UV}(\cdot|u,v))
=\pi_{i}^{\thA}(u)
\notag\\
&=p_{{X}|{U}}(i|u), 
i=1,2,\cdots,l-1, 
\label{eqn:tBCardboundOnec}
\\
&\sum_{v \in {\cal V}}p_{V|U}(v|u)
\pi_{l}^{\thB}
\left((p_{X|UV}(\cdot|u,v))_{v\in{\cal V}}\right)
=\pi_{l}^{\thA}(u)
=I(U=u,V;X|Y),
\label{eqn:tBCardboundTwoc}
\\
&\sum_{v \in {\cal V}}p_{V|U}(v|u)
\pi_{l+1}^{\thB}
\left(p_{X|UV}(\cdot|u,v),
      q_{\overline{X}|
         \overline{U}\, 
         \overline{V}}(\cdot|u,v)
\right)=\pi_{l+1}^{\thA}(u)
\notag\\
&= D(p_{Y|UV}(\cdot|u,\cdot)||
      q_{\overline{Y}|
         \overline{U}\,
         \overline{V}}
            (\cdot|u,\cdot))
 -D(p_{X|UV}(\cdot|u,\cdot)||
      q_{\overline{X}|
         \overline{U}\,
         \overline{V}}
            (\cdot|u,\cdot)).          
\label{eqn:tBCardboundThrc}
\end{align}
Fix any $u\in {\cal U}$. For each 
$v\in {\cal V}$, we define the following $l$ 
quantities: 
\begin{align*}
{\pi}_{i}^{\thbB}(v|u)&=
{\pi}_{i}^{\tbB}(v|u)
=      {q}_{\overline{X}|
            \overline{U}\,
            \overline{V}}(i|u,v), 
i=1,2,\cdots, l-1,
\\
\pi_{l}^{\thbB}(v|u)&=\pi_{l}^{\thbB}
(q_{\overline{X}|
    \overline{U}\,
    \overline{V}}(\cdot|u,v)) 
= I_q((\overline{U},\overline{V})=(u,v);
       \overline{X}|\overline{Y}).
\end{align*}
Then for each $u\in {\cal U}$, we have the following 
$l-1$ equalities:
\begin{align}
&\sum_{v \in \overline{\cal V} }
  {q}_{\overline{V}|\overline{U}}(v|u)
{\pi}_{i}^{\thbB}
      ({q}_{\overline{X}|
            \overline{U}\,
            \overline{V}}(\cdot|u,v))
= {q}_{\overline{X}|\overline{U}}(i|u),         
i=1,2,\cdots,l-1, 
\label{eqn:tbBCardboundOnec}
\\
&\sum_{v \in {\cal V}}
q_{\overline{V}|\overline{U}}(v|u)
\pi_{l}^{\thbB}
\left(q_{\overline{X}|
         \overline{U}\,
         \overline{V}}(\cdot|u,v)\right)
=I_q(\overline{U}=u,
   \overline{V};
   \overline{X}|\overline{Y}).
\label{eqn:tbBCardboundTwoc}
\end{align}
For each $u\in {\cal U}$, define
\begin{align*}  
\underline{\pi}^{\thB}(v|u)
\defeq & \left(
 \pi_1^{\thB}(v|u),\cdots,
 \pi_{l-1}^{\thB}(v|u),
 \pi_{l}^{\thB}(v|u),\right.
\left. 
\pi_{l+1}^{\thB}(v|u)
  \right), v \in {\cal V},
\\
\underline{c}^{\thB}(u)
\defeq & \Bigl(p_{X|U}(1|u),\cdots, p_{X|U}(l-1|u),
    I(U=u,V;X|Y), 
\\
& \left.  
  D(p_{Y|UV}(\cdot|u,\cdot)||
        {q}_{\overline{Y}|
              \overline{U}\,
              \overline{V}}(\cdot|u,\cdot)   
 -D(p_{X|UV}(\cdot|u,\cdot)||
         {q}_{\overline{X}|
              \overline{U}\,
              \overline{V}}(\cdot|u,\cdot)
\right.             
  \Bigr),   
\\  
\underline{\pi}^{\thbB}(v|u)
\defeq & \left(
 \pi_1^{\thbB}(v|u),\cdots,
 \pi_{l-1}^{\thbB}(v|u), \pi_{l}^{\thbB}(v|u)
 \right), v \in {\cal V},
\\
\underline{c}^{\thbB}(u)
\defeq & \left(q_{\overline{X}|
                  \overline{U}}(1|u),
                  \cdots, 
         q_{\overline{X}|\overline{U}}(l-1|u),
     I_q(\overline{U}=u,
   \overline{V};
   \overline{X}|\overline{Y})      
\right).   
\end{align*}
Furthermore, from the $l+1$ equations of 
(\ref{eqn:tBCardboundOnec})-(\ref{eqn:tBCardboundThrc}) 
and from the $l$ equations of (\ref{eqn:tbBCardboundOnec}) 
and (\ref{eqn:tbBCardboundTwoc}),
we obtain the following two equations: 
\begin{align}
&\sum_{v \in {\cal V}}p_{V|U}(v|u)
\underline{{\pi}}^{\thB}(v|u)
=\underline{c}^{\thB}(u), u\in {\cal U},
\label{eqn:tBCarBz}
\\
&\sum_{v \in \overline{\cal V}}
q_{\overline{V}|
   \overline{U}}(v|u)
\underline{{\pi}}^{\thbB}(v|u)
=\underline{c}^{\thbB}(u), u\in {\cal U}.
\label{eqn:tbBCarBz}
\end{align}

{\it Proof of 
$\check{{\ExpF}}_{\tWo}^{({\rm u}^{\prime})}(R)
={{\ExpF}}_{\tWo}^{({\rm u}^{\prime})}(R)$:}
We first derive cardinality bounds on 
$|{\cal V}|$ and $|\overline{\cal V}|$ based on (\ref{eqn:tBCarBz}) and (\ref{eqn:tbBCarBz}).
We apply Support Lemma which is found in 
Appendix C in \cite{elgamal-kim-book}
to (\ref{eqn:tBCarBz}). Then 
$\exists {\cal V}^{\prime}\subseteq {\cal V}$ 
satisfying 
$
|{\cal V}^{\prime}| 
\leq {\rm dim}(\underline{c}^{\thB}(u))=l+1
$ 
such that for each $u \in {\cal U}$,
\begin{align}
\sum_{v \in {\cal V}^{\prime}}p^{\prime}_{V|U}(v|u)
\underline{\pi}^{\thB}(v|u)=\underline{c}^{\thB}(u).
\label{eqn:tbCarBz}
\end{align}
We next observe (\ref{eqn:tbBCarBz}).
We decompose the quantity in the left member of 
(\ref{eqn:tbBCarBz}) into the following two parts:  
\begin{align}
& \sum_{v \in \overline{\cal V}-{\cal V}^{\prime}}
      {q}_{\overline{V}|\overline{U}}(v|u)
 \underline{{\pi}}^{\thbB}(v|u)
+\sum_{v \in {\cal V}^{\prime}}
{q}_{\overline{V}|\overline{U}}(v|u)
 \underline{{\pi}}^{\thbB}(v|u)
\notag\\
&=\kappa(u)\cdot 
 \sum_{v \in \overline{\cal V}-{\cal V}^{\prime}}
 \tilde{q}_{\overline{V}|\overline{U}}(v|u)
 \underline{\pi}^{\thbB}(v|u)
\label{eqn:CadBoundbbz}
\\
&\quad +\sum_{v \in {\cal V}^{\prime}}
{q}_{\overline{V}|\overline{U}}(v|u)
 \underline{\pi}^{\thbB}(v|u)
=\underline{c}^{\thbB}(u).
\label{eqn:CadBoundbbcz}
\end{align}
Here we set  
\begin{align*}
&
\left.
\ba{rcl} 
\kappa(u) &\defeq & 
\ds \sum_{v \in \overline{\cal V}-{\cal V}^{\prime}}
{q}_{\overline{V}|\overline{U}}(v|u),
\vspace{1mm}\\
\tilde{q}_{\overline{V}|\overline{U}}(v|u) &\defeq  &
[\kappa(u)]^{-1} {q}_{\overline{V}|\overline{U}}
(v|u), v \in \overline{\cal V}
-{\cal V}^{\prime}. 
\ea
\right\}
\end{align*} 
By definition we have that 
$\tilde{q}_{\overline{V}|\overline{U}}(v|u)$ 
becomes a probability distribution
on $\overline{\cal V}-{\cal V}^{\prime}$. Applying 
Support Lemma to (\ref{eqn:CadBoundbbz}), 
$\exists \overline{\cal V}^{\prime} \subseteq 
 \overline{\cal V}
         -{\cal V}^{\prime}$ satisfying 
$
|\overline{\cal V}^{\prime}| 
\leq {\rm dim}(\underline{c}^{\thbB}(u))=l 
$ 
such that for $u\in {\cal U}$,
\begin{align}
&\sum_{v \in \overline{\cal V}
                     -{\cal V}^{\prime}}
 \tilde{q}_{\overline{V}|\overline{U} }(v|u)
 \underline{{\pi} }^{\thbB}(v|u)
=\sum_{ v  \in  \overline{\cal V}^{\prime} }
\tilde{q}^{\prime}_{\overline{V}|
                    \overline{U}}(v|u)
\underline{\pi}^{\thbB}(v|u).
\label{eqn:CadBoundssc}
\end{align}
From (\ref{eqn:CadBoundbbcz}) and (\ref{eqn:CadBoundssc}), we have 
for $u\in {\cal U}$, 
\begin{align}
&\sum_{v  \in \overline{\cal V}^{\prime}}
\kappa(u) 
\tilde{q}^{\prime}_{\overline{V}|
                    \overline{U}}(v|u)
\underline{\pi}^{\thbB}(v|u)
 +\sum_{v \in {\cal V}^{\prime}}
 {q}_{\overline{V}|\overline{U}}(v|u)
 \underline{\pi}^{\thbB}(v|u)
=\underline{c}^{\thbB}(v|u).
\label{eqn:CadBoundzzcc}
\end{align}
We next define a probability distribution 
$q^{\prime}_{\overline{V}|\overline{U}}(\cdot|u)$
on $\overline{\cal V}^{\prime}
         \cup{\cal V}^{\prime}$ by 
$$
q^{\prime}_{\overline{V}|\overline{U}}(v|u)=
\left\{
\ba{rl}
\kappa(u) 
\tilde{q}^{\prime}_{\overline{V}|\overline{U}}(v|u),
& v \in \overline{\cal V}^{\prime},
\\
{q}_{\overline{V}|\overline{U}}(v|u),
& v \in {\cal V}^{\prime}.
\ea
\right.
$$
Then from (\ref{eqn:CadBoundzzcc}), we have that 
for $u\in {\cal U}$,
\beq
\sum_{v \in \overline{\cal V}^{\prime}
              \cup {\cal V}^{\prime}}
q^{\prime}_{\overline{V}|\overline{U}}(v|u)
 \underline{{\pi}}^{\thbB}(v|u)
=\underline{c}^{\thbB}(u).
\label{eqn:CadBoundzzcdc}
\eeq
In (\ref{eqn:tbCarBz}), we have 
$|{\cal V}^{\prime}|\leq l+1$. Furthermore, 
in (\ref{eqn:CadBoundzzcdc}), we have that 
for $u\in {\cal U}$,
\begin{align*}
& |\overline{\cal V}^{\prime} \cup {\cal V}^{\prime}|
\leq |\overline{\cal V}^{\prime}|   
+|{\cal V}^{\prime}|
\leq  
{\rm dim}(\underline{c}^{\thB}(u))+
{\rm dim}(\underline{c}^{\thbB}(u))
=l+1+l=2l+1.
\end{align*}
We finally derive a cardinality bound on 
$|{\cal U}|$ based on (\ref{eqn:tACarBz}).
We apply Support Lemma to (\ref{eqn:tACarBz}). Then 
$\exists {\cal U}^{\prime}$ satisfying 
$
|{\cal U}^{\prime}| 
\leq {\rm dim}(\underline{c}^{\thA})=l+3
$ 
such that 
\begin{align}
\sum_{u \in {\cal U}^{\prime}}p^{\prime}_{U}(u)
\underline{\pi}^{\thA}(u)=\underline{c}^{\thA}.
\label{eqn:tACarBac}
\end{align}
Thus we have 
$\check{{\ExpF}}_{\tWo}^{({\rm u}^{\prime})}(R)
      ={{\ExpF}}_{\tWo}^{({\rm u}^{\prime})}(R)$.
\hfill 
\hfill\IEEEQED
}

Our main result is the following. 
\begin{Th}
\label{th:MainThThr}\irBl{
For any $\varepsilon \in (0,1)$, 
any $\irb{R}\geq 0 $, and 
any $\irOlg{p_{XY}}$, 
    $\irBr{q_{\overline{X}\,\overline{Y}}}$ 
    $\in {\cal P}({\cal X}\times {\cal Y})$,
$ {{\ExpF}}_{\tWo}^{\star}(\irb{R}) 
\leq {{\ExpF}}_{\tWo}^{\rm (u^{\prime})}
(\irb{R})$.}
\end{Th}


Proof of this theorem is given in 
the next section. 

\subsection{Evaluation of Upper Bounds}

We define exponent functions related to 
$\widehat{\ExpF}^{(\rm u)}(R)$.
For $p=p_{UXY}\in {\cal P}(
{\cal U}\times 
{\cal X}\times
{\cal Y})$, define a subset of 
${\cal P}(
{\cal U}\times 
{\cal X}\times
{\cal Y})$ by 
\begin{align*}
& \wt{\cal P}(p_{UXY})\defeq 
\{\wt{p}_{UXY}\in {\cal P}(
{\cal U}\times 
{\cal X}\times
{\cal Y}): 
\wt{p}_{UX}=p_{UX},\: 
       \wt{p}_{UY}= p_{UY}\}.
\end{align*}
Set 
\begin{align*}
\widehat{\cal F}^{(\rm out)} (\irOlg{p_{XY}})
\defeq & 
\{\irOlg{p_{UXY}}: \pa \irOlg{\cal U} 
\pa \leq \pa {\cal X} \pa+1,
U\markov X\markov Y, 
R \geq I(U;X|Y) \}.
\end{align*}
Define two exponent functions by
\begin{align*}
 \widehat{\ExpF}^{(\rm u)}(R) &
\defeq D(p_X||p_{\overline{X}})+
 \max_{\scs p_{UXY}         
              {\scs\in  
                   \wh{\cal F}^{(\rm out)}(R|p_{XY})
                   }
             }
\min_{\scs \wt{p}_{UXY}\in \wt{\cal P}(p_{UXY})}
D(\wt{p}_{Y|XU}||p_{
\overline{Y}|
\overline{X}})  
\\
\widehat{\ExpF}_{\tWo}^{(\rm u)}(R) &
\defeq 
 \max_{\scs p_{UXY}         
              {\scs\in  
                   \wh{\cal F}^{(\rm out)}(R|p_{XY})
                   }
             }
\min_{\scs \wt{p}_{UXY}\in \wt{\cal P}(p_{UXY})}
D(\wt{p}_{Y|XU}||q_{
\overline{Y}|
\overline{X}}).  
\end{align*}
By simple computation we have the following: 
\begin{align}
 \widehat{\ExpF}^{(\rm u)}(R) &
= \max_{\scs p_{UXY}         
              {\scs\in  
                   \wh{\cal F}^{(\rm out)}(R|p_{XY})
                   }
             }
\min_{\scs \wt{p}_{UXY}\in \wt{\cal P}(p_{UXY})}
\left[
D(\tilde{p}_{XY}||p_{\overline{X}\,\overline{Y}})
+ I_{\wt{p}}(U;X|Y) \right], 
\label{eqn:HatER}\\
 \widehat{\ExpF}_{\tWo}^{(\rm u)}(R) &
= \max_{\scs p_{UXY}         
              {\scs\in  
                   \wh{\cal F}^{(\rm out)}(R|p_{XY})
                   }
             }
\min_{\scs \wt{p}_{UXY}\in \wt{\cal P}(p_{UXY})}
\left[
D(\tilde{p}_{XY}||q_{\overline{X}\,\overline{Y}})
+ I_{\wt{p}}(U;X|Y) \right]. 
\label{eqn:HatERb}
\end{align}
We look at the two quantities of 
$D(\tilde{p}_{XY}||p_{\overline{X}\,\overline{Y}})$
and 
$D(\tilde{p}_{XY}||q_{\overline{X}\,\overline{Y}})$,
respectively, appearing in 
(\ref{eqn:HatER}) and (\ref{eqn:HatERb}).  
Since $\tilde{p}_{XY} 
\in {\cal M}(p_X,p_Y)$ and 
$
=D(q_{\overline{X}\,\overline{Y}}||
   p_{\overline{X}\,\overline{Y}}),
$
we have that the following Pythagorean theorem:
\begin{align}
 D(\tilde{p}_{XY}||p_{\overline{X}\,\overline{Y}})
 =D(\tilde{p}_{XY}|| 
  q_{\overline{X}\,\overline{Y}})
 +D(q_{\overline{X}\,\overline{Y}}|| 
    p_{\overline{X}\,\overline{Y}})
= D(\tilde{p}_{XY}|| 
  q_{\overline{X}\,\overline{Y}}) 
  +E_{\oNe}.
\label{eqn:HatERc}
\end{align}
From (\ref{eqn:HatER}), 
     (\ref{eqn:HatERb}), and (\ref{eqn:HatERc}),
we have the following:
$$
 \widehat{\ExpF}^{(\rm u)}(R)
={\ExpF}_{\oNe}+ 
\widehat{\ExpF}_{\tWo}^{(\rm u)}(R).
$$

We next define exponent functions related to 
$\ExpF_{\tWo}^{(\rm u)}(R)$ and 
$\ExpF_{\tWo}^{(\rm u^{\prime})}(R)$.
For $p=p_{UVXY}\in {\cal P}(
{\cal U}\times $ $
{\cal V}\times 
{\cal X}\times
{\cal Y})$, define a subset of 
${\cal P}(
{\cal U}\times 
{\cal V}\times 
{\cal X}\times
{\cal Y})$ by 
\begin{align*}
& \wt{\cal P}(p)\defeq 
\{\wt{p}=\wt{p}_{UVXY}\in {\cal P}(
{\cal U}\times 
{\cal V}\times 
{\cal X}\times
{\cal Y}): 
p_{UVX}=\wt{p}_{UVX},\: 
        p_{UVY}=\wt{p}_{UVY} \}.
\end{align*}
Set 
\begin{align*}
&\overline{\cal P}^{(\rm out)} (\irOlg{p_{XY}})
\defeq 
\{(\irOlg{p},q): \pa \irOlg{\cal U} 
\pa \leq \pa {\cal X} \pa+4,
\pa \irOlg{ {\cal V} }\pa \leq 
\pa {\cal X} \pa +1,
\\
& \qquad\irOlg{p}=(\irOlg{p_U},
 \irOlg{p_{V|U}},\irOlg{ p_{X|UV}},
                 \irOlg{p_{Y|X}}) \}, 
\\
& \overline{\cal F}^{(\rm out)}
(R|p_{XY})
\defeq 
 \{p \in \overline{\cal P}^{\rm (out)}(p_{XY}): 
       R \geq \max \{I(U;X), 
          I(UV;X|Y)\} \}.
\end{align*}
Let $\wh{q}=(p_{UVX},{q}_{\overline{Y}|
          \overline{X}})$.
Define two exponent functions by 
\begin{align*}
& \overline{\ExpF}_{\tWo}^{(\rm u)}(R) 
\defeq 
\max_{p
\in \overline{\cal F}^{(\rm out)}
(R|p_{XY})}
\min_{\scs \wt{p}\in \wt{\cal P}(p)}
D(\wt{p}||\wh{q}),  
\\
& \overline{{\ExpF}}_{\tWo}^{(\rm u^{\prime})}(R) 
\defeq 
\max_{(p,q)
\in {\cal F}^{(\rm out^{\prime})}
(R|p_{XY}, q_{\overline{X}\,\overline{Y}})
}\min_{{\wt{p}}\in \wt{\cal P}(p)}
D(\wt{p}||\wh{q}).
\end{align*}
By definition we have 
$\overline{{\ExpF}}_{\tWo}^{(\rm u^{\prime})}
(R) \leq 
\overline{{\ExpF}}_{\tWo}^{(\rm u)}(R).$
Then we have 
the following lemma.
\begin{lm}\label{lm:KeyUpLm}
\begin{align}
& {\ExpF}^{(\rm u)}(R)
\leq \widehat{\ExpF}^{(\rm u)}(R)
={\ExpF}_{\oNe}+ 
\widehat{\ExpF}_{\tWo}^{(\rm u)}(R),
\label{eqn:HatEUpb}\\
& {\ExpF}_{\tWo}^{(\rm u)}(R)
\leq  \overline{{\ExpF}}_{\tWo}^{(\rm u)}(R),
\quad
{\ExpF}_{\tWo}^{(\rm u^{\prime})}(R)
\leq \overline{{\ExpF}}_{\tWo}^{(\rm u^{\prime})}(R). 
\label{eqn:BarEUpb}
\end{align}
\end{lm}

Proof of this lemma is given in Appendix 
\ref{apd:SeveralEUpBs}.
\newcommand{\PrfofGoodUpb}{
We prove Lemma \ref{lm:KeyUpLm}.
We define quantities to prove this lemma.  
We observe that 
$(p_{UXY},
p_{\overline{U}\,\overline{X}\,
   \overline{Y}})\in {\cal S}
(R|p_{XY}, p_{ \overline{X}\,\overline{Y}})$ implies 
 $p_{UXY}\in \widehat{\cal F}^{(\rm out)} (R|p_{XY})$.
For each $p_{UXY}\in \widehat{\cal F}^{(\rm out)} 
(R|p_{XY})$, 
we set   
$$
{\cal S}(R,p_{UXY}|p_{XY},
p_{\overline{X}\,\overline{Y}})
\defeq \{p_{\overline{U}\,
             \overline{X}\,
             \overline{Y}}: 
(p_{UXY}, p_{\overline{U}\,
             \overline{X}\,
             \overline{Y}}) 
\in {\cal S}(R|p_{XY}, p_{\overline{X}\,
                          \overline{Y}})\}.
$$
Then we have the following:
\begin{align}
&{\cal S}(R|p_{XY}, p_{\overline{X}\,
                       \overline{Y}})
= \bigcup_{ p_{UXY}
\in \widehat{\cal F}^{(\rm out)}   (R|p_{XY})}
\{ p_{UXY} \}\times 
{\cal S} (R,p_{UXY}|p_{XY}, 
p_{\overline{X}\,\overline{Y}}).
\label{eqn:SetFoutA}
\end{align}
We observe that 
$(p,q)\in {\cal F}^{(\rm out)}(R|p_{XY},
q_{ \overline{X}\,\overline{Y}})$ implies 
 $p\in \overline{\cal F}^{(\rm out)}
 (R|p_{XY})$. 
 For each $p\in \overline{\cal F}^{(\rm out)}
(R|p_{XY})$, we set 
$$
{\cal F}^{(\rm out)}(R,p|p_{XY},
q_{\overline{X}\,\overline{Y}})
\defeq \{q: (p,q)
\in {\cal F}^{(\rm out)}(R|p_{XY},
q_{ \overline{X}\,\overline{Y}})\}.
$$
Then we have the following:
\begin{align}
&{\cal F}^{(\rm out)}(R|p_{XY},
q_{\overline{X}\,\overline{Y}})
= \bigcup_{ p
\in \overline{\cal F}^{(\rm out)}(R|p_{XY})}
\{p\}\times {\cal F}^{(\rm out)}(R,p|p_{XY},
q_{\overline{X}\,\overline{Y}}).
\label{eqn:SetFout}
\end{align}

{\it Proof of Lemma \ref{lm:KeyUpLm}:} 
We first prove (\ref{eqn:HatEUpb}) 
in Lemma \ref{lm:KeyUpLm}.
For each $(p_{UXY},
p_{\overline{U}\,
   \overline{X}\,
   \overline{Y}} )\in {\cal S} 
(R|p_{XY}, p_{\overline{X}\,\overline{Y}})$, 
we choose 
$\wt{p}_{UXY}\in \wt{\cal P}(p_{UXY})$.
Then we have the following chain of inequalities:   
\begin{align}
&D(p_{Y|U}||{p}_{\overline{Y}|
             \overline{U}}|p_{U})
 -D(p_{X|U}||
        {p}_{\overline{X} |
             \overline{U}}|p_{U})
=D(p_{UY}||{p}_{\overline{U}\,
                \overline{Y}})
 -D(p_{UX}||{p}_{\overline{U}\,
                  \overline{X}}) 
\notag\\                 
  &\MEq{a}D(\wt{p}_{UY}||
             {p}_{\overline{U}\,\overline{Y}})
  -D(p_{UX}||{p}_{\overline{U}\,\overline{X}}) 
 \leq D(\wt{p}_{UXY}||{p}_{\overline{U}\,
                \overline{X}\,
                 \overline{Y}})
 -D(p_{UX}||{p}_{\overline{U}\,
                 \overline{X}})   
=D(\wt{p}_{Y|UX}||
      {p}_{\overline{Y}|
          \overline{X}}|p_{UX}).
\label{eqn:DivUpBzA}
\end{align}
Step (a) follows from $\wt{p}_{UXY}\in 
\wt{\cal P}(p_{UXY})$.
Since we have the bound (\ref {eqn:DivUpBzA})  
for any $\wt{p}_{UXY}\in {\cal P}(p_{UXY})$, 
we have that for any 
$(p_{UXY},
  p_{\overline{U}\,
     \overline{X}\,
     \overline{Y}})\in {\cal S}(R|p_{XY}, 
  p_{\overline{X}\,\overline{Y}})$, 
\begin{align}
&D(p_{Y|U}||{p}_{\overline{Y}|
             \overline{U}}|p_{U})
 -D(p_{X|U}||
        {p}_{\overline{X} |
             \overline{U}}|p_{U})           
\leq \min_{\wt{p}_{UXY} \in \wt{\cal P}(p_{UXY})} 
D(\wt{p}_{Y|UX}||
      {p}_{\overline{Y}|
           \overline{X}}|p_{UX}).
\label{eqn:DivUpBA}
\end{align}
Then, we have the following: 
\hfill
\begin{align*}
&{{\ExpF}}^{(\rm u)}(R)-D(p_X||p_{\overline{X}})
=\max_{\scs (p_{UXY},
                 p_{\overline{U}\,
                    \overline{X}\,
                    \overline{Y}}) \in 
                   \atop{\scs {\cal S}(R|p_{XY},
                   p_{\overline{X}\,\overline{Y}})
                 }
             }
\Bigl[ D(p_{Y|U}||
      p_{\overline{Y}|
        \overline{U}}|p_{U})
-D(p_{X|U}||
     p_{\overline{X}|
        \overline{U}}|p_{U})\Bigl]
\\
&\MLeq{a}
\max_{\scs 
(p_{UXY},
  p_{\overline{U}\,
     \overline{X}\,
     \overline{Y}})
   \atop{\scs\in {\cal S}(R|p_{XY}, 
   p_{\overline{X}\,\overline{Y}})}
    } 
\min_{\wt{p}_{UXY} \in \wt{\cal P}(p_{UXY})} 
D(\wt{p}_{Y|UX}||
      {p}_{\overline{Y}|
           \overline{X}}|p_{UX})
\\           
& \MEq{b}\max_{p_{UXY}
\in \widehat{\cal F}^{(\rm out)}(R|p_{XY})}
\max_{\scs p_{\overline{U}\,
              \overline{X}\,\overline{Y}} 
     \atop{\scs \in {\cal S} (R,p_{UXY}|p_{XY},
         p_{\overline{X}\,\overline{Y}})}
     }
\min_{{\wt{p}_{UXY}}\in \wt{\cal P}(p_{UXY})}
D(\wt{p}_{Y|UX}||{p}_{\overline{Y}|
                      \overline{X}}|p_{UX})
\\
&\MEq{c}\max_{p_{UXY}
\in \widehat{\cal F}^{(\rm out)}(R|p_{XY})}
\min_{{\wt{p}_{UXY}}\in \wt{\cal P}(p_{UXY})}
D(\wt{p}_{Y|UX}||
      {p}_{\overline{Y}|
           \overline{X}}|p_{UX})
=\widehat{{\ExpF}}^{(\rm u )}(R)
-D(p_X||p_{\overline{X}}).
\end{align*}
Step (a) follows from (\ref{eqn:DivUpBA}).
Step (b) follows from (\ref{eqn:SetFoutA}).
Step (c) follows from that the quantity  
$$
\min_{\wt{p}_{UXY}\in \wt{P}(p_{UXY})} 
D(\wt{p}_{Y|UX}||{p}_{\overline{Y}|
                      \overline{X}}|p_{UX})
$$ 
does not depend on 
$p_{\overline{U}\,\overline{X}\,
    \overline{Y}} \in {\cal S}(R,p_{UXY}|p_{XY},p_{\overline{X}\,\overline{Y}})$.
    
We next prove the first bound in (\ref{eqn:BarEUpb}) 
in Lemma \ref{lm:KeyUpLm}.
For each $(p,q)\in {\cal F}^{(\rm out)}(R|p_{XY},
q_{ \overline{X}\,\overline{Y}})$, 
we choose 
$\wt{p}\in \wt{\cal P}(p)$.
Then we have the following chain of inequalities:   
\begin{align}
&D(p_{Y|UV}||{q}_{\overline{Y}|
             \overline{U}\,
             \overline{V}}|p_{UV})
 -D(p_{X|UV}||
        {q}_{\overline{X}|
             \overline{U}\,
             \overline{V}}|p_{UV})
=D(p_{UVY}||{q}_{\overline{U}\,
                 \overline{V}\,
                 \overline{Y}})
 -D(p_{UVX}||{q}_{\overline{U}\,
                 \overline{V}\,
                 \overline{X}}) 
\notag\\                 
  &\MEq{a}D(\wt{p}_{UVY}||{q}_{\overline{U}\,
                 \overline{V}\,
                 \overline{Y}})
 -D(p_{UVX}||{q}_{\overline{U}\,
                 \overline{V}\,
                 \overline{X}}) 
 \leq D(\wt{p}_{UVXY}||{q}_{\overline{U}\,
                 \overline{V}\,
                  \overline{X}\,
                 \overline{Y}})
 -D(p_{UVX}||{q}_{\overline{U}\,
                 \overline{V}\,
                 \overline{X}})   
\notag\\
& =D(\wt{p}_{Y|UVX}||
     {q}_{\overline{Y}|
          \overline{X}}|p_{UVX})
=D(\wt{p}||\wh{q}).
\label{eqn:DivUpBz}
\end{align}
Step (a) follows from $\wt{p}\in \wt{\cal P}(p)$.
Since we have the bound (\ref {eqn:DivUpBz})  
for any $\wt{p}\in {\cal P}(p)$, we have 
that for any $(p,q)\in  
{\cal F}^{(\rm out)}(R|p_{XY},
q_{ \overline{X}\,\overline{Y}})$,
\begin{align}
&D(p_{Y|UV}||{q}_{\overline{Y}|
             \overline{U}\,
             \overline{V}}|p_{UV})
 -D(p_{X|UV}||
        {q}_{\overline{X}|
             \overline{U}\,
             \overline{V}}|p_{UV})
\leq \min_{\wt{p} \in \wt{\cal P}(p)} D(\wt{p}||\wh{q}).
\label{eqn:DivUpB}
\end{align}
From (\ref{eqn:DivUpB}), we have the following: 
\hfill
\begin{align*}
& {{\ExpF}}_{\tWo}^{(\rm u)}(R) 
\leq 
\max_{(p,q) \in {\cal F}^{(\rm out)}
(R|p_{XY},q_{\overline{X}\,\overline{Y}})}
\min_{{\wt{p}}\in \wt{\cal P}(p)}
D(\wt{p}||\wh{q})
\MEq{a}\max_{p
\in \overline{\cal F}^{(\rm out)}
(R|p_{XY}   )}
\max_{q \in {\cal F}^{(\rm out)}
(R,p|p_{XY},q_{\overline{X}\,\overline{Y}})}
\min_{{\wt{p}}\in \wt{\cal P}(p)}
D(\wt{p}||\wh{q})
\\
&\MEq{b}\max_{p
\in \overline{\cal F}^{(\rm out)}
(R|p_{XY})}
\min_{{\wt{p}}\in \wt{\cal P}(p)}
D(\wt{p}||\wh{q})=
\overline{{\ExpF}}_{\tWo}^{(\rm u)}(R).
\end{align*}
Step (a) follows from (\ref{eqn:SetFout}).
Step (b) follows from that the quantity  
$\min_{\wt{p}\in \wt{P}(p)}D(\wt{p}||\hat{q})$ 
does not depend on 
$q \in {\cal F}^{(\rm out)}
(R,p|p_{XY},q_{\overline{X}\,\overline{Y}})$. 

We finally prove the second bound in 
(\ref{eqn:BarEUpb}). 
Since 
${\cal F}^{(\rm out^{\prime})}(R|p_{XY}, 
q_{ \overline{X}\,\overline{Y}}) 
\subseteq {\cal F}^{(\rm out)}(R|p_{XY}, 
q_{ \overline{X}\,\overline{Y}})$, we have that 
for each $(p,q)\in {\cal F}^{(\rm out^{\prime})}
(R|p_{XY}, q_{ \overline{X}\,\overline{Y}})$,
we have the bound  (\ref{eqn:DivUpB}). Hence 
we have the following: 
\hfill
\begin{align*}
& {{\ExpF}}_{\tWo}^{(\rm u^{\prime})}(R) 
\leq 
\max_{(p,q) \in {\cal F}^{(\rm out^{\prime})}
(R|p_{XY},q_{\overline{X}\,\overline{Y}})}
\min_{{\wt{p}}\in \wt{\cal P}(p)}
D(\wt{p}||\wh{q})
=\overline{{\ExpF}}_{\tWo}^{(\rm u^{\prime})}(R),
\end{align*}
completing the proof.
\hfill \IEEEQED
}

\subsection{Complete Solution to the Test against Dependence}
For $p=p_{UXY}\in {\cal P}(
{\cal U}\times 
{\cal X}\times
{\cal Y})$, define a subset of 
${\cal P}(
{\cal U}\times 
{\cal X}\times
{\cal Y})$ by 
\begin{align*}
& \wt{\cal P}^{(\rm Han)}(p_{UXY})\defeq 
\{ \wt{p}_{UXY}\in {\cal P}(
{\cal U}\times 
{\cal X}\times
{\cal Y}): 
p_{UX}=\wt{p}_{UX},\: 
        p_{UY}=\wt{p}_{UY} \}.
\end{align*}
Set 
\begin{align*}
&{\cal P}(\irOlg{p_{XY}})
\defeq 
\{\irOlg{p_{UXY}}: \pa \irOlg{\cal U} 
\pa \leq \pa {\cal X} \pa+1,
\irOlg{p_{UXY}}=(\irOlg{p_U},
 \irOlg{ p_{X|U}},
                 \irOlg{p_{Y|X}}) \}, 
\\                 
&{\cal P}^{\prime}(\irOlg{p_{XY}})
\defeq 
\{\irOlg{p_{UXY}}: \pa \irOlg{\cal U} 
\pa \leq \pa {\cal X} \pa+2,
\irOlg{p_{UXY}}=(\irOlg{p_U},
 \irOlg{ p_{X|U}},
                 \irOlg{p_{Y|X}}) \}.                 
\end{align*}
Let $\wh{q}_{\overline{U}\,
          \overline{X}\,
          \overline{Y}}=(p_{UX},{q}_{\overline{Y}|
          \overline{X}})$.
Define two exponent functions by 
\begin{align*}
& {\ExpF}_{\tWo}^{({\rm Han})}(R) 
\defeq 
\max_{\scs p_{UXY}\in {\cal P}(p_{XY}):
\atop{\scs I(U;X)\leq R}}
\min_{\scs \wt{p}_{UXY}
\atop{\scs \in \wt{\cal P}^{(\rm Han)}(p_{UXY})}}
D(\wt{p}_{UXY}||\wh{q}_{\overline{U}\,
                        \overline{X}\,
                        \overline{Y}}).
\\
& {\ExpF}_{\tWo}^{({\rm Han}^{\prime})}(R) 
\defeq 
\max_{\scs p_{UXY}\in {\cal P}^{\prime}(p_{XY}):
\atop{\scs I(U;X)\leq R}}
\min_{\scs \wt{p}_{UXY}
\atop{\scs \in \wt{\cal P}^{(\rm Han)}(p_{UXY})}}
D(\wt{p}_{UXY}||\wh{q}_{\overline{U}\,
                        \overline{X}\,
                        \overline{Y}}).                     
\end{align*}
By simple argument on the cardinality bound we can 
show that ${\ExpF}_{\tWo}^{({\rm Han})}(R)
={\ExpF}_{\tWo}^{({\rm Han}^{\prime})}(R).$ 
On upper bound of ${\ExpF}_{\tWo}^{({\rm Han}^{\prime})}(R)$, 
we have the following lemma:
\begin{lm}\label{lm:KeyUpLmc}
For any $R>0$ and any $(p_X\times p_Y, 
q_{\overline{X}\,\overline{Y}})$, we have   
$$
\wt{\ExpF}_{\tWo}^{(\rm u)}(R)
\leq  {\ExpF}_{\tWo}^{(\rm Han^{\prime})}(R)
     ={\ExpF}_{\tWo}^{(\rm Han)}(R). 
$$
\end{lm}

Proof of this lemma is given 
in Appendix \ref{apd:SeveralEUpBs}. 
\newcommand{\SeveralUpBsHead}{
\subsection{Derivations of Good Upper Bounds}
\label{apd:SeveralEUpBs}
}
\newcommand{\PrfofGoodtiUpb}{

We prove Lemma \ref{lm:KeyUpLmc}.
We prepare some quantities to prove this 
lemma. 

We first observe that $(p,q)
\in {\cal Q}^{(\rm out)}
(p_{X}\times p_{Y},q_{\overline{X}\,
                      \overline{Y}})$ 
implies $p_{UXY}\in {\cal P}^{\prime}(p_{XY})$.
For each $p_{UXY}\in {\cal P}^{\prime}(p_{XY})$, 
we set 
\begin{align*}
&  {\cal Q}^{(\rm out )}(p_{UXY}|p_{X}\times p_{Y},
q_{\overline{X}\,\overline{Y}})
\\
& \defeq \{(p_{V|U},q): (p_{V|U},p_{UXY},q)
\in {\cal Q}^{(\rm out )}(p_{X}\times p_{Y},
q_{\overline{X}\,\overline{Y}})\}.
\end{align*}
Then we have the following:
\begin{align}
&{\cal Q}^{(\rm out)}
(p_{X}\times p_{Y},q_{\overline{X}\,\overline{Y}})
\notag\\
&= \bigcup_{p_{UXY}
\in {\cal P}^{\prime}(p_{XY})}
\{p_{UXY}\}\times {\cal Q}^{(\rm out)}(p_{UXY}|
p_{X}\times p_{Y}, 
q_{\overline{X}\,\overline{Y}}).
\label{eqn:SetFoutQ}
\end{align}

{\it Proof of Lemma \ref{lm:KeyUpLmc} :} 
For each $(p,q)
\in {\cal Q}^{(\rm out)}(p_{X}\times p_{Y},
q_{ \overline{X}\,\overline{Y}})$, 
we choose 
$\wt{p}_{UXY}\in {\cal P}^{\rm (Han)}(p_{UXY})$. 
Furthermore set 
\begin{align}
\wt{p}=\wt{p}_{UVXY}=(p_{V|U},\wt{p}_{UXY}).  
\label{eqn:tilpdist}
\end{align}
Then we have the following:
\begin{align}
\wt{p}_{UVY}\MEq{a}(p_{V|U},\wt{p}_{UY})
\MEq{b}(p_{V|U},{p}_{UY})=p_{UVY}.
\label{eqn:tilpUVY}
\end{align}
Step (a) follows from that by (\ref{eqn:tilpdist}),
$
\wt{p}=(p_{V|U},\wt{p}_{UY},\wt{p}_{X|UVY}).
$
Step (b) follows from $\wt{p}_{UXY}
\in {\cal P}^{\rm (Han)}(p_{UXY})$.
Then we have the following chain of inequalities:   
\begin{align}
&D(p_{Y|UV}||{q}_{\overline{Y}|
             \overline{U}\,
             \overline{V}}|p_{UV})
 -D(p_{X|UV}||
        {q}_{\overline{X}|
             \overline{U}\,
             \overline{V}}|p_{UV})
=D(p_{UVY}||{q}_{\overline{U}\,
                 \overline{V}\,
                 \overline{Y}})
 -D(p_{UVX}||{q}_{\overline{U}\,
                 \overline{V}\,
                 \overline{X}}) 
\notag\\                 
  &\MEq{a}D(\wt{p}_{UVY}||{q}_{\overline{U}\,
                 \overline{V}\,
                 \overline{Y}})
 -D(p_{UVX}||{q}_{\overline{U}\,
                 \overline{V}\,
                 \overline{X}}) 
 \leq D(\wt{p}_{UVXY}||{q}_{\overline{U}\,
                 \overline{V}\,
                  \overline{X}\,
                 \overline{Y}})
 -D(p_{UVX}||{q}_{\overline{U}\,
                 \overline{V}\,
                 \overline{X}})   
\notag\\
& =D(\wt{p}_{Y|UVX}||
     {q}_{\overline{Y}|
          \overline{X}}|p_{UVX})
\MEq{b}D(\wt{p}_{Y|UX}||
     {q}_{\overline{Y}|
          \overline{X}}|p_{UX})
          =D(\wt{p}_{UXY}||
          \wh{q}_{\overline{U}\,
                  \overline{X}\,
                  \overline{Y}}).           
\label{eqn:DivUpBzc}
\end{align}
Step (a) follows from (\ref{eqn:tilpUVY}).
Step (b) follows from (\ref{eqn:tilpdist}).
Since we have the bound (\ref{eqn:DivUpBzc})  
for any $\wt{p}_{UXY}
\in {\cal P}^{\rm (Han)}(p_{UXY})$, we have 
that for any $(p,q)\in  
{\cal Q}^{(\rm out)}(p_{X}\times p_Y,
q_{ \overline{X}\,\overline{Y}})$,
\begin{align}
&D(p_{Y|UV}||{q}_{\overline{Y}|
             \overline{U}\,
             \overline{V}}|p_{UV})
 -D(p_{X|UV}||
        {q}_{\overline{X}|
             \overline{U}\,
             \overline{V}}|p_{UV})
\notag\\
& 
\leq \min_{\scs \wt{p}_{UXY} \atop{\scs \in 
{\cal P}^{\rm (Han)}(p_{UXY})}}
D(\wt{p}_{UXY}||\wh{q}_{\overline{U}\,
                        \overline{X}\,
                        \overline{Y}}). 
\label{eqn:DivUpBc}
\end{align}
From (\ref{eqn:DivUpBc}), we have the following: 
\hfill
\begin{align*}
& {\wt{\ExpF}}_{\tWo}^{(\rm u)}(R) 
\leq 
\max_{\scs (p,q) \in {\cal Q}^{(out)}
(p_{X}\times p_{Y}, 
 q_{\overline{X}\,\overline{Y}}):
 \atop{\scs I(U;X)\leq R}
 }  
\min_{\scs \wt{p}_{UXY} \atop{\scs \in 
{\cal P}^{\rm (Han)}(p_{UXY})}}
D(\wt{p}_{UXY}||\wh{q}_{\overline{U}\,
                        \overline{X}\,
                        \overline{Y}}). 
\\
&\MEq{a}\max_{\scs p_{UXY} \in {\cal P}^{\prime}(p_{XY}):
\atop{\scs I(U;X)\leq R}}
 \max_{\scs (p_{V|U},q)
    \atop{\scs \in {\cal Q}^{\rm (out)}
      (p_{UXY}
     \atop{\scs | p_{XY},q_{\overline{X}\,\overline{Y}})
      }
   } 
 }
\min_{\scs \wt{p}_{UXY} \atop{\scs \in 
{\cal P}^{\rm (Han)}(p_{UXY})}}
D(\wt{p}_{UXY}||\wh{q}_{\overline{U}\,
                        \overline{X}\,
                        \overline{Y}}). 
\\
&\MEq{b}\max_{\scs p_{UXY} \in {\cal P}^{\prime}(p_{XY}):
\atop{\scs I(U;X)\leq R}}
\min_{\scs \wt{p}_{UXY} 
\atop{\scs \in 
{\cal P}^{\rm (Han)}}(p_{UXY})}
D(\wt{p}_{UXY}||\wh{q}_{\overline{U}\,
                        \overline{X}\,
                        \overline{Y}}) 
={\ExpF}_{\tWo}^{(\rm Han^{\prime})}(R).
\end{align*}
Step (a) follows from (\ref{eqn:SetFoutQ}).
Step (b) follows from that the quantity  
$$
\min_{\scs \wt{p}_{UXY} 
\atop{\scs \in 
{\cal P}^{\rm (Han)}}(p_{UXY})}
D(\wt{p}_{UXY}||\wh{q}_{\overline{U}\,
                        \overline{X}\,
                        \overline{Y}}) 
=\min_{\scs \wt{p}_{UXY} 
\atop{\scs \in 
{\cal P}^{\rm (Han)}}(p_{UXY})}
D(\wt{p}_{Y|UX}||{q}_{\overline{Y}|
                      \overline{X}}|p_{UX})                  
$$ 
does not depend on 
$(p_{V|U},q) \in {\cal Q}^{(\rm out )}
(p_{UXY}|p_{X}\times p_{Y}, q_{\overline{X}\,\overline{Y}})
$. \hfill \IEEEQED
}
According to 
Han \cite{han:87}, we have the following result.
\begin{Th}
[
Han \cite{han:87}]
\label{th:TestForIndDirect} 
For any $R\geq 0$ and 
any $\varepsilon \in (0,1)$, we have 
$$
 {\ExpF}_{\tWo}^{(\rm Han)}(R) 
 \leq {{\ExpFb}}_{\tWo}^{\ast}(R)
\leq {{\ExpFb}}_{\tWo}^{\ast}(R,\varepsilon).
$$
\end{Th} 

Combining Theorem \ref{th:MainThTwo}, 
Lemma \ref{lm:KeyUpLmc} and 
Theorem \ref{th:TestForIndDirect}, we have 
the following corollary:
\begin{co}\label{co:TestOfInda} 
For any $\varepsilon \in (0,1)$, 
any $\irb{R}\geq 0$, and any 
$(p_{X}\times p_{Y}, p_{\overline{X}\,\overline{Y}})$  
$\in {\cal P}^2({\cal X}\times{\cal Y})$ 
satisfying 
${\rm Supp}(\irr{p_{\overline{X}\,\overline{Y}}})
={\cal X} \times {\cal Y}$,
we have 
\begin{align*}
 {\ExpF}_{\tWo}^{(\rm Han)}(R) 
=& {{\ExpFb}}_{\tWo}^{\ast}(R)
  ={{\ExpFb}}_{\tWo}^{\ast}(R,\varepsilon)
=\wt{\ExpF}_{\tWo}^{\star}(R)=\wt{\ExpF}_{\tWo}^{(\rm u)}(R),  
\\
 {\ExpF}_{\oNe} +{\ExpF}_{\tWo}^{(\rm Han)}(R) 
=& {\ExpFb}^{\ast}(R)={{\ExpFb}}^{\ast}(R,\varepsilon)
={\ExpFb}^{\star}(R) 
= {\ExpF}_{\oNe}+\wt{\ExpF}_{\tWo}^{(\rm u)}(R).  
\end{align*}
\end{co}

In the remaining part of this subsection we discuss 
the tightness of the upper bound ${\ExpF}^{(u)}(R)$ 
of $E^{\star}(R)$ that the author obtained 
in \cite{oohamaIeiceTecRep:19a}.
By simple computation we have that
when $p_{XY}=p_X\times p_{Y}$, we have 
$\widehat{E}_{\tWo}^{\rm (u)}(R)={\ExpF}_{\tWo}^{(\rm Han)}(R)$.
Then by Lemma (\ref{lm:KeyUpLm}) and Theorem \ref{th:TestForIndDirect}, we have the following theorem:
\begin{Th}\label{th:TestOfIndaZ} 
For any $\varepsilon \in (0,1)$, 
any $\irb{R}\geq 0$, and any 
$(p_{X}\times p_{Y}, p_{\overline{X}\,\overline{Y}})$  
$\in {\cal P}^2({\cal X}\times{\cal Y})$ 
satisfying 
${\rm Supp}(\irr{p_{\overline{X}\,\overline{Y}}})
={\cal X} \times {\cal Y}$,
we have 
\begin{align*}
 {\ExpF}_{\oNe} +{\ExpF}_{\tWo}^{(\rm Han)}(R) 
=& {\ExpFb}^{\ast}(R)={{\ExpFb}}^{\ast}(R,\varepsilon)
={\ExpFb}^{\star}(R) 
={\ExpF}^{(\rm u)}(R)=\widehat{\ExpF}^{(\rm u)}(R)
={\ExpF}_{\oNe}+\widehat{\ExpF}_{\tWo}^{(\rm u)}(R).  
\end{align*}
\end{Th}



\newcommand{\ConvAn}{
\section{Convex Analysis related to the Exponent Functions}
In this section we give some results on the 
characterizations of ${\ExpF}_{\tWo}(R)$, 
${\ExpF}_{\tWo}^{\rm (u)}(R)$,
$\tilde{\ExpF}_{\tWo}(R)$, and 
$\tilde{\ExpF}_{\tWo}^{\rm (u)}(R)$.
We define two regions, which are subsets of
$\mathbb{R}_{+}^2$ 
$\defeq \{(R_1,R_2): R_1\geq 0, R_2\geq 0\}$. One
is a region related to ${\ExpF}_{\tWo}(R)$, 
${\ExpF}_{\tWo}^{\rm (u)}(R)$. The other is a 
region related to 
$\tilde{\ExpF}_{\tWo}(R)$, 
$\tilde{\ExpF}_{\tWo}^{\rm (u)}(R)$.
To describe those two regions, we define several 
quantities. Define two subsets 
$\hat{\cal P}^{(\rm out)}(p_{XY},
         q_{\overline{X}\,
            \overline{Y}})$ 
and $\hat{\cal Q}^{(\rm out)}(p_{X}\times p_{Y}),
         q_{\overline{X}\,
            \overline{Y}})$             
of ${\cal P} ({\cal U}
     \times{\cal V}
     \times{\cal X}
     \times{\cal Y})$ 
$\times {\cal P} (\overline{\cal U}
     \times\overline{\cal V}
     \times{\cal X}
     \times{\cal Y})$     
     by
\begin{align*}
&\hat{\cal P}^{(\rm out)} (\irOlg{p_{XY}}, 
                    \irBr{q}_{
                    \irBr{\overline{X}}\,
                    \irBr{\overline{Y}}})
\defeq 
\{(\irOlg{p}, 
   \irBr{q}): 
  \pa \irOlg{\cal U} \pa \leq \pa {\cal X} \pa+4,
  {\cal V}\subseteq \overline{\cal V},
\\
& \qquad
  \pa \irOlg{\cal V} \pa \leq 
\pa {\cal X} \pa+2, 
\pa \irOlg{\overline{\cal V} }\pa \leq 
2\pa {\cal X} \pa+1,
\\
& \qquad\irOlg{p}=(\irOlg{p_U},\irOlg{p_{V|U}},\irOlg{ p_{X|UV}},
            \irOlg{p_{Y|X}}),
\\ 
& \qquad \irBr{q}=(\irOlg{p_U},
\irBr{q_{\overline{V}|
         \overline{U}}},
\irBr{q_{\overline{X}|
         \overline{U}\,
         \overline{V}}},
\irBr{q_{\overline{Y}|\overline{X}}}),
\irOlg{p_{X|U}}=\irBr{q_{\overline{X}|\overline{U}}}
\},
\\
&\hat{\cal Q}^{(\rm out)} (\irOlg{p_{X}}\times \irOlg{p_{Y}},
                    \irBr{q}_{
                    \irBr{\overline{X}}\,
                    \irBr{\overline{Y}}})
\defeq 
\{(\irOlg{p}, 
   \irBr{q}): 
  \pa \irOlg{\cal U} \pa \leq \pa {\cal X} \pa+3,
\\
& \qquad
 {\cal V}\subseteq \overline{\cal V}, 
\pa \irOlg{{\cal V} }\pa \leq 2, 
\pa \irOlg{\overline{\cal V} }\pa \leq 
\pa {\cal X}\pa+1,
\\
& \qquad\irOlg{p}=(\irOlg{p_U},
 \irOlg{p_{V|U}},\irOlg{ p_{X|U}},
                 \irOlg{p_{Y}}),
\\ 
& \qquad \irBr{q}=(\irOlg{p_{U}}, 
\irBr{q_{\overline{V}|
         \overline{U}}},
\irBr{q_{\overline{X}|
         \overline{U}\,
         \overline{V}}},
\irBr{q_{\overline{Y}|\overline{X}}}),
\irOlg{p_{X|U}}
=\irBr{q_{\overline{X}|\overline{U}}}
\}. 
\end{align*}
We set 
\begin{align*}
&\hat{\cal F}^{(\rm out)} (R|p_{XY},
                   q_{\overline{X}\,
                      \overline{Y}})
\defeq 
 \{(p,q) \in \hat{\cal P}^{\rm (out)}
   (p_{XY}, {q}_{\overline{X}\,
                 \overline{Y}}): 
\\
&\qquad\quad
       R \geq \max[I(U;X),I(UV;X|Y)
                ]\},
\\                
 &\hat{\cal F}^{(\rm out)} (R|
                   p_{X}\times p_{Y},
                   q_{\overline{X}\,
                      \overline{Y}})
\defeq 
 \{(p,q) \in \hat{\cal Q}^{\rm (out)}
   (p_{X}\times p_Y, {q}_{\overline{X}\,
                          \overline{Y}}): 
\\
&\qquad\quad   R \geq I(U;X)\}.              
\end{align*}
Define two regions by
\begin{align*}
&{\cal E}_{\tWo}(R)=
 {\cal E}_{\tWo}(R|p_{XY},
                   q_{\overline{X}\,
                      \overline{Y}}) 
\defeq \{ (\Gamma, E): 
\\
& \qquad  \Gamma \geq D(p_{X|UV}|| {q}_{\overline{X}|
                    \overline{U}\,
                    \overline{V}}|p_{UV}),
\\
& \qquad  E\leq  D(p_{Y|UV}||{q}_{\overline{Y}|
                             \overline{U}\,   
                             \overline{V}}|p_{UV}),
\\
&\qquad \quad \mbox{for some }(p,q)\in 
\hat{\cal F}^{(\rm out)} (R|p_{XY},
                   q_{\overline{X}\,
                      \overline{Y}})\},\:
\end{align*}
\begin{align*}  
&\tilde{\cal E}_{\tWo}(R)=
 \tilde{\cal E}_{\tWo}(R|p_{X}\times{p}_Y,
                   q_{\overline{X}\,
                      \overline{Y}}) 
\defeq \{ (\Gamma, \tilde{E}): 
\\
& \qquad \Gamma \geq D(p_{X|U}|| {q}_{\overline{X}|
                    \overline{U}\,
                    \overline{V}}|p_{UV}),
\\
& \qquad  \tilde{E}\leq  D(p_{Y}||{q}_{\overline{Y}|
                             \overline{U}\,   
                             \overline{V}}|p_{UV}),
\\
&\qquad \quad \mbox{for some }(p,q) \in 
\hat{\cal F}^{(\rm out)} (R|p_{X}\times p_Y,
                   q_{\overline{X}\,
                      \overline{Y}})\}.                  
\end{align*}
We have the following property for 
${{\cal E}}_{\tWo}(R)$ and 
${\tilde{\cal E}}_{\tWo}(R)$. 
\begin{pr}\label{pr:prThrE} $\quad$
\begin{itemize}
\item[a)] 
Let $\check{\hat{{\cal P}}}(p_{XY}, q_{\overline{X}\,
                                 \overline{Y}})$ 
be a set obtained by deleting the conditions 
on $|{\cal U}|$, $|{\cal V}|$, and 
$|\overline{\cal V}|$ 
appearing in ${\cal P}{}(p_{XY},$ $
                 q_{\overline{X}\,
                    \overline{Y}})$.
In a similar manner we define 
$\check{\hat{{\cal Q}}}^{({\rm out})}
(p_{X}\times p_Y,$ $ 
              q_{\overline{X}\,
                 \overline{Y}})$.
We define the region $\check{{\cal E}}_{\tWo}(R)$ by replacing 
$\hat{\cal P}{}($ $p_{XY},q_{\overline{X}\,\overline{Y}})$
in the definition of ${{\cal E}}_{\tWo}(R)$ with 
$\check{\hat{{\cal P}}}(p_{XY},q_{\overline{X}\,\overline{Y}})$.
In a similar manner we define 
$\check{\wt{{\cal E}}}_{\tWo}(R)$ based on 
$\check{\hat{{\cal Q}}}^{({\rm out})}
(p_{X}\times p_Y,$ $ 
              q_{\overline{X}\,
                 \overline{Y}})$. 
Then we have 
$\check{{\cal E}}_{\tWo}(R)={{\cal E}}_{\tWo}(R)$ and 
$\check{\tilde{{\cal E}}}_{\tWo}(R)
                  ={\tilde{\cal E}}_{\tWo}(R)$.
\item[b)]
${{\cal E}}_{\tWo}{} (R)$ and ${\tilde{\cal E}}_{\tWo}(R)$ 
are closed and convex sets of $\mathbb{R}_{+}^2$. 
\end{itemize}
\end{pr}

We set 
\begin{align*}
&{\ExpF}_{\tWo}(R,\Gamma) 
={\ExpF}_{\tWo}(R,\Gamma| 
          p_{XY},q_{\overline{X}\,
                    \overline{Y}})
\defeq 
\max_{(\Gamma,E)\in {\cal E}_{\tWo}(R|p_{XY},q_{\overline{X}\,
             \overline{Y}})}E,
\\
& {\ExpFb}_{\tWo}(R,\Gamma) 
 ={\ExpFb}_{\tWo}(R,\Gamma|p_{X}\times{p}_Y,
                   q_{\overline{X}\,
                      \overline{Y}})
\defeq 
\max_{(\Gamma,\tilde{E}) \in \tilde{\cal E}_{\tWo}
    (R|p_{XY},q_{\overline{X}\,
                 \overline{Y}})}\tilde{E}.
\end{align*}
By the definitions of 
${\cal E}_{\tWo}(R|p_{XY},q_{\overline{X}\,
             \overline{Y}})$
and 
$\tilde{\cal E}_{\tWo}(R|p_{X}\times{p}_Y
            ,q_{\overline{X}\,
                \overline{Y}})$, we have          
\begin{align*}
 {\ExpF}_{\tWo}(R,\Gamma| 
          p_{XY},q_{\overline{X}\,
                    \overline{Y}})
&=\max_{\scs (p,q)\in 
     \hat{\cal F}^{({\rm out})}(R|p_{XY},q_{\overline{X}\,
                         \overline{Y}}):
       \atop{\scs  
       D(p_{X|UV}|| {q}_{\overline{X}|
                         \overline{U}\,
                         \overline{V}}|p_{UV})
       \leq \Gamma
            }
      } D(p_{Y|UV}||{q}_{\overline{Y}|
                         \overline{U}\,   
                         \overline{V}}|p_{UV}),
\\
 \tilde{\ExpF}_{\tWo}(R, \Gamma | 
          p_{X}\times{p}_Y, q_{\overline{X}\,
                    \overline{Y}})
 &=\max_{\scs (p,q)\in 
     \hat{\cal F}^{({\rm out})}                   (R|p_{X}\times{p}_{Y},q_{\overline{X}\,
                         \overline{Y}}):
       \atop{\scs  
       D(p_{X|U}|| {q}_{\overline{X}|
                         \overline{U}\,
                         \overline{V}}|p_{UV})
       \leq \Gamma
            }
      } D(p_{Y}||{q}_{\overline{Y}|
                         \overline{U}\,   
                         \overline{V}}|p_{UV}).
\end{align*}
By Property \ref{pr:prThrE} part b), we have that 
for fixed $R$, ${\cal E}_{\tWo}(\Gamma,R)$ 
and ${\cal E}_{\tWo}(\Gamma,R)$ are convex upward 
function of $\Gamma$. By the convex 
properties of 
      ${\cal E}_{\tWo}(R)$, 
$\tilde{\cal E}_{\tWo}(R)$, we have that 
those two regions have presentations of 
the supporting lines. To describe this result  
for $\lambda\geq 0$, we define the following functions:
\begin{align*}
&F_{\lambda}(R)=F_{\lambda} (R|p_{XY},
                          q_{\overline{X}\,
                             \overline{Y}}) 
\\
&\defeq \max_{(p,q)
\in {\cal F}^{({\rm out})}
             (R|p_{XY},q_{\overline{X}\,
                          \overline{Y}})} 
\Bigl[ D(p_{Y|UV}||
       {q}_{\overline{Y}|
            \overline{U}\,   
            \overline{V}}|p_{UV})
\\
&\qquad  -\lambda D(p_{X|UV}||
       {q}_{\overline{X}|
            \overline{U}\,
            \overline{V}}|p_{UV})
\Bigr],                    
\\
&\tilde{F}_{\lambda}(R)=
 \tilde{F}_{\lambda}(R| 
          p_{X}\times{p}_Y, q_{\overline{X}\,
                               \overline{Y}})
\\
& \defeq \max_{\scs 
(p,q)\in {\cal Q}^{\rm (out)}
(\irOlg{p_{X}}\times \irOlg{p_{Y}}, 
q_{\overline{X}\,\overline{Y}}):
\atop{\scs I(U;X)\leq R}}\Bigl[
D(p_{Y}||
        {q}_{\overline{Y}|
             \overline{U}\,
             \overline{V}}|p_{UV})
\\
&\qquad -\lambda D(p_{X|U}||
        {q}_{\overline{X}|
             \overline{U}\,
             \overline{V}}|p_{UV})
\Bigr].
\end{align*}  
We have the following property for 
$F_{\lambda}(R)$ and $\tilde{F}_{\lambda}(R)$. 
\begin{pr}\label{pr:prFouE} $\quad$
\begin{itemize}

\item[a)] 
We define the function 
$\check{F}_{\lambda} (R)$ by replacing 
${\cal F}^{({\rm out})}
(p_{XY},q_{\overline{X}\,
                       \overline{Y}})$
in the definition of $F_{\lambda}(R)$ with 
$\check{\cal F}^{({\rm out})}
(p_{XY}, q_{\overline{X}\,
                        \overline{Y}})$.
Similarly, we define  
$\check{\tilde{F}}_{\lambda}(R)$ 
based on 
$\check{\cal Q}^{({\rm out})}
(p_{X}\times{p}_{Y}, q_{\overline{X}\,
                        \overline{Y}})$. 
Then we have 
$\check{F}_{\lambda}(R)={F}_{\lambda}(R)$ and 
$\check{\tilde{F}}_{\lambda}(R)={\tilde{F}}_{\lambda}(R)$.
 \item[b)]
 $F_{\lambda}(R)$ and $\tilde{F}_{\lambda}(R)$ 
are monotone increasing and convex upward 
functions of $R\geq 0$.           
\end{itemize}
\end{pr}

We have the following proposition.
\begin{pro}
\begin{align*}
{\cal E}(R)&=\bigcap_{\lambda\geq 0}
\{(\Gamma,E): E\leq \lambda \Gamma +F_{\lambda}(R)\}, 
\\
\tilde{\cal E}(R)&=\bigcap_{\lambda\geq 0}
\{(\Gamma,\tilde{E}): \tilde{E} 
      \leq \lambda\Gamma +\tilde{F}_{\lambda}(R)\}. 
\end{align*}
Furthermore we have  
\begin{align*}
&{E}_{\tWo}(\Gamma,R)=\inf_{\lambda\geq 0}
[\lambda \Gamma +F_{\lambda}(R)],\:
\tilde{E}_{\tWo}(\Gamma,R)=\inf_{\lambda\geq 0}
[\lambda\Gamma +\tilde{F}_{\lambda}(R)]. 
\end{align*} 
\end{pro}
}

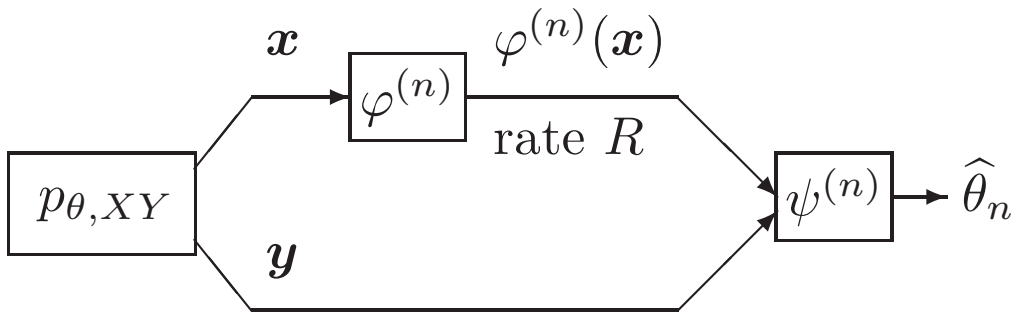
\begin{figure}[t]
\setlength{\unitlength}{0.94mm}
\begin{picture}(84,35)(0,4)

\put(3,17){\framebox(13,7)}
\put(5,20){$p_{\theta,XY}$ }

\put(16,23){\line(4,5){4}}
\put(16,18){\line(4,-5){4}}

\put(21,31){${{\vcx}}$}
\put(20,28){\vector(1,0){7}}
\put(21,16){${{\vcy}}$}
\put(20,13){\line(1,0){16}}

\put(27,25){\framebox(8,6){$\varphi^{(n)}$}}
\put(37,31){$\varphi^{(n)}({{\vcx}})$}
\put(37,24){rate $R$}


\put(50,28){\vector(1,-1){7}}
\put(50,13){\vector(1,1){7}}
\put(57,18){\framebox(8,6){$\psi^{(n)}$}}
\put(35,28){\line(1,0){15}}
\put(35,13){\line(1,0){15}}

\put(65,21){\vector(1,0){4}}
\put(70,20){$\widehat{\theta}_n$}

\end{picture}
\vspace*{-8mm}
\caption{
Distributed parameter estimation 
under one side data compression.
}
\label{fig:MultiStatThr}
\vspace*{-4mm}
\end{figure}
\section{\normalsize Distributed 
Parameter Estimation}
In this section we deal with 
the distributed parameter 
estimation problem at positive rates.

Suppose that a family 
$$
\left\{p_{\theta, XY}=
\{p_{\theta, XY}(x,y)
\}_{(x,y)\in {\cal X}\times{\cal Y}}
\right\}_{\theta \in \Theta}
$$
of joint distribution on ${\cal X}\times {\cal Y}$ 
is given. Here $\Theta$ is an open subset of 
the real line and $p_{\theta, XY}(x,y)$ 
is assumed to be a twice continuously 
differentiable function of $\theta\in \Theta$.
We consider the distributed data compression 
system with universal encoder $\varphi^{(n)}$ 
and decoder $\psi^{(n)}$. The system is shown in 
Fig. \ref{fig:MultiStatThr}. 
We denote by 
$(\rvcx_{\theta},\rvcy_{\!\theta})$ 
an i.i.d. random variables
of blocklength $n$ subject to 
joint probability distribution $p_{\theta, XY}$.
Set $C^{(n)}_{\theta}
\defeq \varphi^{(n)}(\rvcx_\theta)$.
In general, an estimator $\widehat{\theta}_n$ of 
the parameter $\theta$ at decoder is written as 
$$
\widehat{\theta}_n=
\widehat{\theta}_n
(C^{(n)}_{\theta},\rvcz_\theta)
=\psi^{(n)}(
\varphi^{(n)}(\rvcx_{\theta}),
\rvcy_{\theta}).
$$
Fix 
$R>0$.
A sequence 
$\left\{\left(\varphi^{(n)},
  \widehat{\theta}_n\right)\right\}_{n\geq 1}$ 
of pairs is said to be 
$R$-achievable
if for any $\theta \in \Theta$ and 
any $\tau>0$,  
\begin{align*}
&\limsup_{n\to \infty} 
\frac{1}{n}\log ||\varphi^{(n)}|| 
\leq R,\quad
\lim_{n\to\infty}
p_{C^{(n)}_{\theta}\lrvcy_\theta}
\left\{|\widehat{\theta}_n
-\theta|\geq \tau\right\}=0.
\end{align*}
Let the set of all $R$-achievable 
$\left\{\left(\varphi^{(n)},
  \widehat{\theta}_n\right)
  \right\}_{n\geq 1}$ be denoted by 
$\Psi(R)$. We set 
\begin{align*}
& F^{\ast}(\theta|R)
 \defeq 
 \sup_{\scs 
 \left\{
 \left(\varphi^{(n)},
  \widehat{\theta}_n\right)
 \right\}_{n\geq 1} 
\atop{\scs \in {\Psi}(R)}}
\lim_{\tau\to 0}
 \limsup_{n\to\infty}
\frac{1}{\tau^2 n}
  \log \frac{1}{ 
  p_{C^{(n)}_{\theta}
    \lrvcy_\theta}
\left\{|\widehat{\theta}_n-\theta|\geq
\tau\right\}}. 
\end{align*}
Our aim is to find an explicit form 
of $F^{\ast}(\theta|R)$. 
We set
\begin{align*}
&\ExpF^{\star}(R|\theta,\theta+\tau)
\defeq \ExpF^{\star}(R|
p_{\theta+\tau,XY},p_{\theta,XY}),
 \\
& \ExpF^{\star}(R|\theta,\theta-\tau)
\defeq \ExpF^{\star}(R|
p_{\theta-\tau,XY},p_{\theta,XY}),
\\
&F^{\star}_{\tau}(R|\theta)
 \defeq \frac{1}{\tau^2}
\min\{\ExpF^{\star}(R|\theta,\theta+\tau), 
\ExpF^{\star}(R|\theta,\theta-\tau)\},
\\
& F^{\star}(R|\theta)
\defeq \lim_{\tau\to 0}
F^{\star}_{\tau}(R|\theta).
\end{align*}
Then we have the following proposition:
\begin{pro}\label{pro:proEstimate}
\begin{align}
& F^{\ast}(\theta|R)
 \leq F^{\star}(R|\theta).
\label{eqn:EAstandEStarz}
\end{align}
\end{pro}

Proof of this proposition is given in 
Appendix \ref{apd:PrfPropEstim}.
\newcommand{\PrPropEstim}{
\subsection{Proof of Proposition 
\ref{pro:proEstimate}}
\label{apd:PrfPropEstim}

In this appendix we prove 
Proposition \ref{pro:proEstimate}. 


{\it Proof of Proposition \ref{pro:proEstimate}:} 
\newcommand{\DelZZpp}{
We first prove 
the inequality 
$F^{\ast}(\theta|R)
 \geq F^{\star}(R|\theta).$
We set  
\begin{align*}
& \wt{F}^{\ast}_{n,\tau}(\theta|R)
\\
& \defeq 
 \sup_{\scs \left(\varphi^{(n)},
 \widehat{\theta}_n\right): 
 \atop{\scs 
 \left\{\left(\varphi^{(n)},
  \widehat{\theta}_n\right) \right\}_{n\geq 1} 
{\scs \in {\Psi}(R)}}}
\left(\frac{1}{-\tau^2 n}\right)
  \log 
  { 
  p_{C^{(n)}_{\theta}
     \lrvcy_\theta}
\left\{|\widehat{\theta}_n-\theta|\geq
\tau\right\}}. 
\end{align*}
Let $(\varphi_{{\rm opt}}^{(n)}, 
      \widehat{\theta}_{\rm opt,n})$ 
be the pair attaining 
$\wt{F}^{\ast}_{n,\tau}(\theta|R)$.
Set 
$
 C^{(n)}_{{\rm opt},\theta}
\defeq \varphi_{{\rm opt}}^{(n)}(\rvcx_\theta).
$
Furthermore, set   
\begin{align*}
& \wt{F}^{\ast}_{\tau}(\theta|R)
\defeq \lim_{n\to\infty} 
\wt{F}^{\ast}_{n,\tau}(\theta|R),\:
\\
&\wt{F}^{\ast}(\theta|R)
\defeq \lim_{\tau\to 0 } 
\wt{F}^{\ast}_{\tau}(\theta|R).
\end{align*}
Then by the definitions of  
$\wt{F}^{\ast}(\theta|R)$ and 
${F}^{\ast}(\theta|R)$, we have 
the following: 
\begin{align}
& \wt{F}^{\ast}(\theta|R)
  =\lim_{\tau\to 0}\lim_{n\to \infty}
  \wt{F}^{\ast}_{n,\tau}(\theta|R)
\notag\\
& =\lim_{\tau\to 0}\lim_{n\to \infty}
\left(\frac{-1}{\tau^2 n}\right)
 \log 
  {p_{C^{(n)}_{{\rm opt},\theta}\lrvcy_\theta}
\left\{
|\widehat{\theta}_{{\rm opt},n}-\theta|\geq
\tau\right\}}
\notag\\
&\leq {F}^{\ast}(\theta|R).
\label{eqn:EstimZero}
\end{align}
We estimate lower bound of 
$\wt{F}^{\ast}(\theta|R)$.
For simplicity of notation we set 
$\theta^{\prime}
=\theta^{\prime}(\tau)
\defeq \theta+\tau+\tau^2$.
We fix 
any sequence 
$\{\varphi^{(n)}\}_{n\geq 1}$
satisfying 
$||\varphi^{(n)}|| \leq \log nR$.
Fix $n\in \mathbb{N}$. Let    
$
\{\widehat{\theta}_{k}:
({\cal C}^{(n)})^k
\times {\cal Y}^{nk} \to \Theta 
\}_{k=1}^{\infty}
$
be the maximum likelihood estimator for 
the family: 
$
\left\{ p_{\varphi^{(n)}
({\lrvcx}_\theta)
{\lrvcy}_\theta}
\right\}_{\theta\in \Theta}.
$
Since 
$
\{\widehat{\theta}_{k}
\}_{k\geq 1}$ satisfies the consistency, we have
\begin{align*}
\left\{(\varphi ^{(nk)},
        \widehat{\theta}_{k})
\right\}_{k\geq 1}\in \Psi(R).       
\end{align*}
By the definitions of 
$\left\{(C^{(nk)}_{{\rm opt},\theta}, 
       \widehat{\theta}_{{\rm opt},nk})
    \right\}_{k \geq 1}$ and 
$\left\{(C^{(n)}_{\theta},
       \widehat{\theta}_{k})
    \right\}_{k \geq 1}$, we have 
\begin{align}
& \tau^2 \wt{F}^{\ast}_{nk,\tau}(\theta|R)
=
\left(\frac{-1}{nk}\right)
  \log 
  {p_{C^{(nk)}_{{\rm opt},\theta}
      \lrvcy_\theta^k}
\left\{
|\widehat{\theta}_{{\rm opt},nk}-\theta|
\geq \tau\right\}}
\notag\\
& \geq \left(\frac{-1}{nk}\right)\log
p^k_{C^{(n)}_{\theta}
 \lrvcy_{\theta}}
\left\{|\widehat{\theta}_k-\theta|
\geq \tau \right\}.
\label{eqn:EstimZerob}
\end{align}
To evaluate lower bound of the quantity in 
the right member of (\ref{eqn:EstimZerob}), 
we consider the following hypothesis testing:
$$
{\rm H}_0: p_{
\varphi^{(n)}(\lrvcx_{\theta^{\prime}})
              \lrvcy_{\theta^{\prime}}},
                \quad
{\rm H}_1: p_{  
\varphi^{(n)}(\lrvcx_\theta)
              \lrvcy_\theta}.
$$
Based on $\{\widehat{\theta}_k\}_{k=1}^{\infty}$, 
we define ${\cal A}_k$ by 
$$
{\cal A}_k\defeq
\left\{ ({c}^k,\vcy^k) 
\in ({\cal C}^{(n)})^k
 \times {\cal Y}^{nk}:
\widehat{\theta}_k
({c}^k,\vcy^k) 
\geq \theta+\tau \right\}.
$$
We set 
\begin{align*}
&\alpha_{nk}=
p^k_{C^{(n)}_{\theta^{\prime}}
  \lrvcy_{\theta^{\prime}}}({\cal A}_k^{\rm c})  
=p^k_{C^{(n)}_{\theta^{\prime}}
  \lrvcy_{\theta^{\prime}}}
\left\{\widehat{\theta}_k<\theta+\tau\right\},
\\
&\beta_{nk}=
p^k_{C^{(n)}_{\theta} 
\lrvcy_{\theta}}({\cal A}_k)
=p^k_{C^{(n)}_{\theta}\lrvcy_{\theta}}
\left\{\widehat{\theta}_k \geq \theta+\tau \right\}.
\end{align*}
Since $\{\widehat{\theta}_k\}$ has the 
consistency, $\forall \vep \in (0,1)$,
$\exists k_0=k_0(\vep)\in \mathbb{N}$ such 
that $\forall k\geq k_0$ 
\begin{align*}
& \alpha_{nk}
=p^k_{C^{(n)}_{\theta^{\prime}}
   \lrvcy_{\theta^{\prime}}}
\left\{\widehat{\theta}_k < \theta+\tau \right\}
\\
&\leq 
p^k_{C^{(n)}_{\theta^{\prime}}
  \lrvcy_{\theta^{\prime}}}
\left\{
\left|\widehat{\theta}_k -
\theta^{\prime}
\right|\geq \tau^2 
\right\}\leq \vep.
\end{align*}
By Stein's lemma, we have 
\begin{align}
& \lim_{k \to\infty }
\left(\frac{-1}{nk}\right)\log p^k_{C^{(n)}_{\theta} \lrvcy_{\theta}}
\left\{\widehat{\theta}_k \geq \theta+\tau \right\}
\notag\\
&\geq \frac{1}{n} 
D(p_{
\varphi^{(n)}({\lrvcx}_{\theta^{\prime}})
              {\lrvcy}_{\theta^{\prime}}}
|| p_{\varphi^{(n)}({\lrvcx}_\theta)
                    {\lrvcy}_\theta}) 
\label{eqn:Flbd}
\end{align}
for every $\vep\in (0,1)$. 
Since we have (\ref{eqn:Flbd}) for any 
$\varphi^{(n)}$ satisfying
$\log ||\varphi^{(n)}||
\leq nR$, we have 
\begin{align}
&\lim_{k \to\infty }
\left(\frac{-1}{nk}\right)\log p^k_{C^{(n)}_{\theta}\lrvcy_{\theta}}
\left\{\widehat{\theta}_k \geq \theta+\tau \right\}
\notag\\
&\geq E_n^{\star}(R|\theta,\theta+\tau+\tau^2).
\label{eqn:EstmLbOne}
\end{align}
In a manner quite parallel with 
that of derivation of (\ref{eqn:EstmLbOne}), 
we have 
\begin{align}
&\lim_{k \to\infty }
\left(\frac{-1}{nk}\right)\log 
p^k_{C^{(n)}_{\theta}\lrvcy_{\theta}}
\left\{\widehat{\theta}_k \leq \theta-\tau \right\}
\notag\\
&\geq E_n^{\star}(R|\theta,\theta-\tau-\tau^2).
\label{eqn:EstmLbTwo}
\end{align}
The two bounds  
(\ref{eqn:EstmLbOne}) and (\ref{eqn:EstmLbTwo}) 
together with the bound 
$$
\log\frac{1}{a+b}
\geq 
\min\left\{\log \frac{1}{a},
           \log \frac{1}{b}\right\}
-\log 2 
$$
yield the following:   
\begin{align}
& \lim_{k \to\infty }
\left(\frac{-1}{nk}\right)\log 
p^k_{C^{(n)}_{\theta} \lrvcy_{\theta}}
\left\{|\widehat{\theta}_k -\theta |\geq 
\tau \right\}
\notag\\
&\geq \min\{ 
E_n^{\star}(R|\theta,\theta-\tau-\tau^2),
E_n^{\star}(R|\theta,\theta+\tau+\tau^2)\}.
\label{eqn:EstmLbThreeA}
\end{align}
Then we have the following: 
\begin{align}
& \lim_{k\to\infty}\tau^2 
\wt{F}^{\ast}_{nk,\tau}(\theta|R)
\notag\\
& 
=\lim_{k\to\infty}
\left(\frac{-1}{nk}\right)
  \log 
  {p_{C^{(nk)}_{{\rm opt},\theta}
   \lrvcy_\theta^k}
\left\{
|\widehat{\theta}_{{\rm opt},nk}-\theta|
\geq \tau\right\}}
\notag\\
&\MGeq{a} \lim_{k \to\infty }
\left(\frac{-1}{nk}\right)\log 
p^k_{C^{(n)}_{\theta} \lrvcy_{\theta}}
\left\{|\widehat{\theta}_k -\theta |\geq 
\tau \right\}
\notag\\
&\MGeq{b} \min\{ 
E_n^{\star}(R|\theta,\theta-\tau-\tau^2),
E_n^{\star}(R|\theta,\theta+\tau+\tau^2)\}.
\label{eqn:EstmLbThree}
\end{align}
Step (a) follows from (\ref{eqn:EstimZerob}).
Step (b) follows from (\ref{eqn:EstmLbThreeA}).
Since we have that for $kn\leq m <(k+1)n$,
$$
nk\wt{F}^{\ast}_{nk,\tau}(\theta|R)
\leq 
m \wt{F}^{\ast}_{m,\tau}(\theta|R)
\leq n(k+1)\wt{F}^{\ast}_{n(k+1),
 \tau}(\theta|R),
$$
it follows that
\begin{align}
\wt{F}^{\ast}_{\tau}(\theta|R)
=\lim_{m\to\infty}
\wt{F}^{\ast}_{m,\tau}(\theta|R)
=\lim_{k\to\infty}
\wt{F}^{\ast}_{nk,\tau}(\theta|R).
\label{eqn:EstimTwo}
\end{align}
On lower bound of 
$\wt{F}^{\ast}_{\tau}(\theta|R)$,
we have the following chain of inequalities: 
\begin{align}
 &\wt{F}^{\ast}_{\tau}(\theta|R)
=\lim_{m\to\infty}
\wt{F}^{\ast}_{m,\tau}(\theta|R)
\MEq{a}\lim_{k\to\infty}
\wt{F}^{\ast}_{nk,\tau}(\theta|R)
\notag\\
&\MGeq{b}\frac{1}{\tau^2} \lim_{n\to\infty}\min\{ 
E_n^{\star}(R|\theta,\theta-\tau-\tau^2),
E_n^{\star}(R|\theta,\theta+\tau+\tau^2)\}
\notag\\
&=\frac{1}{\tau^2}\min\{ 
\lim_{n\to\infty} 
E_n^{\star}(R|\theta,\theta-\tau-\tau^2),
\notag\\
&\qquad \qquad 
\: \:\:\:
\lim_{n\to\infty}
E_n^{\star}(R|\theta,\theta+\tau+\tau^2)\}
\notag\\
&=(1+\tau)^2 F^{\star}_{\tau+\tau^2}(\theta|R).
\label{eqn:EstmLbFou} 
\end{align}
Step (a) follows from (\ref{eqn:EstimTwo}).
Step (b) follows from (\ref{eqn:EstmLbThree}). 
Hence we have the following: 
\begin{align*}
&F^{\ast}(\theta|R)
\MGeq{a} \lim_{\tau \to 0} 
\wt{F}^{\ast}_{\tau}(\theta|R)
\MGeq{b} \lim_{\tau\to 0} 
(1+\tau)^2 F^{\star}_{\tau+\tau^2}(\theta|R)
=F^{\star}(\theta|R).
\end{align*}
Step (a) follows from (\ref{eqn:EstimZero}).
Step (b) follows from (\ref{eqn:EstmLbFou}).
}
We assume that 
$
 \left\{\left(\varphi^{(n)},
  \widehat{\theta}_n\right) \right\}_{n\geq 1} 
\in {\Psi}(R).
$
Under this assumption, $\forall \delta>0$ 
and $\forall \vep \in (0,1)$, 
$\exists n_0=n_0(\delta,\vep)\in \mathbb{N}$, 
such that $n\geq n_0$, 
\begin{align}
&
\frac{1}{n}\log ||\varphi^{(n)}|| 
\leq R+\delta,
\label{eqn:EstimRate}\\
& p_{C^{(n)}_{\theta}
     \lrvcy_\theta}
\left\{ |\widehat{\theta}_n-\theta|\geq \tau\right\}
\leq \vep.
\label{eqn:EstimConsistency}
\end{align}
Based on $\{\widehat{\theta}_n\}_{n=1}^{\infty}$, 
we define ${\cal A}_n$ by 
$$
{\cal A}_n\defeq
\left\{ ({c},\vcy) 
\in {\cal C}^{(n)}
\times {\cal Y}^{n}:
\widehat{\theta}_n
({c}_,\vcy) 
\geq \theta+\tau \right\}.
$$
We set 
\begin{align*}
&\alpha_{n}=
p_{C^{(n)}_{\theta^{\prime}}
\lrvcy_{\theta^{\prime}}}
({\cal A}_n^{\rm c})  
=p_{C^{(n)}_{\theta^{\prime}}
 \lrvcy_{\theta^{\prime}}}
\left\{\widehat{\theta}_n<\theta+\tau\right\},
\\
&\beta_{n}=
p_{C^{(n)}_{\theta}\lrvcy_{\theta}}({\cal A}_n)
=p_{C^{(n)}_{\theta}\lrvcy_{\theta}}
\left\{\widehat{\theta}_n \geq \theta+\tau \right\}.
\end{align*}
On upper bound of $\alpha_n$, we have 
that for $n\geq n_0$, 
\begin{align}
& \alpha_{n}
=p_{C^{(n)}_{\theta^{\prime}}
  \lrvcy_{\theta^{\prime}}}
\left\{\widehat{\theta}_n < \theta+\tau \right\}
\leq  
p_{C^{(n)}_{\theta^{\prime}}
  \lrvcy_{\theta^{\prime}}}
\left\{
\left|\widehat{\theta}_n -
\theta^{\prime}
\right|\geq \tau^2 
\right\}\MLeq{a} \vep.
\label{eqn:EstimConsisTwo}
\end{align}
Step (a) follows from (\ref{eqn:EstimConsistency}).
To evaluate upper bounds of $(1/n)\log(1/\beta_n)$, we observe the following: 
\begin{align}
&
D(p_{C_{\theta^{\prime}}^{(n)}
     \lrvcy_\theta}||
p_{C_{\theta}^{(n)}
    \lrvcy_\theta})
\geq D(\alpha_n||\overline{\beta_n})
 =\alpha_n \log 
 \frac{\alpha_n}{\overline{\beta_n}}
 +\overline{\alpha_n}
 \log \frac{\overline{\alpha_n}}{\beta_n}
\geq -h(\alpha_n) 
 + \overline{\alpha_n}
 \log \frac{1}{\beta_n}.
\label{eqn:EstarEastBz} 
\end{align}
From 
 (\ref{eqn:EstarEastBz}), 
we have
\begin{align}
& \frac{1}{n}\log \frac{1}{\beta_n}
= \left(\frac{-1}{n}\right)\log p_{C^{(n)}_{\theta} \lrvcy_{\theta}}
\left\{\widehat{\theta}_n \geq \theta+\tau \right\}
\leq \frac{1}{\overline{\alpha_n}}
 \left[
\frac{1}{n} D(p_{C_{\theta^{\prime}}^{(n)}
     \lrvcy_\theta}||
p_{C_{\theta}^{(n)} \lrvcy_\theta})
+ \frac{1}{n}h(\alpha_n)   
 \right]
\notag\\ 
& 
\MLeq{a} \frac{1}{\overline{\vep}}
\left[E_n^{\star}(R+\delta|
\theta,\theta^{\prime})+\frac{1}{n} \right]
\leq 
  \frac{1}{\overline{\vep}}\left[
E^{\star}(R+\delta|\theta,\theta^{\prime})
+\frac{1}{n}\right]
\MLeq{b}  \frac{1}{\overline{\vep}}
\left[
E^{\star}(R|\theta,\theta^{\prime})+
\sqrt{\delta}D(p_{XY}||
p_{\overline{X}\,\overline{Y}})
+\frac{1}{n}\right].
\label{EastEstarDz}
\end{align}
Step (a) follows from (\ref{eqn:EstimRate}) 
and (\ref{eqn:EstimConsisTwo}).
Step (b) follows from Property \ref{pr:prThetaZero}.
By letting $n\to \infty$ in (\ref{EastEstarDz}),
we have 
\begin{align}
&\lim_{n \to\infty }
\left(\frac{-1}{n}\right)
\log p_{C^{(n)}_{\theta}
\lrvcy_{\theta}}
\left\{\widehat{\theta}_k \geq \theta+\tau \right\}
\leq  \frac{1}{\overline{\vep}}
\left[E^{\star}(R|\theta,\theta^{\prime})
+\sqrt{\delta}D(p_{XY}||
p_{\overline{X}\,\overline{Y}})\right].
\label{eqn:EstmLbOnezz}
\end{align}
Since $\vep\in (0,1)$ and $\delta>0$ 
can arbitrary be small in (\ref{eqn:EstmLbOnezz}), 
we have
\begin{align}
&\lim_{n \to\infty }
\left(\frac{-1}{n}\right)
\log p_{C^{(n)}_{\theta}\lrvcy_{\theta}}
\left\{\widehat{\theta}_n 
\geq \theta+\tau \right\}
\leq 
E^{\star}(R|\theta,\theta+\tau+\tau^2).
\label{eqn:EstmLbOnezzc}
\end{align}
In a manner quite parallel with 
that of derivation 
of (\ref{eqn:EstmLbOnezzc}), we have 
\begin{align}
&\lim_{n \to\infty }
\left(\frac{-1}{n}\right)
\log p_{C^{(n)}_{1,\theta} \lrvcy_{\theta}}
\left\{\widehat{\theta}_n 
\leq \theta-\tau \right\}
\leq E^{\star}
(R|\theta,\theta-\tau-\tau^2).
\label{eqn:EstmLbTwozzc}
\end{align}
The two bounds 
(\ref{eqn:EstmLbOnezzc}) and (\ref{eqn:EstmLbTwozzc}) together 
with the bound 
$$
\log \frac{1}{a+b} \leq 
\min\left\{\log \frac{1}{a}, 
           \log \frac{1}{b}\right\} 
$$
yield that 
\begin{align}
& \lim_{n \to\infty }
\left(\frac{-1}{\tau^2 n}\right)
\log p_{C^{(n)}_{\theta} \lrvcz_{\theta}}
\left\{|\widehat{\theta}_n-\theta|\geq 
\tau 
\right\}
\leq (1+\tau)^2 
F_{\tau+\tau^2}^{\star}(\theta|R).
\label{eqn:EstmLbTwozzd}
\end{align}
By letting $\tau\to 0$ 
in (\ref{eqn:EstmLbTwozzd}), 
we have 
\begin{align}
& \lim_{\tau\to 0}\lim_{n \to\infty }
\left(\frac{-1}{\tau^2 n}\right)
\log p_{C^{(n)}_{\theta}\lrvcy_{\theta}}
\left\{|\widehat{\theta}_n-\theta|
\geq \tau \right\}
\leq 
F^{\star}(\theta|R).
\label{eqn:EstmLbTwozze}
\end{align}
Since we have the bound (\ref{eqn:EstmLbTwozze}) 
for any 
$$
\left\{(\varphi^{(n)},
\widehat{\theta}_n)\right\}_{n\geq 1}
\in \Psi(R),
$$ 
we have the bound   
$F^{\ast}(\theta|R)\leq  
F^{\star}(\theta|R).$ 
\hfill\IEEEQED
}

Based on this proposition we derive an upper bound 
of $F^{\ast}(\theta|R)$. 
We first look at the following quantity:
\begin{align*}
& \ExpF_{\oNe}(p_{\theta+\tau,X}\times p_{\theta+\tau,Y},
p_{\theta,XY})
=D({\cal M}(p_{\theta+\tau,X}, p_{\theta+\tau,Y})||p_{\theta,XY}). 
\end{align*}
Let 
$q_{(\theta,\theta+\tau), XY}$ be 
the unique probability distribution 
which attains the minimization defining 
$\ExpF_{\oNe}(p_{\theta+\tau,X}
\times $ $p_{\theta+\tau,Y}, p_{\theta,XY}).$
We have the following Pythagorean theorem:
\vspace*{-3mm}
\begin{align*}
&D(p_{\theta+\tau, XY}||p_{\theta,{X}{Y}})
=D(p_{\theta+\tau, XY}
  ||q_{(\theta,\theta+\tau), {X}{Y}})
\\
& \qquad + D(q_{(\theta,\theta+\tau),{X}{Y}}
      ||p_{\theta, {X}{Y}}).
\end{align*}
\begin{figure}[t]
\bc
\includegraphics[width=6.7
cm]{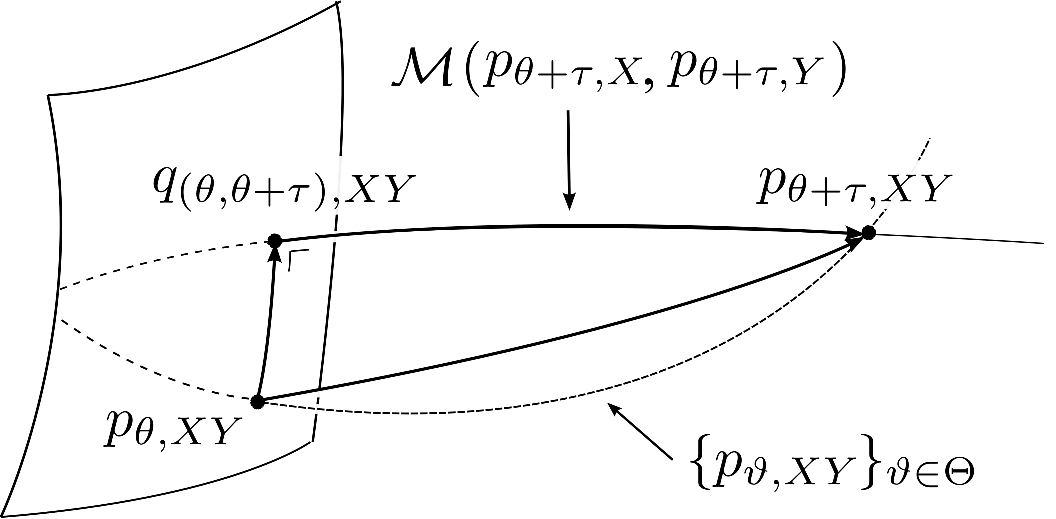}
\ec
\vspace*{-1mm}
\caption{
Pythagorean theorem for parameter estimation.   
}
\label{fig:PhthagoEst}
\vspace*{-3mm}
\end{figure}
Pythagorean theorem is shown in Fig. \ref{fig:PhthagoEst}. 
We set 
\begin{align*}
& \ExpF_{\oNe}(\theta,\theta+\tau)
\defeq 
\ExpF_{\oNe}(p_{\theta+\tau,X}\times p_{\theta+\tau,Y},
p_{\theta,XY}),
\\
&\widehat{\ExpF}_{\tWo}^{(\rm u)}
(R|\theta, \theta+\tau)
\defeq \widehat{\ExpF}_{\tWo}^{(\rm u)}(R|p_{\theta+\tau,XY},q_{(\theta,\theta+\tau),XY}).  
\end{align*}
In a similar manner we define  
$q_{(\theta,\theta-\tau), \overline{X}\,\overline{Y}}$, 
$\ExpF_{\oNe}(\theta,\theta-\tau)$, 
and $\wh{\ExpF}_{\tWo}^{(\rm u)}(R|\theta,\theta-\tau)$.
Since $p_{\theta,XY}$
is twice differentiable, we have
\begin{align}
&
\lim_{\tau \to 0} \frac{1}{\tau^2}
\ExpF_{\oNe}(\theta,\theta+\tau)
=\lim_{\tau \to 0} \frac{1}{\tau^2}
\ExpF_{\oNe}(\theta,\theta-\tau).
\label{eqn:limExPOne}
\end{align}
We denote the common value of 
the equality (\ref{eqn:limExPOne}) 
by $F_{\oNe}(\theta)$.  
By some analytical argument we can prove the 
following: 
\begin{align}
&
\lim_{\tau \to 0} \frac{1}{\tau^2}
\widehat{\ExpF}_{\tWo}^{(\rm u)}(R|\theta,\theta+\tau)
=\lim_{\tau \to 0} \frac{1}{\tau^2}
\widehat{\ExpF}_{\tWo}^{(\rm u)}
(R|\theta,\theta-\tau).
\label{eqn:limExPTwo}
\end{align}
We denote the common value of 
the equality (\ref{eqn:limExPTwo}) 
by $ F_{\tWo}^{(\rm u)}(\theta|R)$.  
From Theorem \ref{th:MainTh}, 
Propositions \ref{pro:proTheta}
and  \ref{pro:proEstimate}, we have the following:
\begin{Th}\label{mainThEstim} 
$$
F^{\ast}(\theta|R)\leq F_{\oNe}(\theta)
+F_{\tWo}^{(\rm u)}(\theta|R). 
$$
\end{Th}

\section{ Proofs of Theorems 
\ref{th:MainTh}, \ref{th:MainThTwo},
and \ref{th:MainThThr}}
\label{subsec:proofth}

\newcommand{\PrTwoaProof}{
\subsection{Proof of Property \ref{pr:prTwoE}
part a)}
\label{sub:PrTwoaProof}
}

In this section we prove Theorems 
\ref{th:MainTh}, \ref{th:MainThTwo}, 
and \ref{th:MainThThr}. 
Those theorems are proved by a standard argument of 
single letterization in network information theory.

Let $s=\varphi^{(n)}({\vcx})$ be 
an image of ${\vcx} \in {\cal X}^n$
by $\varphi^{(n)}$. Set $S=\varphi^{(n)}({\rvcx})$, 
$\overline{S}=\varphi^{(n)}({\ovrvcx})$.
For $t=1,2,\cdots,n$, we introduce the following 
two variables
$u_t\defeq (x^{t-1},s)$,
$v_t\defeq (x^{t-1},y_{[t]}^n)$.
We further introduce the following four 
random variables 
$U_t$, $\overline{U}_t$,
$V_t$, $\overline{V}_t$:
\begin{align*}
&U_t\defeq (X^{t-1},S),
 \overline{U}_t\defeq (
 \overline{X}^{t-1},
 \overline{S}),
          {V}_t\defeq {Y}_{t+1}^n,
 \overline{V}_t\defeq 
 \overline{Y}_{t+1}^n.
\end{align*}
By definition, it is obvious that
$$
p_{X|V_t}=p_{X_t},\:
p_{U_tX_t}=q_{\overline{U}_t
              \overline{X}_t}.
$$
Furthermore, we can prove the following: 
\begin{align}
\left.
\ba{l}
p_t=p_{U_tV_tX_tY_t}
    =(p_{U_t},p_{V_t|U_t},p_{X_t|U_tV_t},p_{Y_t|X_t}),
\\
q_t=q_{\overline{U}_t
        \overline{V}_t
        \overline{X}_t
        \overline{Y}_t}
    =(q_{\overline{U}_t},
      q_{\overline{V}_t|
         \overline{U}_t},
      q_{\overline{X}_t|
         \overline{U}_t
         \overline{V}_t},
      q_{\overline{Y}_t|
        \overline{X}_t}).
\ea
\right\}
\label{eqn:SdFhhaa}
\end{align}
Those are equivalent to 
\begin{align*}
& (U_t,V_t) \markov X_t \markov Y_t,\: 
(\overline{U}_t,\overline{V}_t) 
   \markov \overline{X}_t \markov \overline{Y}_t. 
\end{align*}

{\it Proof of Theorems 
\ref{th:MainTh} and \ref{th:MainThThr}:} 
Since we have 
$E^{(u^{\prime})}(R) \leq E^{(u)}(R)$, 
it suffices $E^{\star}(R) \leq E^{(u^{\prime})}(R)$ 
to prove Theorems \ref{th:MainTh} and \ref{th:MainThThr}. 
On $D(p_{S|{\lrvcy}}||
      q_{\overline{S}|{\lovrvcy}}|p_{\lrvcy})$, 
we have the following chain of equalities:   
\begin{align}
& D(p_{S           |  \lrvcy}||
    q_{\overline{S}|\lovrvcy}|p_{\lrvcy})
 =\sum_{s,{\lvcy}}p_{S{\lrvcy}}(s,{\vcy})
 \log \frac{p_{S|{\lrvcy}}(s|{\vcy})}
           {q_{\overline{S}|{\lovrvcy}}(s|{\vcy})}
\notag\\
&\MEq{a}\sum_{s,{\lvcx},{\lvcy}}
p_{S {\lrvcx} {\lrvcy} }(s,{\vcx},{\vcy})
\biggl[
\log \frac{p^n_{X|Y}({\vcx}|{\vcy})}
          {q^n_{ \overline{X}| 
                 \overline{Y}}
               ({\vcx}|{\vcy})}
-\log \frac{p_{{\lrvcx}|{\lrvcy}S}({\vcx}|{\vcy},s)}
           {q_{{\lovrvcx}|
               {\lovrvcy}\,
              \overline{S}}({\vcx}|{\vcy},s)}
\biggr]
\notag\\
&
=\sum_{t=1}^nD(p_{X_t|Y_t}||
           q_{\overline{X}_t|
              \overline{Y}_t}|p_{Y_t})
 -\sum_{s,{\lvcx},{\lvcy}}
   p_{S {\lrvcx} {\lrvcy} }(s,{\vcx},{\vcy})
  \log \frac{p_{{\lrvcx}|{\lrvcy}S}({\vcx}|{\vcy},s)}
           {q_{{\lovrvcx}|
               {\lovrvcy}\,
              \overline{S}}({\vcx}|{\vcy},s)}.
\label{eqn:AdSSa}
\end{align}
Step (a) follows from that $s=\varphi^{(n)}({\vcx})$ 
is a function of ${\vcx}$. Here we observe that for 
the quantities inside the logarithm we have the 
followings: 
\begin{align}
& \frac{p_{{\lrvcx}|{\lrvcy}S}({\vcx}|{\vcy},s)}
          {{q}_{{\lovrvcx}|
                {\lovrvcy}\,
              \overline{S}}({\vcx}|{\vcy},s)}
=\prod_{t=1}^n
\frac{p_{X_t|X^{t-1}{\lrvcy}S}(x_t|x^{t-1}{\vcy},s)}
     {q_{\overline{X}_t|
           \overline{X}^{t-1} 
           {\lovrvcy}\,
           \overline{S}}(x_t|x^{t-1}{\vcy},s)}
=\prod_{t=1}^n
\frac{p_{X_t|Y_tU_tV_t}(x_t|y_t,u_t,v_t)}
     {q_{\overline{X}_t|
         \overline{Y}_t 
         \overline{U}_t 
         \overline{V}_t}(x_t|y_t,u_t,v_t)}.
\label{eqn:AdSSb}
\end{align}
From (\ref{eqn:AdSSa}) and (\ref{eqn:AdSSb}), we have 
\begin{align}
&\frac{1}{n}D(p_{\varphi^{(n)}({\lrvcx}){\lrvcy}}||
              q_{\varphi^{(n)}({\lovrvcx}){\lovrvcy}})
=\frac{1}{n}\sum_{t=1}^n
\Bigl[D(p_{X_t|Y_t}||
       {q}_{\overline{X}_t|
            \overline{Y}_t}| p_{Y_t})
- D(p_{X_t|Y_t U_t V_t}||
       {q}_{\overline{X}_t|
            \overline{Y}_t
            \overline{U}_t
            \overline{V}_t}| p_{Y_tU_tV_t})\Bigr]
\notag\\
&=\frac{1}{n}\sum_{t=1}^n
\Bigl[D(p_{X_t|Y_t}||
       {q}_{\overline{X}_t|
            \overline{Y}_t}| p_{Y_t})
    - D(p_{X_tY_t U_t V_t}||
        {q}_{\overline{X}_t
             \overline{Y}_t
             \overline{U}_t
             \overline{V}_t})
+ D(p_{Y_t U_t V_t}||
           q_{\overline{Y}_t
              \overline{U}_t
              \overline{V}_t})\Bigr]
\notag\\
&\MEq{a} \frac{1}{n}\sum_{t=1}^n
\Bigl[   D(p_{Y_t U_t V_t}||
           q_{\overline{Y}_t
              \overline{U}_t
              \overline{V}_t})-
         D(p_{X_t U_t V_t}||
           q_{\overline{X}_t
              \overline{U}_t
              \overline{V}_t})\Bigr]
\notag\\
& =\frac{1}{n}\sum_{t=1}^n
\Bigl[ D(p_{Y_t|U_t V_t}||
         q_{\overline{Y}_t|
            \overline{U}_t
            \overline{V}_t}|p_{U_tV_t})
- D(p_{X_t|U_t V_t}||
           q_{\overline{X}_t|
              \overline{U}_t
              \overline{V}_t}|p_{U_tV_t})\Bigr].
\label{eqn:SdFFiiaa}
\end{align}
Step (a) follows from 
$$
\ba{l}
p_t=(p_{U_tV_tX_t},p_{Y_t|X_t}), 
q_t=(q_{\overline{U}_t
        \overline{V}_t
        \overline{X}_t},
      q_{\overline{Y}_t|
         \overline{X}_t}),
\\
p_{X_t}=q_{\overline{X}_t},\:
p_{Y_t}=q_{\overline{Y}_t}.
\ea
$$
For the rate constraint on $\varphi^{(n)}$, we have the 
following chain of inequalities:
\begin{align}
&n R \geq \log || \varphi^{(n)} ||
\geq \frac{1}{n} H(S) \geq H(S|{\rvcy})
\label{eqn:AsddP}\\
& =I(S;{\rvcx}|{\rvcy}) = 
H({\rvcx}|{\rvcy}T)- 
H({\rvcx}|{\rvcy}S)
=\sum_{t=1}^n \left[
 H(X_t|{\rvcy})-H(X_t|X^{t-1}{\rvcy}S)\right]
\notag\\
&= \sum_{t=1}^n \left[
 H(X_t|Y_t)-H(X_t|Y_tU_tV_t)\right]
=\sum_{t=1}^n I(U_tV_t;X_t|Y_t).
\label{eqn:AszddP}
\end{align}
Furthermore, we have 
\begin{align}
&n R \geq \log || \varphi^{(n)} ||
\geq H(S)=I(S;{\rvcx})=H({\rvcx})-H({\rvcx}|S)
\notag\\
&=\sum_{t=1}^n \left[H(X_t)-H(X_t|X^{t-1}S)\right]
 =\sum_{t=1}^n I(X^{t-1}S;X_t)=\sum_{t=1}^n I(U_t;X_t). \label{eqn:AsddPxxx}
\end{align}
From (\ref{eqn:AsddP}), 
     (\ref{eqn:AszddP}), 
     (\ref{eqn:AsddPxxx}), we have 
\begin{align}
& R \geq  
    \frac{1}{n}H(S)
    =\frac{1}{n}\sum_{t=1}^n I(U_t;X_t)
    \geq \frac{1}{n}H(S|{\rvcy})
    =\frac{1}{n}\sum_{t=1}^n I(U_tV_t;X_t|Y_t).
\label{eqn:RateLowBd}
\end{align}
In a similar manner we can prove the following:
\begin{align}
& R \geq  
    \frac{1}{n}H(\overline{S})
    =\frac{1}{n}H({S})
    =\frac{1}{n}\sum_{t=1}^n I(U_t;X_t)
    \geq \frac{1}{n}H(\overline{S}|\overline{{\rvcy}})
    =\frac{1}{n}\sum_{t=1}^n 
    I_{q_t}(\overline{U}_t\overline{V}_t;
      \overline{X}_t|\overline{Y}_t).
\label{eqn:RateLowBdb}
\end{align}

Let $J$ be the uniform distribution 
over $\{1,2,\cdots,n \}$. We assume that $J$ 
is independent all other random variables. 
We introduce the random variables $U=(U_{J},J)$, $V=(V_{J},J)$, 
$\overline{U}=(\overline{U}_{J},{J})$, and 
$\overline{V}=(\overline{V}_{J},J)$. 
Then, from
(\ref{eqn:SdFhhaa}),
(\ref{eqn:SdFFiiaa}), 
(\ref{eqn:RateLowBd}), and 
(\ref{eqn:RateLowBdb}),
for $n \in \mathbb{N}$, we have the following:
\begin{align}
& \frac{1}{n}
D(p_{\varphi^{(n)}({\lrvcx}){\lrvcy}}||
  q_{\varphi^{(n)}({\lovrvcx}){\lovrvcy}})
= D(p_{Y|UV}||
    {q}_{\overline{Y}
        |\overline{U}\,
         \overline{V}}|p_{UV})
-D(p_{X|UV}||
    {q}_{\overline{X}
        |\overline{U}\,
         \overline{V}}|p_{UV}),
\label{eqn:Asdqqa}\\
&   R \geq I(U;X)\geq 
\max\{I(UV;X|Y),
I_q(\overline{U}\,\overline{V};
    \overline{X}|\overline{Y})\},           
\label{eqn:Asdqqb}\\
& 
\left.
\ba{l}
p=p_{UVXY}
    =(p_{U},p_{V|U},p_{X|UV},p_{Y|X}),
\\
q=q_{\overline{U}\,
     \overline{V}\,
     \overline{X}\,
     \overline{Y} }
    =(p_{{U}},
      q_{\overline{V}|
         \overline{U}}
      q_{\overline{X}|
         \overline{U}\,
         \overline{V}},
   q_{\overline{Y}|
      \overline{X}}),
\\
p_{X|U}=q_{\overline{X}|
           \overline{U}}. 
\ea
\right\}
\label{eqn:SdFhhaaZz}
\end{align}
For $n\in \mathbb{N}$, we have the following:
\begin{align*}
&      \frac{1}{n}D(p_{\varphi^{(n)}
                ({\lrvcx}){\lrvcy}}||
       {q}_{\varphi^{(n)}({\lovrvcx})
                          {\lovrvcy}})
\MEq{a} D(p_{Y|UV}||
   {q}_{\overline{Y}
       |\overline{U}\,
        \overline{V}}|p_{UV})
        -D(p_{X|UV}||
       {q}_{\overline{X}
           |\overline{U}\,
            \overline{V}}|p_{UV})
\MLeq{b} 
 \check{\ExpF}_{\tWo}^{\rm (u^{\prime})}(R) \MEq{c}          {\ExpF}_{\tWo}^{\rm (u^{\prime})} (R). 
\end{align*}
Step (a) follows from (\ref{eqn:Asdqqa}).
Step (b) follows from (\ref{eqn:Asdqqb}),
                      (\ref{eqn:SdFhhaaZz}), 
         and the definition of $\check{\ExpF}_{\tWo}^{\rm (u^{\prime})}(R)$.
Step (c) follows from Property \ref{pr:prTwoEc} part a).
Thus ${\ExpF}_{\tWo}^{\star}(R)\leq {\ExpF}_{\tWo}^{\rm (u^{\prime})}(R)$ is proved. 
\hfill\IEEEQED

{\it Proof of Theorem \ref{th:MainThTwo}:} 
When $p_{XY}=p_{X}\times p_{Y}$, 
we have that $\rvcx\perp \rvcy$. 
Then we have $(U_t,X_t)\perp Y_t$ and 
$V_t \perp (U_t,X_t,Y_t)$.
From the above relationship, we have that 
$V_t\markov U_t \markov X_t$.  Hence 
we have the following: 
\begin{align}
\left.
\ba{l}
p_t=p_{U_tV_tX_tY_t}
    =(p_{U_t},p_{V_t|U_t},p_{X_t|U_t},p_{Y_t}),
\\
q_t=q_{\overline{U}_t
        \overline{V}_t
        \overline{X}_t
        \overline{Y}_t}
    =(q_{\overline{U}_t},
      p_{\overline{V}_t|
         \overline{U}_t}
      q_{\overline{X}_t|
         \overline{U}_t
         \overline{V}_t},
   q_{\overline{Y}_t|
      \overline{X}_t}),
\\
p_{U_tX_t}=q_{\overline{U}_t
              \overline{X}_t}.
\ea
\right\}
\label{eqn:SdFhhaab}
\end{align}
Those are equivalent to 
\begin{align*}
&  (U_t, X_t) \perp Y_t, V_t \markov U_t \markov X_t, 
\\ 
& (\overline{U}_t,\overline{V}_t), 
   \markov \overline{X}_t \markov \overline{Y}_t. 
\end{align*}
On $D(p_{S|{\lrvcy}}||
      q_{\overline{S}|{\lovrvcy}}|p_{\lrvcy})$, 
we have the same bound as (\ref{eqn:SdFFiiaa})
in the proof of Theorem \ref{th:MainTh}.
For the rate constraint on $\varphi^{(n)}$, we have the 
same bound as (\ref{eqn:AsddPxxx}) 
in the proof of Theorem \ref{th:MainTh}.
Let $J$ be the uniform distribution 
over $\{1,2,\cdots,n \}$. We assume that $J$ 
is independent all other random variables. 
We introduce the random variables $U=(U_{J},J)$, $V=(V_{J},J)$, 
$\overline{U}=(\overline{U}_{J},{J})$, and 
$\overline{V}=(\overline{V}_{J},J)$. 
Then, from  (\ref{eqn:SdFFiiaa}), 
            (\ref{eqn:AsddPxxx}), 
        and (\ref{eqn:SdFhhaab}), we have that for $n \in \mathbb{N}$, 
\begin{align}
& \frac{1}{n}
D(p_{\varphi^{(n)}({\lrvcx}){\lrvcy}}||
  q_{\varphi^{(n)}({\lovrvcx}){\lovrvcy}})
= D(p_{Y}||
    {q}_{\overline{Y}
        |\overline{U}\,
         \overline{V}}|p_{UV})
-D(p_{X|U}||
    {q}_{\overline{X}
        |\overline{U}\,
         \overline{V}}|p_{UV}),
\label{eqn:AsdqqaB}\\
&   R \geq I(U;X),
\label{eqn:AsdqqbB}\\
& \left.
  \ba{l}
p=p_{UVXY} =(p_{U},p_{V|U},p_{X|U},p_{Y}),
\\
q=q_{\overline{U}\,
     \overline{V}\,
     \overline{X}\,
     \overline{Y} }
    =(p_{{U}},
      q_{\overline{V}|
         \overline{U}},
      q_{\overline{X}|
         \overline{U}\,
         \overline{V}},
   q_{\overline{Y}|
      \overline{X}}),
\\
p_{X|U}=q_{\overline{X}|
           \overline{U}}.
\ea
\right\}
\label{eqn:SdFhhaaZzb}
\end{align}
The condition (\ref{eqn:SdFhhaaZzb}) and 
the two bounds (\ref{eqn:AsdqqaB}),(\ref{eqn:AsdqqbB}) 
yield that for $n\in \mathbb{N}$, 
\begin{align*}
&      \frac{1}{n}D(p_{\varphi^{(n)}
                ({\lrvcx}){\lrvcy}}||
       {q}_{\varphi^{(n)}({\lovrvcx})
                          {\lovrvcy}})
\MEq{a} D(p_{Y}||
   {q}_{\overline{Y}
       |\overline{U}\,
        \overline{V}}|p_{UV})
        -D(p_{X|U}||
       {q}_{\overline{X}
           |\overline{U}\,
            \overline{V}}|p_{UV})
\MLeq{b} \check{\ExpFb}_{\tWo}^{\rm (u)}(R) \MEq{c}
          \tilde{\ExpF}_{\tWo}^{\rm (u)}(R). 
\end{align*}
Step (a) follows from (\ref{eqn:AsdqqaB}).
Step (b) follows from (\ref{eqn:AsdqqbB}),
                      (\ref{eqn:SdFhhaaZzb}), 
and the definition of 
$\check{\ExpFb}^{\rm (u)}(R)$.
Step (c) follows from Property \ref{pr:prTwoE} part b).
Thus ${\ExpFb}_{\tWo}^{\star}(R)
\leq {\ExpFb}_{\tWo}^{\rm (u)}(R)$ 
is proved. \hfill\IEEEQED

\section*{\empty}

\appendix

\ApdaAAAA
\ApdLemZero
\ApdLemOneA
\PrLemProbZero
\ApdPrLemProb

\PrTwobProof
\PrTwobProofB
\PrTwoProofC
\PrTwoConvProof
\PrTwocProof
\PrTwoProof
\PrTwoProofB
\SeveralUpBsHead
\PrfofGoodUpb
\PrfofGoodtiUpb
\PrPropEstim

\bibliographystyle{IEEEtran}

\bibliography{RefEdByOh}
\end{document}